\documentclass[11pt]{article}

\usepackage[utf8]{inputenc}
\usepackage[T1]{fontenc}
\usepackage{amsmath,amsthm,amsfonts,amssymb,mathtools,bbm,mathdots,tensor}
\usepackage[sans]{dsfont}
\usepackage[mathscr]{eucal}
\usepackage{authblk}
\usepackage{enumitem}
\usepackage{slashed,extarrows,bigints,cancel}
\usepackage[new]{old-arrows}
\usepackage{graphicx}
\usepackage{float,caption,multirow,makecell,longtable}
\usepackage{bm}
\usepackage[font=small,labelfont=bf]{caption} %
\usepackage[dvipsnames]{xcolor}
\usepackage[]{hyperref}
\usepackage[sort,compress]{cite}
\usepackage{cprotect}
\hypersetup{colorlinks = true, linktoc=page, urlcolor=MidnightBlue, citecolor=red, linkcolor=ao!90!black}
\definecolor{ao}{rgb}{0.0, 0.5, 0.0}
\usepackage[hyperpageref]{backref}
\usepackage{booktabs} 
\usepackage{simpler-wick}
\usepackage{upgreek}
\usepackage{multirow}
\usepackage{array}
\usepackage{changepage}

\usepackage{tikz}
\usepackage{pgfplots}
\usetikzlibrary{decorations.markings, decorations.pathmorphing, arrows,calc,knots,hobby, decorations.pathreplacing, shapes.geometric, calc, arrows, arrows.meta,patterns,intersections, pgfplots.fillbetween,arrows.meta}

\pgfdeclarelayer{ft}
\pgfdeclarelayer{bg}
\pgfsetlayers{bg,main,ft}

\pgfplotsset{compat=1.18}

\tikzset{->-/.style={decoration={
			markings,
			mark=at position .58 with {\arrow{>[scale=2]}}},postaction={decorate}}}
\usepackage{tikz-cd}

\usepackage[top=20mm,left=29mm,right=29mm]{geometry}

\theoremstyle{definition}
\newtheorem{thr}{Theorem}[section]

\newtheorem{cor}[thr]{Corollary}
\newtheorem{prop}[thr]{Proposition}
\newtheorem{rmk}[thr]{Remark}

\newtheorem{dfn}[thr]{Definition}

\usepackage[most]{tcolorbox}

\newtcbox{\eqbox}[1][blue]{
    on line,
    math upper,
    colframe=#1,
    colback=white,
    boxrule=0.8pt,
    arc=0pt,
    boxsep=4pt,
    left=2pt,
    right=2pt,
    top=2pt,
    bottom=2pt
}

\usepackage{xcolor}
\usepackage{lipsum}
\usepackage{amsthm}

\newtheoremstyle{note}%
{3pt}%
{3pt}%
{\itshape\color{blue!70!black}}%
{}%
{}%
{.}%
{.5em}%
{\textcolor{blue!70!black}{\textbf{\thmname{#1} \thmnumber{#2}}}}%

\theoremstyle{note}

\newenvironment{eqaligned}
{%
\begin{equation}
    \begin{aligned}
    } 
{%
\end{aligned}
\end{equation}
\ignorespacesafterend}

\newenvironment{eqaligned*}
{%
\begin{equation*}
    \begin{aligned}
    } 
{%
\end{aligned}
\end{equation*}
\ignorespacesafterend}

\newenvironment{eqgathered}
{%
\begin{equation}
    \begin{gathered}
    } 
{%
\end{gathered}
\end{equation}
\ignorespacesafterend}

\newenvironment{eqgathered*}
{%
\begin{equation*}
    \begin{gathered}
    } 
{%
\end{gathered}
\end{equation*}
\ignorespacesafterend}

\theoremstyle{definition}
\newtheorem*{prf}{Proof}

\newcommand{\mscr}[1]{\mathscr{#1}}

\newcommand{\mfk}[1]{\mathfrak{#1}}
\newcommand{\mbs}[1]{\boldsymbol{#1}}
\newcommand{\mbb}[1]{\mathbb{#1}}

\newcommand{\mbf}[1]{\mathbf{#1}}
\newcommand{\msf}[1]{\mathsf{#1}}
\newcommand{\mcal}[1]{\mathcal{#1}}

\newcommand{\mrm}[1]{\mathrm{#1}}
\newcommand{\im}{\mathrm{i}}
\newcommand{\rd}{\mathrm{d}}
\newcommand{\wt}[1]{\widetilde{#1}}

\newcommand{\bz}{\bar{z}}
\newcommand{\bw}{\bar{w}}

\newcommand{\g}{\mfk{g}}
\newcommand{\A}{\msf{A}}
\newcommand{\B}{\msf{B}}
\newcommand{\F}{\msf{F}}

\newcommand{\bun}{\text{Bun}_G(C)}

\newcommand{\dbar}{\overline\partial}

\newcommand{\cA}{\mcal{A}}
\newcommand{\cF}{\mcal{F}}

\newcommand{\fd}{\mathfrak{d}}
\newcommand{\fg}{\mathfrak{g}}
\newcommand{\fh}{\mathfrak{h}}
\newcommand{\fp}{\mathfrak{p}}

\newcommand{\CA}{{\mathcal A}}

\newcommand{\CE}{{\mathcal E}}

\newcommand{\CK}{{\mathcal K}}

\newcommand{\CO}{{\mathcal O}}

\newcommand{\CT}{{\mathcal T}}

\newcommand{\R}{{\mathbb R}}
\newcommand{\C}{{\mathbb C}}

\newcommand{\wh}{\widehat}

\newcommand{\End}{\mathrm{End}}

\newcommand{\Hom}{\mathrm{Hom}}

\newcommand{\lbb}{[\![}
\newcommand{\rbb}{]\!]}

\newcommand{\be}{\begin{equation}}
\newcommand{\ee}{\end{equation}}

\renewcommand{\footnoterule}{\vfill\kern -3pt \hrule width 0.4\columnwidth \kern 2.6pt}

\newcommand*\ovl[1]{%
  \vbox{%
    \hrule height 0.8pt%
    \kern 0.30ex%
    \hbox{%
      \kern 0.0em%
      \ifmmode#1\else\ensuremath{#1}\fi%
      \kern 0.05em%
    }%
  }%
}

\newlength{\bibitemsep}
\newlength{\bibparskip}
\let\oldthebibliography\thebibliography
\renewcommand\thebibliography[1]{%
  \oldthebibliography{#1}%
  \setlength{\parskip}{\bibitemsep}%
  \setlength{\itemsep}{\bibparskip}%
}

\makeatletter
\renewcommand{\paragraph}{%
  \@startsection{paragraph}{4}%
  {\z@}{1.ex \@plus 1ex \@minus .2ex}{-1em}%
  {\normalfont\normalsize\bfseries}
}
\makeatother

\allowdisplaybreaks
\numberwithin{equation}{section}

\definecolor{Passage}{RGB}{185,23,36}
\definecolor{Proposal}{RGB}{12,68,184}

\makeatletter

\newcommand{\ReviewLabel}[1]{%
    \let\ReviewSaveLabel\ltx@label
    \def\ltx@label##1{\ReviewSaveLabel{#1}}%
}

\newcommand{\ReviewRef}[2]{%
    \expandafter\let\expandafter\ReviewSavedRef
    \csname r@#2\endcsname
    \expandafter\let\csname r@#1\endcsname
    \ReviewSavedRef
}

\makeatother

\title{\vspace{-2cm}\bf\LARGE\centering Integrable Spin-Chain Models for General Riemann Surfaces: The Case of Cotangent Lie Algebras}

\author[a]{Raschid Abedin\footnote{\href{mailto:raschid.abedin@uni-hamburg.de}{\texttt{raschid.abedin@uni-hamburg.de}}}}
\author[b,c,d]{Seyed Faroogh Moosavian\footnote{\href{mailto:sfmoosavian@gmail.com}{\texttt{sfmoosavian@gmail.com}}}}
\author[e]{Wenjun Niu\footnote{\href{mailto:wjniu950925@gmail.com}{\texttt{wjniu950925@gmail.com}}}}

\affil[a]{{\small  Fachbereich Mathematik, Universit\"at Hamburg, Bundesstraße 55, 20146 Hamburg, Germany}}
\affil[b]{{\small Mathematical Institute, University of Oxford, Woodstock Road, Oxford, OX2 6GG, United Kingdom}}
\affil[c]{{\small Shanghai Institute for Mathematics and Interdisciplinary Sciences, Block A, International Innovation Plaza, No. 657 Songhu Road, Yangpu District, Shanghai, China}}
\affil[d]{{\small Department of Physics, Sharif University of Technology, P.O. Box 11155-9161, Tehran, Iran}}
\affil[e]{{\small Perimeter Institute for Theoretical Physics, 31 Caroline Street, Waterloo, ON N2L 2Y5, Canada}}

\date{}

\begin{document}

\maketitle

\vspace{-1cm}
\begin{abstract}
We construct integrable spin chains whose spectral parameters lie on a general compact Riemann surface $C$ of arbitrary genus $g$ and whose $r$-matrix coefficients take values in $T^*\g$, the cotangent Lie algebra associated with a complex simple Lie algebra $\g$. The dynamical parameters are supplied by local coordinates on the regularly stable locus of the moduli space of holomorphic $G$-bundles on $C$, where $\g=\mrm{Lie}(G)$. As such, these $r$-matrices evade the Belavin--Drinfeld classification of the (non-dynamical) classical Yang--Baxter equation and the Etingof--Varchenko classification for its dynamical counterpart. On the mathematical side, we describe the \v{C}ech construction of spectral classical dynamical $r$-matrices and develop a Dolbeault construction from splittings of the deformation sequence of a holomorphic $G$-bundle on $C$. The kernels of the projected inverse of the Dolbeault operator are defined at all pairs of distinct spectral points for each bundle in a local family. We derive a generalized classical dynamical Yang--Baxter equation for this family of kernels. Finally, we describe the formal quantization of the \v{C}ech construction by dynamical twisting of the Yangian associated with $T^*\g$ and examine the singularities that arise in the analogous Dolbeault quantization. We then supply the physical counterpart of the story by studying four-dimensional holomorphic-topological (HT) BF theory on $\Sigma\times C$, where $C$ and $\Sigma$ play the role of holomorphic and topological planes of the theory, respectively. We first show that the algebra of gauge transformations of the theory is $T^*\g$. We then construct line defects carrying representations of $T^*\g$, including lines with holomorphic derivative couplings, and compute their crossing at order $\hbar$ on a fixed classical background given by a holomorphic $G$-bundle on $C$. With an appropriate gauge choice, we express this crossing in terms of the kernel of the projected inverse of the Dolbeault operator on the chosen background $G$-bundle on $C$. We compute this kernel explicitly for holomorphically trivial and nontrivial bundles, thereby, by our mathematical construction and the general philosophy of HT theories, providing explicit formulas for classical dynamical $r$-matrices of our integrable spin chains. We also comment on the construction of the quantum $R$-matrix. Finally, we connect our setup to four-dimensional $\mscr{N}=2$ supersymmetric gauge theory by constructing the classical Batalin--Vilkovisky (BV) master action of Kapustin's $\beta''$ twist of the pure $\mscr{N}=2$ vector multiplet and explicitly reducing it to the classical BV master action of 4d HT BF theory.
\end{abstract}

\pagenumbering{gobble}
\pagebreak 
\pagenumbering{roman}
\tableofcontents
\pagenumbering{arabic}

\setcounter{section}{-1}

\section{Introduction}
\label{sec:introduction}
The equations of motion of a Hamiltonian system can sometimes be solved by exploiting its conserved quantities. Liouville's criterion makes this precise: A classical Hamiltonian system with $n$ degrees of freedom is integrable in Liouville's sense if it has $n$ functionally independent first integrals, including the Hamiltonian, whose pairwise Poisson brackets vanish. Under suitable regularity hypotheses, these integrals reduce the solution of Hamilton's equations to quadratures, that is, to the evaluation of integrals \cite{Liouville185505}. This is what makes integrability useful even for systems whose equations of motion are nonlinear and coupled. In physics, one often studies an intractable system as a small deformation of a solvable integrable system. The known solution then gives a starting point for perturbation theory. Hence, the study of such systems is of utmost importance. 

\subsection{Integrable Spin Chains and Their Spectral Parameters}\label{sec:integrable spin chains and their spectral parameters}

\smallskip Some of the simplest examples of quantum integrable systems are spin-chain models, in which the degrees of freedom live at discrete sites along a one-dimensional chain, and the dynamics is governed by a Hamiltonian. At each site, the state space carries a representation of a Lie algebra $\g$ or, more generally, of an associated quantum group. The quantum space of the chain is the tensor product of the state spaces at all sites. An early example is the Heisenberg spin chain, the one-dimensional version of the exchange model that Heisenberg introduced to describe ferromagnetism \cite{Heisenberg192809}.

\smallskip There are two separate questions regarding such a spin chain. The first is whether $\g$ is a symmetry of the system. The second is whether the system is integrable. For the spin chains considered here, the aim is to find a family of commuting conserved operators that contains or generates the Hamiltonian. The answer to the first question is straightforward: The generators of $\g$, or of a Lie subalgebra thereof, act as symmetries if they commute with the Hamiltonian. The question of integrability is much more subtle. One way to solve the energy eigenvalue problem is to propose an ansatz for the eigenstates and check it against the Schr\"odinger equation, as in Bethe's coordinate ansatz \cite{Bethe193103}. The quantum inverse scattering method provides a systematic construction of such a family. The algebraic Bethe ansatz then provides a way to find their joint eigenstates in many models \cite{SklyaninTakhtadzhyanFaddeev197908,Faddeev199605}. These operators organize the states by their joint eigenvalues and, in many interacting models, make exact calculations of the energy spectrum possible.

\smallskip A standard construction starts with an $R$-matrix $R(u,v)$, an operator on the tensor product of two representation spaces assigned spectral parameters $u$ and $v$. To construct the transfer matrix $t(u)$, we introduce an auxiliary representation space with spectral parameter $u$. We use the $R$-matrix to couple this space to each site in turn, compose the resulting operators in the order of the sites, and take the trace over the auxiliary space. The spectral parameters assigned to the sites are held fixed, so varying $u$ gives a family of operators on the same quantum space.

\smallskip In the transfer-matrix construction, the exchange relation at each site is the quantum Yang--Baxter equation applied to two auxiliary spaces and the state space at that site. The equation reads
\begin{equation}\label{eq:quantum Yang Baxter equation in the introduction}
R_{12}(u,v)R_{13}(u,w)R_{23}(v,w)=R_{23}(v,w)R_{13}(u,w)R_{12}(u,v).
\end{equation}
Here, $u,v,w$ are the spectral parameters of three representation spaces, and $R_{ij}$ acts on factors $i$ and $j$ and as the identity on the remaining factor. In the study of one-dimensional many-body systems with contact interactions \cite{McGuire196405}, this equation expresses the consistency of different orders of pairwise scattering \cite{Yang196712}. It also appears in the solution of the eight-vertex model \cite{Baxter197104,Baxter197203}, which was later extended to arbitrary planar lattices \cite{Baxter197805}. As we will explain in \S\ref{sec:classification of curves of spectral parameters and its limitations}, under certain assumptions, the possible space on which the spectral parameter can take value are $\C$, $\C^\times$, and $\mbb{E}_\tau$, where $\mbb{E}_\tau$ is an elliptic curve with the complex structure $\tau$.  

\smallskip When $R$ is generically invertible, \eqref{eq:quantum Yang Baxter equation in the introduction} implies that the transfer matrices constructed above commute, $[t(u),t(v)]=0$ \cite{SklyaninTakhtadzhyanFaddeev197908,Faddeev199605}. Expanding $t(u)$ about a regular value of the parameter gives commuting coefficients. For a homogeneous periodic chain with the same representation at each site and in the auxiliary space, the common site parameter is a regular point if the $R$-matrix there permutes the two tensor factors. The logarithmic derivative of $t(u)$ at that point gives the local Hamiltonian, as shown in \eqref{eq:transfer-matrix} and \eqref{eq:local-hamiltonian}. Together these conditions give a sufficient criterion for integrability. One can also establish integrability by constructing commuting conserved operators directly, without an $R$-matrix. If the proposed $R$-matrix fails to satisfy the Yang--Baxter equation, commutativity of the associated transfer matrices requires a separate proof.

\smallskip One can also introduce a dynamical $R$-matrix which depends on the spectral parameters and on an additional variable $\lambda\in\mfk h^*$, where $\mfk h$ is an Abelian Lie algebra acting diagonally on the representation spaces. In the exchange relation, the weight of the remaining tensor factor specifies a shift of $\lambda$. To write this relation, set $(u_1,u_2,u_3)=(u,v,w)$ and abbreviate $R_{ij}(u_i,u_j;\xi)$ to $R_{ij}(\xi)$. The quantum dynamical Yang--Baxter equation is \cite{FelderVarchenko199605,EtingofVarchenko199708}
\begin{eqaligned}\label{eq:quantum dynamical Yang Baxter equation in the introduction}
&R_{12}(\lambda-\hbar h^{(3)})R_{13}(\lambda)R_{23}(\lambda-\hbar h^{(1)})=R_{23}(\lambda)R_{13}(\lambda-\hbar h^{(2)})R_{12}(\lambda).
\end{eqaligned}
On a tensor whose $k$th factor has weight $\mu_k\in\mfk h^*$, the argument $\lambda-\hbar h^{(k)}$ means $\lambda-\hbar\mu_k$. The quantum dynamical Yang--Baxter equation first appeared in Liouville theory \cite{GervaisNeveu198405}. Felder formulated the equation with an elliptic spectral parameter and obtained its classical limit from the compatibility of the Knizhnik--Zamolodchikov--Bernard equations \cite[Secs.~2 and~3, Eqs.~(5) and~(6)]{Felder199407}.

\smallskip In the construction of elliptic spin chains, the transfer operators act on meromorphic functions of $\lambda$ valued in the zero-weight subspace of the quantum space \cite[Sec.~2, Thm.~1]{FelderVarchenko199605}. The bundle interpretation of $\lambda$ comes from taking $\mfk h$ to be the Lie algebra of a maximal torus $\mbb{T}\subset G$. A degree-zero $\mbb{T}$-bundle on an elliptic curve $C$ associates a degree-zero line bundle to each character of $\mbb{T}$. Choosing a basis of the character lattice therefore describes the $\mbb{T}$-bundle by $\dim\mfk h$ points of $\mrm{Pic}^0(C)$, where $\mrm{Pic}^0(C)$ is the degree-zero component of the Picard variety of $C$, i.e. the space of isomorphism classes of line bundles on $C$. Local additive coordinates on these factors give a parameter in $\mfk h$, which an invariant form identifies with $\lambda\in\mfk h^*$ \cite{Felder199609}.

\smallskip On the other hand, there is no holomorphically nontrivial vector bundle on $\C$ and $\C^\times$, as these are noncompact Riemann surfaces \cite[Theorem 30.4]{Forster1981}. Noting that the compactification of both $\C$ and $\C^\times$ is $\mbb P^1$, one can see that the same source of parameters is absent on $\mbb P^1$, where $\mrm{Pic}^0(\mbb P^1)$ consists of a single point. In the ordinary rational and trigonometric constructions on $\C$ and $\C^\times$, the bundle on the compactification $\mbb P^1$ is fixed and the boundary conditions leave no additional bundle parameter. Rational and trigonometric dynamical $R$-matrices can still be constructed by introducing an independent variable in the dual of a Cartan subalgebra \cite[Sec.~4.3]{EtingofVarchenko199703}.

\smallskip Whether we consider non-dynamical or dynamical $R$-matrices, the transfer matrix depends on a single complex parameter, yet its expansion can supply many conserved operators. The curve of spectral parameters specifies the global range of that parameter. In the standard rational construction, it is the complex line, which compactifies to $\mbb{P}^1$. The trigonometric construction uses the multiplicative parameter on $\mbb{C}^{\times}$, while the elliptic construction uses a complex parameter modulo a lattice of two periods. The choice of curve matters because it governs how local expressions for the $R$-matrix fit together and what poles are possible. This leads to the question of how the construction extends to curves of higher genus, which is the main aim of the present work.

\subsection{Classification of Curves of Spectral Parameters and Its Limitations}\label{sec:classification of curves of spectral parameters and its limitations}

The transfer-matrix method described above starts with a solution $R(u,v)$ of the quantum Yang--Baxter equation \eqref{eq:quantum Yang Baxter equation in the introduction}. The local Lax operator at site $i$ is $R(u,z_i)$, acting on the auxiliary representation at $u$ and the site representation at $z_i$. Classifying solutions of the equation is therefore a step towards classifying spin chains obtained by this method. Since both spectral arguments range over a common curve, a first question is which curves can serve as their domain.

\smallskip A first set of restrictions comes from the classical limit. If the quantum $R$-matrix is normalized so that $R$ has the following expansion
\begin{equation}\label{eq:quantum R-matrix expansion in the introduction}
    R=\mathbf{1}+\hbar r+\mcal{O}(\hbar^2),
\end{equation}
the coefficient of $\hbar^2$ in \eqref{eq:quantum Yang Baxter equation in the introduction} gives the classical Yang--Baxter equation
\begin{equation}\label{eq:classical Yang Baxter equation in the introduction}
[r_{12},r_{13}]+[r_{12},r_{23}]+[r_{13},r_{23}]=0.
\end{equation}
Here, $r_{ij}$ acts in tensor factors $i$ and $j$ and is evaluated at their spectral parameters $z_i,z_j$.

\smallskip To study the solutions of \eqref{eq:classical Yang Baxter equation in the introduction}, Belavin and Drinfeld make the following assumptions \cite[Thm.~1.1 and Sec.~5]{BelavinDrinfeld198207}
\begin{enumerate}
    \item The Lie algebra $\g$ is finite-dimensional, complex and simple.
    \item The solution of \eqref{eq:classical Yang Baxter equation in the introduction} has difference form $r(z_i,z_j)=\widetilde r(z_i-z_j)$, where $\widetilde r$ is a $\g\otimes\g$-valued meromorphic germ at zero.\footnote{A meromorphic germ at zero is represented by a meromorphic function on a neighborhood of zero. Two such functions define the same germ if they agree on a smaller neighborhood of zero.}
    \item The solution is nondegenerate, meaning that contraction with $\widetilde r(z)$ gives an isomorphism $\g^*\to\g$ for generic $z$.
\end{enumerate}
Under these assumptions, the solution extends meromorphically to $\C$, and its simple poles form a discrete subgroup of the additive group $\C$. The rank of this subgroup is zero, one or two, giving the rational, trigonometric and elliptic types, respectively. The corresponding curves of spectral parameters are $\C$, $\C^\times$, and an elliptic curve $\mbb{E}_\tau$, where $\tau$ denotes the complex structure of the elliptic curve. This is the Belavin--Drinfeld trichotomy. The elliptic case occurs only for Lie algebras of type $A$.

\smallskip In a separate result, Belavin and Drinfeld start with a nondegenerate meromorphic solution $r(z_i,z_j)$ of \eqref{eq:classical Yang Baxter equation in the introduction} for a complex simple $\g$. They show that a local change of spectral coordinate and spectral-parameter-dependent automorphisms of $\g$ bring the solution to difference form \cite{BelavinDrinfeld198307}. See also \cite[Sec.~1]{Abedin202107} for the distinction between this local reduction and the trichotomy.

\smallskip The same classification question arises for the quantum dynamical Yang--Baxter equation \eqref{eq:quantum dynamical Yang Baxter equation in the introduction}. In its classical limit, the shifts of the dynamical variable give rise to derivatives with respect to that variable \cite[Secs.~2 and~3, Eqs.~(5) and~(6)]{Felder199407}. The classification of Etingof and Varchenko uses the following assumptions \cite[Sec.~4.1 and Thm.~4.2]{EtingofVarchenko199703} 
\begin{enumerate}
    \item The Lie algebra $\g$ is finite-dimensional, complex and simple. The dynamical variable $\lambda$ lies in the dual $\mfk h^*$ of a Cartan subalgebra $\mfk h\subset\g$.
    \item The spectral arguments enter through $z=z_i-z_j$. The solution $r(\lambda,z)$ is a $\g\otimes\g$-valued meromorphic germ along $\mfk h^*\times\{0\}\subset\mfk h^*\times\C$ and satisfies the classical dynamical Yang--Baxter equation. Here $0$ is the origin of the spectral $z$-plane.
    \item The solution has zero weight for the diagonal action of $\mfk h$ and satisfies the generalized unitarity relation, $r_{12}(\lambda,z)+r_{21}(\lambda,-z)=0$.
    \item The residue at $z=0$ is a fixed nonzero multiple of the Casimir tensor.
\end{enumerate}
Up to the gauge transformations of the classification, every such germ is equivalent to a rational, trigonometric or elliptic solution. Unlike the non-dynamical case classified by Belavin and Drinfeld, the elliptic dynamical solutions exist for every complex simple $\g$.

\smallskip An important assumption in both classifications is the rapidity-difference property. The three spectral types correspond to the additive group $\C$, the multiplicative group $\C^\times$, and an elliptic curve $\mbb{E}_\tau$ with a choice of origin. The group law makes the difference of two spectral points meaningful, as a ratio in the multiplicative case. Both classifications leave open solutions in which the two spectral points enter independently. This formulation depending on two independent points also makes sense on a compact curve of genus $g\geq 2$, where the negative degree of the tangent bundle rules out a holomorphic group law on the curve itself. The study of such solutions is the main topic of the present paper. In an upcoming work, we consider the geometric classification of classical dynamical $r$-matrices \cite{AbedinMoosavianNiu2027II}.

\subsection{Possibility of Genus-\texorpdfstring{$g\ge 2$}{g >= 2} Curves of Spectral Parameter}\label{sec:possibility of higher genus curves of spectral parameters}

The classification results stated in \S\ref{sec:classification of curves of spectral parameters and its limitations} raise the question of whether an integrable spin-chain model can have a curve of spectral parameters of genus $g\ge 2$. 

\subsubsection{What is Already Known?}

To the best of our knowledge, at least two families of examples are known.

\begin{enumerate}
    \item In the special branch of the three-state vertex models of \cite{Martins201303}, the curve of spectral parameters has genus five for generic values of the coupling $U$ in its defining equation \cite[Eq.~(4)]{Martins201706}. The $R$-matrix depends separately on the two spectral points. Taking the logarithmic derivative of the transfer matrix at its regular point gives the Hamiltonian of an integrable spin-$1$ chain. The eigenvalues of the transfer matrix and the spectrum of the associated chain were studied for this branch in \cite[Secs.~2 and~3]{Martins201706}.\footnote{As a side comment, we note that there exists a separate nineteen-vertex model, the weights lie on an algebraic threefold. Its zero-field subvariety is birational to a K3 surface \cite{Martins201410}.}

    \item In the chiral Potts model, the local Boltzmann weights depend on two points of the curve of spectral parameters, which is called the rapidity curve. The star-triangle relation for these weights implies that the transfer matrices commute. In the three-state model, the rapidity curve has genus ten for generic values of the parameters of the model  \cite{AuYangMcCoyPerkTangYan198708,BaxterPerkAuYang198803}. Bazhanov and Stroganov established the relation to the six-vertex model with its deformation parameter at a root of unity \cite{BazhanovStroganov199005}. The $\mbb Z_N\times\mbb Z_N$ and $(\mbb Z_N)^{\times(n-1)}$ generalizations are described in \cite{BazhanovKashaevMangazeev1990,BazhanovKashaevMangazeevStroganov199105}. A representation-theoretic construction of generalized chiral Potts models uses minimal cyclic representations of $U_q(\widehat{\mfk{gl}}(n,\C))$ with $q^N=1$ \cite{DateJimboKeiMiwa199103}. The braid group representations arising from these models are studied in \cite{DateJimboMikiMiwa199201}.
\end{enumerate}

\smallskip In fact, for a prescribed compact curve $C$ of genus $g\ge 2$, one can obtain an $R$-matrix by pulling back a rational solution along a meromorphic map $C\to\mbb P^1$. To obtain such a map, fix $p\in C$. By Riemann--Roch Theorem, $h^0(C,\mcal{O}_C((g+1)p))\geq (g+1)+1-g=2$. This gives a nonconstant meromorphic function $f$ on $C$ whose only pole is at $p$ and whose pole order is at most $g+1$.

\smallskip Given a rational difference-form solution $R_{\mrm{rat}}$, set
\begin{equation}\label{eq:pullback of a rational R matrix in the introduction}
R_C(u,v)\coloneqq R_{\mrm{rat}}(f(u)-f(v)).
\end{equation}
Substituting $f(u),f(v),f(w)$ for the three spectral parameters in the rational Yang--Baxter equation proves \eqref{eq:quantum Yang Baxter equation in the introduction} for $R_C$ wherever all the factors are defined. The equality extends as a meromorphic identity on $C^3$. For site parameters $z_i$ at which $f$ is finite, the resulting transfer matrix is the rational transfer matrix with auxiliary parameter $f(u)$ and site parameters $f(z_i)$. Thus, the transfer matrices commute, and their dependence on the spectral points of $C$ factors through $f$.\footnote{For the poles of the pullback, see \S\ref{sec:classical r matrices on higher genus curves}. For the defining equations of the chiral Potts rapidity curve, see \cite{BaxterPerkAuYang198803}.}

\smallskip Holomorphic bundles on higher-genus curves supply dynamical variables for classical $r$-matrices. Felder uses such matrices to express the Knizhnik--Zamolodchikov--Bernard connection on the bundle of conformal blocks \cite{Felder199609}. In the Hitchin system, $r$-matrices encode the Poisson brackets of the Lax differential \cite{Hitchin1987,Dolgushev200209,Abedin202401}. Loop group uniformization also gives a cotangent-valued dynamical $r$-matrix in formal spectral coordinates \cite{AbedinNiu202411}.

\subsubsection{The Approach of the Present Work}

In the problem considered here, the compact curve $C$ is given. We seek classical dynamical $r$-matrices defined at every pair of distinct spectral points on $C$, with the holomorphic $G$-bundle on $C$ supplying the dynamical parameters. The Dolbeault construction of the classical dynamical $r$-matrix in \S\ref{sec:dolbeault_rmat_construction} uses the following data.
\begin{enumerate}
    \item A complex simple Lie algebra $\g=\mrm{Lie}(G)$ and its cotangent Lie algebra $T^*\g\coloneqq \g\oplus_{\mrm{ad}^*}\g^*$.
    \item A prescribed compact Riemann surface $C$ of arbitrary genus $g$ and two independently varying spectral points $p_1,p_2\in C$ with $p_1\ne p_2$.
    \item A local analytic chart of the regularly stable locus of $\mrm{Bun}_G(C)$, the moduli stack of holomorphic $G$-bundles on $C$, together with a family $P_\lambda$ over the chart. The coordinates $\lambda$ supply the dynamical variables.
    \item A choice of Dolbeault operators representing the bundles in this family. Differentiating these operators with respect to $\lambda$ splits the deformation sequence by selecting $(0,1)$-form representatives of $H^1(C,\g_{P_\lambda})$.
\end{enumerate}

The quantum dynamical $R$-matrix of \cite{AbedinNiu202411} is constructed over a formal neighborhood of a regularly stable $G$-bundle, with both spectral variables in a formal disc at a chosen point of $C$. The Dolbeault construction here gives a classical $r$-matrix that can be evaluated at any pair of distinct points of $C$, as the bundle varies in a local analytic family.

\subsection{Holomorphic-Topological Theories as a Guiding Framework}\label{sec:holomorphic topological theories as a guiding framework}

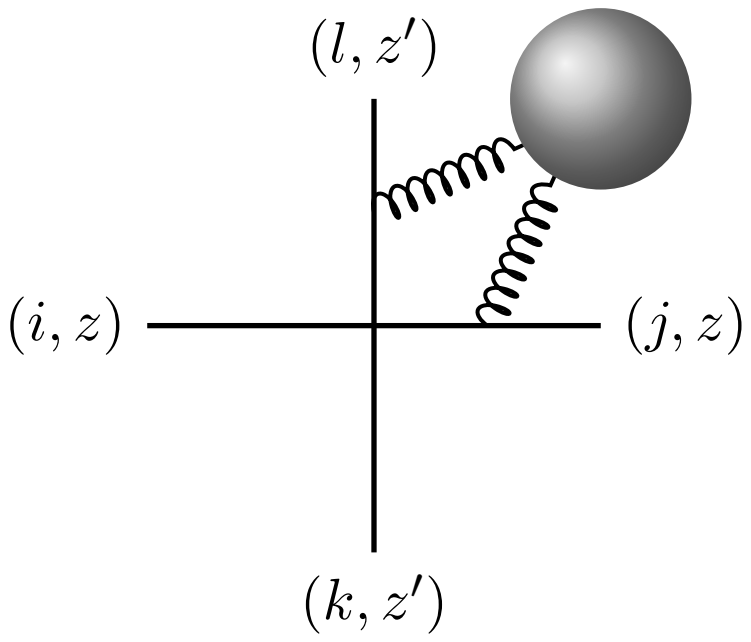
\begin{figure}[htbp]
    \centering
    \begin{tikzpicture}
        \draw[line width=1pt] (-1.5,0) node[left]{$(i,z)$} -- (1.5,0) node[right]{$(j,z)$};
        \draw[line width=1pt] (0,-1.5) node[below]{$(k,z')$} -- (0,+1.5) node[above]{$(l,z')$};
        \draw[decorate, decoration={coil, amplitude=.1cm, segment length=.125cm, aspect=.4}, line width=.75pt] (.75,0) -- (1.2,1);
        \draw[decorate, decoration={coil, amplitude=.1cm, segment length=.125cm, aspect=.4}, line width=.75pt] (0,.75) -- (1,1.2);
        \shade[ball color=gray!60] (1.5,1.5) circle (.6cm);
    \end{tikzpicture}
    \caption{Two line operators at $z$ and $z'$ in $C$. The straight segments are their projections to $\Sigma$, and the coils indicate couplings to the bulk fields.}
    \label{fig:crossing of line operators in the introduction}
\end{figure}

In recent years, a field-theoretic approach to integrable spin-chain models has been developed using holomorphic-topological theories \cite{Costello201308,CostelloWittenYamazaki201709,CostelloWittenYamazaki201802}. Consider a four-dimensional theory on $\Sigma\times C$ that is topological along $\Sigma$ and holomorphic along $C$. The line operators used in this approach run along curves in $\Sigma$ and are placed at fixed points of $C$. The sites of a one-dimensional spin chain give one direction of a lattice, and successive steps of its discrete evolution give the other. The lattice is formed by the projections of the line operators to $\Sigma$, with a local operator at each crossing. Fig.~\ref{fig:crossing of line operators in the introduction} shows the projections to $\Sigma$ of two lines at distinct points $z,z'\in C$. The lines are disjoint in $\Sigma\times C$, and the crossing of their projections gives the matrix element of $R(z,z')$ from the incoming states labeled by $i,k$ to the outgoing states labeled by $j,l$. For the local Lax operator $R(u,z_i)$, the two points are the auxiliary parameter $u$ and the parameter $z_i$ of site $i$. With three lines at distinct points of $C$, moving one projected line across the crossing of the other two reverses the order of the three pairwise crossings. Topological invariance equates the resulting operators, giving a schematic proof of the Yang--Baxter equation \eqref{eq:quantum Yang Baxter equation in the introduction}.

\smallskip To obtain a transfer matrix, the site lines are placed at $z_1,\ldots,z_N\in C$, and one considers an the auxiliary line at $u$ crossing them in order. The crossings give the ordered product of local Lax operators. Closing the auxiliary line takes the trace over its representation. The monodromy and transfer matrices are given in \eqref{eq:monodromy} and \eqref{eq:transfer-matrix}.

\smallskip Four-dimensional Chern--Simons (CS) theory is a well-studied example of this approach. It gives a gauge-theoretic realization of the rational, trigonometric and elliptic spin chains  \cite{Costello201308,CostelloWittenYamazaki201709,CostelloWittenYamazaki201802}. The action uses a meromorphic one-form $\omega$ on the compactification $\overline C$ of the curve of spectral parameters. The standard choices in the three cases are $\rd z$, $\rd z/z$ and $\rd z$, respectively, on $\C$, $\C^\times$ and an elliptic curve \cite[Sec.~3.2]{CostelloWittenYamazaki201709}. These differentials have no zeros. The divisor of a nonzero meromorphic differential has degree $2g(\overline C)-2$. With only poles contributing to this degree, it is nonpositive, so $g(\overline C)\leq 1$. For further applications and developments, see \cite{IshtiaqueMoosavianZhou201809,CostelloYagi201810,BittlestonSkinner201903,Vicedo201908,DelducLacroixMagroVicedo201909,AshwinkumarTan201910,Schmidtt201912,FukushimaSakamotoYoshida202003,CostelloStefanski202005,Tian202005,TianHeChen202007,BeniniSchenkelVicedo202008,Stedman202009,BittlestonSkinner202011,CaudrelierStoppatoVicedo202012,Zucchini202101,FukushimaSakamotoYoshida202105,Schmidtt202109,IshtiaqueMoosavianRaghavendranYagi202110,FukushimaSakamotoYoshida202112,BoujakhroutSaidi202204,BoujakhroutSaidi202207,IshtiaqueZhou202211,LiniadoVicedo202301,BoujakhroutSaidiLaamaraDrissi202303,Khan202209,HeTianChen202105,Levine202309,Schmidtt202307,AshwinkumarSakamotoYamazaki202309,MoosavianYamazakiZhou202502,LacroixLevineWallberg202505,Schmidtt202508,SakamotoTateoYamazaki202509,BittlestonMasonMoosavian202601}.

\subsubsection{Four-Dimensional HT BF Theory and the Cotangent Lie Algebra}\label{sec:bf theory and the cotangent lie algebra in the introduction}

Four-dimensional Chern--Simons theory gives a field-theoretic description of familiar integrable spin chains associated with complex simple Lie algebras. In this work, we use four-dimensional holomorphic-topological BF theory to construct spin chains whose curve of spectral parameters is a prescribed compact Riemann surface $C$. The theory is defined on $M=\Sigma\times C$. Its fields are a partial connection $\A$ along $\Sigma$ and in the antiholomorphic direction of $C$, and a coadjoint-valued two-form $\B$ with one holomorphic leg on $C$. The action is
\begin{equation}\label{eq:BF action in the introduction}
S_{\mrm{htBF}_4}[\A,\B]=\frac{1}{2\pi}\bigintsss_M\langle\B,\F_\A\rangle,
\end{equation}
where $\F_\A$ is the partial curvature, and the brackets pair the coefficients by evaluation and wedge the form factors. The field $\B$ supplies the holomorphic leg of the integrand, so the action is defined on a compact curve of any genus.\footnote{Holomorphic BF theories on complex manifolds were studied in \cite{Popov199909}, and their symmetries were considered in \cite{IvanovaPopov200002}.} In four-dimensional Chern--Simons theory, the action uses a chosen meromorphic one-form $\omega$, and the variational problem requires boundary conditions at its poles. 

\smallskip The theory has ordinary gauge transformations and coadjoint-valued shifts of $\B$ at fixed $\A$. The shifts commute, and ordinary gauge transformations act on their parameters by the coadjoint action. The combined infinitesimal transformation law in \eqref{eq:cotangent Lie algebra bracket for gauge transformations} therefore gives the pointwise Lie algebra of gauge transformations in a local frame of $K_C$, the canonical bundle of $C$
\begin{equation}\label{eq:cotangent Lie algebra in the introduction}
T^*\g\coloneqq \g\oplus_{\mrm{ad}^*}\g^*.
\end{equation}
For a holomorphic $G$-bundle $P$ on $C$, write $\g_P=P\times_G\g$ for its adjoint bundle. The corresponding bundle of Lie algebras on $C$ is
\begin{equation}\label{eq:cotangent Lie algebra bundle in the introduction}
T^*\g_P\coloneqq\g_P\ltimes\mbb{S}\g_P,\qquad \mbb{S}\g_P\coloneqq K_C\otimes\g_P^*.
\end{equation}
The invariant symmetric pairing on $T^*\g_P$ pairs the two summands by evaluation and takes values in $K_C$.

\smallskip An important ingredient of the theory for our development is its line defects. Let $\gamma:I\to\Sigma$ be a curve parametrized by $\tau$ and let $p\in C$. A generalized Wilson line on $\gamma\times\{p\}$ carries a holomorphic representation $\rho$ of $H_p=G\ltimes(\g^*\otimes K_{C,p})$. In a trivialization along the line, its operator is
\begin{equation}\label{eq:generalized Wilson line in the introduction}
\mcal W_u[\A,\B;\gamma,p]=\mrm{P}\exp\left(-\bigintsss_I\rho_*\left(\A_\tau,u\B_{\tau z}\left.\rd z\right|_p\right)\rd\tau\right).
\end{equation}
Here, $\rho_*$ is the differential of $\rho$, $\A_\tau$ and $\B_{\tau z}$ are the components obtained by contracting with the tangent to $\gamma$, $u\in\C$ sets the strength of the $\B$ coupling, and $\mrm{P}$ denotes path ordering. We develop these line defects in \S\ref{sec:line defects associated with Cotangent Lie algebra}. More general types of line defects are studied in \S\ref{sec:generalized Wilson lines with holomorphic derivative couplings} and \S\ref{sec:different derivative orders for the two fields on a line}.

\smallskip We compute the crossing of two such lines about a classical solution $(\A^{\mrm{cl}},0)$ whose antiholomorphic component along $C$ defines the holomorphic bundle $P$. In a certain gauge choice explained in \S\ref{sec:kinetic operator and propagator}, the factor along $C$ in the propagator between $\A$ and $\B$ is the kernel of a projected inverse of $\bar\partial_{\g_P}$, with harmonic representatives used in the projection. For two lines with $u_1=u_2=1$, the coefficient of the simple diagonal pole is the image of the split Casimir under the two line representations, with $K_C$ trivialized in a common local frame.

\smallskip In the Dolbeault construction of \S\ref{sec:dolbeault_rmat_construction}, the local family $P_\lambda$ determines the splitting. The kernel of the corresponding projected inverse takes values in $\g_{P_\lambda}\boxtimes\mbb{S}\g_{P_\lambda}$ at distinct points. Exchanging the spectral points and the tensor factors gives a kernel with values in $\mbb{S}\g_{P_\lambda}\boxtimes\g_{P_\lambda}$. Subtracting the exchanged kernel from the original gives the classical dynamical $r$-matrix with values in $T^*\g_{P_\lambda}\boxtimes T^*\g_{P_\lambda}$.

\subsubsection{The Role of Kapustin's Twist of 4d \texorpdfstring{$\mscr{N}=2$}{} Gauge Theories}\label{sec:role of the Kapustin twist in the introduction}

Kapustin's holomorphic-topological twist of four-dimensional $\mscr{N}=2$ gauge theory admits Wilson and 't Hooft line operators \cite[Sec.~4.2]{Kapustin200612}. It was proposed in \cite[Sec.~1]{Costello201308} that this twist gives integrable lattice models whose partition functions are expectation values of configurations of these line operators. In this work, we realize the electric part of this proposal for the pure vector multiplet at the level of the classical BV master action and the order-$\hbar$ crossing.

\smallskip In Appendix~\ref{sec:four dimensional holomorphic topological BF theory from Kapustin twist}, we construct the classical BV master action of Kapustin's $\beta''$ twist of the pure vector multiplet and explicitly reduce it to the classical BV master action of 4d HT BF theory. Opening Kapustin's Wilson loop gives the ordinary Wilson line $\mcal W_0$, where $\mcal W_u$ is defined in \eqref{eq:generalized Wilson line in the introduction}, with the orientation specified in \S\ref{sec:line operators and S duality in the Kapustin twist}. In the reduction, the antifield of the gaugino whose BRST variation is the partial curvature becomes the BF field $\B$, as shown in \eqref{eq:exchange of the curvature gaugino and its antifield for the BF field}. The same change of variables thus expresses the $\B$ coupling of the generalized Wilson lines in the twisted vector multiplet. Their crossing at a fixed classical background gives the classical $r$-matrix, as computed in \S\ref{sec:classical r matrix from crossing line defects of 4d htBF theory}.

\subsection{Contributions of the Paper}\label{sec:contributions of the paper}

Let us briefly summarize the main contributions of the paper.

\paragraph{(1) \v{C}ech vs Dolbeault Pictures of Classical Integrability on Compact Curves.}\label{par:Cech and Dolbeault pictures of classical integrability on compact curves in the introduction} We first develop the two pictures of classical integrability and spectral $r$-matrices: \v{C}ech as well as Dolbeault constructions. 

\smallskip The \v{C}ech construction uses loop group uniformization on a single formal disc at a chosen point of $C$ \cite[\S~3.2, Eq.~(3.23)]{AbedinNiu202411}. In \S\ref{sec:dyn_cech_rmat_construction}, we recall the single-disc splitting \eqref{eq:gdynamicalsplit} and extend the construction to several formal discs. In \S\ref{sec:dolbeault_rmat_construction}, we construct an $r$-matrix that can be evaluated at every pair of distinct points of the prescribed compact curve $C$, with dynamical variables given by the moduli of holomorphic $G$-bundles on $C$.

\smallskip The starting point of the Dolbeault construction is the deformation sequence \eqref{eq:AtiyahTSES}. For a local family of regularly stable bundles $P_\lambda$, where $\lambda$ labels the local coordinates, write $D_\lambda=\bar\partial_{\g_{P_\lambda}}$ and let $\pi_\lambda$ send an adjoint-valued $(0,1)$-form to its Dolbeault class. The choice $\xi$ of local representatives for the family induces a splitting $s_\lambda$ of $\pi_\lambda$. This lets us decompose a source into an exact form and the chosen representative of its cohomology class. The decomposition obtained by choosing harmonic representatives is established in \S\ref{sec:the splitting induced by the harmonic forms} of Appendix~\ref{sec:splitting of the Dolbeault exact sequence for the adjoint bundle}. We define $L_\lambda$ by inverting $D_\lambda$ on the exact part and sending the chosen representatives to zero. Thus,
\begin{equation}\label{eq:projected Dolbeault inverse in the introduction}
D_\lambda L_\lambda=\mrm{id}-s_\lambda\pi_\lambda,\qquad L_\lambda D_\lambda=\mrm{id}.
\end{equation}
The operator $L_\lambda$ acts by integration against the kernel $\uptau_\xi$, with the normalization in \eqref{eq:dbarinverse_uptau}. The output point and the point at which the source is evaluated give the two spectral arguments of the kernel. Exchanging these points and the tensor factors gives the skew-symmetrization
\begin{equation}\label{eq:skew symmetrized Dolbeault kernel in the introduction}
r_\xi(p_1,p_2;\lambda)=\uptau_\xi(p_1,p_2;\lambda)-\uptau_\xi^{(21)}(p_2,p_1;\lambda).
\end{equation}
In a fixed smooth trivialization, the generalized dynamical identity studied around  \eqref{eq:DolbeaultgcdYBE} has the operator form
\begin{equation}\label{eq:operator form of the dynamical identity in the introduction}
[L_\lambda\alpha,L_\lambda\beta]-L_\lambda[\alpha,L_\lambda\beta]-L_\lambda[L_\lambda\alpha,\beta]=(\partial_{\pi_\lambda\alpha}L_\lambda)\beta-(\partial_{\pi_\lambda\beta}L_\lambda)\alpha,
\end{equation}
where $\alpha$ and $\beta$ are adjoint-valued $(0,1)$-forms and the derivatives act on $L_\lambda$ in the moduli directions determined by their Dolbeault classes. The Lie algebroid splitting \eqref{eq:Dolbeaultxisplit} explains the two kinds of terms in this identity. A source lifts to the complementary Lie subalgebroid with a gauge component determined by the projected inverse and a tangent component determined by its Dolbeault class. Closure under the Lie algebroid bracket gives the identity, with the tangent components accounting for the derivatives along the moduli.

\smallskip In \S\ref{sec:dyn_cl_rmats_spin_chains}, we explain how a classical dynamical $r$-matrix gives spin-chain Hamiltonians. For distinct site parameters $c_1,\ldots,c_n\in C$, the Gaudin Hamiltonian associated with site $i$ is given in \eqref{eq:dyn_cl_gaudin_hamiltonians} by
\begin{equation}\label{eq:dynamical Gaudin Hamiltonian in the introduction}
H_{r,\underline{c},i}^{\mrm{cl}}=\sum_\alpha p_\alpha\omega_\alpha^{(i)}(c_i,\lambda)+\sum_{j\ne i}r^{(ij)}(c_i,c_j,\lambda).
\end{equation}
Here, $p_\alpha$ is the momentum conjugate to the dynamical coordinate $\lambda^\alpha$, and $\omega_\alpha^{(i)}$ is the corresponding coefficient at site $i$. Under the dynamical Yang--Baxter and weight conditions \eqref{eq:dcYB} and \eqref{eq:dynamical_weight_zero_condition}, the Hamiltonians Poisson-commute after reduction by the constraints $Q_\alpha=\sum_j\omega_\alpha^{(j)}(c_j,\lambda)$, as shown in the Poisson bracket calculation following \eqref{eq:dyn_cl_gaudin_hamiltonians}.

\paragraph{(2) Formal Quantization of Classical $r$-Matrices.}\label{par:formal quantization of classical r-matrices}
In \S\ref{subsubsec:Cech}, we describe the formal quantization of the \v{C}ech construction by a dynamical twist of the cotangent Yangian \cite{ANyangian,AbedinNiu202411}. With $F_\xi$ the tensor part of the twist in the convention of \S\ref{subsubsec:Cech}, the dynamical $R$-matrix is
\begin{equation}\label{eq:dynamically twisted R matrix in the introduction}
R_\xi(t_1,t_2;\lambda)=F_\xi^{(21)}(t_2,t_1;\lambda)\,R(t_1-t_2)\,F_\xi(t_1,t_2;\lambda)^{-1}.
\end{equation}
The superscript $(21)$ exchanges the two tensor factors of $F_\xi$. In \S\ref{sec:classicalrmatrix}, we construct the transfer operators associated with quantum dynamical $R$-matrices. On the dynamical state space $\mcal{H}$, the transfer operator is
\begin{equation}\label{eq:dynamical transfer operator in the introduction}
T_W(t)=\left.\mrm{Tr}_W L_W(t)\right|_{\mcal{H}},\qquad L_W(t)=\left(\Theta_W^{(10)}\right)^{-1}R_{W(t),V[B]}(t,c_1,\ldots,c_n,\lambda),
\end{equation}
where $W$ is the auxiliary representation and $V[B]$ is the tensor product of the site representations extended over the dynamical base $B$. In the \v{C}ech construction, $B$ is the formal neighborhood of a regularly stable $G$-bundle in $\mrm{Bun}_G(C)$. The operator $\Theta_W^{(10)}$ is obtained from the shift tensor $\Theta$ in \eqref{eq:dynamical shift tensor} by letting its algebra factor act on $W$ and its differential-operator factor act on functions on $B$.

\smallskip In \S\ref{subsec:failedquantization}, we examine the analogous construction for the Dolbeault kernel. The Lie algebroid $\mfk G$ in \eqref{eq:Dolbeaultxisplit} combines vector fields on the bundle chart with infinitesimal gauge transformations and adjoint-valued $(0,1)$-forms on $C$. It has one splitting determined by the family $\xi$ and another in which the $(0,1)$-forms constitute the complementary summand. The latter summand is an Abelian ideal, and the construction gives a cocommutative quantization for this splitting. The formal twist $T_\xi$ relates this quantization to the one determined by $\xi$, giving the candidate quantum dynamical $R$-matrix $(T_\xi^{(21)})^{-1}T_\xi$. Writing $T_\xi=\exp(\hbar\theta_\xi)$ and $\theta_\xi=\sum_{n\geq1}\hbar^{n-1}\theta_{\xi,n}$, the proposed space for the coefficients at a fixed bundle $P$ is
\begin{equation}\label{eq:coefficient spaces for the Dolbeault twist in the introduction}
\theta_{\xi,n}\in\Omega^{0,0}\left(C^{n+1},\left(\g_P\boxtimes(\mbb{S}\g_P)^{\boxtimes n}\right)\left(\sum_{1\leq i<j\leq n+1}\Delta_{ij}\right)\right)^{S_n}.
\end{equation}
Here, $\Delta_{ij}$ is the diagonal where the $i$th and $j$th points coincide, and $S_n$ permutes the $n$ source variables. The diagonal singularities require a prescription for the products with shared tensor factors and for the evaluations that enter the quantum dynamical Yang--Baxter equation.

\paragraph{(3) Physics Approach to Integrability on Higher-Genus Curves of Spectral Parameter.}\label{par:gauge theoretic formulation in the introduction}
In \S\ref{sec:field content, the classical action, and gauge transformations}, we describe the fields and gauge symmetries of 4d HT BF theory. The partial connection $\A$ has components along $\Sigma$ and in the antiholomorphic direction of $C$. The coadjoint-valued two-form $\B$ has one holomorphic leg on $C$. The action is given in \eqref{eq:BF action in the introduction}. Its gauge symmetries are ordinary gauge transformations and the coadjoint-valued shifts of $\B$ in \eqref{eq:finite coadjoint valued gauge shift}. Their infinitesimal composition gives the cotangent Lie algebra bracket \eqref{eq:cotangent Lie algebra bracket for gauge transformations}.

\smallskip In \S\ref{sec:equations of motion and classical backgrounds}, we derive the classical equations \eqref{eq:covariant classical equations of motion},
\begin{equation}\label{eq:BF equations of motion in the introduction}
\F_\A=0,\qquad \mrm{D}_\A^*\B=0,
\end{equation}
where $\mrm{D}_\A^*$ is the covariant differential on coadjoint-valued forms. A classical background $(\A^{\mrm{cl}},\B^{\mrm{cl}})$ is a solution of these equations subject to the prescribed field conditions. On $\Sigma=\R^2$, flat parallel transport along $\Sigma$ identifies the holomorphic bundles on the slices $\{\sigma\}\times C$ with the reference bundle $P_0$ on $\{0\}\times C$, as in \eqref{eq:principal bundle identification by flat surface transport in full 4d htBF theory}. Its holomorphic structure comes from the restriction of $\A^{\mrm{cl}}$ in \eqref{eq:induced Dolbeault operator on principal bundle}.

\smallskip At fixed $\A^{\mrm{cl}}$, a smooth coadjoint-valued shift to $(\A^{\mrm{cl}},0)$ exists precisely when the class of $\iota_0^*\B^{\mrm{cl}}$ vanishes in $H^1(C,K_C\otimes E^*)$, where $\iota_0\colon C\to\Sigma\times C$ is given by $\iota_0(z)=(0,z)$ and $E=\g_{P_0}$. This is the solvability condition for \eqref{eq:Dolbeault equation for the reference curve component of the full coadjoint background}. Stability of $P_0$ for semisimple $G$ gives $H^0(C,E)=0$ by \eqref{eq:vanishing of holomorphic adjoint sections for stable semisimple backgrounds}, so Serre duality makes the obstruction group vanish. Appendix~\ref{sec:sufficient conditions for removing B^cl} also constructs a compactly supported shift when $\B^{\mrm{cl}}$ has compact support along $\Sigma$. The comparison of perturbative expansions requires the shift and its inverse to preserve the field conditions and the boundary term \eqref{eq:boundary term under coadjoint valued gauge shifts} to vanish for the allowed fields.

\smallskip In \S\ref{sec:quadratic action, gauge fixing and propagator}, we expand about $(\A^{\mrm{cl}},0)$ and impose the gauge conditions \eqref{eq:gauge conditions on antiholomorphic connection and coadjoint fluctuation},
\begin{equation}\label{eq:BF gauge fixing conditions in the introduction}
\bar\partial_E^*(\A'_{\bz}\rd\bz)=0,\qquad \iota_\sigma^*\B'=0.
\end{equation}
Here $\iota_\sigma\colon C\to\Sigma\times C$ is the inclusion $\iota_\sigma(z)=(\sigma,z)$.  The first condition makes the fluctuation $\A'_{\bz}\rd\bz$ harmonic, and the second sets the component of $\B'$ with both legs on $C$ to zero. The harmonic modes are held fixed in the crossing calculation. In this gauge, the inversion of the kinetic block in \eqref{eq:inverse of the kinetic block for connection components along Sigma} gives the propagator
\begin{equation}\label{eq:factorized BF propagator in the introduction}
\left\langle\A'_\mu(\sigma,z)\,\B'_{\nu z'}(\sigma',z')\,\rd z'\right\rangle_0=-2\pi\im\hbar\,\epsilon_{\mu\nu}\,\delta_\Sigma(\sigma,\sigma')\,\mbf{K}_E(z,z'),
\end{equation}
where $\epsilon_{xy}=1$ in oriented coordinates on $\Sigma$ and $\delta_\Sigma(\sigma,\sigma')$ is the Dirac delta two-form supported on the diagonal of $\Sigma\times\Sigma$. In these coordinates it is $\delta(x-x')\delta(y-y')\,\rd x\wedge\rd y$. The factor $\mbf{K}_E$ along $C$ is the kernel of the projected inverse of $\bar\partial_E$. It satisfies the Green equation \eqref{eq:distributional equation for the kernel of the projected Dolbeault inverse},
\begin{equation}\label{eq:Green equation for the BF propagator in the introduction}
\bar\partial_{E,z}\mbf{K}_E(z,z')=\delta^{(1)}_{\Delta_C,E}(z,z')-\Pi_E^{(1)}(z,z').
\end{equation}
The first term is the identity kernel on $E$-valued $(0,1)$-forms, and $\Pi_E^{(1)}$ is the kernel of the projection onto harmonic $(0,1)$-forms.

\paragraph{(4) Explicit Formulas of the Kernel of the Projected Inverse of the Dolbeault Operator.}\label{sec:explicit computation of kernel of the projected inverse of Dolbeault operator} As the kernel of the projected inverse of the Dolbeault operator corresponds to classical $r$-matrices in our construction, we compute it explicitly for both holomorphically trivial and nontrivial bundles.

\smallskip We compute the kernel for holomorphically trivial bundles in \S\ref{sec:kernel for the case of holomorphically-trivial bundles} and for general holomorphic bundles in \S\ref{sec:kernel for the case of holomorphically nontrivial bundles}. The scalar formula \eqref{eq:prime form formula for the scalar Dolbeault kernel} uses the normalized differential of the third kind $\omega_{z,p}$ from \eqref{eq:definition of omega_{z,p}(z')} and the unit volume form $\mu_C$. For a general bundle, \eqref{eq:integral kernel of the solution for exact E valued sources} constructs the operator $\wt{\mbf{K}}_E$ from an auxiliary Szeg\H{o} kernel and a holomorphic correction. The normalized kernels are
\begin{equation}\label{eq:scalar and general bundle Dolbeault kernels in the introduction}
\mbf{K}_{\mcal{O}_C}(z,z')=\frac{1}{2\pi\im}\bigintsss_C\omega_{z,p}(z')\,\mu_C(p),\qquad \mbf{K}_E=(1-\Pi_E^{(0)})\wt{\mbf{K}}_E(1-\Pi_E^{(1)}),
\end{equation}
where the second equality, derived in \eqref{eq:prime form formula for the Dolbeault kernel of a general bundle}, is an equality of integral operators. The projection $\Pi_E^{(0)}$ removes the holomorphic part of the output. The explicit derivations of both kernel formulas are given in \S\ref{sec:derivation of the formulas for the kernel of the inverse of the Dolbeault operator} of Appendix~\ref{sec:details of derivations}.

\smallskip In \S\ref{sec:sheaf theoretic description of the propagator of 4d htBF theory}, we identify the bundle of the kernel as in \eqref{eq:coefficient bundle and distributional section of the inverse Dolbeault kernel}. With $X=C\times C$, this gives
\begin{equation}\label{eq:coefficient bundle of the BF kernel in the introduction}
\mbf{K}_E\in\Gamma\left(X,\mcal{D}'_X(\mcal{F}_E)\right),\qquad \mcal{F}_E=E\boxtimes(E^*\otimes K_C),
\end{equation}
where $\mcal{D}'_X(\mcal{F}_E)$ is the sheaf of distributional sections of $\mcal{F}_E$. The $E$ factor is at the output point and the $E^*\otimes K_C$ factor is at the source point. For fixed indices $\mu,\nu$ along $\Sigma$, the propagator in \eqref{eq:factorized BF propagator in the introduction} is obtained by pulling $\mbf{K}_E$ back under $M\times M\to C\times C$ and multiplying by the Dirac delta two-form along $\Sigma$ and the scalar coefficient in that equation. Its dependence on $\Sigma$ is supported on the diagonal of $\Sigma\times\Sigma$.

\smallskip Varying the holomorphic bundle changes the Dolbeault operator through \eqref{eq:dependence of the adjoint Dolbeault operator on the background connection} and changes the harmonic projections used to normalize its inverse. For a family $P_b$ parametrized by $B\to\mrm{Bun}_G(C)$, write $E_b=\g_{P_b}$ and $X_B=C\times C\times B$. The coefficient bundle $\mcal{F}_B$ in \eqref{eq:relative square and coefficient bundle over a family} has fiber $(E_b)_z\otimes(E_b)_{z'}^*\otimes K_{C,z'}$ at $(z,z',b)$. With locally constant cohomology dimensions and smoothly varying Hermitian metrics, the factor of the propagator along $C$ is given by \eqref{eq:normalized Dolbeault kernel as a section over a family},
\begin{equation}\label{eq:BF kernel over a family in the introduction}
\mbf{K}_B\in\Gamma\left(X_B,\mcal{D}'_{X_B/B}(\mcal{F}_B)\right).
\end{equation}
This is a smooth family over $B$ of distributional sections in the two variables on $C$. At distinct points of $C$, it is a smooth section of $\mcal{F}_B$.

\paragraph{(5) Computation of Classical $r$-Matrices.}\label{par:computation of classical r-matrices} The physical computation that leads to the construction of $R$-matrices of the corresponding integrable spin chain is the crossing of two lines supported on two different points along $C$. Hence, in \S\ref{sec:line defects associated with Cotangent Lie algebra}, we construct a class of line defects of the theory given in \eqref{eq:generalized Wilson line in the introduction}, which we dub generalized Wilson lines. In \S\ref{sec:classical r matrix from crossing line defects of 4d htBF theory}, we compute their normalized crossing at order $\hbar$ at a fixed background. For lines without derivative couplings at $p_1\ne p_2$, \eqref{eq:classical r matrix from the two mixed contractions of crossing htBF lines} gives
\begin{equation}\label{eq:classical crossing coefficient in the introduction}
r_{12}(p_1,p_2)=2\pi\im\left[u_1(\rho_1^\B\otimes\rho_2^\A)\mbf{K}_E^{21}(p_2,p_1)-u_2(\rho_1^\A\otimes\rho_2^\B)\mbf{K}_E(p_1,p_2)\right].
\end{equation}
Here $\rho_i^\A$ and $\rho_i^\B$ are the representation maps on the two summands and $u_i$ is the coefficient of the $\B$ coupling. For $u_1=u_2=1$, the numerator of the simple diagonal pole is the image of the split Casimir of $T^*\g$, as in \eqref{eq:diagonal singularity of the classical r-matrix crossing in a holomorphic frame}. The bundle in which the crossing takes values as $P$ varies is specified in \eqref{eq:crossing operator through first order as a section over a family}.

\smallskip In \S\ref{sec:generalized Wilson lines with holomorphic derivative couplings}, we construct lines that couple to the holomorphic jets of the fields. When both fields are coupled through order $N$, \eqref{eq:finite jet Lie algebra as the cotangent of the Takiff algebra} identifies the Lie algebra represented on the line as
\begin{equation}\label{eq:cotangent Takiff Lie algebra in the introduction}
\mrm{Lie}(H_p^{(N)})\simeq T^*\g_N=\g_N\oplus_{\mrm{ad}^*_{\g_N}}\g_N^*,\qquad \g_N=\g\otimes\C[z]/(z^{N+1}).
\end{equation}
We compute their crossing in \eqref{eq:classical r matrix for crossing lines with finite holomorphic jet couplings} by taking the corresponding derivatives of $\mbf{K}_E$. In local coordinates $z_i$ centered at $p_i$, let $k_{12}$ and $k_{21}$ denote the coefficients of the kernel in the two orders, and let $\rho_{i,m,a}$ and $\rho_{i,m}{}^a$ denote the representation matrices of the degree-$m$ adjoint and coadjoint coefficients. Then
\begin{eqaligned}\label{eq:crossing with holomorphic derivative couplings in the introduction}
r_{12}^{\mrm{jet}}(p_1,p_2)
&=2\pi\im\left[u_1\sum_{m=0}^{N_{1,\B}}\sum_{n=0}^{N_{2,\A}}\left.\frac{\rho_{1,m}{}^a\otimes\rho_{2,n,b}}{m!\,n!}\partial_{z_1}^m\partial_{z_2}^n k_{21}^{b}{}_{a}(q_2,q_1)\right|_{q_i=p_i}\right.\\
&\qquad\left.-u_2\sum_{m=0}^{N_{1,\A}}\sum_{n=0}^{N_{2,\B}}\left.\frac{\rho_{1,m,a}\otimes\rho_{2,n}{}^b}{m!\,n!}\partial_{z_1}^m\partial_{z_2}^n k_{12}^{a}{}_{b}(q_1,q_2)\right|_{q_i=p_i}\right],
\end{eqaligned}
where $N_{i,\A}$ and $N_{i,\B}$ are the derivative orders of the two fields on line $i$.

\paragraph{(6) Relation to Four-Dimensional Gauge Theory with $\mscr{N}=2$ Supersymmetry.}\label{par:relation to supersymmetric gauge theory in the introduction} Motivated by the proposal in \cite[\S 1]{Costello201308} on the construction of integrable spin-chain models from Kapustin's twist of four-dimensional gauge theory with $\mscr N=2$ supersymmetry, we explore the relationship between this twist and our 4d HT BF theory in Appendix~\ref{sec:four dimensional holomorphic topological BF theory from Kapustin twist}. In \S\ref{sec:classical BV reduction of the Kapustin vector multiplet}, we construct the classical BV master action of Kapustin's $\beta''$ twist of the pure $\mscr{N}=2$ vector multiplet \cite{Kapustin200612}. In \S\ref{sec:classical master action from the Kapustin twist}, we give the canonical changes of fields and antifields that bring the reduced action to the BF master action \eqref{eq:reduced classical BV master action of 4d htBF theory}. In addition to $\A$ and $\B$, the BF theory has an adjoint-valued scalar ghost $c$ for ordinary gauge transformations and a coadjoint-valued holomorphic one-form ghost $\eta$ for coadjoint shifts. Both ghosts have ghost number one. The antifields $\A^\vee,\B^\vee,c^\vee,\eta^\vee$ pair with their respective fields or ghosts by evaluation on the coefficient bundles and wedge product on the form factors. Their form degrees are $3,2,4,3$ and their ghost numbers are $-1,-1,-2,-2$, respectively, as recorded in Table~\ref{tab:Kapustin and HT BF fields and antifields}. With this pairing denoted by a dot, the master action is
\begin{eqaligned}\label{eq:classical BV master action in the introduction}
S_{\mrm{htBF}_4}^{\mrm{BV}}
&=S_{\mrm{htBF}_4}[\A,\B]\\
&\quad+\frac{1}{2\pi}\bigintsss_M\left(\A^\vee\cdot\mrm{D}_\A c+\B^\vee\cdot(\mrm{D}_\A^*\eta-\mrm{ad}_c^*\B)-\frac{1}{2}c^\vee\cdot[c,c]-\eta^\vee\cdot\mrm{ad}_c^*\eta\right).
\end{eqaligned}
The reduction identifies the origin of the coadjoint shift in the twisted vector-multiplet action through \eqref{eq:Kapustin fermionic term as the BV Hamiltonian for the coadjoint shift}. In \S\ref{sec:line operators and S duality in the Kapustin twist}, we identify the ordinary Wilson line with the line obtained by opening Kapustin's Wilson loop with the specified orientation, and express the generalized Wilson-line coupling using the field identification \eqref{eq:BF field in the original Kapustin BV variables}. The relation of the twist to the cotangent Yangian was proposed in \cite[Sec.~0.16]{Costello201303}. The perturbative equivalence with 4d HT BF theory follows by setting the matter representation to zero in \cite[Thm.~10.7 of the arXiv version]{ElliottSafronovWilliams202002}.

\subsection{Organization of the Paper}\label{sec:organization of the paper}

In \S\ref{sec:classicalrmatrix}, we explain how spectral $r$- and $R$-matrices enter the construction of integrable spin chains. In \S\ref{sec:classical}, we construct classical dynamical $r$-matrices using \v{C}ech and Dolbeault cohomology. In \S\ref{sec:quantization}, we describe the formal quantization of the \v{C}ech construction and examine the singularities that arise in the Dolbeault approach. In \S\ref{sec:holomorphic-topological bf theory in four dimensions}, we introduce four-dimensional holomorphic-topological BF theory, describe its gauge symmetries and derive its propagator. We use this propagator in \S\ref{sec:R-matrices from 4d holomorphic-topological BF theory} to compute the crossing of generalized Wilson lines and obtain the classical $r$-matrix for our spin chains. We conclude in \S\ref{sec:conclusion and future directions} by summarizing our results and discussing some future directions.

\smallskip Appendix~\ref{sec:some mathematical excursions} reviews the mathematical background on cotangent Lie algebras, Riemann surfaces and holomorphic bundles. Appendix~\ref{sec:splitting of the Dolbeault exact sequence for the adjoint bundle} studies splittings of the Dolbeault exact sequence. In Appendix~\ref{sec:four dimensional holomorphic topological BF theory from Kapustin twist}, we construct the classical BV master action of Kapustin's twisted vector multiplet and reduce it to that of four-dimensional holomorphic-topological BF theory. Appendix~\ref{sec:sufficient conditions for removing B^cl} gives conditions under which a coadjoint shift removes the background value of the $\B$ field.  The detailed derivation of some of the main results of the paper is relegated to Appendix \ref{sec:details of derivations}. 

\subsection{Glossary of Notations}

Some often-used symbols in this work are summarized below. 

\subsubsection*{Latin}
\begin{longtable}{rl}
$\Sigma$ & Topological plane of HT theories in four dimensions with the local coordinate $w$;
\\
$C$ & Holomorphic plane of HT theories in four dimensions with the local coordinate $z$;
\\
$M$ & Shorthand for the four-dimensional spacetime $\Sigma\times C$
\\
$E$ & A holomorphic vector bundle over a Riemann surface $C$
\\
$S_E$ & The Szeg\"o kernel associated with a holomorphic vector bundle $E$
\\
$\mbb{E}_E$ & The prime form associated with a holomorphic vector bundle $E$
\\
$K_{\bar\partial_C}$ & Kernel/Green's function of the $\bar\partial_C$ operator on a genus-$g$ Riemann surface $C$
\\
$\mbb{D}_c$ & Formal disk around \(c \in C\) whose space of functions is denotes as $\CO_c$.
\\
$\mbb{D}^\circ_c$ & Formal punctured disk around \(c \in C\) whose space of functions is denoted as $\CK_c$. 
\\
$C_c$ & Complement \(C\setminus \{c\}\) of a point \(c \in C\).
\\
$\g$ & A simple or semi-simple Lie algebra
\\
$\g^*$ & The dual of a simple or semi-simple Lie algebra $\g$
\\
$G$ & A simple or semi-simple Lie group
\\
$\g_P$ & The Lie-algebra bundle/sheaf associated with a principal $G$-bundle $P$
\\
$\g^*_P$ & The dual Lie-algebra bundle/sheaf associated with a principal $G$-bundle $P$
\\
$\fd_P$ & The cotangent Lie algebra $\fg_P\ltimes \mathbb S\fg_P$
\\
$E^\vee (\mathrm{or}\,\mbb{S}E)$ & The Serre-dual of a coherent sheaf $E$
\\
$\mscr{M}_C(n)$ & Moduli space of rank-$n$ semistable holomorphic bundles on a genus-$g$ curve $C$
\\
$\mscr{M}^{\mrm{s}}_C(n)$ & Moduli space of rank-$n$ stable holomorphic bundles on a genus-$g$ curve $C$
\\
$\mathbb S$ & Serre duality functor
\\
\end{longtable}

\subsubsection*{Greek}
\begin{longtable}{rl}
$\kappa$ & The Killing from $\g \times \g \to \C$.
\\
$\omega$ & Meromorphic one-form on a genus-$g$ Riemann surface.
\\
$\omega_i$ & a normalized holomorphic one-form on a genus-$g$ Riemann surface.
\\
$\mbs{\tau}$  & Period matrix of a genus-$g$ Riemann surface $C$ with component $\tau_{ij},i,j=1,\ldots,g$
\\
$\Gamma(X,E)$ &  Space of smooth sections of the bundle $E$ over a space $X$
\\
$\Omega^n(X,\g_P)$ & Space of de-Rham $n$-forms on $X$ with values in $\g_P$ 
\\
$\Omega^{(p,q)}(X,\g_P)$ & Space of Dolbeault $(p,q)$-forms on $X$ with values in $\g_P$ 
\\
$\Omega_X$ & dualizing sheaf of a complex variety $X$. 

\end{longtable}

\subsubsection*{Operations}
\begin{longtable}{rl}
$\langle \cdot,\cdot \rangle$ & The canonical pairing $\g^*\times\g \to \C$.
\\
$\otimes$  & Tensor product of bundles/sheaves
\\
$\boxtimes$ & External tensor product\footnote{Let $E\to\Sigma$ and $F\to C$ be two bundles/sheaves over $\Sigma$ and $C$, respectively, and $\pi_\Sigma:\Sigma\times C\to\Sigma$ and $\pi_C:\Sigma\times C\to C$ are the obvious projections. Then, the external tensor product $\boxtimes$ is defined as
\begin{equation*}
    E\boxtimes F\coloneqq \pi_\Sigma^*E\otimes\pi_C^*F.
\end{equation*}
} of bundles/sheaves
\end{longtable}

\newpage 

\part{Quantum \texorpdfstring{\(R\)}{}-Matrices on Cotangent Lie Algebras}

\section{Spectral \texorpdfstring{$R$}{}-Matrices and Integrable Spin Chains}
\label{sec:classicalrmatrix}

\subsection{Classical \texorpdfstring{\(r\)}{}-Matrices and Integrable Spin Chains}

\subsubsection{The Non-Dynamical Case}\label{sec:nondyn_cl_rmats_spin_chains}

Let $\fp$ be a finite-dimensional complex Lie algebra. Recall that a classical spectral \(r\)-matrix, or simply \(r\)-matrix, with values in a finite-dimensional complex Lie algebra \(\fp\) is a local series \(r \in (\fp \otimes \fp)(\!(t_1,t_2)\!)\) satisfying 
\begin{align}
        &r(t_1,t_2) + r^{(21)}(t_2,t_1) = 0 \label{eq:skew-symmetry}\\
        &\textnormal{cYB}(r) = 0, \label{eq:CYBE}
\end{align}
for the expression
\begin{equation}
    \textnormal{cYB}(r) \coloneqq [r^{(12)},r^{(13)}] + [r^{(12)},r^{(23)}] + [r^{(13)},r^{(23)}].
\end{equation}
This expression is understood inside \(U(\fp)^{\otimes 3}(\!(t_1,t_2,t_3)\!)\), where e.g.\ \((a \otimes b)^{(13)} = a \otimes 1 \otimes b\) and \(r^{(13)} = r(t_1,t_3)^{(13)}\) for \(a , b \in \fp\). 

The skew-symmetry condition \eqref{eq:skew-symmetry} is thereby very naturally associated to the classical Yang-Baxter equation \eqref{eq:CYBE}. Indeed, if \(\fp = \fg\) is simple, it turns out that there is a natural non-degeneracy condition on solutions of \eqref{eq:CYBE}, which implies that 
\begin{equation}\label{eq:cl_non_degenerate}
    r(t_1,t_2) = \frac{\gamma}{t_1-t_2} + r_{\textnormal{reg}}(t_1,t_2) \,,\qquad r_{\textnormal{reg}}(t_1,t_2) \in (\fg \otimes \fg)[\![t_1,t_2]\!]
\end{equation}
holds, where \(\gamma \in\fg \otimes \fg\) is the Casimir element, and then
\(r\) is automatically skew-symmetric; see \cite{BelavinDrinfeld198207}.

Let us remark that the simplest non-trivial spectral \(r\)-matrices are of the form 
\begin{equation}
    r(t_1,t_2) = \frac{\gamma}{t_1-t_2},
\end{equation}
where \(\gamma \in (S^2\fp)^\fp\) is any \(\fp\)-invariant symmetric tensor. In particular, in the case that \(\fp = \fg\) is simple again, this amounts to \(r_{\textnormal{reg}} = 0\) in \eqref{eq:cl_non_degenerate}.

\paragraph{Classical Gaudin models.}
Classical spectral \(r\)-matrices \(r\) are connected to classical and quantum integrable systems in a variety of ways. One particularly straight-forward way to see this relation, and the most relevant for us, is through integrable spin chains. 
Assume that \(r\) extends to some local meromorphic function on the product \(C \times C\) of a complex connected curve \(C\) with itself in such a way that for a set of points \(\underline{c} = \{c_1,\dots, c_n\}\) of the curve the evaluations \(r(c_i,c_j)\), \(i \neq j\), are well-defined. Then, we can consider  
\begin{equation}\label{eq:cl_gaudin_hamiltonians}
    H_{r,\underline{c},i}^{\textnormal{cl}} \coloneqq \sum_{j \neq i} r^{(ij)}(c_i,c_j) \in S(\fp)^{\otimes n} \cong \C[M]
\end{equation}
as an algebraic function on the Poisson variety 
\begin{equation}
    M = (\fp^*)^n. 
\end{equation} 
Since the Poisson structure on \(M\) is simply dual to the Lie bracket of \(\fp^n\), we find that 
\begin{equation}\label{eq:involutivity_of_cl_Gaudin}
    \begin{split}
    &\{H_{r,\underline{c},i}^{\textnormal{cl}},H_{r,\underline{c},k}^{\textnormal{cl}}\} = \sum_{i \neq j}\sum_{k \neq \ell} [r^{(ij)}(c_i,c_j),r^{(k\ell)}(c_k,c_\ell)] 
    \\&= -\sum_{j \neq i,k} ([r^{(ij)}(c_i,c_j),r^{(ik)}(c_i,c_k)]
        +[r^{(ij)}(c_i,c_j),r^{(jk)}(c_j,c_k)]
        +[r^{(ik)}(c_i,c_k),r^{(jk)}(c_j,c_k)])
        \\&= -\sum_{j \neq i,k}\textnormal{cYB}(r)(c_i,c_j,c_k)^{(ijk)} = 0.
    \end{split}
\end{equation}
Here, we used the skew-symmetry \eqref{eq:skew-symmetry} and the fact that \eqref{eq:CYBE} combined with the fact that \(C\) is connected implies that this identity holds for all evaluations for which it is well-defined.

We deduce that the Hamiltonian system associated to \(H_{r,\underline{c},i}\) comes with a set of conserved quantities which are in involution among themselves, namely the other \(H_{r,\underline{c},k}\). This gives a first indication towards integrability. In fact, under appropriate circumstances, complete integrability can be deduced by constructing even more conserved quantities using \(r\) and invariant polynomials of \(\fp\).

\paragraph{Quantization to Gaudin spin chains.}

The classical Gaudin hamiltonians have a straightforward quantization. In fact, the functions \({S((\fp^*)^n) \cong S(\fp^*)^{\otimes n}}\)
on the phase space admit a canonical quantization to the algebra \(U({\fp}^n) \cong U({\fp})^{\otimes n}\) of left-invariant differential operators on the formal group \(\exp({\fp}^n)\).

In this regard, we also have a canonical quantization of \eqref{eq:cl_gaudin_hamiltonians}, since the two factors of each interaction act at different sites. Namely,
\begin{equation}\label{eq:gaudin_hamiltonians}
    H_{r,\underline{c},i} = \sum_{i \neq j}r^{(ij)}(c_i,c_j) \in U(\fp)^{\otimes n}.
\end{equation}
These are the so-called Gaudin spin chain hamiltonians. 
Using the same calculation as \eqref{eq:involutivity_of_cl_Gaudin}, we find that
\begin{equation}\label{eq:commutativity_Gaudin}
    [H_{r,\underline{c},i},H_{r,\underline{c},k}] = 0. 
\end{equation}
This suggests now a quantum integrable system, and in fact this can be established for particularly simple \(r\) and \(\fp\). 

\paragraph{Generalized classical spectral \(r\)-matrices.}
We mentioned above that the conditions \eqref{eq:skew-symmetry} and \eqref{eq:CYBE} are closely linked to each other, even though in complete generality one has to assume both in the context of usual Gaudin spin chains. However, there is a natural generalization of \eqref{eq:CYBE} that admits a well-behaved behaved similar theory, namely 
\begin{equation}\label{eq:GCYBE}
    \textnormal{gcYB}(r) = 0
\end{equation}
for the adjusted expression
\begin{equation}\label{eq:GCYB}
    \textnormal{gcYB}(r) = [r^{(13)},r^{(21)}] + [r^{(12)},r^{(23)}] + [r^{(13)},r^{(23)}].
\end{equation}
A solution of {\eqref{eq:GCYBE}} will be called generalized classical \(r\)-matrix. 
Observe that a skew-symmetric solution of {\eqref{eq:GCYBE}} satisfies \eqref{eq:CYBE}.

\paragraph{Generalized classical Gaudin models}
We would now like to construct hamiltonians of the form \eqref{eq:cl_gaudin_hamiltonians} from generalized \(r\)-matrices. However, applying the same formula results in an immediate issue: since \(r\) is not skew-symmetric, we have 
\begin{equation}
    [r(t_1,t_2),r^{(21)}(t_2,t_1)] \neq 0    
\end{equation}
in general. However, note that, if the limits \(t_1 \to t_2\) and \(t_1 \to t_3\) exists in \eqref{eq:GCYBE}, this term can be explicitly calculated from \eqref{eq:GCYBE}.

A clean formula for a generalization of \eqref{eq:cl_gaudin_hamiltonians} can be achieved e.g.\ if \(\fp = \fg\) is simple and \(r\) satisfies  \eqref{eq:non-degenerate}. Then one can prove that 
\begin{equation}\label{eq:gen_cl_Gaudin}
    H_{r,\underline{c},i}^{\textnormal{cl}} = \sum_{i \neq j} {r^{(ij)}(c_i,c_j)} + r_{\textnormal{reg}}^{(ii)}(c_i,c_i) \in S(\fg)^{\otimes n}
\end{equation}
satisfies 
\begin{equation}
    \{H_{r,\underline{c},i}^{\textnormal{cl}},H_{r,\underline{c},k}^{\textnormal{cl}}\} = 0.
\end{equation}
Therefore, this provides again a first indication towards classical integrability.

\paragraph{Quantization to generalized Gaudin spin chains.} 
One can again approach the quantization question by using the canonical quantization that replaces \(S(\fg)\) by \(U(\fg)\).
However, contrary to before, there is now an ordering ambiguity in the second term in \eqref{eq:gen_cl_Gaudin}. It turns out that the correct choice is 
\begin{equation}\label{eq:gen_Gaudin}
    H_{r,\underline{c},i} = \sum_{i \neq j} r^{(ij)}(c_i,c_j) + \frac{1}{2}(r_{\textnormal{reg}}(c_i,c_i) + \sigma(r)_{\textnormal{reg}}(c_i,c_i))^{(ii)}\in U(\fg)^{\otimes n},
\end{equation}
where \(\sigma(a \otimes b) = b \otimes a\); see \cite{Skrypnyk2006Dec}. Then we again have
\begin{equation}
    [ H_{r,\underline{c},i}, H_{r,\underline{c},k}] = 0.
\end{equation}

Let us note that, although not visible in this direct computational approach, we are actually at a critical level limit. Indeed, there is a natural deformation of \eqref{eq:gen_Gaudin} by the level \(\mathbf{k}\) of a background affine extension of \(\fg\) to a generalized KZ connection via 

\begin{equation}
    \nabla_{r,\underline{c},i} = {-(h^\vee + k)}\frac{\partial}{\partial c_i} + \sum_{i \neq j} r^{(ij)}(c_i,c_j) + r_{\textnormal{reg}}^{(ii)}(c_i,c_i) + \frac{\mathbf{k}}{2h^\vee} [r_{\textnormal{reg}}(c_i,c_i)]^{(i)},
\end{equation}
where $[r_{\textnormal{reg}}(c_i,c_i)]$ is obtained by applying the Lie bracket $\g\otimes\g\to\g$ to $r_{\textnormal{reg}}(c_i,c_i)$. For generalized Knizhnik--Zamolodchikov equations associated with non-skew-symmetric classical $r$-matrices, see \cite{Skrypnyk2010Aug}. These satisfy 
\begin{equation}
    [\nabla_{r,\underline{c},i},\nabla_{r,\underline{c},k}] = 0\,,\qquad \lim_{\mathbf{k} \to -h^\vee} \nabla_{r,\underline{c},i} = H_{r,\underline{c},i}.
\end{equation}

\subsubsection{The Dynamical Case}\label{sec:dyn_cl_rmats_spin_chains}
There is a natural generalization of \(r\)-matrices that encode additional informations of a background phase space \(B\) in terms of a dynamical variable. For simplicity, let us assume that \(B\) is affine and we choose coordinates \(\lambda = (\lambda^1,\dots,\lambda^N)\).

To clarify what dynamical \(r\)-matrix actually means in the generality we need, one has to give a relation between the background phase space \(B\) and the Lie algebraic datum. This can be encoded in the form of a collection of elements \(\{\omega_\alpha\}_{\alpha = 1}^N \in \fp[B][\![t]\!]\) satisfying \([\omega_\alpha,\omega_\beta] = 0\), \(\alpha,\beta = 1,\dots N\), which we think of being ``dual'' to the
coordinates of \(B\). 

A dynamical \(r\)-matrix \(r \in (\fp \otimes \fp)[B](\!(t_1,t_2)\!)\) is now a solution of 
\begin{align}
    &r(t_1,t_2,\lambda) = -r^{(21)}(t_2,t_1,\lambda),
    \\&\textnormal{cYB}(r) = -\sum_{\alpha = 1}^N \left(\omega_\alpha^{(1)} \partial_\alpha r^{(23)} - \omega^{(2)}_\alpha \partial_\alpha r^{(13)} + \omega_\alpha^{(3)}\partial_\alpha r^{(12)}\right),\label{eq:dcYB}
    \\&[\omega_\alpha^{(1)} + \omega_\alpha^{(2)},r] =-\sum_{\beta = 1}^N \left(\omega_\beta^{(2)} \partial_\beta \omega_\alpha^{(1)}-\omega_\beta^{(1)} \partial_\beta \omega_\alpha^{(2)}\right),  \label{eq:dynamical_weight_zero_condition}
\end{align}
where we wrote \(\partial_\alpha = \partial/\partial \lambda^\alpha\).

In most common literature on dynamical \(r\)-matrices, it is assumed that \(B \subseteq \fh^*\) is an open subset of the dual of an abelian subalgebra of \(\fh \subseteq \fp\), \((\lambda^1,\dots,\lambda^N)\) is simply a basis of \(\fh\) viewed as linear functional on \(\fh^*\), and \(\{\omega_\alpha \coloneqq d\lambda^\alpha\}_{\alpha = 1}^N \subseteq \fh\) are then simply the differentials of said basis viewed as constant functions. Then the right hand side in \eqref{eq:dynamical_weight_zero_condition} vanishes and the condition is known as the weight zero condition.

\paragraph{The dynamical classical Gaudin model.}

Assume again that the \(t_1\) and \(t_2\) dependence of \(r\) extends locally meromorphic on the product \(C \times C\) of a complex connected curve \(C\) with itself in such a way that for a set of points \(\underline{c} = \{c_1,\dots, c_n\}\) of the curve the evaluations \(r(c_i,c_j,\lambda)\), \(i \neq j\), are well-defined for all \(\lambda \in B\). Then, we can consider  
\begin{equation}\label{eq:dyn_cl_gaudin_hamiltonians}
   H_{r,\underline{c},i}^{\textnormal{cl}} \coloneqq \sum_{\alpha = 1}^Np_{\alpha} \omega_\alpha^{(i)}(c_i,\lambda) +  \sum_{i \neq j} r^{(ij)}(c_i,c_j,\lambda) \in S_{\C[B]}(TB) \otimes S(\fp)^{\otimes n} \cong S(\fp)^{\otimes n}[T^*B],\end{equation}
where \(p = (p_1,\dots,p_N)\) are the cotangent coordinates induced by \(\lambda = (\lambda^1,\dots,\lambda^N)\) of \(T^*B\).

Indeed, we have
\begin{equation}
    \begin{split}
    &\{H_{r,\underline{c},i}^{\textnormal{cl}}, H_{r,\underline{c},k}^{\textnormal{cl}}\}
    =\sum_{\alpha,\beta = 1}^N \{p_{\alpha} \omega_\alpha^{(i)}(c_i,\lambda),p_{\beta}\omega_\beta^{(k)}(c_k,\lambda)\} + \sum_{i \neq j}\sum_{k \neq \ell} \{r^{(ij)}(c_i,c_j,\lambda),r^{(k\ell)}(c_k,c_\ell,\lambda)\} 
    \\&-  \sum_{\alpha = 1}^N \sum_{k \neq \ell} \{p_\alpha \omega_\alpha^{(i)} (c_i,\lambda),r^{(k\ell)}(c_k,c_\ell,\lambda)\} - \sum_{\alpha = 1}^N \sum_{i \neq j} \{p_\alpha \omega_\alpha^{(k)}(c_k,\lambda) ,r^{(ij)}(c_i,c_j,\lambda)\}
    \\&=\sum_{\alpha,\beta = 1}^N
       p_\beta\left((\omega_\alpha^{(i)}\partial_\alpha\omega_\beta^{(k)}+\omega_\alpha^{(k)}\partial_\alpha\omega_\beta^{(i)})-[\omega_\beta^{(i)}+\omega_\beta^{(k)},r^{(ik)}]
        \right)
       -\sum_{\alpha = 1}^N
        \partial_\alpha r^{(ik)} (\omega_{\alpha}^{(i)}+{\omega_{\alpha}}^{(k)})
        \\&-\sum_{j \neq i,k}\left(
        [r^{(ij)},r^{(ik)}]
        +[r^{(ij)},r^{(jk)}]
        +[r^{(ik)},r^{(jk)}]+\sum_{\alpha = 1}^N\left(
           \omega_{\alpha}^{(i)}\partial_\alpha r^{(jk)}
            +\omega_{\alpha}^{(k)}\partial_\alpha r^{(ij)}
        \right)
    \right) 
    \\& = -\sum_{\alpha = 1}^N \partial_\alpha r^{(ik)} Q_\alpha ,
    \end{split}
\end{equation}
where we dropped the dependence on \(\lambda,c_i,c_j,c_k\) after the second equality for brevity and used the notation
\begin{equation}
    Q_\alpha \coloneqq Q_\alpha(\lambda) \coloneqq \sum_{i = 1}^n \omega(c_i,\lambda)
\end{equation}

As we can see, the hamiltonians are actually not immediately commutative, but they become commutative modulo the ideal \(I \coloneqq (Q_1,\dots,Q_N)\), where \(Q_\alpha \coloneqq \sum_{k = 1}^n\omega_\alpha^{(k)}(c_k)\), since one can additionally show that $\{Q_\beta,H_{r,\underline{c},i}^{\textnormal{cl}}\}=\sum_{\alpha = 1}^N(\partial_\alpha \omega_{\beta}(c_i))Q_\alpha$. Hence the Hamiltonians commute in the Poisson normalizer modulo $I$.

\paragraph{Quantization to dynamical Gaudin spin chains.}

We can again apply the canonical quantization, that replaces \(S_{\C[B]}(TB) \otimes S(\fp)^{\otimes n}\) with
\(D_B \otimes U(\fp)^{\otimes n}\). Here, \(D_B = U_{\C[B]}(TB)\) is the algebra of differential operators on \(B\), which we can identify with the universal enveloping algebroid of the tangent Lie algebroid \(TB\).

Then, 
\begin{equation}
    \begin{split}
    H_{r,\underline{c},i} \coloneqq \sum_{\alpha = 1}^N\partial_{\alpha}^{(0)} \omega_\alpha^{(i)}(c_i,\lambda) +  \sum_{0,i \neq j} r^{(ij)}(c_i,c_j,\lambda) \in &\,\,D_B^{\le 1} \otimes U(\fp)^{\otimes n} 
    \\&\cong \left(\left(\C \oplus \bigoplus_{\alpha = 1}^N \C\partial_\alpha\right) \otimes U(\fg)^{\otimes n}\right)[B],
    \end{split}
\end{equation}
where the ordering in the first summand is important, since \([\partial_{\alpha}^{(0)},\omega_\alpha^{(i)}(c_i,\lambda)] = \partial_\alpha \omega_\alpha(c_i,\lambda)\).
Indeed, essentially repeating the classical level calculation, we have that
\begin{equation}
    \begin{split}
    &[H_{r,\underline{c},i}, H_{r,\underline{c},k}] = -\sum_{\alpha = 1}^N \partial_\alpha r^{(ik)}Q_\alpha 
    ,
    \end{split}
\end{equation}
holds.

As we can see, the hamiltonians are actually not immediately commutative. But, since one can show as in the classical setup that \([Q_\beta,H_{r,\underline{c},i}] = \sum_{\alpha = 1}^N \partial_\alpha \omega_\beta^{(i)}(c_i,\lambda)Q_\alpha\) holds, they become commutative on the zero-weight subspace \(V_0\) of every representation \(V\) of \(D_B \otimes U(\fg)^{\otimes n}\) defined by
\begin{equation}
    V_0 = \bigcap_{\alpha = 1}^N \textnormal{Ker}(Q_\alpha).
\end{equation}
In a universal language, they are commutative inside the quotient algebra of the normalizer of the left-ideal \(I = (D_B \otimes U(\fg)^{\otimes n})(Q_1,\dots,Q_N)\) modulo \(I\).

\paragraph{Generalized dynamical \(r\)-matrices.}
As before, we can now investigate the option to relax the skew-symmetry assumption. It turns out that in this case it is also natural to change the dynamical term. A generalized dynamical \(r\)-matrix is a solution of 

\begin{align}
    &\textnormal{gcYB}(r) =- \sum_{\alpha = 1}^N \left(\omega_\alpha^{(1)} \partial_\alpha r^{(23)} - \omega_\alpha^{(2)} \partial_\alpha r^{(13)}\right),\label{eq:gdcYB}
    \\&[\omega_\alpha^{(1)},r] - [\omega_\alpha^{(2)},r^{(21)}] = -\sum_{\beta = 1}^N \left(\omega_\beta^{(2)} \partial_\beta \omega_\alpha^{(1)}-\omega_\beta^{(1)} \partial_\beta \omega_\alpha^{(2)}\right).  \label{eq:dynamical_weight_zero_condition_nonskew}
\end{align}
Observe that, contrary to the non-dynamical case, not every skew-symmetric solution of \eqref{eq:gdcYB} is a solution of \eqref{eq:dcYB}.

\paragraph{Generalized classical and quantum Gaudin models.}

The conditions \eqref{eq:gdcYB} and \eqref{eq:dynamical_weight_zero_condition_nonskew} were introduced in \cite{Felder199609}, where a solution of this equation was used to write the KZB equation on higher genus Riemann surfaces explicitly. There it is shown that for a particular solution of these equations, there exists some \(q \in \fg[B][\![t]\!]\) that extends appropriatly on the background curve \(C\) such that
\begin{equation}
    \nabla_{r,\underline{c},i} = -(h^\vee + k)\frac{\partial}{\partial c_i} + \sum_{\alpha = 1}^N \omega_\alpha^{(i)}(c_i,\lambda) \partial_\alpha^{(0)} + \sum_{i \neq j} r^{(ij)}(c_i,c_j,\lambda) + r_{\textnormal{reg}} ^{(ii)}(c_i,c_i,\lambda) + \mathbf{k} q(c_i,\lambda)^{(i)},
\end{equation}
defines a set of commuting differential operators. 

Although not shown there, it is possible to define \(q = \frac{1}{2h^\vee}([r_{\textnormal{reg}}] - \partial_\alpha \omega_\alpha)\) for every non-degenerate generalized dynamical \(r\)-matrices, not only for the generalized dynamical \(r\)-matrices from \cite{Felder199609}. 
We will not go into details though, since these differential operators will not be the ones of interest here.

As a critical level limit \(\mathbf{k} \to -h^\vee\), we obtain the set of commuting higher genus Gaudin spin chain hamiltonians 
\begin{equation}
    H_{r,\underline{c},i} = \sum_{\alpha = 1}^N \omega_\alpha^{(i)}(c_i,\lambda) \partial_\alpha^{(0)} + \sum_{i \neq j} r^{(ij)}(c_i,c_j,\lambda) + r_{\textnormal{reg}}^{(ii)}(c_i,c_i,\lambda) - h^\vee q(c_i,\lambda)^{(i)}
\end{equation}
and in the classical limit, we obtain the same expression with \(\partial_\alpha^{(0)}\) replaced by \(p_\alpha\) and understood in the underlying symmetric algebra.

\subsection{Quantum Spectral \texorpdfstring{\(R\)}{}-Matrices and Integrable Spin Chains}

\subsubsection{The Non-Dynamical Case}

\paragraph{Hopf-algebraic origin of quantum spectral \(R\)-matrices.} Let us consider now a Hopf algebra $H$ over
$\mathbb{C}$ equipped with a family of Hopf algebra
automorphisms
\[
    \tau_t\colon H\longrightarrow H,
\]
parametrized by some \(t\), which we read as a coordinate on a parameter space \(C\), e.g.\ a complex curve like in the previous section. Furthermore, let us write 
\[\Delta_{t_1,t_2}^{s}\coloneqq (\tau_{t_1} \otimes \tau_{t_2})\Delta\tau_{s}^{-1} \colon H(s) \to H(t_1) \otimes H(t_2)\]
for the shifted coproduct, where \(H(t)\) is a copy of \(H\) thought of as living over the spectral parameter \(t\).

A pseudotriangular structure on $(H,\tau)$ is an
invertible, formal or meromorphic family
\[
    R(t_1,t_2)\in H(t_1)\otimes H(t_2),
\]
called the universal spectral quantum $R$-matrix, satisfying
the intertwining property
\begin{equation}\label{eq:spectral-intertwining}
    R(t_1,t_2)
    \Delta^{s}_{t_1,t_2}(x) R(t_1,t_2)^{-1}
    =
    \Delta^{\mathrm{op},s}_{t_2,t_1}(x)
\end{equation}
for every $x\in H$, together with the compatibility
relations
\begin{equation}\label{eq:spectral-hexagon-2}
    \begin{split}
    &(\Delta_{t_1,t_2}^s \otimes 1)R(s,t_3)
    =
    R^{(13)}(t_1,t_3)R^{(23)}(t_2,t_3),\\
    &(1\otimes\Delta_{t_2,t_3}^s)R(t_1,s)
    =
    R^{(13)}(t_1,t_3)R^{(12)}(t_1,t_2).
    \end{split}
\end{equation}
The expression \(R\) and all identities involving it are thereby understood in appropriate completions
and domains of the spectral parameters.
These properties imply the universal {quantum spectral
Yang-Baxter equation}
\begin{equation} \label{eq:spectral-qybe}
    \begin{aligned}
        R^{(12)}(t_1,t_2)
         R^{(13)}(t_1,t_3)
         R^{(23)}(t_2,t_3) =
         R^{(23)}(t_2,t_3)
         R^{(13)}(t_1,t_3)
         R^{(12)}(t_1,t_2).
    \end{aligned}
\end{equation}

\paragraph{The spin chain Hilbert space.}
For a representation $(V,\rho_V)$
of $H$ and a point \(c \in C\), we denote by $V(c)$ the representation on the
same underlying vector space with action
$\rho_c\coloneqq\rho_V\circ\tau_c$.

Given another representation $(W,\rho_W)$
of $H$, evaluation of the universal spectral $R$-matrix
yields
\[
    R_{V,W}(c_1,c_2)
    \coloneqq
    (\rho_V\otimes\rho_W)R(c_1,c_2)
    \in\operatorname{End}(V(c_1)\otimes W(c_2)),
\]
whenever the evaluation is well-defined.

Let $V_1,\ldots,V_n$ be finite-dimensional representations
of $H$ and let $c_1,\ldots,c_n \in C$ be a collection of points in the spectral
parameter space. The
state space of the associated quantum spin chain is
\[
    \mathcal{H}
    \coloneqq
    V_1(c_1)\otimes\cdots\otimes V_n(c_n).
\]

\paragraph{Transfer matrices.}
In addition to the representations $V_i$ associated with
the sites \(c_i\) of the spin chain, one introduces a further
finite-dimensional auxiliary representation $W$. The corresponding
auxiliary space carries an independent spectral parameter
$t$.

The interaction of the auxiliary space \(W\) with the
spin chain \(\mathcal{H}\) is encoded by the monodromy matrix
\begin{equation}
    L_W(t) \coloneqq R_{W,\mathcal{H}}(t)
    \coloneqq
    R_{W,V_n}^{(0n)}(t,c_n)\cdots R_{W,V_1}^{(01)}(t,c_1)
    \in\operatorname{End}(W\otimes\mathcal{H}),
    \label{eq:monodromy}
\end{equation}
where we labeled the the \(W\)-tensor factor with number 0,
since evaluating 
\[
    (1 \otimes \Delta^{s,(n)}_{c_1,\dots,c_n})R(t,s)
    =
    R^{(0n)}(t,c_n)\cdots R^{(01)}(t,c_1).
\]
in the representations
$W,V_1(c_1),\ldots,V_n(c_n)$ reproduces
\eqref{eq:monodromy}.

Taking the partial trace over the auxiliary space
defines the transfer matrix
\begin{equation}
    T_W(t)
    :=
    \operatorname{tr}_W R_{W,\mathcal{H}}(t)
    \in\operatorname{End}(\mathcal{H}).
    \label{eq:transfer-matrix}
\end{equation}
The trace over the auxiliary space corresponds to closing
the auxiliary line, and is the standard construction for
a spin chain with periodic boundary conditions.

The quantum Yang-Baxter equation implies 
that 

\begin{equation}
    R_{W,W'}^{(12)}(t_1,t_2)L_{W}^{(13)}(t_1)
    L^{(23)}_{W'}(t_2) 
    =
    L^{(23)}_{W'}(t_2) L^{(13)}_{W}(t_1)R_{W,W'}^{(12)}(t_1,t_2),
    \label{eq:rtt}
\end{equation}
which, assuming that \(R_{W,W'}(t_1,t_2)\) is generically invertible, results in 
\begin{equation}
    [T_W(t_1),T_{W'}(t_2)] = 0.
\end{equation}
In particular, the algebra generated by coefficients of any well-defined
formal expansion
\[
    T_W(t)=\sum_k T_{W,k}(t-c_0)^k
\]
is commutative. One can therefore consider now any quantum mechanical with a hamiltonian from this algebra as as a promising candidate for a quantum integrable system.

\paragraph{Nearest neighbor spin chain hamiltonians}
A particular explicit hamiltonian can be obtained by assuming that
\[
    W=V_1=\cdots=V_n=V,\qquad
    c_0 = c_1=\cdots=c_n=0,
\]

and that \(R_{V,V}(t,0)\) is regular at $t=0$ with \(R_{V,V}(0,0) = P\), where is the permutation operator \(P(v \otimes w) = w \otimes v\) for \(v,w \in V\).

Then the logarithmic
derivative of the transfer matrix produces a nearest neighbor hamiltonian 
\begin{equation}
    H_{R,V,n}
    \coloneqq 
    \left.
        \frac{d}{dt}\log T_V(t)
    \right|_{t=0}
    =
    T_V(0)^{-1}T_V'(0) =         \sum_{i=1}^{n} h^{(i,i+1)},
    \label{eq:local-hamiltonian}
\end{equation}
where the indices are understood modulo $n$ and \(h = P \partial_tR_{V,V}(t,0)|_{t=0}\).

\subsubsection{The Dynamical Case}

\paragraph{Hopf-algebraic origin of dynamical spectral quantum \(R\)-matrices.}
In the dynamical case, we follow \cite{xu2001quantum} and consider a Hopf algebroid $H$ over $\C[B]$ with spectral shift \(\tau\) associated to a spectral parameter space \(C\), where \(B\) is now an additional base variety encoding the dynamical parameters. We say that \(H\) is pseudotriangular in the sense that it admits a dynamical spectral quantum $R$-matrix, which is a formal or meromorphic family $\mathcal{R}(t_1, t_2) \in H(t_1)\otimes_{\C[B]}H(t_2)$ satisfying \eqref{eq:spectral-intertwining} and \eqref{eq:spectral-hexagon-2}. In particular, it satisfies also the usual Yang-Baxter equation
\begin{equation}
    \mathcal{R}(t_1, t_2)^{(12)} \mathcal{R}(t_1, t_3)^{(13)}\mathcal{R}(t_2, t_3)^{(23)}=\mathcal{R}(t_2, t_3)^{(23)}\mathcal{R}(t_1, t_3)^{(13)} \mathcal{R}(t_1, t_2)^{(12)}.
\end{equation}
In order to retrieve the dynamical Yang-Baxter equation, we assume that \(H\) is locally trivializable over \(B\). More precisely, after probably shrinking \(B\), our algebroid \(H\) an isomorphism $H=D_B\otimes H_{\nabla} = D_B \ltimes H_{\nabla}[B]$, where $D_B$ is the algebra of differential operators and $H_{\nabla}$ is some horizontal algebra over \(\C\). Furthermore, we assume that $\mathcal{R}$ can also be trivialized in the sense that 
\begin{equation}\label{eq:dynamical shift tensor}
    R(t_1,t_2,\lambda) = \Theta^{(21)}\mathcal{R}(t_1,t_2)\Theta^{-1} \in (H_\nabla(t_1) \otimes H_\nabla(t_2))[B],
\end{equation}
for some $\Theta \in D_B\otimes H_{\nabla}[B] \subset H \otimes_{\C[B]} H$, where we now write \(\lambda\) for a coordinate of \(B\) on the LHS, since \(H_{\nabla}[B]\) is not a Hopf subalgebroid and we therefore have to keep track of this additional information. 

Let us remark that, since the coproduct of a Hopf algebroid maps the source and target maps into different tensor factors and \(R\) commutes with source and target, this \(\Theta\) represents dynamical shifts in \(H\) that encode the passage between source and target: \(\Theta (s(f) \otimes 1)\Theta^{-1} = t(f) \otimes 1\). For the well-behavedness of these shifts, one usually additionally assumes the following restrictive identities
\begin{equation}
    \begin{split}
        &[\Theta^{(13)}, \Theta^{(23)}]=0,
        \\&[\Theta^{(12)}\Theta^{(13)}, R^{(23)}]=0.
    \end{split}
\end{equation}
Under these conditions, by moving the shift operators all the way to the outside, one can reduce the above equation to the dynamical Yang-Baxter equation:
\begin{equation}\label{eq:dYBE}
    \begin{split}
    R^{(12)}(t_1,t_2, \lambda)&R^{(13)}(t_1, t_3,\lambda+h^{(2)})R^{(23)}(t_2,t_3, \lambda)
    \\&=R^{(23)}(t_2,t_3,\lambda+h^{(1)})R^{(13)}(t_1,t_3,\lambda)R^{(12)}(t_1,t_2,\lambda+ h^{(3)}).
    \end{split}
\end{equation}
Here, e.g.\ $R(t_1,t_2,\lambda+h^{(3)})^{(12)}$ is $\Theta^{(13)}\Theta^{(23)} R(t_1,t_2,\lambda)^{(12)}\Theta^{(23),-1}\Theta^{(13), -1}$. 

\paragraph{The dynamical spin chain Hilbert space.}
Given now points \(c_1,\dots,c_n \in C\) and modules \(V_1,\dots,V_n\) of \(H_\nabla\), the dynamical spin chain does not have the underlying Hilbert space obtained by extending 
\begin{equation}
    V = V_1(c_1) \otimes \dots V_n(c_n)
\end{equation}
over \(B\) but rather the subspace

\begin{equation}
    \begin{split}
    &\mathcal{H} \coloneqq \Hom_{\C[B]\textnormal{-biMod}}(\C[B], V[B])
    \\&=\{v \in (V_1(c_1) \otimes \dots V_n(c_n))[B] \mid  fw=wf, \forall f\in \C[B]\}.
    \end{split}
\end{equation}
Here, in the last line, it is understood that we apply the scalar multiplication after the conjugation by \(\Theta\). This is the quantum analog of the weight-zero subspace.

\paragraph{The dynamical transfer matrices.}

Given another auxiliary representation $W$ of \(H_\nabla\), one can define the transfer matrix $T_V$ as the endomorphism
\begin{equation}
    T_W(t)=\mathrm{Tr}_W(L_W(t))|_{\mathcal{H}},\qquad L_W(t)=\Theta_W^{(10),-1}R_{W(t),V[B]}(t,c_1,\dots,c_n, \lambda)
\end{equation}
where $\Theta$ acts with its \(H_{\nabla}[B]\)-component the \(W\)-factor while taking derivatives on $\C[B]$ in the remaining factors. Using \eqref{eq:dYBE} with a second auxilary representation \(W'\) gives
\begin{equation}
    R_{W,W'}^{(12)}(t_1,t_2, \lambda) L_W^{(13)}(t_1)L_{W'}^{(23)}(t_2)=L_{W'}^{(23)}(t_2) L^{(13)}_W(t_1)R^{(12)}(t_1,t_2, \lambda+h^{(3)}).
\end{equation}
Now the weight-zero condition guarantees that $R^{12}(t_1,t_2, \lambda+h^{(3)})=R^{12}(t_1,t_2, \lambda)$ if \(\mathcal{H}\) is at the third tensor position, so we see that
\begin{equation}
    [T_W(t_1, \lambda),T_{W'}(t_2, \lambda)] = 0
\end{equation}
holds again. Thus, the coefficients of series expansions of transfer matrices again generate a large commutative algebra and choosing Hamiltonians from this algebra might lead to a quantum integbrable system. 

A better, but more abstract, way to understand this is as follows. For every $W$, one should assign an object in the category $\C[B]$-bimodules at \(t\). The dynamical $R$-matrix is the shadow of an internal braiding isomorphism
\begin{equation}
  c_{W,W'} \colon  W(t_1)\otimes_{\C[B]} W'(t_2)\cong W'(t_2)\otimes_{\C[B]}W(t_1)
\end{equation}
satisfying the usual third Reidemeister moves. In this formulation, the dynamical shift is precisely the shift that accounts for the change of bimodule structure.

Instead of finite-dimensional modules, we simply require that $W(t)$ is dualizable in $\C[B]$-bimodules. In this case, the transfer matrix can alternatively be described by sending $v\in \Hom_{\C[B]\textnormal{-biMod}}(\C[B], V[B])$ to the following composition
\begin{equation}
    \hspace{-2cm}\begin{tikzcd}[column sep=normal]
        1\ar["\mathrm{coev}" above]{r} & W(t)\otimes_{\C[B]}W(t)^\vee \rar{1\otimes v\otimes 1} & W(t)\otimes_{\C[B]}V[B]\otimes_{\C[B]}W(t)^\vee\ar[out=0, in=180, looseness=1.3,"c_{W,V}" description]{ddl}\\\\ &V[B]\otimes_{\C[B]}W(t)\otimes_{\C[B]} W(t)^\vee\rar{\mathrm{ev}} &V[B]
    \end{tikzcd}
\end{equation}
The commutativity of the transfer matrices is a simple consequence of Reidemeister moves and naturality with respect to evaluation and coevaluation.

\section{Classical Spectral \texorpdfstring{\(r\)}{}-Matrices and Cohomology}
\label{sec:classical}
In this section, we explain two methods of constructing classical spectral \(r\)-matrices with coefficients in cotangent Lie algebra \(\fd = T^*\fg\) from sheaf cohomology. The first one, found in Section \ref{sec:cech_rmat_construction}, is based on \v{C}ech cohomology and goes back to \cite{cherednik_becklund_darboux} in the non-dynamical case and to \cite{Felder199609} in the dynamical case. The second one is based on Dolbeault cohomology and is, to our knowledge, new; see Section \ref{sec:dolbeault_rmat_construction}. An interesting feature of the the second construction is that, contrary to the \v{C}ech \(r\)-matrix, it is global, at the cost of not being holomorphic.

In order to provide the schematic idea, let us mention that the non-dynamical case can be thought of as the special case of the dynamical one where the space of dynamical parameters is zero-dimensional. The gist of both constructions is then that for both cohomologies the moduli space of \(G\)-bundles on a complex projective curve \(C\) with appropriate regularity assumptions can be written as a double quotient space of groups
\begin{equation}\label{eq:bun_as_double_quotient}
    \bun = K_1 \!\setminus\! H / K_2.
\end{equation}
For a regularly stable \(G\)-bundle \(P\) on the underlying coarse moduli space, we obtain a vector space 
\begin{equation}\label{eq:splitting_of_tangent}
    \mathfrak{h} = \mathfrak{k}_1 \oplus T_P\bun \oplus \mathfrak{k}_2.
\end{equation}
after splitting the cohomological complex associated to the double quotient realization, i.e.\ chosing a section
\begin{equation}\label{eq:tangent_and_cohomology}
    T_P\bun = H^1(C,\fg_P) = \mathfrak{h}/(\mathfrak{k}_1\oplus \mathfrak{k}_2) \longrightarrow \mathfrak{h}
\end{equation}
of the quotient map. It turns out that such a splitting can be chosen not only point-wise but uniformly in an open neighborhood \(U\) around \(P\) for some appropriate topology. Then \eqref{eq:splitting_of_tangent} can be upgraded to a Lie algebroid decomposition over said open subset. Such a Lie algebroid decomposition then leads to a dynamical spectral classical \(r\)-matrix over \(U\).

\subsection{Geometry of Spectral Classical \texorpdfstring{\(r\)}{}-Matrices and \v{C}ech Cohomology}\label{sec:cech_rmat_construction}

In this section, we use the description \eqref{eq:bun_as_double_quotient} coming from the loop group uniformization \cite{DrinfeldSimpson1995}:
\begin{equation}
    \bun = G(C_c^\circ)\!\setminus \! G(\mathbb{D}^\circ_c) / G(\mathbb{D}_c),
\end{equation}

where \(c \in C\), \(C_c^\circ = C\setminus\{c\}\), \(\mathbb{D}_c = \textnormal{Spec}(\widehat{\mcal{O}}_{C,c})\) is the formal disc around \(c\), and \(\mathbb{D}_c^\circ = \mathbb{D}_c \setminus\{c\}\). Then a section of the form \eqref{eq:tangent_and_cohomology} is equivalent to splitting the \v{C}ech cohomology complex associated to the covering \(C = C_c^\circ \cup \mathbb{D}_c\).

The structure of this section is as follows. We begin with the rather well-known \v{C}ech cohomological construction of non-dynamical classical spectral \(r\)-matrices in Section \ref{sec:nondyn_cech_rmat_construction}, which one can think of as a degenerate case where the dimesion of \(\bun\) is zero and therefore one considers single sheaves of Lie algebras with vanishing cohomology. Then we pass to the less known dynamical case in Section \ref{sec:dyn_cech_rmat_construction}. Both of these are not new, however, we give a more global \v{C}ech complex interpretation of the latter by combining it with a second twisted classical \(r\)-matrix into one object.

\subsubsection{Non-Dynamical Spectral \texorpdfstring{\(r\)}{}-Matrices and Sheaves of Lie Algebras}\label{sec:nondyn_cech_rmat_construction}

\paragraph{Setup.} Let us consider first non-degenerate non-dynamical generalized classical spectral \(r\)-matrices, i.e.\ solutions of
\begin{equation}\label{eq:non-degenerate}
    \begin{cases}
    \uptau(t_1,t_2) \in \frac{\gamma}{t_1-t_2} + (\fg \otimes \fg^*)[\![t_1,t_2]\!] \subseteq (\fd \otimes \fd)(\!(t_1,t_2)\!); \\
    \textnormal{gcYB}(\uptau) = 0.
    \end{cases}
\end{equation}

\ReviewRef{eq:gcYB}{eq:GCYB}
Here, \(\gamma \in \fg^* \otimes \fg\) is the tensor that represents the identity endomorphism. Notice that this notion of non-degenerate at first sight deviates the one in Section \ref{sec:nondyn_cl_rmats_spin_chains}. However, observe that since the second tensor that in \eqref{eq:gcYB} (contrary to \eqref{eq:CYBE}) the brackets happen either between \(\fg\) with itself or \(\fg\) with \(\fg^*\), never between \(\fg^*\) with itself. From this, one can deduce that, since \(\fg \cong \fg^*\) is simple, solutions to \eqref{eq:non-degenerate} are actually in bijection with non-degenerate solutions of \eqref{eq:gcYB}. 

\paragraph{Geometry.}
It turns out (see \cite{Abedin202107}) that solutions of \eqref{eq:GCYBE} are in bijection with so-called geometric gcYBe-data \((C,\mcal{A})\), i.e.\ pairs consisting of: 
\begin{itemize}
    \item An irreducible projective curve \(C\);
    \item A sheaf of Lie algebras \(\mcal{A}\) on \(C\) satisfying \(H^0(C,\mcal{A}) = 0 = H^1(C,\mcal{A})\) and such that \(\mcal{A}|_c \cong \fg\) holds for all points \(c \in U\) in some smooth open subset \(U \subseteq C\).
\end{itemize}
In the following, we will briefly outline how this bijection between solutions of \eqref{eq:non-degenerate} and such \((C,\mcal{A})\) can be made explicit using \v{C}ech cohomology.

For any quasi-coherent sheaf \(\mcal{F}\) on \(C\) and any \(c \in C\), \v{C}ech cohomology for the covering \(C = C_c^\circ \cup \mathbb D_c\), where \(C_c^\circ = C\setminus \{c\}\) and \(\mathbb D_c\) is the formal neighborhood of \(c\), provides a long exact sequence
\begin{equation}\label{eq:ses_cech}
    0 \to H^0(C,\mcal{F}) \to \Gamma(C_c^\circ,\mcal{F}) \oplus \Gamma(\mathbb D_c,\mcal{F}) \to \Gamma(\mathbb D_c^\times,\mcal{F}) \to H^1(C,\mcal{F}) \to 0,
\end{equation}
where \(\mathbb D_c^\times = \mathbb D_c\setminus \{c\}\). 

For \(\mcal{F} = \mcal{A}\) and \(c \in U\) smooth with coordinate \(t\), this results in a Lie algebra decomposition
\begin{equation}\label{eq:splittingA}
    \fg(\!(t)\!) = \fg[\![t]\!] \oplus \Gamma(C_c^\circ,\mcal{A}),
\end{equation}
since \(H^0(C,\mcal{A}) = 0 = H^1(C,\mcal{A})\) and one can show that \(\mcal{A}|_c \cong \fg\) implies \(\Gamma(\mathbb D_c,\mcal{A}) \cong \fg[\![t]\!]\). Let us mention that for any vector space \(V \subset \fg(\!(t)\!)\) complementary to \(\fg[\![t]\!]\), there exists a unique generating series

\begin{equation}
    \uptau_V \in \left(\frac{\gamma}{t_1-t_2} + (\fg \otimes \fg^*)[\![t_1,t_2]\!]\right) \cap (\fg^* \otimes V)[\![t_1]\!]
\end{equation}
of \(V\).

The fact that the generating series \(\uptau = \uptau_{\Gamma(C_c^\circ,\mcal{A})}\) of \(V = \Gamma(C_c^\circ,\mcal{A})\) is a solution of \(\textnormal{gcYB}(\uptau) = 0\) is now equivalent to the fact that \(\Gamma(C_c^\circ,\mcal{A})\) is a Lie subalgebra of \(\fg(\!(t)\!)\); see \cite{cherednik_becklund_darboux,skrypnyk_infinite_dimensional_Lie_algebras,Abedin202107}. 

\paragraph{Globality of classical \(r\)-matrices.}
The Szeg\"o kernel construction provides a more global interpretation of $\uptau$. Consider the short exact sequence
\begin{equation}\label{eq:SESSzegoA}
    \begin{tikzcd}
        0\rar &\mathbb S\CA\boxtimes \CA|_{C_{\textnormal{sm}}}\rar & \mathbb S\CA \boxtimes \CA|_{C_{\textnormal{sm}}}(\Delta)\rar & \Delta_*(\CE\mathrm{nd}(\CA|_{C_{\textnormal{sm}}}))\rar & 0
    \end{tikzcd}
\end{equation}
induced by taking residue along the diagonal,
where \(C_{\textnormal{sm}}\) is the set of smooth points of \(C\). Applying global cohomology and using the fact that $H^0(C,\CA)= 0 = H^1(C,\CA)$, we find an isomorphism
\begin{equation}
    H^0(C\times C_{\textnormal{sm}}, \mathbb S\CA\boxtimes \CA(\Delta))\cong \End(\CA|_{C_{\textnormal{sm}}}).
\end{equation}
The Szeg\"o kernel $\uptau$ is the unqiue element on the left-hand side that is mapped to $\mathrm{Id}_{\CA|_{C_{\textnormal{sm}}}}$ on the right-hand side. One can verify that the Taylor expansion of this $\uptau$ at $c$ indeed equals the generating series associated to the splitting \eqref{eq:splittingA}. 

\paragraph{Skew-symmetry.}
Observe that since \(\fg\) is simple, we may identify \(\fg \cong \fg^*\) via the Killing form. Then skew-symmetry \(\uptau = -\uptau^{21}\) is equivalent to the fact that \(r = \uptau\) satisfies \(\textnormal{cYB}(r) = 0\) using \eqref{eq:CYBE} and contrarily it was shown in \cite{BelavinDrinfeld198207} that any solution of \(\textnormal{cYB}(r) = 0\) of the form \eqref{eq:cl_non_degenerate} is skew-symmetric. On the geometric side, this skew-symmetry is equivalent to:
\begin{itemize}
    \item \(C\) has a trivial dualizing sheaf, or, equivalently, it is of arithmetic genus one;
    \item There exists a canonical extension \(\mcal{A} \times \mcal{A} \to \mcal{O}_C\) of the fiber-wise Killing form over \(U\).
\end{itemize}
These two facts combine to the global version \(\mathbb{S}\mcal{A} \cong \mcal{A}\) of \(\fg^* \cong \fg\).

\paragraph{Skew-symmetrization to \(\fd = T^*\fg\).}
Even if the skew-symmetrization axioms from the last section are not satisfied, it is still possible to construct a solution of \eqref{eq:skew-symmetry} \& \eqref{eq:CYBE}. In fact, consider 
\begin{equation}
    \mcal{D} \coloneqq \mcal{A} \ltimes \mathbb{S}\mcal{A}.
\end{equation}
Then this sheaf of Lie algebras clearly satisfies \(H^0(C,\mcal{D}) = 0 = H^1(C,\mcal{D})\), so it is still possible to construct a Szegö kernel from it. 

\subsubsection{Dynamical Spectral \texorpdfstring{\(r\)}{}-Matrices and Moduli Spaces of \texorpdfstring{\(G\)}{}-Bundles}\label{sec:dyn_cech_rmat_construction}

In the last subsection, we have seen that the spectral parameter of classical spectral \(r\)-matrices globalizes appropriately to a complex projective curve. What happens in the dynamical case? The general idea is that the dynamical parameter corresponds to varying the sheaf of Lie algebras \(\mcal{A}\). In order to realize such a variation, one considers the sheaves of Lie algebras \(\mcal{A} = \fg_P\) associated to \(G\)-bundles \(P\) over \(C\), since the moduli space of these bundles has a rich established geometric structure and one can thus make formal what variation means. This intuition is compatible with the non-dynamical case outlined above in the sense that for arithmetic genus one curves the moduli space of such bundles is expected to have zero dimensional components.

In order to outline the geometry of dynamical spectral \(r\)-matrices, we investigate the for our purposes most important example of Felder's higher genus \(r\)-matrix from \cite{Felder199609}. Its associated role in the \(r\)-matrix method was investigated in \cite{Abedin202401} and its quantization was considered in \cite{ANgroupoids}. Let \(C\) be a smooth projective curve of genus \(g \ge 2\) and \(\textnormal{Bun}_G(C)\) be the moduli stack of \(G\)-bundles on \(C\). If we consider all \(G\)-bundles, this object is actually a stack, so for simplicity we consider the coarse moduli space \(\textnormal{Bun}_G(C)^{\textnormal{rs}}\) of isomorphism classes of regularly stable \(G\)-bundles, i.e.\ stable \(G\)-bundles \(P\) such that \(\textnormal{Aut}(P)\) is the center of \(G\). This is a quasi-projective smooth complex algebraic variety.

\paragraph{Setup on the moduli space of \(G\)-bundles.}
The traditional approach to dynamical spectral \(r\)-matrices on $\bun$ uses the famous loop-group uniformization \cite{BLuniform}. For every point \(c \in C\), we can glue the trivial \(G\)-bundles on \(C_c^\circ \coloneqq C \setminus \{c\}\) and on the formal disc\footnote{You can also think of a sufficiently small complex analytic disc.} \(\mathbb D_c\) around \(c\) using an element \(g\) of the loop group \(G(\mathbb D_c^\circ) = \textnormal{Hom}(\mathbb D_c^\circ,G)\), where \(\mathbb D_c^\circ = \mathbb D_c \cap C_c^\circ = \mathbb{D}_c \setminus \{c\}\), to obtain a \(G\)-bundle \(P_g\) on \(C\). This gives an identification 
\begin{equation}\label{eq:loop_group_uniformization}
   \bun \cong G(C_c^\circ)\!\setminus\! G(\mathbb{D}_c^\circ)/G(\mathbb{D}_c). 
\end{equation}
Moreover, we obtain a map from the subset \(G(\mathbb{D}_c^\circ)^{\textnormal{rs}} \subset G(\mathbb{D}_c^\circ)\) of loop group elements which produce regularly stable \(G\)-bundles to \(\textnormal{Bun}_G(C)^{\textnormal{rs}}\). This map turns out to be surjective and it admits local sections in the \'etale topology, as can be deduced from \cite{DrinfeldSimpson1995}. In particular, if we fix a \(G\)-bundle \(P_0\), we can choose a section \(\xi\colon B \to G(\mathbb D_c^\circ)\) over an \'etale neighborhood \(B \subset \textnormal{Bun}_G(C)\) of \(P_0\). One can think of this section as choosing \(G\)-bundles \(P\), which are trivial on \(C_c^\circ\) and on \(\mathbb D_c\) and represent all the isomorphism classes in \(U \subset \textnormal{Bun}_G(C)\) uniquely, and then associating to them the gluing element \(\xi(P) \in G(\mathbb D_c^\circ)\) satisfying \(P_{\xi(P)} = P\).

\paragraph{Constructing dynamical \(r\)-matrices.}
To such a choice \(\xi\), one can construct a solution 
\begin{equation}\label{eq:uptauxi}
    \uptau_\xi \colon B \to (\fg \otimes \fg^*)(\!(t_1)\!)(\!(t_2)\!)
\end{equation}
of \eqref{eq:gdcYB}, where \(t\) is a coordinate at \(c\); see \cite{Felder199609,Abedin202401}. For a stable holomorphic principal $G$-bundle $P$ over a compact connected curve $C$, the holomorphic sections of $\fg_P$ are determined by constant elements of the center of $\g$ \cite[Prop.~2.6]{BiswasSchumacher200704}. When $G$ is semisimple, this gives
\begin{equation}\label{eq:vanishing of holomorphic adjoint sections for stable semisimple backgrounds}
H^0(C,\fg_P)=0.
\end{equation}
For $P\in B$, applying this vanishing to \eqref{eq:ses_cech} with $\mcal{F}=\fg_P$ gives the short exact sequence
\begin{equation}
    0 \to \Gamma(C_c^\circ,\fg_{P}) \oplus \Gamma(\mathbb D_c,\fg_{P}) \to \Gamma(\mathbb D_c^\times,\fg_{P}) \to H^1(C,\fg_{P})\to 0.
\end{equation}
Furthermore, \(H^1(C,\fg_{P}) = T_{P}\textnormal{Bun}_G(C)\) and \(U\) is isomorphic to the formal completion of \(H^1(C,\fg_{P})\). The differential of \(\xi\) defines a section 
\begin{equation}
    H^1(C,\fg_{P}) = T_{P}\textnormal{Bun}_G(C) \longrightarrow T_{\xi(P)}G(\mathbb D_c^\circ) \cong \Gamma(\mathbb D_c^\circ,\fg_{P})
\end{equation}
so that we obtain
\begin{equation}\label{eq:gdynamicalsplit}
    \fg(\!(t)\!) = \fg[\![t]\!] \oplus (\xi^{-1}d\xi(H^1(C,\fg_{P})) \oplus \Gamma(C_c^\circ,\fg_{P})).
\end{equation}
Here, we again chose a coordinate \(t\) at \(c\) and identified \(\Gamma(\mathbb D_c,\fg_{P}) \cong \fg[\![t]\!]\) using \(\xi^{-1}\). Now, the complementary space \(\xi^{-1}d\xi(H^1(C,\fg_{P})) \oplus \Gamma(C_c^\circ,\fg_{P})\) is not a Lie subalgebra anymore, so contrary to before, the generating series of this decomposition does not produce a solution of \eqref{eq:non-degenerate} anymore. But it turns out that by varying \(P\) along \(B\) it becomes a Lie algebroid over \(B\) and this implies that said generating series \(\uptau_\xi\) of this family satisfies \eqref{eq:gdcYB}. In particular, the dynamical parameter of the spectral dynamical classical \(r\)-matrix \(\uptau_\xi\) lives on the open subset \(B\) of \(\textnormal{Bun}_G(C)\). 

\paragraph{Completing the the \v{C}ech picture.}
What about the spectral parameters? It is trickier than in the previous section, since the splitting \eqref{eq:gdynamicalsplit} is not global on $C$. In \cite[Section 4.1]{Abedin202401}, a Szeg\"o-kernel interpretation of $\uptau_\xi$ was given, after appropriately twisting by a finite tensor \(c_\xi = c_\xi(P)\). However, the Szeg\"o kernel construction does not provide an element of $H^0(C\times C, \mathbb{S}\fg_{P} \boxtimes \fg_{P}(\Delta))$, but rather of a quotient of $H^0(C_c^\circ\times C, \mathbb{S}\fg_{P} \boxtimes \fg_{P}(\Delta))$. However, the choice of \(\xi\) still provides an element $\uptau_\xi + \gamma_\xi \in H^0(C_c^\circ\times C, \mathbb{S}\fg_{P} \boxtimes \fg_{P}(\Delta))$ that gives a representative of the Szegö kernel class. 

We will now give an alternative refined Szeg\"o-kernel construction of $\uptau_\xi$ using the \v{C}ech complex \(\check{C}_c(C,-)\) and \(\check{C}_c(C \times C,-)\) with respect to the coverings \(C = C_c^\circ \cup \mathbb{D}_c\) and \(C \times C = (C \times C_c^\circ) \cup (C \times \mathbb{D}_c)\) associated to \(c \in C\).

Let us start with
\begin{equation}\label{eq:H1SES_cech}
    \begin{tikzcd}
        0 \rar & \check{C}_c^0(C,\fg_P) \rar{\check{\partial}} & \check{C}_c^1(C,\fg_P)\rar{\check{\pi}} & H^1(C, \fg_P) \rar & 0\\
        0 \rar &H^0(C, \mathbb S\fg_P)\rar{\check{\pi}^\vee} & \check{C}_c^0(C, \mathbb S\fg_P)\rar{\check{\partial}} & \check{C}_c^1(C, \mathbb S\fg_P)\rar & 0,
    \end{tikzcd}
\end{equation}
where we recall that 
\begin{equation}
    \check{C}_c^0(C,\cF) = H^0(C_c^\circ,\cF) \times H^0(\mathbb{D}_c,\cF) \,,\qquad  \check{C}_c^1(C,\cF) = H^0(\mathbb{D}_c^\circ,\cF)
\end{equation}
holds for any quasi-coherent sheaf \(\cF\).

Let us now choose any splitting
\begin{equation}
 \check{\Pi} \colon  H^1(C,\fg_P)\to \check{C}_c^{1}(C, \fg_P),
\end{equation}

which, by Serre duality, is equivalent to the choice of an element 
\begin{equation}
    \check{\Pi}\in H^0(C,\mathbb S\fg_P)\otimes \check{C}_c^{1}(C, \fg_P)\,, \qquad (\check{\pi}\otimes 1)\check{\Pi}=\mathrm{Id}_{H^1(C,\fg_P)}.
\end{equation}
Similar to \eqref{eq:SESSzegoA}, we have the following short exact sequence of sheaves on $C\times C$
\be\label{eq:SESSzego_cech}
\begin{tikzcd}
    0\rar&  \mathbb{S}(\fg_P)\boxtimes \rar \fg_P &  \mathbb{S}(\fg_P)\boxtimes \fg_P(\Delta)\rar{\mathrm{Res}_\Delta} & \Delta_*\mcal{E}nd_C(\fg_P) \rar &0
\end{tikzcd}
\ee
given by taking the residue along the diagonal. We don't have a similar isomorphism \eqref{eq:H0Delta=end} anymore. However, $\check{\Pi}$ allows us to construct a kernel. To see this, note that the short exact sequence \eqref{eq:SESSzego_cech} induces a short exact sequence of \v{C}ech complexes, and therefore a long exact sequence of \v{C}ech cohomology
    \be\label{eq:long_exact}
\vcenter{\begin{tikzcd}
    H^0(C \times U,\mathbb{S}(\fg_P)\boxtimes \fg_P)\rar & H^0(C \times U,\mathbb{S}(\fg_P)\boxtimes \fg_P(\Delta))\rar & \mathrm{End}_U(\fg_P)\ar[out=0, in=180, looseness=1.3,"\delta" above]{ddl}\\ \\ 
      &H^1(C \times U,\mathbb{S}(\fg_P)\boxtimes \fg_P)\rar & \cdots  
\end{tikzcd}}.
\ee
holds for all \(U \subseteq C\) open. 

Using the Künnth formula 
\begin{equation}
    H^*(C \times U,\mathbb{S}(\fg_P)\boxtimes\fg_P) = \bigoplus_{i+j = *} H^i(C,\mathbb{S}(\fg_P)) \otimes H^{j}(U,\fg_P)    
\end{equation}
we can see that
\begin{equation}
    \begin{split}
    &H^0(C \times C,\mathbb{S}(\fg_P)\boxtimes \fg_P) = 0 = H^1(C \times U,\mathbb{S}(\fg_P) \boxtimes \fg_P) 
    \\&H^1(C \times C,\mathbb{S}(\fg_P)\boxtimes \fg_P)=\mathrm{End}(H^1(C,\fg_P))
    \end{split}
\end{equation}
holds for all \(U \subset C\) affine. Therefore, we can find an element 
\begin{equation}
    \uptau \in \check{C}_c(C \times C, \mathbb{S}\fg_P \boxtimes \fg_P(\Delta)) = H^0(C \times C_c^\circ,\mathbb{S}\fg_P\boxtimes \fg_P(\Delta)) \times H^0(C \times \mathbb{D}_c,\mathbb{S}\fg_P\boxtimes\fg_P(\Delta)) 
\end{equation}
such that $\mathrm{Res}_\Delta(\uptau)=\mathrm{Id}_{\fg_P|_{C_c^\circ}} \times \mathrm{Id}_{\fg_P|_{\mathbb{D}_c}}$. Then $\delta$ is computed at cochain level by $\check{\partial} (\uptau)$ and we observe that $\delta(\mathrm{Id}_{\fg_P})=\mathrm{Id}_{H^1(C, \fg_P)}$. Furthermore, we note that $\check\Pi$ is a representative of $\mathrm{Id}_{H^1(C, \fg_P)}$ in the \v{C}ech cochain complex, and thus, for any choice of $\uptau$, the difference $\check\partial(\uptau)-\check\Pi$ is coboundary, and is equal to $\check\partial \zeta$ for some $\zeta\in \check{C}_c(C\times C,\mathbb{S}\fg_P \boxtimes \fg_P)$. Thus $\check\partial (\uptau-\zeta)=\check\Pi$. 

Denote by $\uptau_{\check\Pi}=\uptau-\zeta$. We claim that it is the unique element in  $\check{C}_c(C\times C, \mathbb{S}(\fg_P)\boxtimes \fg_P(\Delta))$ satisfying
\begin{equation}
    \eqbox[blue]{ \check{\partial}(\uptau_{\check\Pi})=\check{\Pi}\,, \qquad \mathrm{Res}_\Delta (\uptau_{\check{\Pi}})=\mathrm{Id}_{\fg_P}}
\end{equation}
To see this is the case, we simply note that if two elements $ \uptau, \uptau'$ both satisfy the above, then $ \uptau-\uptau'\in H^0(C\times C, S\fg_P\boxtimes \mathbb \fg_P)=0$.

Because $\check{\partial}(\uptau_{\check\Pi})=\check{\Pi} \neq 0$, the two components
\begin{equation}
    \uptau_{\check\Pi,C_c^\circ}\in H^0(C \times C_c^\circ,\mathbb S\fg_P\boxtimes \fg_P(\Delta)), \qquad \uptau_{\check\Pi,\mathbb{D}_c}\in H^0(C \times \mathbb{D}_c,\mathbb S\fg_P\boxtimes \fg_P(\Delta))
\end{equation}
of $\uptau_{\check\Pi}$ do not coincide on \(C \times \mathbb{D}_c^\circ\).

In the case where $\check \Pi$ comes from a local \'etale splitting $\xi\colon U \to G(\mathbb{D}_c^\circ)$ of $G(\mathbb{D}_C^\circ)\to \bun$, we can easily identify $\uptau_{\check\Pi}$ with Felder's $r$-matrix from \cite{Felder199609} discussed above: 
\begin{equation}
    \uptau_{\check\Pi,\mathbb{D}_c^\circ}\leftrightarrow \uptau_\xi, \qquad \check \Pi\leftrightarrow \gamma_\xi, \qquad \uptau_{\check\Pi,C^\circ_c}\leftrightarrow \uptau_\xi+\gamma_\xi. 
\end{equation}
In particular, in this way the Szegö kernel \(\uptau_\xi\) can also vary regularly over \(U\) and the two \(r\)-matrices that are discussed in \cite{Abedin202401} actually come from one and the same Szegö kernel construction associated to the splitting \(\xi\).

\paragraph{Multi-point adaptation.} For perspectives in spin chains as in Section \ref{sec:nondyn_cl_rmats_spin_chains}, it is important to be able to evaluate both components of \(\uptau_\xi\) in a finite set of points \(\underline{c} = \{c_1,\dots,c_n\} \subseteq C\). To do so, we can use the multi-point loop group uniformization
\begin{equation}
    \bun = G(C_{\underline{c}}^\circ) \!\setminus\! G(\mathbb{D}_{\underline{c}}^\circ) / G(\mathbb{D}_{\underline{c}}),
\end{equation}
where \(C_{\underline{c}}^\circ = C\setminus \underline{c}\), \(\mathbb{D}_{\underline{c}}\) is the formal neighborhood of \(\underline{c}\), and \(\mathbb{D}_{\underline{c}}^\circ = \mathbb{D}_{\underline{c}}\setminus\underline{c}\).
Then there exists again a local splitting
\begin{equation}
    \xi \colon U \to G(\mathbb{D}_{\underline{c}}^\circ)
\end{equation}
of the quotient map in the \'etale topology around a regularly stable \(G\)-bundle. 

Using \(\xi\), we can now construct 
\begin{equation}
    \uptau_\xi \in \Gamma(C \times \mathbb{D}_{\underline{c}},\mathbb{S}\fg_P \boxtimes \fg_P(\Delta))
\end{equation}
as before. For this expression, we have no issues with understanding \(\uptau_\xi(c_i,c_j)\) for \(i \neq j\).

Let us also note that we could have also considered an open affine covering \(C = V_1 \cup V_2\) in order to allow us to vary along \(\underline{c} \subset V_1 \cap V_2\) in both components of the Szegö kernel.

\subsection{Classical Spectral \texorpdfstring{\(r\)}{}-Matrices and Dolbeault Cohomology}\label{sec:dolbeault_rmat_construction}

In Section \ref{sec:dolbeault_rmat_construction}, we present the new construction of non-holomorphic classical spectral \(r\)-matrices from Dolbeault cohomology, starting with an adaptation of Yang's \(r\)-matrix and other non-dynamical ones to this setup in Section \ref{subsubsec:YangDolbeault}. Then in the remainder of the section, we consider the Dolbeault version of the construction of dynamical classical spectral \(r\)-matrices from \(\bun\).

\subsubsection{Yang's \texorpdfstring{$r$}{}-Matrix in the Dolbeault Realization}\label{subsubsec:YangDolbeault}
Before moving to higher genus curves, we would like to first go through our construction of lower-genus, non-dynamical $r$-matrices and reconsider it in a Dolbeault setup. For simplicity, we will focus on Yang's $r$-matrix, since other situations can be treated the same way, with the additional subtlety that one has to potentially consider Dolbeault theory on a singular curve. 

We take $C=\mathbb P^1$, and the sheaf of Lie algebra $\CA=\fg\otimes \CO(-1)$. The associated classical $r$-matrix, in the Cech setting, is Yang's $r$-matrix, and underlies the Manin triple 
\begin{equation}
    (\fg(\CK), \fg(\CO), t^{-1}\fg[t^{-1}]).
\end{equation}
To realize this in the Dolbeault cohomology, we consider the famous short exact sequence over $C\times C$:
\begin{equation}\label{eq:SESszegoYang}
    \begin{tikzcd}
        \CA\boxtimes \CA\rar & \CA\boxtimes \CA(\Delta)\rar{\mathrm{Res}} & \Delta_*(\CE\mathrm{nd}(\CA))
    \end{tikzcd}
\end{equation}
where we used the self-duality of $\CA$ to take the residue. Taking cohomology, using the fact that $H^0(\CA\boxtimes \CA)=H^1(\CA\boxtimes \CA)=0$, there is an isomorphism
\begin{equation}\label{eq:H0Delta=end}
    H^0(\CA\boxtimes \CA(\Delta))\cong H^0(\CE\mathrm{nd}(\CA))=\mathrm{End}_C(\CA).
\end{equation}
Under this isomorphism, Yang's $r$-matrix $r_\gamma$ is the unique element in the LHS that maps to $\mathrm{Id}$ on the RHS. 

This is what we have outlined above already. What is less-obvious is the Lie-bialgebraic interpretation of this in a Dolbeault context, which we will make clear. Let us consider the Lie algebra
\begin{equation}
    \Omega(\CA):=\Omega^{0,0}(C, \CA)\ltimes \Omega^{0,1}(C, \CA).
\end{equation}
Here, we are treat $\Omega(\CA)$ as an ordinary, rather than DG, Lie algebra. The Lie bracket is induced by the Lie bracket of $\Omega^{0,0}(C, \CA)$ and its action on $\Omega^{0,1}(C, \CA)$, which is a commutative ideal. By Serre-duality, the Lie algebra $\Omega(\CA)$ admits a pairing
\begin{equation}
    \kappa (\omega_1, \omega_2)=\int_C \kappa_\fg (\omega_1, \omega_2), \qquad \kappa_\fg: \CA\otimes \CA\to \CO(-2)=\Omega_C.
\end{equation}
Although $\Omega(\CA)$ is infinite dimensional, we can still say that this pairing is non-degenerate, in the sense that it's kernel is trivial. Thus, it must play the role of the double in the story of Lie bialgebras, and we need to look for Manin triples. 

The first Manin-triple is the obvious one: 
\begin{equation}
    \CT_1= (\Omega(\CA), \Omega^{0,0}(C, \CA), \Omega^{0,1}(C, \CA)).
\end{equation}
Under this Manin-triple, we can identify $\Omega(\CA)$ as a dense Lie subalgebra of the cotangent Lie algebra of $\Omega^{0,0}(C, \CA)$. If one chooses some topology, say under $L^2$-norms of some Riemannian metric, then one can write down an $r$-matrix of the form
\begin{equation}
  r_1=  \sum f_i\otimes \omega^i, \qquad \{f_i\}\subseteq \wh\Omega^{0,0}(C, \CA), ~\{\omega^i\}\subseteq \wh\Omega^{0,1}(C, \CA).
\end{equation}
This cannot be $r_\gamma$ since it lives in the wrong space. To realize $r_\gamma$, we look for another Manin-triple:
\begin{equation}
    \CT_2=(\Omega(\CA), \Omega^{0,0}(C, \CA), \Gamma(\dbar)),
\end{equation}
where $\Gamma(\dbar)$ consists of elements of the form $f+\dbar f$. This forms a Lie subalgebra and a Lagrangian, precisely because $\int_C\dbar\omega=0$ due to Stokes theorem, and it is a splitting precisely because $H^*(\dbar)=0$. Up to choosing topology, this gives us another $r$-matrix
\begin{equation}
    r_2=\sum f_i\otimes \wt \omega^i, \qquad \{f_i\}\subseteq \wh\Omega^{0,0}(C, \CA), ~\{\wt\omega^i\}\subseteq \wh\Gamma(\dbar).
\end{equation}
In the theory of Lie bialgebras, the difference $r_1-r_2$ is called a \textit{twist}. We shall show that
\begin{equation}\label{eq:Yangr=twist}
     \eqbox[blue]{
        r_1-r_2=r_\gamma
    }
\end{equation}

To see this, simply note that $r_1-r_2$ is determined by the property that, for any $\omega \in \Omega^{0,1}(C, \CA)$, the integral
\begin{equation}
    \int_C (r_1(x,y)-r_2(x,y))\omega(x)=-\dbar^{-1}(\omega(y))=\int_C r_\gamma (x, y)\omega(x)
\end{equation}
where the first equation is the definition of twists and the second equation is precisely the content of the identification \eqref{eq:H0Delta=end}. 

In this understanding, the Yang-Baxter equation is a consequence of the twist equation. A twist like $r_\gamma$ must satisfy
\begin{equation}
    \mathrm{Alt}(\delta_1\otimes 1(r_\gamma))+\mathrm{cYB}(r_\gamma)=0.
\end{equation}
However, in the cotangent setting, $\delta_1=0$ on $\Omega^{0,0}$ since $\Omega^{0,1}$ is commutative, and the above reduces to $\mathrm{cYB}(r_\gamma)=0$. We have now explained $r_\gamma$ and its Yang-Baxter equation in terms of Lie bialgebras from Dolbeault forms.

\subsubsection{Dynamical Classical \texorpdfstring{$r$}{}-Matrices from the Dolbeault Complex}

Having spelled-out details for Yang's $r$-matrix, we now consider dynamical $r$-matrices on higher genus curves. In this section, we consider the classical $r$-matrix, which will be valued in $T^*\fg$ since otherwise, we will not be able to retain skew-symmetry necessary for quantization. 

\paragraph{Dolbeault Complex for \texorpdfstring{$G$}{}-Bundles.}\label{subsubsec:point-wiseSzego}
We will first fix a regularly stable $G$-bundle $P$, and let $\fg_P=P\times_G \fg$ be the associated Lie algebra bundle, and the cotangent Lie algebra $\fd_P\coloneqq\fg_P\ltimes \mathbb S\fg_P$. We discussed in Section \ref{sec:dyn_cech_rmat_construction} how choosing a splitting $H^1(C, \fg_P)\to \fg (\CK)$ results in a generalized dynamical $r$-matrix, whose skew-symmetrization is a genuine dynamical $r$-matrix in $T^*\fg$. As in the case of $r_\gamma$, we now study a similar set-up in the Dolbeault setting.

For this, let us consider
\begin{equation}
\begin{aligned}
    \Omega(\fg_P)&=\Omega^{0,0}(C, \fg_P)\ltimes \Omega^{0,1}(C, \fg_P),\\
     \Omega(\fd_P)&=\Omega^{0,0}(C, \fd_P)\ltimes \Omega^{0,1}(C, \fd_P).
\end{aligned}
\end{equation}
The algebra $ \Omega(\fd_P)$ admits a perfect pairing and $\Omega(\fg_P)\subseteq \Omega(\fd_P)$ is a Lagrangian.

As before, \(H^0(C,\fg_P) = 0\) and the tangent space $T_P\bun$ is identified with $H^1(C, \fg_P)$. Using Serre duality, we also have \(H^0(C,\mathbb{S}\fg_P) \cong H^1(C,\fg_P)^*\) and \(H^1(C,\mathbb{S}\fg_P) = 0\). 
Therefore, Dolbeault cohomology provides the following two short exact sequences:
\begin{equation}\label{eq:H1SES}
    \begin{tikzcd}
        0 \rar & \Omega^{0,0}(C, \fg_P)\rar{\dbar} & \Omega^{0,1}(C, \fg_P)\rar{\pi} & H^1(C, \fg_P) \rar & 0\\
        0 \rar &H^0(C, \mathbb S\fg_P)\rar{\pi^\vee} & \Omega^{0,0}(C, \mathbb S\fg_P)\rar{\dbar} & \Omega^{0,1}(C, \mathbb S\fg_P)\rar & 0.
    \end{tikzcd}
\end{equation}

\paragraph{Szegö kernel construction.}
Let us now choose a splitting
\begin{equation}
 \Pi\colon  H^1(C,\fg_P)\to \Omega^{0,1}(C, \fg_P),
\end{equation}
which, by Serre duality, is equivalent to the choice of an element 
\begin{equation}
    \Pi\in  H^0(C,\mathbb S\fg_P) \otimes \Omega^{0,1}(C, \fg_P), \qquad (\pi\otimes 1)\Pi=\mathrm{Id}_{H^1(C,\fg_P)}.
\end{equation}
As in Section \ref{sec:cech_rmat_construction}, the choice of $\Pi$ allows us to construct a kernel. More precisely, as explained there, the short exact sequence \eqref{eq:SESSzego_cech} and the long exact sequence \eqref{eq:long_exact} we can see that there exists an \(\uptau_\Pi\) satisfying
\begin{equation}
    \eqbox[blue]{ \overline{\partial}(\uptau_\Pi)=\Pi\,, \qquad \mathrm{Res}_\Delta (\uptau_\Pi)=\mathrm{Id}_{\fg_P}}.
\end{equation}
Furthermore, it is again unique, since if two elements $ \uptau, \uptau'$ both satisfy the above, then $ \uptau-\uptau'\in H^0(C\times C, \fg_P\boxtimes \mathbb S\fg_P)=0$.

We will call this tensor the \textit{Szego kernel} associated to $\Pi$.  This kernel $\uptau_\Pi$ is not random; rather it is the kernel function that realizes the partial inverse of $\dbar$ associated to $\Pi$. More specifically, define $\dbar_\Pi^{-1}:\Omega^{0,1}(C, \fg_P)\to \Omega^{0,0}(C, \fg_P)$ by the formula
\begin{equation}\label{eq:dbarinverse_uptau}
    \dbar_\Pi^{-1}(\omega)\coloneqq \frac{1}{2\pi i}\int_{y\in C} \uptau_\Pi (x,y)\omega(y).
\end{equation}
Then this satisfies
\begin{equation}
   \dbar_\Pi^{-1} \dbar=\mathrm{Id},\qquad \dbar_{\Pi}^{-1}\Pi=0. 
\end{equation}
The two equations both follow from the fact that we can locally write
\begin{equation}
    \uptau_\Pi=\frac{\mathrm dy}{x-y}+\uptau_\Pi^{reg},~~ (\overline{\partial}\otimes 1)\uptau_\Pi^{\textnormal{reg}}=\Pi,~~ (1\otimes \overline{\partial})\uptau_\Pi^{\textnormal{reg}}=0. 
\end{equation}
Note that for a fixed $x$, the tensor $\uptau_\Pi(x,y)$ is meromorphic in the variable $y$. 

\paragraph{Splitting in Families.}\label{subsubsec:familySzego}

The Szegö kernel $\uptau_\Pi$ itself will not satisfy the Yang-Baxter equations; the subspace $\Pi$ is not invariant under the action of $\Omega^{0,0}(C,\fg_P)$, and this is precisely the reason for dynamical parameters. To include the dynamical parameters, we need to split $\Omega^{0,1}$ in families.

To this end, we come back to the identification
\begin{equation}\label{eq:Doluniform}
    \mathrm{Bun}_G(P)=\overline{\partial}_P+\Omega^{0,1}(C, \fg_P)/G(P).
\end{equation}
Here, $P$ is the regularly-stable holomorphic bundle with connection $\overline \partial_P$, and $G(P)$ is the smooth automorphism group of the underlying smooth bundle, whose Lie algebra is $\Omega^{0,0}(C, \fg_P)$. The space $\mathrm{Bun}_G(P)$ is the moduli space of bundles whose underlying smooth bundle coincides with $P$, it is the connected component of $\bun$ containing $P$.

Let us choose, on some neighborhood $B$ of $\mathrm{Bun}_G(P)$, a splitting
\begin{equation}
    \xi\colon B\to \Omega^{0,1}(C, \fg_P) \text{ of } \overline{\partial}_P+\Omega^{0,1}(C, \fg_P)\to \mathrm{Bun}_G(P)
\end{equation}
It is a splitting in the sense that the underlying connection of $\lambda\in B$ is $\dbar_{\lambda}=\dbar_P+\xi(\lambda)$, up to gauge transformations. For the moment, we assume that this splitting is analytic with respect to the canonical analytic structure on $B$. 

The local representatives allow us to extend the point-wise short exact sequence of \eqref{eq:H1SES} into a family
\begin{equation}\label{eq:AtiyahTSES}
    \begin{tikzcd}
       B\times \Omega^{0,0}(C, \fg_P)\rar{\dbar_{P}+\xi(\lambda)} & B\times \Omega^{0,1}(C, \fg_P)\rar & T_{\mathrm{Bun}_G(P)}
    \end{tikzcd}
\end{equation}
where $T_{\mathrm{Bun}_G(P)}$ is the tangent space of $\mathrm{Bun}_G(P)$. Moreover, the derivative
\begin{equation}
        d\xi \colon TB \longrightarrow B\times \Omega^{0,1}(C,\fg_P)
    \end{equation}
    defines a splitting of \eqref{eq:AtiyahTSES}. 

We can now perform the same argument of Section \ref{subsubsec:point-wiseSzego}, but this time as sheaves over $B$. As a result, we obtain a unique kernel
 \begin{equation}
        \uptau_\xi \in \Omega^{0,0}(C \times C \times B,p^*(\mathbb{S}(\fg_P) \boxtimes \fg_P(\Delta)))
    \end{equation}

    that satisfies 
    \begin{equation}
        \dbar_{\lambda}(\uptau_\xi(\lambda)) = d\xi(\lambda)\,,\qquad  
        \textnormal{Res}_\Delta(\uptau_\xi(\lambda)) = \textnormal{Id}_{\fg_{\lambda}}.
    \end{equation}
    Here $p\colon  C\times C \times B\to C\times C$ is the projection. This kernel depends analytically on $\lambda\in B$, and has a similar interpretation as a partial inverse of $\dbar_{P}+\xi(\lambda)$ induced by $d\xi$. We let $r_\xi$ be the skew-symmetrization
    \begin{equation}
        r_\xi=\uptau_\xi-\uptau_\xi^{(21)}\in \Omega^{0,0}(C \times C \times B,p^*(\fd_P \boxtimes \fd_P(\Delta))).
    \end{equation}

\paragraph{Dynamical Yang-Baxter Equations.}
The splitting $\xi$ also defines a connection on $U\times \Omega^{0,0}(C, \fd_P)$ by
\begin{equation}
\nabla=d+[\xi^{-1}d\xi, -], ~~d\xi\in \Omega^{0,0}(C, \fg_P)\otimes T^*B
\end{equation}
and we can think of $T^*B$ as a sub-bundle of $B\times \Omega^{0,0}(C, \mathbb S\fg_P)$. We shall show that $r_\xi$ is a solution of the classical dynamical Yang-Baxter equation, by showing that $\uptau_\xi$ satisfies the generalized classical dynamical Yang-Baxter equation
\begin{equation}\label{eq:DolbeaultgcdYBE}
    \eqbox[blue]{\textnormal{gcYB}(\uptau_\xi) = -\sum_{\alpha = 1}^N\left(\eta_\alpha^{(1)} \nabla_\alpha\uptau^{(23)}_\xi - \eta_\alpha^{(2)}\nabla_{\alpha} \uptau^{(13)}_\xi\right)\in \Omega^{0}(C\times C\times C, \mathbb{S}\fg_P\boxtimes \mathbb S\fg_P\boxtimes\fg_P)},
\end{equation}
where \(\eta_\alpha \in \Omega^{1,1}(\fg_P)\) are the 1-forms dual to \(\xi d\xi^{-1}\).

To see why this is true, let us take two elements $\omega_1,\omega_2$ in $\Omega^{0,1}(C, \fg_P)$, and integrate them against both sides. For the LHS, we get
\begin{equation}
    [\dbar_\lambda^{-1}\omega_1, \dbar_\lambda^{-1}\omega_2]-\dbar_\lambda^{-1}[\omega_1, \dbar_\lambda^{-1}\omega_2]-\dbar_\lambda^{-1}[\dbar_\lambda^{-1}\omega_1,\omega_2].
\end{equation}
Note that it is zero when $\omega_i\in \mathrm{Im}(d\xi(\lambda))$ or $\omega_i\in \mathrm{Im}(\dbar_\lambda)$. When $\omega_1=\dbar f$ and $\omega_2\in \mathrm{Im}(d\xi(\lambda))$, the above becomes $-\dbar_\lambda^{-1}[f,\omega_2]$.

The RHS is obviously zero after pairing with $\omega_i\in  \mathrm{Im}(\dbar_\lambda)$ or $\omega_i\in \mathrm{Im}(d\xi(\lambda))$, so we also assume that $\omega_1=\dbar_u f$ and $\omega_2\in \mathrm{Im}(d\xi(\lambda))$. Pairing with the RHS gives
\begin{equation}
    \nabla_{\pi\omega_2}(\uptau_\xi(\lambda))(\dbar_\lambda f)=-\uptau_\xi(\lambda)((\nabla_{\pi\omega_2} \dbar_\lambda) f)=-\dbar_\lambda^{-1}[f, \omega_2].
\end{equation}
Here we used that $\uptau_\xi(\lambda)\dbar_\lambda(f)=f$ and $\nabla$ is a derivation. This coincides exactly with the pairing on the LHS.

Consequently, as in \cite[Proposition 3.5.]{ANgroupoids}, the skew-symmetrization $r_\xi = \uptau_\xi - \uptau_\xi^{(21)}$ satisfies
\begin{equation}\label{eq:DolbeaultcdYBE}
    \eqbox[blue]{\textnormal{cYB}(r_\xi)=-\sum_{\alpha = 1}^N\left(\eta_\alpha^{(1)} \nabla_\alpha\uptau^{(23)}_\xi - \eta_\alpha^{(2)}\nabla_{\alpha} \uptau^{(13)}_\xi+\eta_\alpha^{(3)} \nabla_\alpha\uptau^{(12)}_\xi\right)}.
\end{equation}

\subsection{Lie Bialgebraic Interpretation of the Dolbeault Solution}

\paragraph{Algebra and Geometry of the Solution.}
Having constructed a solution, we explain that this solution is natural: it underlies the splitting of a Lie algebroid (just as in the \v{C}ech setting), and that this Lie algebroid is connected to a Dolbeault version of Hecke groupoid (just as in the \v{C}ech setting). 

\paragraph{Dolbeault Splitting and Lie Algebroid.}
We explain \eqref{eq:DolbeaultgcdYBE} and \eqref{eq:DolbeaultcdYBE} in terms of Lie algebroid splittings. To this end, consider the group $H:=\mathrm{Aut}(P)\ltimes \Omega^{0,1}(\fg_P)$. It admits two subgroups: $K_1=\mathrm{Aut}(P)$, and $K_2:=\Gamma (\dbar_P)$, where 
\begin{equation}
    \Gamma (\dbar_P)=\{(g, g^{-1}\dbar_P(g))\vert g\in \mathrm{Aut}(P)\}.
\end{equation}
Now choose $\xi: U\to \Omega^{0,1}(C, \fg_P)\to H$, we consider the following Lie algebroid over $U$:
\begin{equation}
   \mathfrak G:= TU\ltimes \C[U]\otimes \fh, \qquad \fh=\mathrm{Lie}(H).
\end{equation}
Let $\mathfrak k_i$ be the Lie algebra of $K_i$, then we have the following two Lie subalgebroids
\begin{equation}
   \mathfrak G_+:= TU\ltimes \C[U]\otimes \mathfrak k_1, \qquad \C[U]\otimes \mathfrak k_2
\end{equation}
that intersect trivially. They don't quite fill up the entire Lie algebroid $\mathfrak G$. However, with $\xi$, we define:
\begin{equation}
    \nabla^\xi_\alpha \coloneqq \partial_\alpha+\xi^{-1}\partial_\alpha(\xi)=\partial_\alpha+\partial_\alpha(\xi)\in \mathfrak G,
\end{equation}
where $\partial_\alpha(\xi)\in \C[B]\otimes \Omega^{0,1}(C, \fg_P)$ is viewed as an element in $\mathfrak G$. Moreover, we define $\mathfrak k_2(\xi)$ as
\begin{equation}
   \mathfrak k_2(\xi)\coloneqq \xi^{-1} \left(\C[B]\otimes \mathfrak k_2\right)\xi\subseteq \mathfrak G.
\end{equation}
Importantly, these satisfy
\begin{equation}
    [\nabla^\xi_\alpha, \nabla^\xi_\beta]=0, \qquad [\nabla_\alpha^\xi, \mathfrak k_2(\xi)]\subseteq \mathfrak k_2(\xi).
\end{equation}
Hence, we can define the Lie subalgebroid $\mathfrak G_-^\xi\coloneqq \mathrm{Span}(\nabla^\xi_i)\oplus \mathfrak k_2(\xi)$, which gives us the following splitting
\begin{equation}\label{eq:Dolbeaultxisplit}
    \eqbox[blue]{\mathfrak G=\mathfrak G_+\oplus \mathfrak G_-^\xi, \qquad T^*\mathfrak G=N^\perp \mathfrak G_+\oplus N^\perp \mathfrak G_-^\xi}
\end{equation}
As in \cite{ANgroupoids}, the first is a splitting of Lie algebroids and the second is a splitting of a Courrant algebroid into two Lie subalgebroids.

Such a splitting always give rise to a solution of \eqref{eq:DolbeaultgcdYBE}\cite{Abedin202401, ANgroupoids}: this is an element in $\mathfrak G_-^\xi\otimes (\mathfrak G_-^\xi)^*$, that represents the identity element. However, this would not be $\uptau_\xi$ since it would live in the wrong space. As in Section \ref{subsubsec:YangDolbeault}, we consider the obvious splitting $\mathfrak G=\mathfrak G_+\oplus \C[U]\otimes \Omega^{0,1}(C, \fg_P)$. The difference of the two splittings corresponds to a twist $t_\xi$, which is an element in $\mathfrak G_+\otimes (\mathfrak G_-^\xi)^*$. It is not difficult to see, as in \eqref{eq:Yangr=twist},that
\begin{equation}
    \eqbox[blue]{t_\xi=\uptau_\xi}
\end{equation}
Since cotangent Lie algebras always induce trivial cobracket, the twist equation reduces to dynamical Yang-Baxter equation for $\uptau_\xi$, as in the case of $r_\gamma$.  

\paragraph{Lie Algebroid and Geometry.}
We observe the following double-quotient persentation of $\mathrm{Bun}_G(P)$
\begin{equation}\label{eq:dolbeaultdouble}
    \eqbox[blue]{\mathrm{Bun}_G(P)=K_1\backslash H/K_2}
\end{equation}
which resembles the loop-group uniformization. It is acted on by the groupoid
\begin{equation}\label{eq:dolbeaultHecke}
    \eqbox[blue]{K_1\backslash H/K_1=\Omega^{0,1}(C, \fg_P)/K_1}
\end{equation}
via shifting of the connection, or equivalently, the following convolution diagram
\begin{equation}
    \begin{tikzcd}
        K_1\backslash H/K_1\times K_1\backslash H/K_2 & K_1\backslash H\times_{K_1} H/K_2\rar\lar & K_1\backslash H/K_2
    \end{tikzcd}
\end{equation}
We view \eqref{eq:dolbeaultHecke} as the Dolbeault version of the \textit{Hecke groupoid}. By formally completing $H$ (replacing the group by its Lie algebra), we can have a formal version of the Hecke groupoid. It turns out that the Lie algebroid $\mathfrak G_-^\xi$ precisely controls the formal groupoid locally along $U$.

To see this, we simly note that the sequence \eqref{eq:AtiyahTSES} is nothing but the Atiyah sequence associated to the $K_1$-bundle $H/K_2$, which admits an intrinsic definition
\begin{equation}
    \begin{tikzcd}
        \mathfrak k_1\rar & \mathrm{At}(H/K_2)\rar & T\mathrm{Bun}_G.
    \end{tikzcd}
\end{equation}
The Atiyah algebroid is simply the Lie algebroid associated to the Hecke groupoid $K_1\backslash H\times_{K_1} H/K_2$. The section $\xi$ provides a local trivialization of the bundle $H/K_2$, and the associated connection on $\mathrm{At}(H/K_2)$ is precisely $\nabla^\xi$. Thus, the section $\xi$ identifies $\mathrm{At}(H/K_2)$ with $\mathfrak G_-^\xi$. This is extremely to the story of usual Hecke operation, as in \cite{ANgroupoids}.

\paragraph{On Splittings.}
In the construction of $r_\xi$, we need to choose, locally, a splitting $\xi: U\to \Omega^{0,1}(C, \fg_P)$. This is analogous to the splitting used in loop-group uniformization. In the \v{C}ech setting, the existence of such a local splitting is guaranteed by the Drinfeld-Simpson theorem \cite{DrinfeldSimpson1995}. However, the same does not apply in the Dolbeault setting. 

There are a few remedies. First is that we could work analytically around a point $P$. In that case, choosing a splitting $\Pi$, let $\xi_\alpha$ be the a basis for the splitting dual to the coordinates $\lambda^\alpha$ of \(B\). Then since transversality is an open condition, when $B$ is small enough, the image of the connection $\dbar_P+\sum \lambda^\alpha\xi_\alpha$ is still transverse to $\mathrm{Im}(\Pi)$.

In this case, we can write
    \be
    \overline{\partial}(\lambda)=(1+[\lambda\omega, -]\overline{\partial}_\Pi^{-1})\overline{\partial},
    \ee
and therefore for small $\lambda$, with some choice of norms,
    \be\label{eq:formula_dbar_inverse}
    \overline{\partial}_\Pi(\lambda)^{-1}\coloneqq \frac{\dbar^{-1}_\Pi}{1 + [\lambda\omega,-]\dbar_\Pi^{-1}} = \overline{\partial}^{-1}_\Pi\sum_{n = 0}^\infty (-1)^{n} ([\lambda\omega, -]\overline{\partial}_\Pi^{-1})^n
    \ee

defines a left-inverse to $\overline{\partial}(\lambda)$. Thus, the kernel $\uptau_\Pi(\lambda)$ is explicitly given by
 \be\label{eq:kernelt}
\uptau_\Pi (\lambda)= \left(\sum_{n = 0}^\infty (-1)^n[1\otimes \lambda\omega, \uptau_\Pi (0)]^{* n}\right) * \uptau_\Pi (0),
    \ee
    where \(-*-\) denotes the convolution of two kernels.

Another remedy is to consider splittings that does not necessarily preserve the complex structure. Such a splitting was constructed in \cite{BiswasSchumacher200704}, and was shown to exist not only locally, but over the entire regularly-stable bundles. Given such a splitting, the corresponding $r_\xi$ is simply a smooth function on $\mathrm{Bun}_G(C)^{\textnormal{rs}}$. The resulting dynamical Yang-Baxter equation needs to account for smooth derivatives over $\mathrm{Bun}_G(P)^{\textnormal{rs}}$.Understood in this way, the kernel is still a solution to the dynamical Yang-Baxter equation.

\subsection{Connecting \v{C}ech with Dolbeault}

It is abundantly obvious that the constructions outlined in the previous two sections are extremely simialr. In fact, the comparison can be tightly organized into the following diagram

\begin{center}
\begin{tabular}{ |m{2.5cm}| m{6cm} | m{6cm} | } 
 \hline
 \multicolumn{3}{|c|}{\large Comparison of \v{C}ech \& Dolbeault $r$-matrices} \\
 \hline
  & \v{C}ech & Dolbeault\\
 \hline 
\small Uniformization of $\bun$ & ${G(\CO)\backslash G(\CK)/ G(C_c^\circ)}$ & $\dbar+\Omega^{0,1}(C, \fg_P)/G(P)$\\
\hline
\small Parametrization of $\bun$ & $\xi: {\bun\to} G(\CK)$ & $\sigma: {\bun\to} \Omega^{0,1}(C, \fg_P)$\\
\hline
\small Hecke action & $G(\CO)\backslash G(\CK)/G(\CO)$ & $\Omega^{0,1}(C,\fg_P)/{\Omega^{0,0}(C, \fg_P)}$\\
\hline 
\small God-given cotangent Lie algebra splitting & $\fd (\CK)=\fg(\CK)\oplus \fg^*(\CK)$ & $\Omega^{0,*}(C, \fd_P)=\Omega^{0,0}(C, \fd_P)\oplus \Omega^{0,1}(C, \fd_P)$\\ 
\hline
\small Cotangent Lie algebroid splitting from Parametrization & $\fd (\CK)=\fd (\CO)\oplus N^*(\xi^{-1}{\mathrm{d}\xi}(H^1(\fg_P))\oplus \fg_P(C_c^\circ))$ & $\Omega^{0,*}(C, \fd_P)=\Omega^{0,0}(C, \fd_P)\oplus N^*(\Gamma_{\dbar}\oplus \mathrm{d}\sigma(H^1(C, \fg_P)))$\\
\hline
\small Szeg\"o kernel & $\tau_\xi \in \check C^0(C\times C, \fg_P\boxtimes \mathbb S\fg_P(\Delta))$ & $\tau_\sigma \in \Omega^{0,0}(C\times C, \fg_P\boxtimes \mathbb S\fg_P(\Delta))$\\
\hline
\end{tabular}
\end{center}
In addition to the similarities between the Dolbeault and \v{C}ech constructions of the dynamical $r$-matrices, one can pass between the two up to some local choices. 

To do so, let us cover the curve $C$ with $C=C^\circ\cup \mathbb D_c$, with intersection $\mathbb D_c^\circ$. Choose, over both $C^\circ$ and $\mathbb D_c$, a Green's function for $\dbar_{P(\lambda)}$. We will assume that this is chosen locally and analytically in $u$. This choice induces, locally, a partial inverse $\dbar_{P(\lambda)}^{-1}$ of the Dolbeault operator on $C^\circ$ and $\mathbb D_c$. 

For each $\omega\in \mathrm{Im}(\mathrm{d}\xi(\lambda))$, the restriction over $C^\circ$ and $\mathbb D_c$ are exact, and the difference
\begin{equation}
    \dbar_{P(\lambda), C^\circ}^{-1}\omega\vert_{\mathbb D_c^\times}-\dbar_{P(\lambda), \mathbb D_c}^{-1}\omega\vert_{\mathbb D_c^\times} 
\end{equation}
is $\dbar$-clsoed, and thus an element in $\fg_{P(\lambda)}(\CK)$. The image of $\mathrm{Im}(\mathrm{d}\xi(\lambda))$ under this morphism gives representatives of $H^1(C, \fg_P)$ in \v{C}ech cohomology.

It is also easy to relate the corresponding dynamical $r$-matrices. The two differences
\begin{equation}
    \tilde \tau_{C^\circ}=\tau_\xi-\sum_{\alpha = 1}^N \dbar_{P(u), C^\circ}^{-1}\partial_\alpha \xi_\alpha\otimes \omega_\alpha, \qquad \tilde \tau_{\mathbb D_c}=\tau_\xi-\sum_{\alpha = 1}^N \dbar_{P(u), C^\circ}^{-1}\partial_\alpha \xi_\alpha\otimes \omega_\alpha
\end{equation}
are $\dbar$ closed in their respective domain, and define precisely the corresponding dynamical $r$-matrix in the \v{C}ech setting.

\section{Quantization}
\label{sec:quantization}

In this section, we consider quantization of the classical dynamical $r$-matrices constructed in the previous sections, in the sense that we seek a solution of the quantum dynamical $R$-matrix \eqref{eq:dYBE}
The idea, following Drinfeld, is to quantize the underlying Lie bialgebras. In the case of cotangent Lie algebras, the quantization is extremely explicit using the double-quotient quantization following \cite{ANgroupoids}, using the natural local Hecke stacks associated to the Dolbeault or \v{C}ech double quotient interpretation of \(\bun\) in  \eqref{eq:bun_as_double_quotient}.

\subsection{Hopf Algebroids from Hecke Patterns}

Let us consider a complex (ind-)algebraic group 
\(G\) and a closed subgroup \(H\). Then the quasi-coherent sheaves on the double quotient stack \(H\!\setminus G/H\) have a natural monoidal structure using the pull-push of the convolution diagram
\begin{equation}
    H\!\setminus G/H \times H\!\setminus G/H \longleftarrow H\!\setminus (G \times_H G) /H \to H\!\setminus G/H.
\end{equation}
If now \(G\) also acts on a space \(M\), then \(H\!\setminus G/H\) acts on \(M/H\) via
\begin{equation}
   M/H \times H\!\setminus G/H \longleftarrow (M \times_H G) /H \to M/H.
\end{equation}
In this section, we want give a brief survey how these structures can be used to extract a Hopf algebra structure on functions on \(H\!\setminus G/H\) and a dynamical version from the associated action groupoid \((M \times_H G) /H\).

The idea is that, if \(G = KH\) for \(K\) and \(H\) affine, then \(\mathcal{A} = {\mathbb{C}[H\!\setminus G/H] = \mathbb{C} H \ltimes \mathbb{C}[K]}\) and the previously mentioned monoidal structure induces a Hopf algebra structure on this algebra. 
Furthermore, if \(M = BH\), we then have that the groupoid structure of \((M \times_H G) /H = B \times G/H\) induces a Hopf algebroid structure on \(\mathbb{C}[(M \times_H G) /H] = \mathbb{C}[B] \otimes \mathcal{A} \).

The splitting assumptions for the quotients and the affine conditions to reduce these geometric objects to mere function algebras of course are in general not satisfied globally. However, by passing to the formal groups \(\exp(\mfk H) = \widehat{H}_e\) and \(\exp(\mfk G) = \widehat{G}_e\), where \(\mfk H\) and \(\mfk G\) are the Lie algebras of \(H\) and \(G\) respectively. Then \(\exp(\mfk G) = \exp(\mfk K)\exp(\mfk H)\) if and only if \(\mfk G = \mfk H \oplus \mfk K\) is a Lie algebra splitting.

Let us scale the maximal ideal of \(e\) with a formal parameter \(\hbar\), so that \(\exp(\hbar \mfk G) \subset U(\mfk G)[\![\hbar]\!]\). 
Then 
\begin{equation}
    \mathcal{A} = U(\mfk H)[\![\hbar]\!] \ltimes_{\mathbb{C}[\![\hbar]\!]} S(\mfk K^*)[\![\hbar]\!]
\end{equation}
becomes a Hopf algebra. In fact, it is even a quantized universal enveloping algebra, as it deforms the usual universal enveloping algebra \(U(\mfk H\ltimes(\mfk G/\mfk H)^*)\).

Now assume that around a nice point \(m\), \(\widehat{M}_m = B \exp(\mfk H)\), where \(B\) is now a formal scheme, then  
\(\mathbb{C}[B] \widehat{\rtimes} \mathcal{A}\)
becomes a Hopf algebroid, which can be interpreted as a dynamical twist of the trivial extension of \(\mathbb{C}[B] \widehat{\otimes} \mathcal{A}\) over \(B\).

The double quotient quantization and its specialization to Lie algebra splittings can be upgraded to double quotients of groupoids and thus Lie algebroid splittings. In this way, the latter Hopf algebroid itself can be understood as the quantization scheme, if \(M\) is itself a homogeneous space:\ \(M = L \! \setminus \! G\). In this case, \(\exp(\mfk G) = \exp(\mfk L) B \exp(\mfk H)\) can be understood as a groupoid factorization of \(\exp(\mfk G) \times B\) over subgroupoids \(\exp(\mfk L) B \times B\) and \(\exp(\mfk H) \times B\), whereby only \(\exp(\mfk L) B\) has a non-trivial groupoid structure relative to \(B\). In other words, we have a Lie algebroid splitting \(\mfk G \widehat{\otimes} \mathbb{C}[B] = (\mfk H \widehat{\otimes} \mathbb{C}[B]) \oplus ((TB \ltimes \mfk L) \widehat{\otimes} \mathbb{C}[B])\) and the associated Hopf algebroid is \(\mathbb{C}[B] \widehat{\rtimes} \mathcal{A}\).

From construction, it follows that the underlying monoidal structure associated to the Hopf algebra (or algebroid) is independent of the splitting. Indeed, for different choices of splittings, there exists a Drinfeld's twist (or a dynamical twist) that identifies the monoidal structure of the corresponding Hopf algebras (or algebroids).

\subsection{Application to the Cech Setting}\label{subsubsec:Cech}

We apply this to the Cech dynamical $r$-matrix of Section \ref{sec:cech_rmat_construction}. Recall that we choose a splitting $\xi\colon  B\to G(\CK)_C$, where $B$ is a neighborhood of $\bun$.

Then we consider the splitting 
\begin{equation}
    T_B \ltimes \fg(\mathbb{D}^\circ \times B) = T_B \ltimes \fg(\mathbb{D} \times B) \oplus \textnormal{Ad}(\xi^{-1})(T_B \ltimes \fg(C_c^\circ \times B))
\end{equation}
of Lie algebroids in the above scheme. In this way we produce a quantum groupoid \(\Upsilon^\xi_\hbar(\fd)\). 

There is a different natural Lie algebroid splitting of \(T_B \ltimes \fg(\mathbb{D}^\circ \times B)\), namely 
\begin{equation}
    T_B \ltimes \fg(\mathbb{D}^\circ \times B) = (T_B \ltimes \fg(\mathbb{D} \times B)) \oplus (\fg_{<0} \otimes C[B]).
\end{equation}
This is a trivial dynamicalification of the non-dynamical Lie algebra splitting 
\begin{equation}
    \fg(\mathbb{D}^\circ) = \fg(\mathbb{D}) \oplus \fg_{<0}.
\end{equation}
Applying the double quotient quantization to this last Lie algebra splitting produces a quantum group, the so-called cotangent Yangian \(Y_\hbar(\fd)\).
In conclusion, the the quantum groupoid \(\Upsilon^\xi_\hbar(\fd)\) is actually dynamically twisted to the cotangent Yangian \(Y_\hbar(\fd)\) (or more precisely, its trivial dynamicalification \(D_B \ltimes (Y_\hbar(\fd) \otimes \C[B])\).

What is particularly nice about this situation, is the fact that \(Y_\hbar(\fd)\) is pseudo-triangular, i.e.\ it admits a spectral \(R\)-matrix. More precisely, it turns out that  \(Y_\hbar(\fd)\) has a natural additional vertex coalgebra structure, which is weakly cocommutative. Moreover, this vertex comultiplication can be twisted into the coproduct by a spectral parameter dependent tensor series \(R_s\). Applying this twisting procedure twice and using the weak cocommutativity of the vertex comulitplication, we can see that
\begin{equation}
    R(t) = R_s^{(21)}(-t)R_s(t)^{-1}
\end{equation}
is in fact a spectral \(R\)-matrix.

Using the dynamical twist \(\mathcal{F}_\xi\), we obtain a dynamical spectral \(R\)-matrix
\begin{equation}
{R_\xi(t_1,t_2,\lambda) = F_\xi^{(21)} (t_2,t_1,\lambda) R(t_1-t_2) F_\xi(t_1,t_2,\lambda)^{-1}}
\end{equation}
for \(\Upsilon_\hbar^\xi(\fd)\), where we wrote \(\mathcal{F}_\xi = F_\xi \Theta\) for the dynamical shift operator \(\Theta = \exp(\sum_{\alpha = 1}^N \partial_\alpha \otimes \omega_\alpha)\).
The construction \(\Upsilon_\hbar^\xi(\fd)\) now makes direct contact to the geometry of \(\bun\). Indeed, it turns out that it is precisely the algebra underlying the monoidal nature of Hecke modifications on the formal neighborhood \(B\).

\subsection{Application to Dolbeault Setting}\label{subsec:failedquantization}

One would hope to apply the quantization to the Dolbeault setting. However, we encounter a divergence issue in the quantization of the dynamical $r$-matrix.

Here, we let $\mathfrak G$ be the Lie algebroid of \eqref{eq:Dolbeaultxisplit}, together with the two splittings
\begin{equation}
    \mathfrak G=\mathfrak G_+\oplus \mathfrak G_-^\xi=\mathfrak G_+\oplus\Omega^{0,1}(C, \fg_P).
\end{equation}
If we naively apply double-quotient quantization, we obtain two Hopf algebroids $\CA_\xi$ and $\CA_0$. The algebroid $\CA_0$ is undeformed since $\Omega^{0,1}(C,\fg_P)$ is an ideal. Moreover, we have a dynamical twist $T_\xi$  between $\CA_\xi$ and $\CA_0$. Since $\CA_0$ is cocommutative, the tensor $R_\xi=T_\xi^{21, -1}T_\xi$ is thus a solution of the dynamical quantum Yang-Baxter equation. 

The problem is that $T_\xi$, and therefore $R_\xi$, does not truly belong to a completed tensor square of $\CA_0$, but rather an interesting extension thereof. To see this, notice that $T_\xi$ represents the following operation. Taking an element in $S_R(\mathfrak G/\mathfrak G_+)$, we first represent it as an element in $U(\mathfrak G)$ via the PBW identification of $S_R(\mathfrak G/\mathfrak G_+)=U_R(\mathfrak G_-^\xi)$ as an \(R\)-modules. We then use the decomposition
   \begin{equation}
       U_R(\mathfrak G)=U_R(\Omega^{0,1}(C, \fg_P))\otimes_R U_R(\mathfrak G_+)\stackrel{\epsilon\otimes 1}{\longrightarrow} U_R(\mathfrak G_+)\longrightarrow U_R(\Omega^{0,0}(C, \fg_P))
    \end{equation}
  to obtain an element in $U_R(\Omega^{0,0}(C, \fg_P))$. Here the last map is projection using the decomposition $T_R\oplus \Omega^{0,0}(C, \fg_P)$. This $R$-linear map is represented by $T_\xi$.

To compute this tensor, choose $m\in \Omega^{0,1}(C, \fg_P)$, we first need to find $X\in \mathfrak G_+[\![\hbar]\!]$ and $Y\in \mathfrak G_-^\xi\lbb\hbar\rbb$ such that
\begin{equation}\label{eq:Tgrouplike}
    e^{\hbar m}=e^{\hbar Y}e^{\hbar X},
\end{equation}
then further decompose $e^{\hbar X}=e^{\hbar X_1}e^{\hbar X_2}$ for $X_1\in \Omega^{0,0}(C, \fg_P)$ and $X_2\in T_R$. Then, $T_\xi$ sends $e^{\hbar m}$ to $e^{\hbar X_1}$. Now write $Y=Y_1+Y_2$ with $Y_1\in \Gamma(\dbar_u)$ and $Y_2\in \mathrm{Span}\{\nabla^\xi_\alpha\mid 1 \le \alpha \le N\}$, then since $M = \Omega^{0,1}(C,\fg_P)[B][\![\hbar]\!]$ is an ideal,  we find
\begin{equation}
    e^{\hbar \overline{Y}}e^{\hbar X}=1\quad \Rightarrow \quad \overline Y=-X.
\end{equation}

If we denote $X=\wt X_1+\wt X_2$ for $\wt X_1\in T_R$ and $\wt X_2\in \Omega^0(C, \fg_P)$, then $\wt X_i=-\overline Y_i$. This implies that $Y_1 = -\wt X_2-\dbar_u \wt X_2$ and $Y_1 = -\wt X_1-\mathrm{d}\xi(\wt X_1)$. Equation \eqref{eq:Tgrouplike} can be solved using BCH formula
\begin{equation}
    m=Z-\frac{\hbar}{2}[X, Z]+\mathcal{O}(\hbar^2), \qquad Z=-\dbar_u \wt X_2-\mathrm{d}\xi(\wt X_1). 
\end{equation}
At the zero-th order, $Z(0)=m$, and thus
\begin{equation}
    X(0)=-\uptau_\xi (m)- \pi (m).
\end{equation}

At the first order, we find
\begin{equation}
    X=\frac{1}{2}D^{-1}[D^{-1}m, m], \qquad D^{-1}(m)=-\uptau_\xi (m)- \pi (m)\in \mathfrak G_+.
\end{equation}
Since the inverse of $D$ is represented by $\rho_\xi=-\uptau_\xi-\sum_\alpha \nabla_\alpha \otimes \eta^\alpha$, we find that the kernel representing the second-order term is
\begin{equation}
    [\rho_\xi^{13},\rho_{\xi}^{23}]+[\rho_\xi^{12},\rho_\xi^{32}]\in \Omega^{0,0}(C\times C\times C, \fg_P\boxtimes \mathbb S\fg_P\boxtimes \mathbb S\fg_P(\Delta_{12}+\Delta_{13}+\Delta_{23})). 
\end{equation}
This is viewed as a symmetric function on $\Omega^{0,1}(C, \fg_P)$ of degree $2$, and we see that it \textbf{does not} belong to the ordinary symmetric product of $\Omega^{0,0}(C, \mathbb S\fg_P)$.

In general, one can show that $T_\xi=e^{\hbar \theta_\xi}$ for an element $\theta_\xi$ belonging to the space
\begin{equation}
  \eqbox[blue]{  \theta_\xi\in \prod_{n\geq 1}\Omega^{0,0}\left(C\times C^{\times n}, \fg_P\boxtimes \mathbb S\fg_P^{\boxtimes n}\left(\sum_{1\leq i<j\leq n+1} \Delta_{ij}\right)\right)^{S_n}\hbar^{n-1}}
\end{equation}
The RHS is an appropriate subspace of the completion of $\Omega^0(C,\fg_P)\otimes \mathrm{Sym}(\Omega^0(C, \mathbb S\fg_P))$. 

Multiplication still makes sense for elements on the RHS: indeed, given an element $f_n\in \Omega^{0,0}(C^{\times n}, S\fg_P^{\boxtimes n}(\sum \Delta_{ij}))^{S_n}$ and $g_m\in \Omega^{0,0}(C^{\times m}, \mathbb{S}\fg_P^{\boxtimes m}(\sum \Delta_{ij}))^{S_m}$, their multiplication is the shuffle product
\begin{equation}
   f*g= \frac{1}{|S_{n, m}|}\sum_{\sigma\in S_{n, m}}\sigma (f\boxtimes g)\in \Omega^{0,0}\left(C^{\times (m+n)}, \mathbb{S}\fg_P^{\boxtimes (m+n)}\left(\sum \Delta_{ij}\right)\right)^{S_{m+n}}. 
\end{equation}
Thus, the divergence issue does not obstruct writing a formal solution of the dynamical quantum Yang-Baxter equation, as long as we treat it as a solution inside the larger algebra $\wt\CA_0$ that allows poles along the diagonal. However, the naive evaluation homomorphism $\CA_0\to \Omega^{0,0}(C, U(\fd_P))$ is ill-defined for this extended algebra.

Notice that the algebra $\wt \CA_0$ embeds into the space of distributional forms with smooth first derivatives, considered in \cite{CostelloGwilliam201612} for factorization algebras. We believe that factorization algebra should be the correct langauge to formulate the quantization problem of $r_\xi$. We comment on how this works in the case of $r_\gamma$, Yang's r-matrix, and leave the general problem to a future work. 

\subsection{Outlook: \texorpdfstring{\(R\)}{}-Matrices and Factorization Algebras}

We come back, once again, to $C=\mathbb P^1$ and $\CA=\fg\otimes \CO(-1)$. For each open cover $U\subseteq C$, the space of sections $\CA(U)$ admits a Lie bialgebra structure given by $[r_\gamma,\Delta]$, restricting Yang's $r$-matrix to $U$. This makes sense for analytic neighborhood of $U$ as well. Consequently, the Chevalley-Eilenberg complex $\mathrm{CE}(\CA(U))$ is a 1-shifted Poisson algebra, or a $P_2$ algebra. 

The Lie bialgebra structure on $\CA(U)$ induces a Lie bialgebra structure on 
\begin{equation}
\CA(U)^*=H^*(\Omega_c^{0,*}(C, \CA))[1]    
\end{equation}
by Serre duality. The Lie algebra structure can be nicely captured by the following operation
\begin{equation}
    [f,g]=[\dbar^{-1}f, g]+[f, \dbar^{-1}g],
\end{equation}
where the bracket on the RHS is the natural commutator in $\CA$. Shifting the degree, this is the natural Poisson structure on the cochain complex.

Given two analytic open $U_1, U_2\subseteq U$ with $U_1\cap U_2=\emptyset$, the restriction map $\CA(U)\to \CA(U_1)\oplus \CA(U_2)$ is not a map of Lie bialgebras. Rather, one needs to twist the Lie bialgebra structure on $\CA(U_1)\oplus \CA(U_2)$ by 
\begin{equation}
    t_{12}=r_\gamma\big|_{U_1\times U_2} +r_\gamma\big|_{U_2\times U_1}
\end{equation}

At the level of cochain complexes, this $t$ gives rise to a morphism of $P_2$ algebras:
\begin{equation}
    \mathrm{CE}(\CA(U_1)\oplus \CA(U_2))\stackrel{t}{\cong}  \mathrm{CE}(\CA(U_1\cup U_2))\rightarrow \mathrm{CE}(\CA(U))
\end{equation}
where we use $t$ as a homotopy between the 1-shifted Poisson structure. More precisely, $t$ determines a quadratic differential operator on $\mathrm{CE}(\CA(U_1\cup U_2))$ such that $\{\}_1-\{\}_2=\mathrm d t$. 

The attractive feature of the $r$-matrix formalism is that this morphism is automatically associative without higher homotopy, since $t$ satisfies twist equation. Hence, we see that
\begin{equation}
    \eqbox[blue]{\mathrm{Obs}^{cl}:=\{U\mapsto \mathrm{CE}(\CA(U))\} \text{ is a } P_2 \text{-factorization algebra.}}
\end{equation}
This factorization algebra is the classical algebra of observables of the corresponding 4-dimensional Chern-Simons theory. By \cite{wang2024factorization}, it admits a quantization into a $\mathbb E_2$-factorization algebra:
\begin{equation}
     \eqbox[blue]{\mathrm{Obs}^{q}:=\{U\mapsto \text{quantization of }\mathrm{CE}(\CA(U))\} \text{ is a } \mathbb E_2 \text{-factorization algebra.}}
\end{equation}
On the Koszul dual side, $\CA(U)$ admits a quantization into a Hopf algebra, and by the work of \cite{EK3} the factorization structure is precisely induced by the $R$-matrix. 

Thus, for general dynamical $r$-matrices, one should formulate the quantization problem as quantizing the classical factorization algebra $\mathrm{Obs}^{cl}$.

\newpage

\part{4d Holomorphic-Topological BF Theory, \texorpdfstring{$R$}{}-Matrix, and Integrability}

\section{Holomorphic-Topological BF Theory in Four Dimensions}
\label{sec:holomorphic-topological bf theory in four dimensions}

In this section, we define four-dimensional holomorphic--topological BF theory on $M=\Sigma\times C$, specify its classical fields and action, and describe its gauge symmetries. We derive the classical equations of motion, describe the allowed backgrounds, and explain the role of the induced holomorphic structures on the bundles over $C$. We then introduce line defects and compute the propagators needed for their perturbative correlation functions and the construction of the $R$-matrix.

\smallskip The propagators are obtained by gauge fixing the quadratic action about the chosen classical background. We give their explicit formulas and defining Green equations, including the projections required when the kinetic operators have zero modes. These are the subject of \S\ref{sec:kinetic operator and propagator}. Finally, in \S\ref{sec:sheaf theoretic description of the propagator of 4d htBF theory}, we give a sheaf-theoretic description of the propagator. This determines the bundle in which the classical $r$-matrix takes values as the points of the curve of spectral parameter and the background holomorphic bundle vary.

\subsection{Field Content, the Classical Action, and Gauge Transformations}\label{sec:field content, the classical action, and gauge transformations}

In this section, we specify the classical fields on $M=\Sigma\times C$ and write the action in invariant and component form. We then give the ordinary gauge transformations and coadjoint-valued shifts, and state their composition law. This will prepare the ground for later discussion. 

\paragraph{Classical Fields and Action.}\label{par:classical fields and action} Let $\Sigma$ be an oriented smooth surface, let $C$ be a connected Riemann surface, and set $M\coloneqq\Sigma\times C$. We fix a smooth principal $G$-bundle $P\to M$, where $G$ is a connected complex semisimple linear algebraic group with Lie algebra $\g\coloneqq\mrm{Lie}(G)$. The vector bundle associated to the adjoint $\mrm{Ad}$ and the coadjoint $\mrm{Ad}^*$ representations are the adjoint and coadjoint bundles, defined by
\begin{equation}\label{eq:adjoint and coadjoint bundle associated to a principal G-bundle}
\g_P\coloneqq P\times_{\mrm{Ad}}\g,\qquad \g_P^*\coloneqq P\times_{\mrm{Ad}^*}\g^*,
\end{equation}
where $\g^*$ is the complex-linear dual of $\g$. Recall that the coadjoint representation of $g\in G$ is defined by
\begin{equation}\label{eq:coadjoint Lie-group action}
     \langle\mrm{Ad}^*_g\mu,X\rangle\coloneqq \langle \mu,\mrm{Ad}_{g^{-1}}X\rangle, \qquad \mu\in\g^*,\quad X\in\g,
\end{equation}
where $\langle\cdot,\cdot\rangle:\g^*\times\g\to\C$ is the evaluation pairing between $\g^*$ and $\g$, respectively. 

\smallskip Write $\pi_\Sigma$ and $\pi_C$ for the projections from $M$ onto $\Sigma$ and $C$, respectively. Using these projections, we define the exterior tensor products of two vector bundles $E$ on $\Sigma$ and $F$ on $C$ as
\begin{equation}
    E\boxtimes_M F\coloneqq \pi^*_\Sigma E\otimes \pi^*_C F.
\end{equation}
In the following, we often remove the subscript $M$ in $\boxtimes_M$. When $P$ is trivial, choose a global trivialization. In this trivialization, the partial connection $\A$ is a $\g$-valued partial one-form
\begin{equation}\label{eq:space in which A field takes value}
    \A\in \left(\left(\Omega^1(\Sigma)\boxtimes\Omega^{(0,0)}(C)\right)\oplus\left(\Omega^0(\Sigma)\boxtimes\Omega^{(0,1)}(C)\right)\right)\otimes\g,
\end{equation}
and the field $\B$ is a $\g^*$-valued two-form
\begin{equation}\label{eq:space in which B field takes value}
    \B\in \left(\left(\Omega^1(\Sigma)\boxtimes\Omega^{(1,0)}(C)\right)\oplus \left(\Omega^0(\Sigma)\boxtimes\Omega^{(1,1)}(C)\right)\right)\otimes\g^*.
\end{equation}
In real coordinates $(x,y)$ on $\Sigma$, a holomorphic coordinate $z$ on $C$, and a smooth trivialization of $P$, we have
\begin{eqaligned}\label{eq:componets of fields of 4d thBF theory}
\A&=\A_x\rd x+\A_y\rd y+\A_{\bz}\rd\bz,
\\
\B&=\B_{xz}\rd x\wedge\rd z+\B_{yz}\rd y\wedge\rd z+\B_{z\bz}\rd z\wedge\rd\bz.
\end{eqaligned}
The case of nontrivial bundles is explained in Remark \ref{rmk:gluing of fields and gauge transformations on nontrivial bundles}.

\begin{rmk}[Defining Data of 4d HT BF Theory]\label{rmk:defining data of 4d htBF theory}
    We have chosen to define the field content of HT BF theory to include the $\B_{z\bz}$ component. It turns out that for the purpose of the computation of $R$-matrix, it is possible to set this component to zero from the outset. Since this is an additional constraint on the theory that does not have any justification, we avoid doing so, and consider $\B_{z\bz}$ to be generically nonzero. On the other hand, due to the holomorphic nature of the theory, there is no $\B_{xy}$ and $\B_{\mu\bz},\mu\in\{x,y\}$ components. So the theory described by the fields $\A$ and $\B$ taking values in \eqref{eq:space in which A field takes value} and \eqref{eq:space in which B field takes value}, respectively, is the most general version of four-dimensional HT BF theory.  \qed 
\end{rmk}

The corresponding exterior differential uses the de Rham differential $\rd_\Sigma$ along $\Sigma$ and the Dolbeault differential $\bar{\partial}_C$ along $C$
\begin{equation}\label{eq:holomorphic-topological differential}
\rd_{\mrm{HT}}\coloneqq\rd_\Sigma+\bar\partial_C.
\end{equation}
From $\rd_\Sigma\wedge\bar\partial_C=-\bar\partial_C\wedge\rd_\Sigma$ and $\rd_\Sigma^2=0=\bar\partial_C^2$, it follows that $\rd_{\mrm{HT}}^2=0$.

\smallskip The partial curvature of $\A$ is
\begin{equation}\label{eq:partial curvature of 4d htBF theory}
\F_{\A}\coloneqq\rd_{\mrm{HT}}\A+\frac{1}{2}[\A\wedge\A].
\end{equation}
The bracket includes the exterior product of the differential-form factors. From \eqref{eq:componets of fields of 4d thBF theory}, the curvature has the components
\begin{equation}\label{eq:components of partial curvature of 4d htBF theory}
\F_{\A}=\F_{xy}\rd x\wedge\rd y+\F_{x\bz}\rd x\wedge\rd\bz+\F_{y\bz}\rd y\wedge\rd\bz,
\end{equation}
where
\begin{equation}\label{eq:explicit components of partial curvature of 4d htBF theory}
\F_{\mu\nu}=\partial_\mu\A_\nu-\partial_\nu\A_\mu+[\A_\mu,\A_\nu],\qquad \mu,\nu\in\{x,y,\bz\}.
\end{equation}
For an adjoint-valued form $u$ and a coadjoint-valued form $\alpha$, we use the covariant differentials
\begin{equation}\label{eq:coadjoint covariant differential of 4d htBF theory}
\mrm{D}_{\A}u\coloneqq\rd_{\mrm{HT}}u+[\A\wedge u],\qquad \mrm{D}_{\A}^*\alpha\coloneqq\rd_{\mrm{HT}}\alpha+\mrm{ad}_{\A}^*\alpha.
\end{equation}
In the second formula, the one-form factor of $\A$ is wedged on the left, and the infinitesimal coadjoint action $\mrm{ad}^*_X$ on the coefficients is
\begin{equation}\label{eq:coadjoint Lie-algebra action}
\langle\mrm{ad}_X^*\xi,Y\rangle=-\langle\xi,[X,Y]\rangle,\qquad \xi\in\g^*,\quad X,Y\in\g.
\end{equation}

\smallskip Extending the canonical evaluation $\langle\cdot,\cdot\rangle$ by the wedge product of the form factors, we see that $\langle\B,\F_{\A}\rangle$ is a complex four-form, and the classical action with coupling $1\ne0$ is
\begin{equation}\label{eq:classical action of 4d htBF theory}
S_{\mrm{htBF}_4}[\A,\B]\coloneqq\frac{1}{2\pi}\bigintsss_M\langle\B,\F_{\A}\rangle.
\end{equation}
We use the product orientation. We impose support or boundary conditions so that the action is defined and the boundary terms used below vanish. In the local coordinates of \eqref{eq:componets of fields of 4d thBF theory}, set
\begin{equation}\label{eq:volume form on Sigma x C}
\nu\coloneqq\rd z\wedge\rd\bz\wedge\rd x\wedge\rd y.
\end{equation}
The local expression for the action density is
\begin{equation}\label{eq:action of 4d HT BF theory in component form}
\langle\B,\F_{\A}\rangle=\left(\langle\B_{xz},\F_{\bz y}\rangle-\langle\B_{yz},\F_{\bz x}\rangle+\langle\B_{z\bz},\F_{xy}\rangle\right)\nu.
\end{equation}
The two mixed signs follow from $\rd x\wedge\rd z\wedge\rd\bz\wedge\rd y=\nu$ and $\rd y\wedge\rd z\wedge\rd\bz\wedge\rd x=-\nu$. The third term pairs the component of $\B$ with both legs on $C$ with the curvature along $\Sigma$.

\paragraph{Symmetries of the Classical Action.}\label{par:symmetries of the classical action} We next study the transformations that keep the classical action \eqref{eq:classical action of 4d htBF theory} invariant, and we then discuss which one of these we keep as gauge redundancies and which ones as rigid symmetries. 

\subparagraph{Ordinary Gauge Transformations.}\label{par:ordinary gauge transformations} Since $\A$ is a connection on a principal $G$-bundle, the ordinary gauge group is
\begin{equation}\label{eq:gauge group of 4d htBF theory}
\mcal G(P)\coloneqq\mrm{Aut}_M(P),
\end{equation}
the group of smooth principal-bundle automorphisms covering the identity on $M$. Equivalently, its elements are sections of $\mrm{Ad}P\coloneqq P\times_GG$, the adjoint group bundle with $G$ acting on itself by conjugation.\footnote{Fix $x\in M$. A choice of $p\in P_x$ identifies the points of $P_x$ with the elements of $G$ by $k\mapsto pk$. The fiber $(\mrm{Ad}P)_x$ is the group of $G$-equivariant automorphisms of $P_x$. In the frame $p$, the automorphism represented by $g\in G$ sends $pk$ to $pgk$. Changing the reference frame from $p$ to $ph$ changes the coordinate of a point from $k$ to $h^{-1}k$ and the coordinate of an automorphism from $g$ to $h^{-1}gh$. This conjugation law is the one used to form $\mrm{Ad}P$.\label{ftn:fibers of a principal bundle and its adjoint group bundle}} In a local trivialization, an automorphism is represented by a smooth $G$-valued function $g$, and its action is
\begin{equation}\label{eq:gauge transformations of A and B}
\A\longmapsto\A^g\coloneqq g\A g^{-1}+g\rd_{\mrm{HT}}g^{-1},\qquad \B\longmapsto\B^g\coloneqq\mrm{Ad}_g^*\B,
\end{equation}
where $\mrm{Ad}_g^*$ is the coadjoint action, defined in \eqref{eq:coadjoint Lie-group action}. The curvature $\F$ then transforms as
\begin{equation}\label{eq:gauge transformation of partial curvature of 4d htBF theory}
    \F_{\A^g}=g\F_{\A}g^{-1}.
\end{equation}
With $g=\exp(-t\lambda)$ for $\lambda\in\Gamma(M,\g_P)$, differentiation at $t=0$ gives
\begin{equation}\label{eq:infinitesimal gauge transformation of 4d htBF theory}
\delta_\lambda\A=\mrm{D}_{\A}\lambda,\qquad \delta_\lambda\B=-\mrm{ad}_\lambda^*\B.
\end{equation}
The classical action satisfies
\begin{equation}\label{eq:gauge invariance of classical 4d htBF action}
S_{\mrm{htBF}_4}[\A^g,\B^g]=S_{\mrm{htBF}_4}[\A,\B].
\end{equation}
Although, \eqref{eq:gauge invariance of classical 4d htBF action} is almost immediate, we include the proof in Appendix~\ref{sec:invariance of the classical action under classical symmetries}, under \hyperref[par:derivation of ordinary gauge invariance]{Ordinary Gauge Invariance}.

\subparagraph{Coadjoint-Valued Shifts.}\label{par:coadjoint valued shifts} The second type of transformations that leave the action invariant are specific shifts of the $\B$ field valued in the coadjoint bundle. A coadjoint shift acts by
\begin{equation}\label{eq:finite coadjoint valued gauge shift}
\A\mapsto\A,\qquad \B\mapsto\B+\mrm{D}_{\A}^*\varrho,\qquad \varrho\in\Gamma\left(M,\pi_C^*K_C\otimes\g_P^*\right).
\end{equation}
The parameter $\varrho$ is an arbitrary smooth section subject to the support or boundary conditions. In the holomorphic frame $\rd z$, write $\varrho=\varrho_z\rd z$. Then
\begin{equation}\label{eq:component coadjoint valued gauge shifts}
\delta_\varrho\B_{\mu z}=\mrm{D}_\mu^*\varrho_z,\quad \mu\in\{x,y\},\qquad \delta_\varrho\B_{z\bz}=-\mrm{D}_{\bz}^*\varrho_z,
\end{equation}
where
\begin{equation}\label{eq:full del-bar operator}
\mrm{D}_\mu^*\xi\coloneqq\partial_\mu\xi+\mrm{ad}_{\A_\mu}^*\xi,\qquad \mu\in\{x,y,\bz\}.
\end{equation}
The last sign in \eqref{eq:component coadjoint valued gauge shifts} is the sign of interchanging $\rd\bz$ and $\rd z$. The condition $\mrm{D}_{\bz}^*\varrho_z=0$ would restrict the shift to preserving the component $\B_{z\bz}$; the full transformation \eqref{eq:finite coadjoint valued gauge shift} imposes no such condition.

\smallskip For a coadjoint-valued form $\alpha$ of total degree $p$ and an adjoint-valued form $\beta$, the covariant differentials obey
\begin{equation}\label{eq:compatibility of adjoint and coadjoint differentials}
\rd_{\mrm{HT}}\langle\alpha,\beta\rangle=\langle\mrm{D}_{\A}^*\alpha,\beta\rangle+(-1)^p\langle\alpha,\mrm{D}_{\A}\beta\rangle.
\end{equation}
The proof of (a general version) of this identity is included in Appendix~\S\ref{sec:covariant Leibniz identity for vector bundles}. The resulting off-shell invariance is
\begin{equation}\label{eq:coadjoint shift invariance of full classical 4d htBF action}
S_{\mrm{htBF}_4}[\A,\B+\mrm{D}_{\A}^*\varrho]=S_{\mrm{htBF}_4}[\A,\B],
\end{equation}
whose proof is given in Appendix~\ref{sec:invariance of the classical action under classical symmetries}, under \hyperref[par:derivation of coadjoint shift invariance]{Coadjoint-Valued Shift Invariance}.

\begin{rmk}[Antiholomorphic Connection Shifts and Their Classification]\label{rmk:classification of antiholomorphic connection shifts in full 4d htBF theory} In this remark, we allow the gauge group $G$ to be a connected complex reductive Lie group. Consider an additive shift of the antiholomorphic component with a smooth parameter $q$ independent of the fields. It has the form
\begin{equation}\label{eq:q shift transformation of 4d htBF theory}
(\A,\B)\longmapsto(\A+q,\B),\qquad q \in\Gamma\left(M,\pi_C^*T^{*(0,1)}C\otimes\g_P\right).
\end{equation}
Locally, $q=q_{\bz}\rd\bz$.  Among such shifts, those that leave the action invariant for all field configurations are precisely the shifts valued in $\mfk{z}(\g)$, the center of $\g$, which are independent of $\Sigma$. Indeed, invariance requires $\mrm{D}_{\Sigma,\A}q=0$ for every $\A$, where $\mrm{D}_{\Sigma,\A}$ is the part of $\mrm{D}_{\A}$ along $\Sigma$. The proof is given in Appendix~\ref{sec:invariance of the classical action under classical symmetries}, under \hyperref[par:derivation of antiholomorphic connection shift classification]{Antiholomorphic Connection Shifts and Their Classification}.

\smallskip For connected $\Sigma$ and unrestricted smooth parameters $q$, the quotient of these infinitesimal shifts by the field-independent ordinary infinitesimal transformations of the same form is
\begin{equation}\label{eq:central q shift cohomology of 4d htBF theory}
H^{0,1}_{\bar\partial}\left(C,\mfk z(\g)\right)\coloneqq\frac{\Omega^{(0,1)}\left(C,\mfk z(\g)\right)}{\bar\partial_C\Omega^0\left(C,\mfk z(\g)\right)}.
\end{equation}
We treat the resulting additional shifts, when admissible, as rigid symmetries and not redundancies. With the assumption of semisimplicity of $\g$, the center vanishes, so \eqref{eq:q shift transformation of 4d htBF theory} would not be the off-shell symmetry of \eqref{eq:classical action of 4d htBF theory}. \qed
\end{rmk}

In the following, we consider the two types of transformations \eqref{eq:gauge transformations of A and B} and \eqref{eq:finite coadjoint valued gauge shift} as gauge redundancies of the theory described by the action \eqref{eq:classical action of 4d htBF theory}. 

\subparagraph{Combined Gauge Transformation Law.}\label{par:combined gauge transformations} Let $g\in\mcal G(P)$ be an ordinary gauge transformation and let $\varrho\in\Gamma\left(M,\pi_C^*K_C\otimes\g_P^*\right)$, where $\pi_C:M\to \Sigma \times C$ is the projection onto $C$,  be a coadjoint shift parameter. The pair $(g,\varrho)$ acts first by the ordinary gauge transformation \eqref{eq:gauge transformations of A and B} and then by the shift \eqref{eq:finite coadjoint valued gauge shift}, at $\A^g$. The combined transformations compose according to
\begin{equation}\label{eq:semidirect composition of finite gauge transformations}
(g,\varrho)(g',\varrho')=\left(gg',\varrho+\mrm{Ad}_g^*\varrho'\right).
\end{equation}
The derivation is given in Appendix~\ref{sec:derivation of algebra of gauge transformations}. In a local trivialization of $P$ and a local frame of $K_C$, \eqref{eq:semidirect composition of finite gauge transformations} is the pointwise multiplication law of the gauge group of 4d HT BF theory,
\begin{equation}\label{eq:combined gauge group of 4d HT BF theory}
\msf G=G\ltimes\g^*.
\end{equation}
Over $M$, the gauge transformations are the smooth sections of the fiberwise semidirect product $\mrm{Ad}P\ltimes\left(\pi_C^*K_C\otimes\g_P^*\right)$ that preserve the field space and satisfy the imposed support and boundary conditions. The fibers of $\mrm{Ad}P$ are described in Footnote~\ref{ftn:fibers of a principal bundle and its adjoint group bundle}.

\smallskip If a global frame of $K_C$ is chosen, extend $P$ along $g\mapsto(g,0)$ to the principal $\msf G$-bundle $Q\coloneqq P\times_G\msf G$. Conjugation by $(g,0)$ sends $(k,\xi)$ to $(gkg^{-1},\mrm{Ad}_g^*\xi)$, so the group bundle above identifies with $\mrm{Ad}Q$. A section of $\mrm{Ad}Q$ represented by an equivariant map $f:Q\to\msf G$ acts on $Q$ by $q\mapsto qf(q)$. The gauge transformations satisfying the stated restrictions thus form a subgroup of $\mrm{Aut}_M(Q)$, the group of principal-bundle automorphisms covering the identity on $M$.

\smallskip The local infinitesimal law can be expressed using the cotangent Lie algebra $\g\oplus_{\mrm{ad}^*}\g^*$, the semidirect sum of $\g$ and the abelian Lie algebra $\g^*$. The symbol $\oplus_{\mrm{ad}^*}$ means that $\g$ acts on $\g^*$ by the coadjoint action $\mrm{ad}^*$.   Its bracket is
\begin{equation}\label{eq:cotangent Lie algebra bracket for gauge transformations}
[(X,\xi),(Y,\eta)]\coloneqq\left([X,Y],\mrm{ad}_X^*\eta-\mrm{ad}_Y^*\xi\right).
\end{equation}
Some basic facts about cotangent Lie algebras are collected in Appendix \ref{sec:some basic facts about cotangent Lie algebra}.

\smallskip Combining \eqref{eq:infinitesimal gauge transformation of 4d htBF theory} and \eqref{eq:component coadjoint valued gauge shifts} gives
\begin{equation}\label{eq:local cotangent Lie algebra gauge law}
\delta_{\lambda,\varrho}(\A,b)=\rd_{\mrm{HT}}(\lambda,\varrho_z)+[(\A,b),(\lambda,\varrho_z)].
\end{equation}
In particular, the coadjoint part of the bracket is $\mrm{ad}_{\A}^*\varrho_z-\mrm{ad}_\lambda^*b$. The local expression uses $\rd z$ to trivialize $K_C$; intrinsically, the coadjoint summand retains this holomorphic cotangent factor.

\begin{rmk}[Topologically Nontrivial Bundles]\label{rmk:gluing of fields and gauge transformations on nontrivial bundles}
Let $\{\mcal U_\alpha\}$ be a trivializing cover of $P$, with transition functions $h_{\alpha\beta}:\mcal U_\alpha\cap\mcal U_\beta\to G$. The local representatives obey
\begin{equation}\label{eq:transition functions of 4d htBF fields}
\A_\beta=h_{\alpha\beta}^{-1}\A_\alpha h_{\alpha\beta}+h_{\alpha\beta}^{-1}\rd_{\mrm{HT}}h_{\alpha\beta},\qquad \B_\beta=\mrm{Ad}_{h_{\alpha\beta}^{-1}}^*\B_\alpha.
\end{equation}
In particular, the inhomogeneous term cancels in the transformation of $\A-\A_0$. By \eqref{eq:gauge transformation of partial curvature of 4d htBF theory},
\begin{equation}\label{eq:transition functions of partial curvature of 4d htBF theory}
\F_{\A_\beta}=h_{\alpha\beta}^{-1}\F_{\A_\alpha}h_{\alpha\beta},
\end{equation}
so the canonical pairing satisfies
\begin{equation}\label{eq:gluing of 4d htBF Lagrangian}
\langle\B_\beta,\F_{\A_\beta}\rangle=\langle\B_\alpha,\F_{\A_\alpha}\rangle.
\end{equation}
This is the gluing condition for the global action density in \eqref{eq:classical action of 4d htBF theory}.

\smallskip The transition functions relate representatives of the same fields. An ordinary gauge transformation acts on fields in the fixed bundle, with local representatives satisfying
\begin{equation}\label{eq:local representatives of gauge transformations}
g_\beta=h_{\alpha\beta}^{-1}g_\alpha h_{\alpha\beta}.
\end{equation}
For the shifts valued in the coadjoint bundle, $\varrho$ glues as a section of $\pi_C^*K_C\otimes\g_P^*$ and $\mrm{D}_{\A}^*\varrho$ transforms as $\B$ by covariance of the coadjoint differential. \qed
\end{rmk}

\paragraph{Relation to Four-Dimensional Chern--Simons Theory.}\label{par:contraction of four dimensional Chern Simons theory to BF theory} Four-dimensional Chern--Simons theory, introduced in \cite{Costello201303}, provides a gauge-theoretic construction of integrable lattice models \cite{CostelloWittenYamazaki201709,CostelloYamazakiWitten201802} and integrable field theories \cite{CostelloYamazaki201908} in two dimensions. For further applications and developments, see \cite{IshtiaqueMoosavianZhou201809,CostelloYagi201810,BittlestonSkinner201903,Vicedo201908,DelducLacroixMagroVicedo201909,AshwinkumarTan201910,Schmidtt201912,FukushimaSakamotoYoshida202003,CostelloStefanski202005,Tian202005,TianHeChen202007,BeniniSchenkelVicedo202008,Stedman202009,BittlestonSkinner202011,CaudrelierStoppatoVicedo202012,Zucchini202101,FukushimaSakamotoYoshida202105,Schmidtt202109,IshtiaqueMoosavianRaghavendranYagi202110,FukushimaSakamotoYoshida202112,BoujakhroutSaidi202204,BoujakhroutSaidi202207,IshtiaqueZhou202211,LiniadoVicedo202301,BoujakhroutSaidiLaamaraDrissi202303,Khan202209,HeTianChen202105,Levine202309,Schmidtt202307,AshwinkumarSakamotoYamazaki202309,MoosavianYamazakiZhou202502,LacroixLevineWallberg202505,Schmidtt202508,SakamotoTateoYamazaki202509,BittlestonMasonMoosavian202601}. The relation between four-dimensional Chern--Simons theory and four-dimensional holomorphic BF theory has been used in the literature to study integrable models \cite{MoosavianYamazakiZhou202502,ColeHoare202512}. Here, we provide a somewhat different perspective by realizing the holomorphic-topological BF theory action \eqref{eq:classical action of 4d htBF theory} as the limit of a rescaled difference of two four-dimensional Chern--Simons actions. The same limit gives the infinitesimal gauge transformations \eqref{eq:gauge transformations of A and B} and \eqref{eq:finite coadjoint valued gauge shift} of the 4d HT BF theory.

\smallskip Let $U_C\subset C$ be an open set carrying a nowhere-vanishing holomorphic one-form $\omega$. Write $\kappa$ for the Killing form on $\g$ and for the induced pairing on $\g_P$. The brackets $\langle\cdot,\cdot\rangle$ denote the evaluation pairing between $\g_P^*$ and $\g_P$, so
\begin{equation}\label{eq:relation between Killing form and the evaluation pairing}
    \langle\kappa(X,\cdot),Y\rangle=\kappa(X,Y),
\end{equation}
for $X$ and $Y$ in the same fiber of $\g_P$. Both pairings are extended to forms by exterior multiplication in the order of the arguments. The Killing form identifies $\g_P$ with $\g_P^*$, so on $\Sigma\times U_C$ the field $\B$ determines an adjoint-valued one-form $b_\omega$, with components along $\Sigma$ and of type $(0,1)$ along $C$, by
\begin{equation}\label{eq:coadjoint field expressed using the holomorphic one form in the Chern Simons contraction}
\B=\omega\wedge\kappa(b_\omega,\cdot).
\end{equation}
The $(0,1)$ component of $b_\omega$ gives the term $\B_{z\bz}\rd z\wedge\rd\bz$ in \eqref{eq:componets of fields of 4d thBF theory}. In particular, the pairing in the BF action is $\langle\B,\F_{\A}\rangle=\omega\wedge\kappa(b_\omega,\F_{\A})$.

\smallskip We use the four-dimensional Chern--Simons action associated with $\omega$ \cite[Sec.~3.2, Eq.~(3.13)]{CostelloWittenYamazaki201709}, with the following normalization in a local trivialization:
\begin{equation}\label{eq:four dimensional Chern Simons action weighted by a holomorphic one form}
S_\omega[\A]\coloneqq\frac{1}{4\pi}\bigintsss_{\Sigma\times U_C}\omega\wedge\left(\kappa(\A,\rd_{\mrm{HT}}\A)+\frac{1}{3}\kappa(\A,[\A\wedge\A])\right).
\end{equation}
For $b_\omega$ compactly supported in $\Sigma\times U_C$, there is no boundary term. Using $\rd\omega=0$, we integrate by parts in the quadratic term and use invariance of the Killing form in the cubic term to obtain
\begin{eqaligned}\label{eq:variation and shifted curvature for the Chern Simons contraction}
\frac{\rd}{\rd t}S_\omega[\A+t b_\omega]&=\frac{1}{2\pi}\bigintsss_{\Sigma\times U_C}\omega\wedge\kappa(b_\omega,\F_{\A+t b_\omega}),
\\
\F_{\A+t b_\omega}&=\F_{\A}+t\mrm{D}_{\A}b_\omega+\frac{t^2}{2}[b_\omega\wedge b_\omega].
\end{eqaligned}
On a nontrivial bundle, we define the difference of the Chern--Simons actions by integrating this variation along the affine segment between the two partial connections on the same bundle.

\smallskip For $\varepsilon>0$, the change of variables
\begin{equation}\label{eq:definition of Apm in terms of A and b_omega}
    \A_\pm\coloneqq\A\pm\varepsilon b_\omega,
\end{equation}
is invertible. We subtract the corresponding two actions and divide by $2\varepsilon$ to retain the first variation in the direction $b_\omega$ as $\varepsilon\to0$. Integrating the first line of \eqref{eq:variation and shifted curvature for the Chern Simons contraction} from $-\varepsilon$ to $\varepsilon$ gives
\begin{eqaligned}\label{eq:contraction of two four dimensional Chern Simons actions}
\frac{S_\omega[\A_+]-S_\omega[\A_-]}{2\varepsilon}
&=\frac{1}{2\pi}\bigintsss_{\Sigma\times U_C}\langle\B,\F_{\A}\rangle+\frac{\varepsilon^2}{12\pi}\bigintsss_{\Sigma\times U_C}\omega\wedge\kappa(b_\omega,[b_\omega\wedge b_\omega]).
\end{eqaligned}
The term linear in $t$ integrates to zero. At fixed $\A$ and $b_\omega$, the term cubic in $b_\omega$ vanishes as $\varepsilon\to0$, leaving \eqref{eq:classical action of 4d htBF theory} on $\Sigma\times U_C$. This limit is taken at the level of the classical actions.

\smallskip We next discuss gauge transformations. The coadjoint shifts arise from the difference of the two ordinary gauge transformations. Let $\lambda_\pm\coloneqq\lambda\pm\varepsilon\xi$, where $\lambda$ and $\xi$ are sections of $\g_P$ over $\Sigma\times U_C$. From $\delta\A_\pm=\mrm{D}_{\A_\pm}\lambda_\pm$, we obtain
\begin{eqaligned}\label{eq:contraction of the two Chern Simons gauge transformations}
\delta\A&\coloneqq\frac{\delta\A_++\delta\A_-}{2}=\mrm{D}_{\A}\lambda+\varepsilon^2[b_\omega\wedge\xi],
\\
\delta b_\omega&\coloneqq\frac{\delta\A_+-\delta\A_-}{2\varepsilon}=\mrm{D}_{\A}\xi+[b_\omega\wedge\lambda].
\end{eqaligned}
Set
\begin{equation}\label{eq:parameter of coadjoint-valued shift from 4d CS theory}
    \varrho\coloneqq-\omega\kappa(\xi,\cdot),
\end{equation}
Invariance of the Killing form gives $\mrm{D}_{\A}^*\kappa(\xi,\cdot)=\kappa(\mrm{D}_{\A}\xi,\cdot)$. Since $\rd\omega=0$, the covariant Leibniz rule in Appendix~\ref{sec:covariant Leibniz identity for vector bundles} gives
\begin{equation}\label{eq:coadjoint covariant derivative of the shift parameter in the Chern Simons contraction}
\mrm{D}_{\A}^*\varrho=-\mrm{D}_{\A}^*\left(\omega\kappa(\xi,\cdot)\right)=\omega\wedge\kappa(\mrm{D}_{\A}\xi,\cdot).
\end{equation}
Thus, at $\varepsilon=0$, the $\lambda$ transformations give \eqref{eq:infinitesimal gauge transformation of 4d htBF theory}, and the $\xi$ transformations leave $\A$ fixed and give the coadjoint shifts \eqref{eq:finite coadjoint valued gauge shift}. The shifts commute, and the resulting local gauge algebra is the cotangent Lie algebra \eqref{eq:cotangent Lie algebra bracket for gauge transformations}.

\smallskip The substitution \eqref{eq:coadjoint field expressed using the holomorphic one form in the Chern Simons contraction} can be inverted only where $\omega$ is nonzero. On a compact curve of genus $g>1$, every nonzero holomorphic one-form has zeros because $\deg K_C=2g-2>0$ by Riemann--Roch.\footnote{\label{ftn:Riemann Roch formulas on a compact curve}For a holomorphic vector bundle $F$ of rank $r$ on a compact curve $C$ of genus $g$, Riemann--Roch Theorem gives \cite[Lem.~53.5.2]{StacksProjectAuthors0BS6}
\begin{equation*}
h^0(C,F)-h^1(C,F)=\deg F+r(1-g),
\end{equation*}
where $h^q(C,F)=\dim_{\mbb C}H^q(C,F)$. For a line bundle $L$, this becomes
\begin{equation*}
h^0(C,L)-h^1(C,L)=\deg L+1-g.
\end{equation*}
For $L=K_C$, Serre duality gives $h^0(C,K_C)=g$ and $h^1(C,K_C)=1$, so the line-bundle formula gives $\deg K_C=2g-2$.} The density $\frac{1}{2\pi}\langle\B,\F_{\A}\rangle$ that remains in \eqref{eq:contraction of two four dimensional Chern Simons actions} is independent of the local trivialization of $K_C$. These densities therefore agree on overlaps and give the global BF action without a choice of $\omega$.

\paragraph{Relation to Kapustin's Twist.}\label{par:relation of four dimensional holomorphic topological BF theory to Kapustin twist} The action \eqref{eq:classical action of 4d htBF theory} also arises from Kapustin's holomorphic-topological twist of the pure four-dimensional $\mscr{N}=2$ vector multiplet \cite[Secs.~2.4 and 2.5]{Kapustin200612}. In the classical BV formulation, $\B_{z\bz}$ comes from the antifield of the gaugino whose BRST variation is the curvature along $\Sigma$. This accounts for the term $\langle\B_{z\bz},\F_{xy}\rangle$ in \eqref{eq:action of 4d HT BF theory in component form}. In Appendix~\S\ref{sec:four dimensional holomorphic topological BF theory from Kapustin twist}, we reduce Kapustin's action explicitly and show how its fermionic term gives the coadjoint shift \eqref{eq:finite coadjoint valued gauge shift}.

\subsection{Equations of Motion, Classical Backgrounds, and the Role of Stability}\label{sec:equations of motion and classical backgrounds}

In this section, we derive the classical equations of motion from \eqref{eq:classical action of 4d htBF theory}, write them in component form, and define a classical background. We then describe how the antiholomorphic component of the partial connection defines holomorphic structures on the principal bundle and its associated bundles restricted to each fiber $\{\sigma\}\times C$. We then show that parallel transport along $\Sigma$ gives holomorphic isomorphisms between the bundles assigned to $\sigma\in\Sigma$. Finally, for $\Sigma=\mbb R^2$, we state when a coadjoint shift takes $(\A^{\mrm{cl}},\B^{\mrm{cl}})$ to $(\A^{\mrm{cl}},0)$. The shift and the corresponding change of fluctuation variables are constructed in Appendix~\S\ref{sec:sufficient conditions for removing B^cl}.

\paragraph{Classical Equations of Motion.}\label{par:classical equations of motion} The curvature variation is $\delta\F_{\A}=\mrm{D}_{\A}\delta\A$, as follows from \eqref{eq:partial curvature of 4d htBF theory}. Hence, the first variation of \eqref{eq:classical action of 4d htBF theory} is
\begin{equation}\label{eq:first variation of classical 4d htBF action}
\delta S_{\mrm{htBF}_4}=\frac{1}{2\pi}\bigintsss_M\left(\langle\delta\B,\F_{\A}\rangle+\langle\B,\mrm{D}_{\A}\delta\A\rangle\right).
\end{equation}
Since $\B$ has total form degree two, \eqref{eq:compatibility of adjoint and coadjoint differentials} turns the second term into $\rd_{\mrm{HT}}\langle\B,\delta\A\rangle-\langle\mrm{D}_{\A}^*\B,\delta\A\rangle$. The derivative here equals the ordinary exterior derivative because the pairing has one holomorphic leg. Discarding the resulting boundary term under the assumed conditions gives
\begin{equation}\label{eq:integrated first variation of classical 4d htBF action}
\delta S_{\mrm{htBF}_4}=\frac{1}{2\pi}\bigintsss_M\left(\langle\delta\B,\F_{\A}\rangle-\langle\mrm{D}_{\A}^*\B,\delta\A\rangle\right).
\end{equation}
The variations may be taken independently with compact support in the interior. The pairings are nondegenerate, so the bulk equations of motion are
\begin{equation}\label{eq:covariant classical equations of motion}
\F_{\A}=0,\qquad \mrm{D}_{\A}^*\B=0.
\end{equation}
In components these are
\begin{eqgathered}\label{eq:classical equations of motion of 4d htbf theory}
\F_{xy}=\F_{x\bz}=\F_{y\bz}=0,
\\
\mrm{D}_x^*\B_{yz}-\mrm{D}_y^*\B_{xz}=0,\qquad \mrm{D}_{\bz}^*\B_{\mu z}+\mrm{D}_{\mu}^*\B_{z\bz}=0,\quad \mu\in\{x,y\}.
\end{eqgathered}
The plus sign in the equation with index $\mu$ follows from $\rd\bz\wedge\rd x\wedge\rd z=\rd x\wedge\rd z\wedge\rd\bz$, and likewise for $\rd y$.

\smallskip By a \emph{classical background}, we mean a chosen smooth solution $(\A^{\mrm{cl}},\B^{\mrm{cl}})$ of \eqref{eq:covariant classical equations of motion} satisfying the prescribed field conditions which makes them admissible.\footnote{By admissibility, we mean the fields entering the path integral of the theory with appropriate boundary and/or support conditions.} 

\paragraph{Induced Holomorphic Structures on $C$.}\label{par:induced holomorphic structures on C} For $\sigma\in\Sigma$, let $\iota_\sigma:C\hookrightarrow M$ be the inclusion $\iota_\sigma(z)\coloneqq(\sigma,z)$ and set $P_\sigma\coloneqq\iota_\sigma^*P$. The restriction of $\A$ to $P_\sigma$ is the $(0,1)$-partial connection
\begin{equation}\label{eq:partial connection induced on C}
\cA_\sigma\coloneqq\iota_\sigma^*\A=\A_{\bz}(\sigma,z,\bz)\rd\bz.
\end{equation}
In a smooth trivialization, its Dolbeault operator is represented by
\begin{equation}\label{eq:induced Dolbeault operator on principal bundle}
\bar\partial_{P_\sigma}\coloneqq \bar\partial_C+\cA_\sigma.
\end{equation}
The integrability condition is
\begin{equation}\label{eq:integrability of induced Dolbeault operator}
\cF_{\cA_\sigma}^{(0,2)}=\bar\partial_C\cA_\sigma+\frac{1}{2}[\cA_\sigma\wedge\cA_\sigma]=0.
\end{equation}
Since $C$ has complex dimension one, $\Omega^{(0,2)}(C)=0$, so the curvature in \eqref{eq:integrability of induced Dolbeault operator} vanishes identically. By the Koszul--Malgrange integrability theorem \cite[Thm.~2]{KoszulMalgrange195804}, the $(0,1)$-connection \eqref{eq:induced Dolbeault operator on principal bundle} therefore determines a unique holomorphic principal $G$-bundle structure on $P_\sigma$.

\smallskip For a finite-dimensional holomorphic representation $\rho:G\to\mrm{GL}(V)$, let
\begin{equation}\label{eq:induced Lie algebra representation}
\rho_*(X)\coloneqq\left.\frac{\rd}{\rd t}\rho(\exp(tX))\right|_{t=0}
\end{equation}
be its infinitesimal representation. The associated bundle $E_\sigma\coloneqq P_\sigma\times_GV$ has the Dolbeault operator
\begin{equation}\label{eq:holomorphic structure on associated bundles}
\bar\partial_{E_\sigma}\coloneqq \bar\partial_C+\rho_*(\cA_\sigma),
\end{equation}
acting as
\begin{equation}\label{eq:Dolbeault operator on associated bundle sections}
\bar\partial_{E_\sigma}:\Omega^0(C,E_\sigma)\longrightarrow\Omega^{(0,1)}(C,E_\sigma).
\end{equation}
Since $\rho_*$ preserves the bracket, squaring \eqref{eq:holomorphic structure on associated bundles} gives, with curvature acting by exterior product,
\begin{equation}\label{eq:integrability of associated Dolbeault operator}
(\bar\partial_{E_\sigma})^2=\rho_*(\cF_{\cA_\sigma}^{(0,2)})=0.
\end{equation}
In particular, the Dolbeault operators on the adjoint and coadjoint  bundles are
\begin{equation}\label{eq:holomorphic structure on adjoint and coadjoint bundles}
\bar\partial_{\g_{P_\sigma}}=\bar\partial_C+\mrm{ad}_{\cA_\sigma},\qquad \bar\partial_{\g_{P_\sigma}^*}=\bar\partial_C+\mrm{ad}_{\cA_\sigma}^*.
\end{equation}

\paragraph{Parallel Transport along $\Sigma$.}\label{par:flat surface transport of classical backgrounds} We now use the curvature equations in \eqref{eq:classical equations of motion of 4d htbf theory} to identify the bundles over different fibers with a fixed bundle over $C$. The equation $\F_{xy}^{\mrm{cl}}=0$ gives path independence of transport within a simply connected region of $\Sigma$. The equations $\F_{\mu\bz}^{\mrm{cl}}=0$, with $\mu=x,y$, then show that these identifications preserve the induced holomorphic structures.

\smallskip Let $U\subset\Sigma$ be a simply connected coordinate region and fix $\sigma_0\in U$. For each $z\in C$, the equation $\F_{xy}^{\mrm{cl}}=0$ in \eqref{eq:classical equations of motion of 4d htbf theory} says that the connection on $P|_{U\times\{z\}}$ is flat. Since $U$ is simply connected and the connection is flat, parallel transport around every closed loop in $U$ is the identity \cite[Ch.~II, Sec.~9, Thm.~9.1 and Cor.~9.2]{KobayashiNomizu199602}. To see why this gives path independence, let $\gamma_1$ and $\gamma_2$ be two paths from $\sigma_0$ to $\sigma$, and denote their transport maps by $\tau_{\gamma_1,z}$ and $\tau_{\gamma_2,z}$. Following $\gamma_1$ and then the reverse of $\gamma_2$ gives a closed loop based at $\sigma_0$. Transport along the reversed path is the inverse of transport along the original path, so trivial holonomy gives
\begin{equation}\label{eq:path independence of parallel transport along Sigma in full 4d htBF theory}
\tau_{\gamma_2,z}^{-1}\circ\tau_{\gamma_1,z}=\mrm{id}_{(P_{\sigma_0})_z}.
\end{equation}
Composing with $\tau_{\gamma_2,z}$ yields $\tau_{\gamma_1,z}=\tau_{\gamma_2,z}$. Thus, the map depends only on the endpoints, and we denote it by $\tau_{\sigma,z}$:
\begin{equation}\label{eq:principal bundle identification by flat surface transport in full 4d htBF theory}
\tau_{\sigma,z}:(P_{\sigma_0})_z\longrightarrow(P_\sigma)_z,\qquad \tau_{\sigma_0,z}=\mrm{id}_{(P_{\sigma_0})_z}.
\end{equation}
These maps depend smoothly on $(\sigma,z)$ by smooth dependence of the defining transport equation on its parameters. As $z$ varies, they give smooth isomorphisms between the principal bundles over $C$.

\smallskip Transporting a smooth local section $p_0$ of $P_{\sigma_0}$ over $U_C\subset C$ gives the section $p(\sigma,z)=\tau_{\sigma,z}(p_0(z))$ over $U\times U_C$. Relative to another smooth local section $p_{\mrm{ref}}$, write $p=p_{\mrm{ref}}k$, where $k$ is $G$-valued. Denoting the connection coefficients in the reference section by $\A^{\mrm{cl}}$, the defining condition of parallel transport gives
\begin{equation}\label{eq:surface differential equation for transported principal frame in full 4d htBF theory}
\partial_\mu k=-\A_\mu^{\mrm{cl}}k,\qquad \mu\in\{x,y\}.
\end{equation}
In the following, the notation $\A^{\mrm{cl},\parallel}$ denotes the local representative of the background partial connection in the section $p=p_{\mrm{ref}}k$. The superscript $\parallel$ records this choice of trivialization. By \eqref{eq:transition functions of 4d htBF fields},
\begin{equation}\label{eq:definition of background connection in transported trivialization}
\A^{\mrm{cl},\parallel}\coloneqq k^{-1}\A^{\mrm{cl}}k+k^{-1}\rd_{\mrm{HT}}k.
\end{equation}
We write $\F^{\mrm{cl},\parallel}$ for the partial curvature computed from this representative. Taking the components along $\Sigma$ and using \eqref{eq:surface differential equation for transported principal frame in full 4d htBF theory} gives
\begin{equation}\label{eq:vanishing surface connection coefficients in parallel trivialization}
\A_\mu^{\mrm{cl},\parallel}=k^{-1}\A_\mu^{\mrm{cl}}k+k^{-1}\partial_\mu k=0,\qquad \mu\in\{x,y\}.
\end{equation}
By \eqref{eq:vanishing surface connection coefficients in parallel trivialization}, $\A_x^{\mrm{cl},\parallel}$ and $\A_y^{\mrm{cl},\parallel}$ vanish identically. Consequently,
\begin{equation}\label{eq:mixed curvature equations in parallel trivialization}
0=\F_{\mu\bz}^{\mrm{cl},\parallel}=\partial_\mu\A_{\bz}^{\mrm{cl},\parallel}-\partial_{\bz}\A_\mu^{\mrm{cl},\parallel}+[\A_\mu^{\mrm{cl},\parallel},\A_{\bz}^{\mrm{cl},\parallel}]=\partial_\mu\A_{\bz}^{\mrm{cl},\parallel},\qquad \mu\in\{x,y\}.
\end{equation}
Thus, $\partial_x\A_{\bz}^{\mrm{cl},\parallel}=\partial_y\A_{\bz}^{\mrm{cl},\parallel}=0$. For each fixed $z\in C$, the coefficient $\A_{\bz}^{\mrm{cl},\parallel}$ is therefore constant on the connected region $U$:
\begin{equation}\label{eq:surface independence of antiholomorphic connection in parallel trivialization}
\A_{\bz}^{\mrm{cl},\parallel}(\sigma,z,\bz)=\A_{\bz}^{\mrm{cl},\parallel}(\sigma_0,z,\bz).
\end{equation}

\smallskip For any finite-dimensional holomorphic representation $\rho:G\to\mrm{GL}(V)$, let $E_\sigma=P_\sigma\times_GV$. The maps in \eqref{eq:principal bundle identification by flat surface transport in full 4d htBF theory} induce
\begin{equation}\label{eq:associated bundle identification by flat surface transport}
T_\sigma:E_{\sigma_0}\longrightarrow E_\sigma,\qquad T_{\sigma,z}[p,v]\coloneqq[\tau_{\sigma,z}(p),v].
\end{equation}
As a result of \eqref{eq:surface independence of antiholomorphic connection in parallel trivialization}, the Dolbeault operators \eqref{eq:holomorphic structure on associated bundles} in the source and transported frames, i.e. at $\sigma_0$ and $\sigma$, respectively, have the same local expression, namely $\bar\partial_C+\rho_*(\A_{\bz}^{\mrm{cl},\parallel}(\sigma_0,z,\bz))\rd\bz$. Hence
\begin{equation}\label{eq:Dolbeault intertwining by surface parallel transport in full 4d htBF theory}
\bar\partial_{E_\sigma}T_\sigma u=T_\sigma\bar\partial_{E_{\sigma_0}}u,\qquad u\in\Omega^0(C,E_{\sigma_0}).
\end{equation}
Here, $T_\sigma$ acts on bundle-valued forms by leaving the differential-form factor unchanged. This identity makes $T_\sigma$ a holomorphic bundle isomorphism as it intertwines the Dolbeault operators and, as such, the holomorphic structures. Equality of the antiholomorphic connection coefficients likewise shows that the isomorphisms between $P_{\sigma_0}$ and $P_\sigma$ are holomorphic.

\smallskip Finally, a smooth family of sections of $E_\sigma$ can be written as $v_\sigma=T_\sigma u_\sigma$, where every $u_\sigma$ is a section of the fixed bundle $E_{\sigma_0}$. The derivative $\partial_\mu u_\sigma$ differentiates its coefficients in a frame of $E_{\sigma_0}$ independent of $\sigma$. Let $\nabla_{\mu,\rho}^{\mrm{cl}}$ denote the associated covariant derivative, locally represented by $\partial_\mu+\rho_*(\A_\mu^{\mrm{cl}})$. In local frames, with the source frame independent of $\sigma$, parallel transport gives
\begin{equation}\label{eq:parallel transport equation for associated bundle identification in full 4d htBF theory}
\partial_\mu T_\sigma+\rho_*(\A_\mu^{\mrm{cl}})T_\sigma=0,\qquad \mu\in\{x,y\}.
\end{equation}
The product rule therefore yields
\begin{equation}\label{eq:ordinary surface derivatives under parallel identification in full 4d htBF theory}
\nabla_{\mu,\rho}^{\mrm{cl}}\left(T_\sigma u_\sigma\right)=\left(\partial_\mu T_\sigma+\rho_*(\A_\mu^{\mrm{cl}})T_\sigma\right)u_\sigma+T_\sigma\partial_\mu u_\sigma=T_\sigma\partial_\mu u_\sigma.
\end{equation}
We thus end up with two conclusions: (1) the identifications preserve the Dolbeault operators, as encoded in \eqref{eq:Dolbeault intertwining by surface parallel transport in full 4d htBF theory}, and (2) the covariant differentiation along $U$ is the ordinary differentiation of sections of the fixed bundle as implied by \eqref{eq:ordinary surface derivatives under parallel identification in full 4d htBF theory}.

\smallskip When $\Sigma=\mbb R^2$, we may take $U=\mbb R^2$, so these identifications hold globally along $\Sigma$. The reference holomorphic bundle over $C$ may remain nontrivial.

\paragraph{Removing the Coadjoint-Valued Background.}\label{par:reduction to a zero coadjoint background in full 4d htBF theory} We determine when a classical background $(\A^{\mrm{cl}},\B^{\mrm{cl}})$ can be transformed to $(\A^{\mrm{cl}},0)$ while keeping the partial connection fixed. The gauge invariance needed to compare the corresponding classical actions was established in \S\ref{sec:field content, the classical action, and gauge transformations}, under \hyperref[par:symmetries of the classical action]{Symmetries of the Classical Action}.

\smallskip Setting both background fields to zero would impose an additional condition on the partial connection. In a global trivialization of $P$, an ordinary gauge transformation followed by a coadjoint-valued shift would have to satisfy
\begin{equation}\label{eq:conditions for transforming both classical background fields to zero in full 4d htBF theory}
0=g\A^{\mrm{cl}}g^{-1}+g\rd_{\mrm{HT}}g^{-1},\qquad 0=\mrm{Ad}_g^*\B^{\mrm{cl}}+\mrm{D}_{(\A^{\mrm{cl}})^g}^*\varrho.
\end{equation}
The first equation requires the partial connection to be pure gauge. When it holds, the covariant differential in the second equation becomes $\rd_{\mrm{HT}}$. Such a global trivialization and gauge transformation need not exist. Ordinary gauge transformations preserve the holomorphic isomorphism class of each $P_\sigma$ and the conjugacy classes of holonomy along closed curves in $\Sigma$ at fixed $z\in C$. A holomorphically nontrivial $P_\sigma$, or nontrivial holonomy along $\Sigma$, therefore prevents a single global trivialization in which $\A^{\mrm{cl}}=0$.

\smallskip We consequently keep $\A^{\mrm{cl}}$ fixed and ask whether a coadjoint-valued shift can remove $\B^{\mrm{cl}}$. By \eqref{eq:finite coadjoint valued gauge shift}, its parameter must satisfy
\begin{equation}\label{eq:equation for removing the full coadjoint background of 4d htBF theory}
\B^{\mrm{cl}}+\mrm{D}_{\A^{\mrm{cl}}}^*\varrho_0=0.
\end{equation}
The subscript $0$ indicates that this parameter sends the coadjoint background to zero.

\smallskip For $\Sigma=\mbb R^2$, the bundle identifications \eqref{eq:associated bundle identification by flat surface transport} hold globally along $\Sigma$.\footnote{The solvability criterion below also holds over a simply connected region $U\subset\Sigma$, with a reference point $\sigma_0\in U$ in place of $0$. This extension is explained in Appendix~\S\ref{sec:sufficient conditions for removing B^cl}, under \hyperref[par:physical equivalence of perturbative expansions about coadjoint shifted backgrounds]{Physical Equivalence of Perturbative Expansions}.} With reference point $\sigma_0=0$, they identify the adjoint bundles with $E\coloneqq\g_{P_0}$ and the coadjoint bundles with $E^*$. Covariant differentiation along $\mbb R^2$ becomes ordinary differentiation by \eqref{eq:ordinary surface derivatives under parallel identification in full 4d htBF theory}. Writing $\varrho_0=\varrho_{0,z}\rd z$ locally, \eqref{eq:equation for removing the full coadjoint background of 4d htBF theory} becomes
\begin{equation}\label{eq:component equations for removing the full coadjoint background of 4d htBF theory}
\partial_x\varrho_{0,z}=-\B_{xz}^{\mrm{cl}},\qquad \partial_y\varrho_{0,z}=-\B_{yz}^{\mrm{cl}},\qquad \mrm{D}_{\bz}^*\varrho_{0,z}=\B_{z\bz}^{\mrm{cl}}.
\end{equation}
The sign in the last equation follows from \eqref{eq:component coadjoint valued gauge shifts}. The first two equations are compatible because $\partial_x\B_{yz}^{\mrm{cl}}-\partial_y\B_{xz}^{\mrm{cl}}=0$. Solving them globally on $\mbb R^2$ leaves the third condition on the component with both legs on $C$. Let $\iota_0:C\hookrightarrow\mbb R^2\times C$ denote the inclusion at $\sigma=0$. For unrestricted smooth parameters, the necessary and sufficient condition for solving \eqref{eq:equation for removing the full coadjoint background of 4d htBF theory} is the existence of a globally defined form $u$ satisfying
\begin{equation}\label{eq:Dolbeault equation for the reference curve component of the full coadjoint background}
\bar\partial_{E^*}u=\iota_0^*\B^{\mrm{cl}},\qquad u\in\Omega^{(1,0)}(C,E^*).
\end{equation}
Here, $\iota_0^*\B^{\mrm{cl}}=\B_{z\bz}^{\mrm{cl}}(0,z,\bz)\rd z\wedge\rd\bz$ in local coordinates. Necessity follows by taking $u=-\varrho_0(0)$. The converse is proved by the explicit construction in Appendix~\S\ref{sec:sufficient conditions for removing B^cl}, under \hyperref[par:explicit coadjoint background removal on R2 in full 4d htBF theory]{Removing the Coadjoint-Valued Background on $\mbb R^2$}.

\smallskip The same conclusion can be stated in a more systematic form. \eqref{eq:Dolbeault equation for the reference curve component of the full coadjoint background} asks whether the particular form $\iota_0^*\B^{\mrm{cl}}\in\Omega^{(1,1)}(C,E^*)$ can be written as $\bar\partial_{E^*}u$ for a globally defined smooth form $u\in\Omega^{(1,0)}(C,E^*)$. Its solvability is therefore a question about the image of $\bar\partial_{E^*}$. Since $C$ has complex dimension one, every $E^*$-valued $(1,1)$-form is $\bar\partial_{E^*}$-closed. The corresponding Dolbeault cohomology group is consequently
\begin{equation}\label{eq:Dolbeault obstruction space for removing the full coadjoint background}
H_{\bar\partial}^{1,1}(C,E^*)\coloneqq\frac{\Omega^{(1,1)}(C,E^*)}{\bar\partial_{E^*}\Omega^{(1,0)}(C,E^*)}.
\end{equation}
By the definition of this quotient, the class $[\iota_0^*\B^{\mrm{cl}}]$ vanishes precisely when $\iota_0^*\B^{\mrm{cl}}$ belongs to the denominator, that is, precisely when the required global form $u$ exists. For compact $C$, the Dolbeault isomorphism identifies this quotient with the first sheaf cohomology group of $K_C\otimes E^*$ \cite[Ch.~V, Sec.~11, Eq.~(11.7)]{Demailly201206}. Serre duality identifies that group with the complex-linear dual of $H^0(C,E)$ \cite[Ch.~VI, Sec.~7, Thm.~7.3]{Demailly201206}:
\begin{equation}\label{eq:Serre duality for the curve obstruction to eliminating the full coadjoint background}
H_{\bar\partial}^{1,1}(C,E^*)\simeq H^1(C,K_C\otimes E^*)\simeq H^0(C,E)^*.
\end{equation}
Here $H^0(C,E)$ is the space of global holomorphic sections of $E$. The bundle appearing in Serre duality is $E$ because
\begin{equation}\label{eq:bundle identification in Serre duality for coadjoint background removal}
K_C\otimes(K_C\otimes E^*)^*\simeq E.
\end{equation} 
If $H^0(C,E)=0$, the group \eqref{eq:Dolbeault obstruction space for removing the full coadjoint background} is zero. Every smooth $E^*$-valued $(1,1)$-form is then a Dolbeault derivative, including $\iota_0^*\B^{\mrm{cl}}$. Thus, \eqref{eq:Dolbeault equation for the reference curve component of the full coadjoint background} has a solution for every smooth classical coadjoint background. This is a sufficient condition on the holomorphic bundle. It is not necessary for a particular background: even when $H^0(C,E)\ne0$, the particular class $[\iota_0^*\B^{\mrm{cl}}]$ may vanish.

\smallskip We can state another sufficient condition for which \eqref{eq:Dolbeault equation for the reference curve component of the full coadjoint background} has a solution: When $\B^{\mrm{cl}}$ vanishes outside $U_c\times C$ for a compact subset $U_c\subset\mbb R^2$, \eqref{eq:Dolbeault equation for the reference curve component of the full coadjoint background} has a smooth global solution. We prove this by constructing a form $u\in\Omega^{(1,0)}(C,E^*)$ satisfying $\bar\partial_{E^*}u=\iota_0^*\B^{\mrm{cl}}$. The isomorphisms \eqref{eq:associated bundle identification by flat surface transport}, applied to the coadjoint representation, express the coefficients of $\B^{\mrm{cl}}$ as forms with values in the fixed holomorphic bundle $E^*$. Covariant differentiation along $\mbb R^2$ then becomes ordinary differentiation, by \eqref{eq:ordinary surface derivatives under parallel identification in full 4d htBF theory}. Consequently, the equations involving $\B^{\mrm{cl}}$ in \eqref{eq:classical equations of motion of 4d htbf theory} give
\begin{equation}\label{eq:surface variation of curve component in Dolbeault obstruction to coadjoint background removal}
\partial_\mu\left(\iota_\sigma^*\B^{\mrm{cl}}\right)=\bar\partial_{E^*}\left(\B_{\mu z}^{\mrm{cl}}(\sigma)\rd z\right),\qquad \mu\in\{x,y\}.
\end{equation}
Here, $\B_{\mu z}^{\mrm{cl}}(\sigma)\rd z$ is an $E^*$-valued $(1,0)$-form on $C$, whereas $\iota_\sigma^*\B^{\mrm{cl}}$ is an $E^*$-valued $(1,1)$-form.

\smallskip For a point $\sigma_*\in\mbb R^2\setminus U_c$, the support condition gives $\iota_{\sigma_*}^*\B^{\mrm{cl}}=0$. The straight path $\gamma(t)=(1-t)\sigma_*$, with $0\leq t\leq1$, joins $\sigma_*$ to $0$. Integrating the $(1,0)$-forms along this path defines
\begin{equation}\label{eq:smooth solution for restricted coadjoint background from compact surface support}
u\coloneqq\bigintsss_0^1\left(\sum_{\mu=x,y}\dot\gamma^\mu(t)\B_{\mu z}^{\mrm{cl}}(\gamma(t))\rd z\right)\rd t.
\end{equation}
This is a globally defined smooth form on $C$, since the integrand is a smooth family of forms with values in the same bundle $E^*$. The operator $\bar\partial_{E^*}$ is independent of $t$, so \eqref{eq:surface variation of curve component in Dolbeault obstruction to coadjoint background removal} and the chain rule give
\begin{eqaligned}
\bar\partial_{E^*}u&=\bigintsss_0^1\sum_{\mu=x,y}\dot\gamma^\mu(t)\bar\partial_{E^*}\left(\B_{\mu z}^{\mrm{cl}}(\gamma(t))\rd z\right)\rd t
\\
&=\bigintsss_0^1\frac{\rd}{\rd t}\left(\iota_{\gamma(t)}^*\B^{\mrm{cl}}\right)\rd t
\\
&=\iota_0^*\B^{\mrm{cl}}-\iota_{\sigma_*}^*\B^{\mrm{cl}}=\iota_0^*\B^{\mrm{cl}}.
\end{eqaligned}
Thus, compact support of the classical background in the $\Sigma$ directions ensures that \eqref{eq:Dolbeault equation for the reference curve component of the full coadjoint background} has a solution, without requiring $H^0(C,E)=0$.

\smallskip Appendix~\S\ref{sec:sufficient conditions for removing B^cl}, under \hyperref[par:the case of compactly-supported Bcl]{The Case of Compactly-Supported $\B^{\mrm{cl}}$}, constructs a smooth coadjoint shift parameter $\varrho_{0,c}$ satisfying $\mrm{D}_{\A^{\mrm{cl}}}^*\varrho_{0,c}=-\B^{\mrm{cl}}$. The corresponding transformation leaves $\A^{\mrm{cl}}$ fixed and sends $\B^{\mrm{cl}}$ to zero. Formula \eqref{eq:compactly supported parameter removing the full coadjoint background on R2} also shows that $\varrho_{0,c}$ vanishes outside a sufficiently large disk in $\mbb R^2$, so the parameter itself has compact support in the $\Sigma$ directions.

\paragraph{Role of Stable Holomorphic Principal Bundles.}\label{par:role of stable holomorphic principal bundles in full 4d htBF theory} We now explain how stability provides a sufficient condition for removing the coadjoint background. The preceding argument shows that, for compact $C$, the vanishing of $H^0(C,E)$ guarantees solvability of \eqref{eq:Dolbeault equation for the reference curve component of the full coadjoint background}. Stability of the holomorphic principal bundle gives a geometric condition under which this vanishing holds. 

\smallskip The bundle $P_0=\iota_0^*P$ carries the holomorphic structure determined by $\A_{\bz}^{\mrm{cl}}$, and $E=\g_{P_0}$ is its holomorphic adjoint bundle. The induced holomorphic structures are specified by \eqref{eq:induced Dolbeault operator on principal bundle} and \eqref{eq:holomorphic structure on adjoint and coadjoint bundles}. The definitions of holomorphic principal and vector bundles and of stability are recalled in Appendix~\S\ref{sec:holomorphic structures and stability of principal bundles on C}, under \hyperref[par:holomorphic principal and vector bundles on C]{Holomorphic Principal and Vector Bundles} and \hyperref[par:stability of holomorphic principal bundles on C]{Stability of Holomorphic Principal Bundles}, respectively. For the stable bundle $P_0$ and semisimple structure group $G$, the vanishing in \eqref{eq:vanishing of holomorphic adjoint sections for stable semisimple backgrounds} applies to $E=\g_{P_0}$.

\smallskip By \eqref{eq:Serre duality for the curve obstruction to eliminating the full coadjoint background}, the group $H_{\bar\partial}^{1,1}(C,E^*)$ then vanishes. Consequently, \eqref{eq:Dolbeault equation for the reference curve component of the full coadjoint background} has a global smooth solution for every smooth classical coadjoint background. The two Serre-dual Dolbeault sequences in \eqref{eq:H1SES} also explain how to fix the choice of $u$. Any two solutions differ by a holomorphic section of $K_C\otimes E^*$. Choose $(0,1)$-form representatives of $H^1(C,E)$ by splitting the first sequence. Over a regularly stable family, these representatives can be chosen as in \S\ref{sec:dolbeault_rmat_construction}, under \hyperref[subsubsec:familySzego]{Splitting in Families}. By Serre duality, the integrated pairing between the chosen representatives and $H^0(C,K_C\otimes E^*)$ is perfect. There is therefore a unique solution $u$ whose integrated pairing with every chosen representative vanishes. On $\Sigma=\mbb R^2$, the parameter constructed in \eqref{eq:explicit shift removing the full coadjoint background on R2} sends $\B^{\mrm{cl}}$ to zero while keeping $\A^{\mrm{cl}}$ fixed. Whenever this shift satisfies the prescribed boundary conditions and the action is invariant as in \eqref{eq:coadjoint shift invariance of full classical 4d htBF action}, we may use $(\A^{\mrm{cl}},0)$ for the subsequent perturbative expansion.

\smallskip Stability is sufficient for this conclusion. For unrestricted smooth shift parameters on $\mbb R^2$, \eqref{eq:Dolbeault equation for the reference curve component of the full coadjoint background} is the necessary and sufficient condition whether or not $P_0$ is stable. Compact support of $\B^{\mrm{cl}}$ in the $\Sigma$ directions also suffices: \eqref{eq:compactly supported parameter removing the full coadjoint background on R2} gives a parameter with compact support in those directions, without requiring stability. The existence of stable principal bundles depends on the structure group and the topological type of the bundle. The restrictions when $C$ is an elliptic curve are discussed in Appendix~\S\ref{sec:holomorphic structures and stability of principal bundles on C}, Remark~\ref{rmk:genus one restrictions on stable classical backgrounds of 4d htBF theory}.

\subsection{Quadratic Action and Gauge Fixing Conditions}\label{sec:quadratic action, gauge fixing and propagator}

In this section, we derive the quadratic action of the theory, which is required in writing down the propagator of the theory in \S\ref{sec:kinetic operator and propagator}. For this purpose, we first specify the classical background and compute the quadratic action by expanding around that background. We then impose gauge conditions and use the Dolbeault decomposition on $C$ to separate the harmonic modes before inverting the quadratic operator.

\paragraph{Choice of Classical Background.}\label{par:choice of classical background for the quadratic action} We work on $M=\Sigma\times C$ with $\Sigma=\mbb R^2$ and $C$ compact and connected. We hold fixed the smooth principal $G$-bundle $P\to M$. Its restriction to $\{0\}\times C$ is the bundle $P_0=\iota_0^*P\to C$, where $\iota_0(z)=(0,z)$. For a classical solution $(\A^{\mrm{cl}},\B^{\mrm{cl}})$, the restricted partial connection $\iota_0^*\A^{\mrm{cl}}$ determines the holomorphic structure on $P_0$ through \eqref{eq:induced Dolbeault operator on principal bundle}. We consider backgrounds for which $P_0$ is stable, and write $E=\g_{P_0}$ for its holomorphic adjoint bundle. Since $G$ is semisimple, stability gives $H^0(C,E)=0$ by \eqref{eq:vanishing of holomorphic adjoint sections for stable semisimple backgrounds}. The Serre duality isomorphism \eqref{eq:Serre duality for the curve obstruction to eliminating the full coadjoint background} then gives $H^1(C,K_C\otimes E^*)=0$. It follows that \eqref{eq:Dolbeault equation for the reference curve component of the full coadjoint background} has a global smooth solution on $C$. The parameter constructed in \eqref{eq:explicit shift removing the full coadjoint background on R2} therefore defines a smooth coadjoint shift sending $(\A^{\mrm{cl}},\B^{\mrm{cl}})$ to $(\A^{\mrm{cl}},0)$.

\smallskip To compare the expansions about these two backgrounds, the shift and its inverse must preserve the prescribed support and boundary conditions, and the boundary term in \eqref{eq:boundary term under coadjoint valued gauge shifts} must vanish for all allowed configurations, including those that do not satisfy the classical equations of motion. Under these conditions, the gauge invariance \eqref{eq:coadjoint shift invariance of full classical 4d htBF action} identifies the two expansions under the same background, and they lead to physically equivalent theories, as explained in Appendix \ref{sec:sufficient conditions for removing B^cl}, under \hyperref[par:physical equivalence of perturbative expansions about coadjoint shifted backgrounds]{Physical Equivalence of Perturbative Expansions}. We therefore use $(\A^{\mrm{cl}},0)$ as the background for the calculation below.

\paragraph{Quadratic Action.}\label{par:quadratic classical action before gauge fixing} We compute the part of the classical action of degree two in the fluctuations about $(\A^{\mrm{cl}},0)$. We denote the fluctuations around $(\A^{\mrm{cl}},0)$ as $(\A',\B')$. We hold fixed the smooth principal $G$-bundle $P\to M$ introduced in \S\ref{sec:field content, the classical action, and gauge transformations}. The field $\A$ and its background value $\A^{\mrm{cl}}$ are partial connections on this same bundle. In a common local trivialization, the fluctuation is $\A'\coloneqq\A-\A^{\mrm{cl}}$. Under a change of trivialization by a group-valued element $k$, the transition law \eqref{eq:transition functions of 4d htBF fields} gives
\begin{equation}\label{eq:transition law for the connection fluctuation}
\left(k^{-1}\A k+k^{-1}\rd_{\mrm{HT}}k\right)-\left(k^{-1}\A^{\mrm{cl}}k+k^{-1}\rd_{\mrm{HT}}k\right)=k^{-1}\A'k.
\end{equation}
Hence, $A'$ is a global $\g_P$-valued one-form with components along $\Sigma$ and of type $(0,1)$ along $C$. The fluctuation $\B'$ is a coadjoint-valued two-form of the same type as $\B$. For a real parameter $t$, the fields can be expanded around the background $(\A^{\mrm{cl}},0)$ as 
\begin{equation}\label{eq:fluctuations at zero coadjoint background}
\A(t)\coloneqq\A^{\mrm{cl}}+t\A',\qquad \B(t)\coloneqq t\B'.
\end{equation}
The definition of the partial curvature in \eqref{eq:partial curvature of 4d htBF theory} gives
\begin{equation}\label{eq:partial curvature expansion about a classical background}
\F_{\A(t)}=\F_{\A^{\mrm{cl}}}+t\mrm{D}_{\A^{\mrm{cl}}}\A'+\frac{t^2}{2}[\A'\wedge\A'].
\end{equation}
Here $\mrm{D}_{\A^{\mrm{cl}}}\A'=\rd_{\mrm{HT}}\A'+[\A^{\mrm{cl}}\wedge\A']$. The curvature $\F_{\A^{\mrm{cl}}}$ of the background connection vanishes by \eqref{eq:classical equations of motion of 4d htbf theory}, so substitution \eqref{eq:fluctuations at zero coadjoint background} into \eqref{eq:classical action of 4d htBF theory} yields
\begin{equation}\label{eq:classical action expansion at zero coadjoint background}
S_{\mrm{htBF}_4}[\A(t),\B(t)]=\frac{1}{2\pi}\bigintsss_M\left[t^2\left\langle\B',\mrm{D}_{\A^{\mrm{cl}}}\A'\right\rangle+\frac{t^3}{2}\left\langle\B',[\A'\wedge\A']\right\rangle\right].
\end{equation}
The coefficient of $t^2$ is the quadratic action:
\begin{equation}\label{eq:quadratic classical action at zero coadjoint background}
S_{(\A^{\mrm{cl}},0)}^{(2)}[\A',\B']\coloneqq\frac{1}{2\pi}\bigintsss_M\left\langle\B',\mrm{D}_{\A^{\mrm{cl}}}\A'\right\rangle.
\end{equation}
The pairing in the integrand combines the exterior product of the forms with evaluation of the coadjoint-valued coefficients on the adjoint coefficients.

\smallskip The bundle identifications \eqref{eq:associated bundle identification by flat surface transport} express the two fluctuations in the fixed bundles $E$ and $E^*$ over $C$. In a local holomorphic coordinate $z$ on $C$, the fluctuations are
\begin{eqaligned}\label{eq:local fluctuation components for the quadratic action}
\A'&=\A'_x\rd x+\A'_y\rd y+\A'_{\bz}\rd\bz,
\\
\B'&=\B'_{xz}\rd x\wedge\rd z+\B'_{yz}\rd y\wedge\rd z+\B'_{z\bz}\rd z\wedge\rd\bz.
\end{eqaligned}
In the frames obtained by parallel transport, covariant differentiation along $\Sigma$ is ordinary differentiation by \eqref{eq:ordinary surface derivatives under parallel identification in full 4d htBF theory}. The differential along $C$ is the Dolbeault operator $\bar\partial_E$, independent of $(x,y)$ by \eqref{eq:Dolbeault intertwining by surface parallel transport in full 4d htBF theory}. For a local section $v$ of $E$, we write $\bar\partial_Ev=(\mrm{D}_{\bz}v)\rd\bz$. The components of the linearized curvature are then
\begin{eqaligned}\label{eq:linearized partial curvature components in parallel trivialization}
\left(\mrm{D}_{\A^{\mrm{cl}}}\A'\right)_{xy}&=\partial_x\A'_y-\partial_y\A'_x,
\\
\left(\mrm{D}_{\A^{\mrm{cl}}}\A'\right)_{\mu\bz}&=\partial_\mu\A'_{\bz}-\mrm{D}_{\bz}\A'_\mu,\qquad \mu\in\{x,y\}.
\end{eqaligned}
In an arbitrary local trivialization, the commutator terms in the $xy$ component of $\mrm{D}_{\A^{\mrm{cl}}}\A'$ are $[\A_x^{\mrm{cl}},\A'_y]+[\A'_x,\A_y^{\mrm{cl}}]$. Both vanish in the parallel trivialization by \eqref{eq:vanishing surface connection coefficients in parallel trivialization}. In the $\mu\bz$ component, the term $[\A'_\mu,\A_{\bz}^{\mrm{cl},\parallel}]$ is included in $-\mrm{D}_{\bz}\A'_\mu=-\partial_{\bz}\A'_\mu-[\A_{\bz}^{\mrm{cl},\parallel},\A'_\mu]$. The commutator $[\A'_x,\A'_y]$ belongs to the coefficient of $t^2$ in the curvature expansion \eqref{eq:partial curvature expansion about a classical background}. Since $\B(t)=t\B'$ by \eqref{eq:fluctuations at zero coadjoint background}, it contributes to the cubic interaction in the action.

\smallskip The integrand in \eqref{eq:quadratic classical action at zero coadjoint background} is
\begin{eqaligned}\label{eq:quadratic classical action integrand in components}
\left\langle\B',\mrm{D}_{\A^{\mrm{cl}}}\A'\right\rangle
&=\left\langle\B'_{z\bz},\partial_x\A'_y-\partial_y\A'_x\right\rangle\nu
\\
&\quad+\left\langle\B'_{yz},\partial_x\A'_{\bz}-\mrm{D}_{\bz}\A'_x\right\rangle\nu
\\
&\quad-\left\langle\B'_{xz},\partial_y\A'_{\bz}-\mrm{D}_{\bz}\A'_y\right\rangle\nu,
\end{eqaligned}
where $\nu$ is defined in \eqref{eq:volume form on Sigma x C}. Each bracket on the right is evaluation between coadjoint and adjoint coefficients of the corresponding forms. The sign of the last term follows from $\rd x\wedge\rd z\wedge\rd y\wedge\rd\bz=-\nu$, whereas the exterior products in the first two terms give $+\nu$. In particular, the fluctuation $\B'_{z\bz}$ is retained and pairs with the $(x,y)$-component of the linearized curvature.

\paragraph{Gauge-Fixing Conditions.}\label{par:gauge fixing of the quadratic action} The next ingredient we need is the propagator of the theory in our chosen background $(\A^{\mrm{cl}},0)$. Since we are dealing with a gauge theory, we need to impose appropriate gauge conditions to ensure we end up with the correct propagator. For this calculation, we impose the following gauge conditions
\begin{equation}\label{eq:gauge conditions on antiholomorphic connection and coadjoint fluctuation}
\bar\partial_E^*\left(\A'_{\bz}\rd\bz\right)=0,\qquad \iota_\sigma^*\B'=0,\qquad \sigma\in\Sigma.
\end{equation}
Here, $\bar\partial_E^*$ is the formal adjoint of the Dolbeault operator whose explicit form is given in \eqref{eq:Hodge star expression for formal adjoint of Dolbeault operator on C}, where the metrics on $C$ and $E$ held fixed along $\Sigma$ in the identification \eqref{eq:associated bundle identification by flat surface transport}. 

\begin{rmk}[Gauge Fixing for the Coadjoint Field]\label{rmk:gauge condition for the coadjoint fluctuation}
The coadjoint shifts \eqref{eq:finite coadjoint valued gauge shift} preserve the action off shell by \eqref{eq:coadjoint shift invariance of full classical 4d htBF action} and leave $\A$ fixed. The condition on $\A'$ in \eqref{eq:gauge conditions on antiholomorphic connection and coadjoint fluctuation} therefore leaves these shifts unrestricted. The second condition, $\iota_\sigma^*\B'=0$, uses the freedom to shift the restriction of $\B'$ to $C$.

\smallskip Write $\F'\coloneqq\mrm{D}_{\A^{\mrm{cl}}}\A'$ for the linearized curvature. By \eqref{eq:quadratic classical action integrand in components}, variation of $\B'_{xz}$ and $\B'_{yz}$ on this gauge slice gives $\F'_{y\bz}=\F'_{x\bz}=0$, so $\F'=\F'_{xy}\rd x\wedge\rd y$. Linearizing the Bianchi identity \eqref{eq:partial Bianchi identity from the connection commutator in full 4d htBF theory} at the flat background then gives, in the parallel identification,
\begin{equation}\label{eq:remaining curvature constraint from the linearized Bianchi identity}
0=\mrm{D}_{\A^{\mrm{cl}}}\F'=\rd x\wedge\rd y\wedge\bar\partial_E\F'_{xy}.
\end{equation}
Thus, $\F'_{xy}$ is a holomorphic section of $E$ on each slice and vanishes by \eqref{eq:vanishing of holomorphic adjoint sections for stable semisimple backgrounds}. This recovers the equation imposed by $\B'_{z\bz}$ before gauge fixing.
\qed
\end{rmk}

 We next determine the residual gauge transformations, i.e. those that preserve the gauge conditions in \eqref{eq:gauge conditions on antiholomorphic connection and coadjoint fluctuation}. If we take $g=\exp(-t\lambda)$ in \eqref{eq:gauge transformations of A and B}, then infinitesimal ordinary and coadjoint-valued gauge transformations add $\bar\partial_E\lambda$ to $\A'_{\bz}\rd\bz$ and $\bar\partial_{E^*}\varrho$ to $\iota_\sigma^*\B'$. The ordinary gauge transformation reaches the first condition by solving $\bar\partial_E^*\bar\partial_E\lambda=-\bar\partial_E^*(\A'_{\bz}\rd\bz)$. The degree-zero Dolbeault Laplacian is invertible because its kernel is $H^0(C,E)=0$, by \eqref{eq:vanishing of holomorphic adjoint sections for stable semisimple backgrounds}. The coadjoint shift reaches the second condition by solving $\bar\partial_{E^*}\varrho=-\iota_\sigma^*\B'$, which is possible by \eqref{eq:Serre duality for the curve obstruction to eliminating the full coadjoint background}. Both equations are solved on $C$ at each $\sigma$, so the parameters can be chosen with compact support along $\Sigma$ whenever the fluctuations have that support.

\subsection{Kinetic Operator and Propagator}\label{sec:kinetic operator and propagator}

At the background $(\A^{\mrm{cl}},0)$, the quadratic action \eqref{eq:quadratic classical action at zero coadjoint background} pairs $\B'$ with the image of $\A'$ under the kinetic operator
\begin{equation}\label{eq:kinetic operator in parallel identification}
\frac{1}{2\pi}\mrm{D}_{\A^{\mrm{cl}}}=\frac{1}{2\pi}\left(\rd_\Sigma+\bar\partial_E\right).
\end{equation}
The second expression follows from the identification: \eqref{eq:ordinary surface derivatives under parallel identification in full 4d htBF theory} gives the ordinary derivatives along $\Sigma$, and \eqref{eq:Dolbeault intertwining by surface parallel transport in full 4d htBF theory} gives the fixed Dolbeault operator on $C$. We use Gaussian integration by parts with the oscillatory weight $\exp(\im S^{(2)}/\hbar)$.

\begin{rmk}[Gaussian Integration by Parts]\label{rmk:Gaussian integration by parts and the free propagator}
Consider a theory described by a collection of bosonic fields. They are collected into a section $\phi$ of a vector bundle $V\to M$. The quadratic action is
\begin{equation}\label{eq:component quadratic action for Gaussian integration by parts}
S^{(2)}[\phi]=\frac{1}{2}\bigintsss_M\left\langle\mrm{D}\phi,\phi\right\rangle,
\end{equation}
where $\mrm{D}\phi$ takes values in $V^*$ tensored with top forms. For a field that is a bundle-valued form, the pairing uses bundle evaluation and the wedge product with a form of complementary degree. The symmetry of the Hessian gives $\delta S^{(2)}/\delta\phi=\mrm{D}\phi$.

\smallskip For $\mbs{x},\mbs{x}'\in M$, Gaussian integration by parts gives
\begin{equation}\label{eq:Stokes theorem for path integrals}
\bigintsss\mcal D\phi\,\frac{\delta}{\delta\phi(\mbs{x})}\left(\phi(\mbs{x}')\exp\left(\frac{\im}{\hbar}S^{(2)}[\phi]\right)\right)=0.
\end{equation}
This is the formal Gaussian identity, read in the sense of distributions. Differentiating $\phi(\mbs{x}')$ gives the identity kernel $\delta(\mbs{x},\mbs{x}')$, while differentiating the weight inserts $(\im/\hbar)(\mrm{D}\phi)(\mbs{x})$. After dividing by the Gaussian normalization, the Green equation is
\begin{equation}\label{eq:Green equation for the free two point function from Gaussian integration by parts}
\mrm{D}_{\mbs{x}}\left\langle\phi(\mbs{x})\,\phi(\mbs{x}')\right\rangle_0=\im\hbar\,\delta(\mbs{x},\mbs{x}').
\end{equation}
Here $\langle\cdot\rangle_0$ denotes the normalized free expectation value, with the bundle indices left free. The delta is the identity kernel on the space on which $\mrm{D}$ is inverted. The two-point function is therefore $\im\hbar$ times the Green kernel of the kinetic operator $\mrm{D}$.\qed
\end{rmk}

\smallskip In \eqref{eq:classical action expansion at zero coadjoint background}, the parameter $t$ records the order in the fluctuations. The change of variables $\A=\A^{\mrm{cl}}+\A'$, $\B=\B'$ is a translation and has unit (formal) Jacobian. The free expectation uses the quadratic term \eqref{eq:quadratic classical action at zero coadjoint background}, and the constant background term cancels in the normalization.

\smallskip Varying $\B'$ at fixed $\A'$ gives
\begin{equation}\label{eq:coadjoint variation of the quadratic action}
\delta_{\B'}S^{(2)}=\frac{1}{2\pi}\bigintsss_M\left\langle\delta\B',\mrm{D}_{\A^{\mrm{cl}}}\A'\right\rangle.
\end{equation}
Applying \eqref{eq:Stokes theorem for path integrals} with the derivative taken with respect to $\B'(\mbs{x})$ and with insertion $\B'(\mbs{x}')$ gives
\begin{equation}\label{eq:Green equation for the connection and coadjoint two point function}
\frac{1}{2\pi}\mrm{D}_{\A^{\mrm{cl}},\mbs{x}}\left\langle\A'(\mbs{x})\wedge\B'(\mbs{x}')\right\rangle_0=\im\hbar\,\delta(\mbs{x},\mbs{x}').
\end{equation}
The Green equation is tested against the allowed $\B'$ variations in the first variable. The distribution $\delta(\mbs{x},\mbs{x}')$ is the identity kernel on the sources paired with those variations, with the gauge conditions and the prescription for zero modes understood. The wedge product acts on the form factors pulled back from the two copies of $M$, with the adjoint and coadjoint bundle indices left free. The propagator is consequently
\begin{equation}\label{eq:propagator as the inverse background covariant differential}
\msf{P}(\mbs{x},\mbs{x}')\coloneqq\left\langle\A'(\mbs{x})\wedge\B'(\mbs{x}')\right\rangle_0=2\pi\im\hbar\left(\mrm{D}_{\A^{\mrm{cl}}}^{-1}\right)(\mbs{x},\mbs{x}'),
\end{equation}
where the inverse denotes the Green operator on the spaces selected by the gauge conditions and also the prescription for zero modes. By \eqref{eq:ordinary surface derivatives under parallel identification in full 4d htBF theory} and \eqref{eq:Dolbeault intertwining by surface parallel transport in full 4d htBF theory}, the operator to invert in the parallel identification is
\begin{equation}\label{eq:background covariant differential to invert for the propagator}
\mrm{D}_{\A^{\mrm{cl}}}=\rd_\Sigma+\bar\partial_E,
\end{equation}
where $\bar\partial_E$ is the Dolbeault operator on the fixed holomorphic adjoint bundle $E=\g_{P_0}$.

\smallskip The quadratic integrand in \eqref{eq:quadratic classical action integrand in components} can be written as
\begin{equation}\label{eq:quadratic classical action integrand in matrix form}
\frac{1}{2\pi}\begin{pmatrix}\B'_{xz}\\\B'_{yz}\\\B'_{z\bz}\end{pmatrix}^{\mrm{t}}\begin{pmatrix}0&\mrm{D}_{\bz}&-\partial_y\\-\mrm{D}_{\bz}&0&\partial_x\\-\partial_y&\partial_x&0\end{pmatrix}\begin{pmatrix}\A'_x\\\A'_y\\\A'_{\bz}\end{pmatrix}\nu.
\end{equation}
Here $\bar\partial_E a=(\mrm{D}_{\bz}a)\rd\bz$, and the row of coadjoint coefficients pairs with the resulting column of adjoint coefficients by bundle evaluation.

\smallskip In the gauge \eqref{eq:gauge conditions on antiholomorphic connection and coadjoint fluctuation}, $\B'_{z\bz}=0$, so the third row drops out of the action. To extract the inverse entries that return $\A'_x$ and $\A'_y$, we multiply each of the first two row outputs by $\rd\bz$ and apply $\bar\partial_E^*$. The terms from the third column vanish, since $\bar\partial_E^*\partial_\mu\left(\A'_{\bz}\rd\bz\right)=\partial_\mu\bar\partial_E^*\left(\A'_{\bz}\rd\bz\right)=0$. The two row outputs after applying $\bar\partial_E^*$ are $\bar\partial_E^*\bar\partial_E\A'_y$ and $-\bar\partial_E^*\bar\partial_E\A'_x$, respectively. Since $H^0(C,E)=0$, the degree-zero Laplacian is invertible. Composing its inverse with $\bar\partial_E^*$ gives $\bar\partial_E^{-1}\coloneqq\left(\bar\partial_E^*\bar\partial_E\right)^{-1}\bar\partial_E^*$. Thus, the inverse of the original block on $\mrm{im}\,\bar\partial_E\oplus\mrm{im}\,\bar\partial_E$ is
\begin{equation}\label{eq:inverse of the kinetic block for connection components along Sigma}
\begin{pmatrix}0&\bar\partial_E\\-\bar\partial_E&0\end{pmatrix}^{-1}=\begin{pmatrix}0&-\bar\partial_E^{-1}\\\bar\partial_E^{-1}&0\end{pmatrix}.
\end{equation}
The formula for $\bar\partial_E^{-1}$ extends this inverse by zero on $\ker\bar\partial_E^*$ in each source component.

\smallskip We write the two insertion points as $\mbs{x}=(\sigma,z)$ and $\mbs{x}'=(\sigma',z')$. Denoting the kernel of $\bar\partial_E^{-1}$ by $\mbf{K}_E(z,z')$, we obtain\footnote{\label{ftn:tensor product of fields in the mixed propagator}In \eqref{eq:factorized propagator for connection components along Sigma}, juxtaposition denotes the tensor product of the two field values in their respective fibers. Explicitly,
\begin{equation*}
\left\langle\A'_\mu(\sigma,z)\,\B'_{\nu z'}(\sigma',z')\rd z'\right\rangle_0
\coloneqq\left\langle\A'_\mu(\sigma,z)\otimes\bigl(\B'_{\nu z'}(\sigma',z')\rd z'\bigr)\right\rangle_0.
\end{equation*}
The two factors belong to $E_z$ and $E_{z'}^*\otimes K_{C,z'}$, respectively. In the calculation crossing lines of \S\ref{sec:classical r matrix from crossing line defects of 4d htBF theory}, consider the contraction with $\A'$ on line $1$ and $\B'$ on line $2$. The factor of the propagator along $C$ is $\mbf{K}_E(p_1,p_2)\in E_{p_1}\otimes(E_{p_2}^*\otimes K_{C,p_2})$. The differentials of the representations carried by lines $1$ and $2$ give the maps $\rho_1^{\A}$ and $\rho_2^{\B}$ on the first and second factors, respectively. Applying these maps gives the endomorphism $(\rho_1^{\A}\otimes\rho_2^{\B})\mbf{K}_E(p_1,p_2)$ appearing in \eqref{eq:classical r matrix from the two mixed contractions of crossing htBF lines}.}
\begin{equation}\label{eq:factorized propagator for connection components along Sigma}
\left(\left\langle\A'_\mu(\sigma,z)\,\B'_{\nu z'}(\sigma',z')\rd z'\right\rangle_0\right)_{\mu,\nu=x,y}=2\pi\im\hbar\,\delta_\Sigma(\sigma,\sigma')\begin{pmatrix}
0&-\mbf{K}_E(z,z')
\\
\mbf{K}_E(z,z')&0
\end{pmatrix}.
\end{equation}
The factor $\delta_\Sigma(\sigma,\sigma')$ is the identity kernel along $\Sigma$, since the inverse in \eqref{eq:inverse of the kinetic block for connection components along Sigma} acts separately at each $\sigma$. It is characterized by 
\begin{equation}\label{eq:defining relation of delta_Sigma}
    \bigintsss_\Sigma\delta_\Sigma(\sigma,\sigma')=1.
\end{equation}
In the real coordinate $\sigma=(x,y)$ and $\sigma'=(x',y')$ on $\Sigma$, it is represented as $\delta_\Sigma(\sigma,\sigma')=\delta(x-x')\delta(y-y')\rd x\wedge\rd y$. 

\subsubsection{Role of the Kernel of the Inverse of the Dolbeault Operator}\label{sec:role of the kernel of the inverse of Dolbeault operator} 

As it is clear from \eqref{eq:factorized propagator for connection components along Sigma}, the propagator of the theory is determined by the kernel of the inverse of the Dolbeault operator $\bar\partial_E$ on $C$. In \S\ref{sec:classical r matrix from crossing line defects of 4d htBF theory}, we use this kernel to compute the order-$\hbar$ crossing coefficient \eqref{eq:classical r matrix from the two mixed contractions of crossing htBF lines}. As such, we now compute the integral kernel $\mbf{K}_E$ of the inverse of the Dolbeault operator $\bar\partial_E$ that enters the propagator in \eqref{eq:factorized propagator for connection components along Sigma}. We use the same convention for trivial and nontrivial bundles: the kernel takes values in $E_z\otimes E_{z'}^*\otimes K_{C,z'}$ and acts by
\begin{equation}\label{eq:action of the Dolbeault kernel on a source}
\left(\bar\partial_E^{-1}\alpha\right)(z)=\bigintsss_C\left\langle \mbf{K}_E(z,z'),\alpha(z')\right\rangle,\qquad \alpha\in\Omega^{(0,1)}(C,E).
\end{equation}
In this pairing, the kernel is wedged before the source, and $E_{z'}^*$ is evaluated on $E_{z'}$. Let $\Pi_E^{(0)}$ and $\Pi_E^{(1)}$ be the $L^2$ orthogonal projections onto $H^0(C,E)$ and the space of harmonic $E$-valued $(0,1)$-forms, respectively. For $q=0,1$, let $\{e_a^{(q)}\}_a$ be an $L^2$-orthonormal basis of the space onto which $\Pi_E^{(q)}$ projects. Write $h_q$ for the pointwise Hermitian product on $E$-valued $(0,q)$-forms, conjugate-linear in its first argument, and $\mrm{vol}_g$ for the volume form of the chosen metric on $C$. The integral kernel of the projection is
\begin{equation}\label{eq:integral kernels of the Dolbeault projections in degrees zero and one}
\Pi_E^{(q)}(z,z')=\sum_a e_a^{(q)}(z)\otimes h_{q,z'}\bigl(e_a^{(q)}(z'),\cdot\bigr)\,\mrm{vol}_g(z'),\qquad q=0,1.
\end{equation}
Pairing the second factor with a form at $z'$ and integrating gives the $L^2$ projection onto the chosen basis. The normalized inverse solves $\bar\partial_E u=\alpha$ for $\alpha\in\mrm{im}\,\bar\partial_E$ with $\Pi_E^{(0)}u=0$, and vanishes on $\ker\bar\partial_E^*$. When $H^0(C,E)=0$, this is the inverse used in \eqref{eq:inverse of the kinetic block for connection components along Sigma}. 

\smallskip The explicit expressions for $\mbf{K}_E(z,z')$ for the case of holomorphically trivial and nontrivial bundles appear in \S\ref{sec:kernel for the case of holomorphically-trivial bundles} and \S\ref{sec:kernel for the case of holomorphically nontrivial bundles}, respectively.

\paragraph{Topological and Holomorphic Triviality.}\label{par:topological and holomorphic triviality of the coefficient bundle} Let us briefly expand on the role of topological and holomorphic triviality in our computations. A holomorphic trivialization of $E$ with a constant Hermitian metric reduces the computation of $\mbf{K}_E$ to the case of the trivial line bundle. A smooth trivialization alone leaves a connection term in $\bar\partial_E$. We therefore give the scalar formula first and then construct the integral kernel for an arbitrary holomorphic vector bundle, whether or not its underlying smooth bundle is trivial.

\smallskip In our theory, $E=\g_{P_0}$ is isomorphic to its holomorphic dual by the invariant Killing form, so $\deg E=\deg E^*=-\deg E$. Thus
\begin{equation}\label{eq:vanishing of the degree of the adjoint bundle associated with P_0}
    \deg E=\deg \g_{P_0}=0,
\end{equation}
and the classification of smooth complex vector bundles on $C$ by rank and degree makes the underlying smooth vector bundle of $E$ trivial \cite[Sec.~6]{AtiyahBott198303}. However, the principal bundle $P_0$ may have a nonzero class in $H^2(C;\pi_1(G))$ \cite[Sec.~6]{AtiyahBott198303}. For the stable backgrounds considered here, \eqref{eq:vanishing of holomorphic adjoint sections for stable semisimple backgrounds} rules out a holomorphic trivialization of the positive-rank bundle $E$. The general construction is therefore the one used for the propagator in both the topologically trivial and the topologically nontrivial sectors of $P_0$.

\begin{rmk}[The Role of the Splitting of the Dolbeault Exact Sequence]\label{rmk:role of the harmonic splitting in the inverse of the Dolbeault operator}
In the following discussion, we would like to determine $\mbf{K}_E(z,z')$, the factor of the propagator \eqref{eq:factorized propagator for connection components along Sigma} along $C$. At each fixed $\sigma\in\Sigma$, the block of the kinetic operator inverted in \eqref{eq:inverse of the kinetic block for connection components along Sigma} maps $(\A'_x,\A'_y)$ to $(\bar\partial_E\A'_y,-\bar\partial_E\A'_x)$. Prescribing the first component to be an $E$-valued $(0,1)$-form $\alpha$ on $C$ gives the equation $\bar\partial_Eu=\alpha$ for $u=\A'_y(\sigma,\cdot)$. Prescribing the second component gives the same equation with $u=-\A'_x(\sigma,\cdot)$ and $\alpha$ the source for that component.

\smallskip By exactness of \eqref{eq:Dolbeault exact sequence for a holomorphic vector bundle on C}, the equation $\bar\partial_Eu=\alpha$ has a solution precisely when $\pi(\alpha)=0$, where $\pi$ sends $\alpha$ to its cohomology class in $H^1(C,E)$. The section $s$ used here is the harmonic choice of the splitting denoted by $\Pi$ in the discussion of \eqref{eq:H1SES}. Its \v{C}ech counterpart is the section $\check{\Pi}$ used with the residue sequence \eqref{eq:SESSzego_cech}. Both splittings choose representatives of the classes in $H^1(C,E)$. Here, $s$ assigns to each class its harmonic representative, as in \eqref{eq:harmonic section of the Dolbeault cohomology projection}, and the projection onto harmonic $(0,1)$-forms is $\Pi_E^{(1)}=s\circ\pi$. Subtracting that representative gives the orthogonal projection of $\alpha$ onto $\mrm{im}\,\bar\partial_E$:
\begin{equation}\label{eq:projection onto the image of the Dolbeault operator from the harmonic splitting}
\left(1-\Pi_E^{(1)}\right)\alpha=\alpha-s\left(\pi(\alpha)\right)\in\mrm{im}\,\bar\partial_E.
\end{equation}
Thus, the integral operator with kernel $\mbf{K}_E$ solves $\bar\partial_Eu=\alpha-s\left(\pi(\alpha)\right)$. For an exact source, the right-hand side is $\alpha$ itself since there is no harmonic part.

\smallskip Solving $\bar\partial_Eu=\alpha$ for an exact source does not require the section $s$ of $\pi$. For a holomorphically nontrivial bundle $E$, there is no global holomorphic frame in which to apply \eqref{eq:prime form formula for the scalar Dolbeault kernel}, the formula for the integral kernel $\mbf{K}_{\mcal O_C}$ on the trivial holomorphic line bundle, to each component separately. In the construction below, we embed $E$ as a holomorphic subbundle of another vector bundle and use the Szeg\H{o} kernel of an auxiliary line bundle to solve the equation in that bundle.

\smallskip Write $j:E\hookrightarrow F$ for the holomorphic inclusion and $q:F\to F/j(E)$ for the quotient map. Let $v$ be the smooth section of $F$ obtained using the Szeg\H{o} kernel, so that $\bar\partial_Fv=j(\alpha)$, where $j$ acts on the bundle factor of $\alpha$. Since $\alpha$ is $\bar\partial_E$-exact, there exists a smooth section $u$ of $E$ with $\bar\partial_Eu=\alpha$. Holomorphicity of $j$ gives $\bar\partial_F\left(v-j(u)\right)=j(\alpha)-j\left(\bar\partial_Eu\right)=0$. Moreover, $q\left(v-j(u)\right)=q(v)$ because $q\left(j(u)\right)=0$. Thus, $v-j(u)$ is a holomorphic lift of the section $q(v)$ of $F/j(E)$ to the bundle $F$. The section $u$ is used only to prove that a holomorphic lift exists; the construction below obtains a lift from the values of $q(v)$ at finitely many points of $C$. For any holomorphic section $h$ of $F$ with $q(h)=q(v)$, the section $v-h$ takes values in $j(E)$ and satisfies $\bar\partial_F(v-h)=j(\alpha)$. The inverse of $j:E\to j(E)$ therefore sends $v-h$ to a solution of $\bar\partial_Eu=\alpha$. The integral kernel for the choice of lift specified below is given by \eqref{eq:integral kernel of the solution for exact E valued sources}.

\smallskip Any two solutions of $\bar\partial_Eu=\alpha$ differ by an element of $H^0(C,E)$, since their difference is annihilated by $\bar\partial_E$. We select the solution orthogonal to $H^0(C,E)$ in $L^2$; the projection $1-\Pi_E^{(0)}$ imposes this condition in \eqref{eq:prime form formula for the Dolbeault kernel of a general bundle} below. For the backgrounds considered here, $P_0$ is a stable holomorphic principal $G$-bundle with $G$ semisimple. Its associated adjoint bundle $E=\g_{P_0}$ satisfies $H^0(C,E)=0$ by \eqref{eq:vanishing of holomorphic adjoint sections for stable semisimple backgrounds}, so there is only one solution for an exact source. When $H^1(C,E)\ne0$, the splitting still determines the extension of the inverse to all smooth sources: the extension vanishes on $s(H^1(C,E))$, while its action on exact sources is independent of $s$.

\smallskip The detailed construction of the kernel is the content of \S\ref{sec:kernel for the case of holomorphically-trivial bundles}, \S\ref{sec:kernel for the case of holomorphically nontrivial bundles}, and Appendix \ref{sec:derivation of the formulas for the kernel of the inverse of the Dolbeault operator}.\qed
\end{rmk}

\subsubsection{Kernel for the Case of Holomorphically Trivial Bundles}\label{sec:kernel for the case of holomorphically-trivial bundles}

The adjoint bundle $E=\g_{P_0}$ of the background used in the propagator calculation satisfies $H^0(C,E)=0$ by \eqref{eq:vanishing of holomorphic adjoint sections for stable semisimple backgrounds}. Since $E$ has positive rank, it cannot be holomorphically trivial: a holomorphic trivialization would give a nonzero holomorphic section for each nonzero constant vector in the fiber. For comparison, we compute the kernel $\mbf{K}_{\mcal O_C}$ of the normalized inverse on the trivial line bundle. On a trivial bundle $C\times V$ with a fixed Hermitian metric on $V$, the Dolbeault operator and its normalized inverse act componentwise, so $\mbf{K}_{C\times V}(z,z')=\mbf{K}_{\mcal O_C}(z,z')\mrm{id}_V$. Let $\nu_C$ be the volume form on $C$, hence the total area is 
\begin{equation}
    A_C=\bigintsss_C \nu_C. 
\end{equation}
We set
\begin{equation}\label{eq:unit volume form on C}
    \mu_C\coloneqq \frac{\nu_C}{A_C}.
\end{equation}
Since the holomorphic functions on the compact connected curve $C$ are constant, the normalization is 
\begin{equation}\label{eq:normalization of the inverse on the trivial line bundle}
\bigintsss_C\left(\bar\partial_{\mcal O_C}^{-1}\alpha\right)(z)\,\mu_C(z)=0,
\end{equation}
for any $\alpha\in\Omega^{(0,1)}(C)$.

\smallskip Write $\mbs{\omega}=(\omega_1,\ldots,\omega_g)^{\mrm t}$ for the column of holomorphic one-forms normalized by \eqref{eq:a period normalization of holomorphic one forms on C}, and let $Y\coloneqq\mrm{Im}\,\mbs{\tau}$, with $\mbs{\tau}$ is the period matrix, as defined in \eqref{eq:definition of normalized period matrix of C}. The definition, normalization, and period multipliers of the prime form $\mbf{E}$ are given in Appendix~\S\ref{sec:theta functions, prime forms, and Szego kernels on C}. Set
\begin{equation}\label{eq:definition of omega_{z,p}(z')}
    \omega_{z,p}(z')\coloneqq\partial_{z'}\log\frac{\mbf{E}(z',z)}{\mbf{E}(z',p)}-2\pi\im\,\mbs{\omega}(z')^{\mrm t}Y^{-1}\mrm{Im}\left(\bigintsss_p^z\mbs{\omega}\right).
\end{equation}
Then, the formula for the kernel $\mbf{K}_{\mcal O_C}(z,z')$ is   
\begin{equation}\label{eq:prime form formula for the scalar Dolbeault kernel}
\mbf{K}_{\mcal O_C}(z,z')=\frac{1}{2\pi\im}\bigintsss_C\omega_{z,p}(z')\,\mu_C(p).
\end{equation}
The prime forms and the Abelian integral in \eqref{eq:definition of omega_{z,p}(z')} are evaluated using compatible lifts to the universal cover of $C$. Their combination is independent of these lifts. For $z\ne p$, $\omega_{z,p}$ is a differential of the third kind in $z'$, with residues $+1$ at $z$ and $-1$ at $p$. Thus, the integral kernel \eqref{eq:prime form formula for the scalar Dolbeault kernel} is scalar in $z$ and takes values in $K_{C,z'}$. Its local one-form factor $\rd z'$ wedges with the source in the order specified in \eqref{eq:action of the Dolbeault kernel on a source}.

\smallskip The singular term along the diagonal is $\rd z'/\left(2\pi\im(z'-z)\right)$. With the wedge-product order in \eqref{eq:action of the Dolbeault kernel on a source}, the Green equation is
\begin{equation}\label{eq:Green equation for the scalar prime form kernel}
\bar\partial_z \mbf{K}_{\mcal O_C}(z,z')=\delta_C^{(1)}(z,z')-\frac{\im}{2}\overline{\mbs{\omega}(z)}^{\mrm t}Y^{-1}\mbs{\omega}(z').
\end{equation}
Here, $\delta_C^{(1)}$ is the distributional kernel of the identity on scalar $(0,1)$-forms.\footnote{$\delta_C^{(1)}$ is characterized by
\begin{equation*}
    \bigintssss_C\delta_C^{(1)}(z,z')\wedge_{z'}\alpha(z')=\alpha(z),
\end{equation*}
for every smooth scalar $(0,1)$-form $\alpha$. Here $\wedge_{z'}$ wedges the second-variable form factor of the kernel with the source. In a holomorphic coordinate, $\delta_C^{(1)}(z,z')=\frac{\im}{2}\delta^{(2)}(z-z')\,\rd\bz\otimes\rd z'$, where $\delta^{(2)}$ is the Dirac delta function relative to coordinate area $\frac{\im}{2}\rd z'\wedge\rd\bar z'$.\label{ftn:definition of the kernel delta^(1)_C}} The term subtracted from it is the integral kernel of the orthogonal projection onto the harmonic $(0,1)$-forms. The Green equation therefore specifies the part of the source that is inverted, while \eqref{eq:normalization of the inverse on the trivial line bundle} fixes the additive constant in the solution. The proof of \eqref{eq:prime form formula for the scalar Dolbeault kernel}, including independence of the lifts and verification of these two identities, is given in Appendix~\S\ref{sec:proof of the kernel formula on the trivial line bundle}.

\begin{rmk} 
The above construction treats the holomorphically trivial line bundle $\mcal O_C$. The general formula below uses the projection onto $H^0(C,E)$ to select a unique solution when holomorphic sections are present. For the stable adjoint bundles used in the construction of the propagator, this projection vanishes by \eqref{eq:vanishing of holomorphic adjoint sections for stable semisimple backgrounds}. In the \v{C}ech construction around \eqref{eq:long_exact}, the chosen cohomology representatives enter through the differences of the local meromorphic kernels on overlaps. In the Dolbeault calculation, the harmonic representatives enter through the projection term in \eqref{eq:distributional equation for the kernel of the projected Dolbeault inverse}.
\end{rmk}

\subsubsection{Kernel for the Case of General Holomorphic Bundles}\label{sec:kernel for the case of holomorphically nontrivial bundles}

Let $E$ be a holomorphic vector bundle on the compact connected Riemann surface $C$. The kernel of $\bar\partial_E$ on smooth sections is $H^0(C,E)$, so subtracting the orthogonal projection of a section onto this space leaves its Dolbeault derivative unchanged. Thus, the restriction of $\bar\partial_E$ to the orthogonal complement of $H^0(C,E)$ in $\Omega^{(0,0)}(C,E)$ is bijective onto $\mrm{im}\,\bar\partial_E$. Extending its inverse by zero on the harmonic $(0,1)$-forms gives
\begin{equation}\label{eq:projected right inverse identity for the Dolbeault operator}
\bar\partial_E\bar\partial_E^{-1}=\mbf{1}-\Pi_E^{(1)}
\end{equation}
on $\Omega^{(0,1)}(C,E)$. On $\Omega^{(0,0)}(C,E)$, one has
\begin{equation}\label{eq:projected left inverse identity for the Dolbeault operator}
\bar\partial_E^{-1}\bar\partial_E=\mbf{1}-\Pi_E^{(0)}.
\end{equation}
Here, $\mbf{1}$ denotes the identity operator on $\Omega^{(0,1)}(C,E)$ in \eqref{eq:projected right inverse identity for the Dolbeault operator} and on $\Omega^{(0,0)}(C,E)$ in \eqref{eq:projected left inverse identity for the Dolbeault operator}. The projections are defined after \eqref{eq:action of the Dolbeault kernel on a source}. The second identity holds because $u-\Pi_E^{(0)}u$ is the unique section orthogonal to $H^0(C,E)$ with Dolbeault derivative $\bar\partial_Eu$. In the integral kernel identity corresponding to \eqref{eq:projected right inverse identity for the Dolbeault operator}, $\bar\partial_E$ acts in $z$, and the kernel of the identity operator is supported on the diagonal. A nonzero smooth projection kernel cannot be supported on the diagonal, which has empty interior. Thus, when $\Pi_E^{(1)}\ne0$, $\bar\partial_{E,z}\mbf{K}_E(z,z')$ is nonzero somewhere off the diagonal. Hence, a meromorphic kernel with a pole only along the diagonal cannot satisfy this equation, since its Dolbeault derivative vanishes off the diagonal.

\smallskip In \eqref{eq:splitting identities for the Dolbeault exact sequence}, each class in $H^1(C,E)$ has a unique representative in $\ker\bar\partial_E^*$. The rank of $\Pi_E^{(1)}$ is therefore $h^1(C,E)\coloneqq\dim_{\mbb C}H^1(C,E)$. For the adjoint bundle, \eqref{eq:vanishing of the degree of the adjoint bundle associated with P_0} gives $\deg E=0$, and \eqref{eq:vanishing of holomorphic adjoint sections for stable semisimple backgrounds} gives $H^0(C,E)=0$. Riemann--Roch Theorem for vector bundles \cite[Lem.~53.5.2]{StacksProjectAuthors0BS6} then gives
\begin{equation}\label{eq:first cohomology of the degree zero adjoint bundle}
h^1(C,E)=\mrm{rk}(E)(g-1).
\end{equation}
Thus, $\Pi_E^{(1)}$ is nonzero for these backgrounds when $g>1$.  

\begin{rmk}[Genus Zero and Genus One]\label{rmk:degree zero adjoint bundles in genus zero and genus one}
For $g=0$, Riemann--Roch Theorem and $\deg E=0$ give
$h^0(C,E)=\mrm{rk}(E)+h^1(C,E)$. Thus, every degree-zero bundle of positive rank has a nonzero holomorphic section in genus zero. In particular, the assumption $H^0(C,E)=0$ made above cannot hold in this genus.

\smallskip For $g=1$, Riemann--Roch Theorem gives $h^1(C,E)=h^0(C,E)$. On a holomorphic $G$-bundle background with $H^0(C,E)=0$, both groups therefore vanish: every smooth $E$-valued $(0,1)$-form is the Dolbeault derivative of a unique smooth section of $E$. The kernel $\mbf{K}_E$ is obtained directly from the Szeg\H{o} kernel of $E$ \cite[Def.~3.4.1]{BenZviBiswas200211}, with local singular term $\frac{\rd z'}{2\pi\im(z'-z)}$ times the identity matrix in a holomorphic frame. This construction requires no auxiliary line bundle.
\qed
\end{rmk}

\begin{rmk}[Outline of the Construction of the Integral Kernel]\label{rmk:outline of the construction of the integral kernel for general holomorphic bundles}

\smallskip To determine the factor $\mbf{K}_E(z,z')$ of the propagator along $C$, we construct the integral operator that sends a smooth source $\alpha\in\Omega^{(0,1)}(C,E)$ to the smooth section $u$ satisfying
\begin{equation}\label{eq:equations defining the normalized solution for a general holomorphic bundle}
\bar\partial_Eu=\left(\mbf{1}-\Pi_E^{(1)}\right)\alpha,
\qquad
\Pi_E^{(0)}u=0.
\end{equation}
The first equation removes the obstruction to solving $\bar\partial_Eu=\alpha$. The second selects a unique solution by requiring orthogonality to $H^0(C,E)$. In the 4d HT BF theory, at fixed $\sigma\in\Sigma$, $\alpha$ is the source paired with the corresponding component of the coadjoint-valued fluctuation $\B'$ in the kinetic block of \eqref{eq:inverse of the kinetic block for connection components along Sigma}; the unknown is $u=\A'_y(\sigma,\cdot)$ for the first component and $u=-\A'_x(\sigma,\cdot)$ for the second.

\smallskip As the construction could seem rather intricate, we provide its summary as follows.

\begin{enumerate}
\item Set $\alpha_\perp\coloneqq\left(\mbf{1}-\Pi_E^{(1)}\right)\alpha$. By the splitting of the Dolbeault exact sequence discussed in Appendix~\ref{sec:the splitting induced by the harmonic forms}, $\alpha_\perp$ is exact. We first solve $\bar\partial_Eu=\alpha_\perp$ and impose the orthogonality condition at the end.

\item Choose an auxiliary line bundle $L_{\mrm{aux}}$ of degree $g-1$ outside the theta divisor. Since $H^0(C,L_{\mrm{aux}})=H^1(C,L_{\mrm{aux}})=0$, its Dolbeault operator is bijective from smooth sections to smooth $(0,1)$-forms with values in $L_{\mrm{aux}}$. Its inverse has the integral kernel $\mbf{K}_{L_{\mrm{aux}}}$ given in \eqref{eq:normalized Szego kernel for the auxiliary line bundle}.

\item Choose a reduced effective divisor $D$ so that $E^*\otimes L_{\mrm{aux}}(D)$ is generated by global sections. A basis of those sections gives a holomorphic inclusion $j:E\hookrightarrow F$, where $F=L_{\mrm{aux}}(D)^{\oplus N}$. This places $E$ in a bundle in which we can solve the equation using $\mbf{K}_{L_{\mrm{aux}}}$.

\item Solve $\bar\partial_Fv=j(\alpha_\perp)$ in $F$ for $v$. To construct a right inverse of $\bar\partial_F$, divide the source by the canonical section $s_D$ of $\mcal O_C(D)$ in the integration variable, apply $\mbf{K}_{L_{\mrm{aux}}}$ in each summand, and multiply by $s_D$ in the evaluation variable. This gives the integral kernel $T$ in \eqref{eq:auxiliary kernel on the sum of line bundles} and the solution $v=T(j(\alpha_\perp))$.

\item Let $q:F\to F/j(E)$ be the quotient map. Since $\alpha_\perp$ is exact, there exists a section $u_0$ with $\bar\partial_Eu_0=\alpha_\perp$. The section $v-j(u_0)$ is holomorphic and has image $q(v)$ under $q$. This proves that $q(v)$ admits a holomorphic lift to $F$. We compute such a lift $h$ from the values of $q(v)$ at finitely many points using \eqref{eq:holomorphic lifts of the dual basis of the image of global sections in Q}. Then $v-h$ takes values in $j(E)$ and still has Dolbeault derivative $j(\alpha_\perp)$. Applying the smooth left inverse $r:F\to E$ of $j$ gives a solution $r(v-h)$ in $E$.

\item Substitute the integrals for $v(z)$ and for its values at the evaluation points into the expression for $r(v-h)$. This gives the integral kernel $\wt{\mbf{K}}_E(z,z')$ in \eqref{eq:integral kernel of the solution for exact E valued sources}, so the solution before imposing orthogonality is $\wt{\mbf{K}}_E(\alpha_\perp)$.

\item Subtract the orthogonal projection of this solution onto $H^0(C,E)$. The subtraction leaves its Dolbeault derivative unchanged and imposes the second equation in \eqref{eq:equations defining the normalized solution for a general holomorphic bundle}. The resulting operator is
\begin{equation*}
\mbf{K}_E=\left(\mbf{1}-\Pi_E^{(0)}\right)\wt{\mbf{K}}_E\left(\mbf{1}-\Pi_E^{(1)}\right),
\end{equation*}
as in \eqref{eq:prime form formula for the Dolbeault kernel of a general bundle}.
\end{enumerate}
In the following and in Appendix~\ref{sec:proof of the kernel formula for a general holomorphic bundle}, we will explain the details of this construction.\qed
\end{rmk}

\smallskip The construction below applies to any holomorphic vector bundle $E$ on $C$ with $g\geq1$. We use it for the adjoint-valued backgrounds of genus $g>1$; for the genus-one backgrounds in Remark~\ref{rmk:degree zero adjoint bundles in genus zero and genus one}, the Szeg\H{o} kernel of $E$ itself suffices. Choose an auxiliary holomorphic line bundle $L_{\mrm{aux}}$ of degree $g-1$ outside the theta divisor.\footnote{\label{ftn:theta divisor in the Picard variety of degree g minus one}The theta divisor in $\mrm{Pic}^{g-1}(C)$, the space of isomorphism classes of holomorphic line bundles of degree $g-1$ on $C$, is the locus of bundles admitting a nonzero holomorphic section. The zero divisor of such a section is an effective divisor $D'$ of degree $g-1$. These divisors are parametrized by the symmetric product $\mrm{Sym}^{g-1}(C)$, and the theta divisor is the image of the map sending $D'$ to the isomorphism class of $\mcal O_C(D')$. Its dimension is therefore at most $g-1$, whereas $\mrm{Pic}^{g-1}(C)$ has dimension $g$. For more details, see Appendix~\ref{sec:theta functions, prime forms, and Szego kernels on C}, under \hyperref[par:theta divisor and theta functions associated to line bundles on C]{The Theta Divisor}.} Then, $H^0(C,L_{\mrm{aux}})=0$ by the choice of $L_{\mrm{aux}}$, and $H^1(C,L_{\mrm{aux}})=0$ by Riemann--Roch Theorem since $\deg L_{\mrm{aux}}=g-1$. By \eqref{eq:Dolbeault exact sequence for a holomorphic vector bundle on C}, the first vanishing gives uniqueness and the second gives existence of a solution for every smooth $L_{\mrm{aux}}$-valued $(0,1)$-form. With the wedge-product order of \eqref{eq:action of the Dolbeault kernel on a source}, the inverse of $\bar\partial_{L_{\mrm{aux}}}$ has kernel
\begin{equation}\label{eq:normalized Szego kernel for the auxiliary line bundle}
\mbf{K}_{L_{\mrm{aux}}}(z,z')=-\frac{1}{2\pi\im}\frac{\theta_{L_{\mrm{aux}}}\left(\bigintsss_{z'}^z\mbs{\omega}\,\middle|\,\mbs{\tau}\right)}{\theta_{L_{\mrm{aux}}}(0\mid\mbs{\tau})\,\mbf{E}(z,z')}.
\end{equation}
The prime form $\mbf{E}$ and the theta function $\theta_{L_{\mrm{aux}}}$ are specified in Appendix~\S\ref{sec:theta functions, prime forms, and Szego kernels on C}, with the characteristic of the latter given by \eqref{eq:characteristic of the theta function in the Szego kernel}. Its value at zero is nonzero because $L_{\mrm{aux}}$ is outside the theta divisor. \eqref{eq:normalized Szego kernel for the auxiliary line bundle} is $-1/(2\pi\im)$ times the Szeg\H{o} kernel in \eqref{eq:theta function formula for the Szego kernel of a line bundle}. It takes values in $(L_{\mrm{aux}})_z\otimes (L_{\mrm{aux}})_{z'}^*\otimes K_{C,z'}$ and has a simple pole on the diagonal and no other poles. The verification that it inverts $\bar\partial_{L_{\mrm{aux}}}$ is given in Appendix~\S\ref{sec:proof of the kernel formula for a general holomorphic bundle}, under \hyperref[par:verification of the inverse on the auxiliary line bundle]{The Kernel on the Auxiliary Line Bundle}.

\smallskip To use this kernel for $E$, we first place $E$ in a direct sum of copies of a twist of $L_{\mrm{aux}}$. The twist supplies the holomorphic maps needed to separate the vectors in each fiber of $E$. Choose a reduced effective divisor $D$, a sum of distinct points, such that $E^*\otimes L_{\mrm{aux}}(D)$ is generated by its global sections. Here $L_{\mrm{aux}}(D)\coloneqq L_{\mrm{aux}}\otimes\mcal O_C(D)$, and $\mcal O_C(D)$ is the line bundle associated to $D$. On an open set of $C$, its holomorphic sections are represented by meromorphic functions on that set with at most simple poles at the points of $D$ and no other poles. To obtain $D$, take a sufficiently high power $A^{\otimes n}$ of a very ample line bundle $A$\footnote{\label{ftn:definition of a very ample line bundle on C}A line bundle $A$ on $C$ is very ample if there is a closed embedding $i:C\hookrightarrow\mbb P^M$ such that $A\simeq i^*\mcal O_{\mbb P^M}(1)$, where $\mcal O_{\mbb P^M}(1)$ is the hyperplane line bundle.} so that $E^*\otimes L_{\mrm{aux}}\otimes A^{\otimes n}$ is generated by its global sections. A general hyperplane section\footnote{\label{ftn:definition of a hyperplane section of an embedded curve}For a closed embedding $i:C\hookrightarrow\mbb P^M$, a hyperplane section is the divisor cut out on $C$ by a hyperplane in $\mbb P^M$ that does not contain $i(C)$. It is the zero divisor of the pullback of the section of $\mcal O_{\mbb P^M}(1)$ defining that hyperplane.} of the embedding defined by $A^{\otimes n}$ yields a reduced divisor $D$ with $\mcal O_C(D)\simeq A^{\otimes n}$. The existence of this choice is proved in Appendix~\S\ref{sec:proof of the kernel formula for a general holomorphic bundle}, under \hyperref[par:holomorphic inclusion used in the general bundle kernel derivation]{The Inclusion into a Direct Sum of Line Bundles}.

\smallskip Write $N\coloneqq\dim_{\mbb C}H^0(C,E^*\otimes L_{\mrm{aux}}(D))$ and choose a basis $s_1,\ldots,s_N$ of this space. Each $s_i(z)$ is a linear map $E_z\to L_{\mrm{aux}}(D)_z$. Their values span all the linear maps from $E_z$ to $L_{\mrm{aux}}(D)_z$ as it is implied by the fact $E^*\otimes L_{\mrm{aux}}(D)$ is generated by its global sections, so the only vector annihilated by all of them is zero. Hence, the map $j:E\to F\coloneqq L_{\mrm{aux}}(D)^{\oplus N}$ given by $j_z(e)=\left(s_1(z)(e),\ldots,s_N(z)(e)\right)$ is injective on every fiber and its image is a holomorphic subbundle. Define
\begin{equation}\label{eq:definition of quotient space Q}
    Q\coloneqq F/j(E),
\end{equation}
and let $q:F\to Q$ be the holomorphic quotient map. To obtain a smooth left inverse $r:F\to E$, choose a smooth Hermitian metric on $F$, project orthogonally onto $j(E)$, and apply the inverse of $j:E\to j(E)$.

\smallskip We next solve $\bar\partial_F v=\beta$ for a smooth $F$-valued $(0,1)$-form $\beta$. Let $s_D$ be the canonical section of $\mcal O_C(D)$ represented by the constant function $1$ in the description above. Near a point of $D$, a holomorphic coordinate $u$ vanishing there gives the local frame $1/u$ of $\mcal O_C(D)$; the section $s_D$ has coefficient $u$ in that frame. Thus, its zeros are simple, and multiplication by $s_D$ identifies $L_{\mrm{aux}}^{\oplus N}$ with $F$ away from $\mrm{supp}\,D$. Since $s_D$ is holomorphic, a smooth section $\xi$ of $L_{\mrm{aux}}^{\oplus N}$ satisfies
\begin{equation}\label{eq:Dolbeault differential of a section multiplied by the divisor section}
\bar\partial_F(s_D\xi)=s_D\bar\partial_{L_{\mrm{aux}}^{\oplus N}}\xi.
\end{equation}
Away from $D$, \eqref{eq:Dolbeault differential of a section multiplied by the divisor section} converts the equation for $v=s_D\xi$ to the equation $\bar\partial_{L_{\mrm{aux}}^{\oplus N}}\xi=\beta/s_D$. The inverse on the direct sum acts by \eqref{eq:normalized Szego kernel for the auxiliary line bundle} on each summand. To obtain the kernel acting on $\beta$ and returning $v$, we divide by $s_D$ in the integration variable $z'$ and multiply by $s_D$ in the evaluation variable $z$. This gives
\begin{equation}\label{eq:auxiliary kernel on the sum of line bundles}
T(z,z')\coloneqq\left(s_D(z)\otimes s_D(z')^{-1}\right)\mbf{K}_{L_{\mrm{aux}}}(z,z')\,\mrm{id}_{\mbb C^N}.
\end{equation}
For $z'\notin\mrm{supp}(D)$, $s_D(z')^{-1}$ denotes the unique element of the dual line $\mcal O_C(D)_{z'}^*$ whose value on $s_D(z')$ is $1$. For every $\beta\in\Omega^{(0,1)}(C,F)$, define
\begin{equation}\label{eq:action of the auxiliary kernel on a smooth F valued form}
\left(T(\beta)\right)(z)\coloneqq\bigintsss_C\left\langle T(z,z'),\beta(z')\right\rangle.
\end{equation}
The pairing evaluates $F_{z'}^*$ on $F_{z'}$ and wedges the $(1,0)$-form of the kernel before the $(0,1)$-form of the source, as in \eqref{eq:action of the Dolbeault kernel on a source}. Thus, the integral is a vector in $F_z$.

\smallskip The possible singularities in the integration variable in \eqref{eq:action of the auxiliary kernel on a smooth F valued form} are at $z'=z$ and at $z'\in\mrm{supp}(D)$. Away from their intersections, each pole is simple. At an intersection, \eqref{eq:local integrability estimate for the auxiliary kernel across the divisor} bounds the coefficients of $T$ by a constant times the sum of two terms of the form $|w-a|^{-1}$, where $w$ is a coordinate in the integration variable and $a$ is the coordinate of a pole. Each such term is integrable over a disk about $a$ by \eqref{eq:integral of the inverse distance on a complex coordinate disk}. Thus, the integral in \eqref{eq:action of the auxiliary kernel on a smooth F valued form} converges absolutely for each $z$ and every smooth $\beta$. The definition of local integrability and the proof that $T(\beta)$ is smooth and satisfies $\bar\partial_F(T(\beta))=\beta$ on all of $C$ are given in Appendix~\S\ref{sec:proof of the kernel formula for a general holomorphic bundle}, under \hyperref[par:distributional right inverse on the sum of auxiliary line bundles]{The Right Inverse on $F$}.

\smallskip Next, take an exact source $\alpha=\bar\partial_E u\in\Omega^{(0,1)}(C,E)$ and let $v\coloneqq T(j(\alpha))$. By \eqref{eq:right inverse identity on the sum of auxiliary line bundles} and holomorphicity of $j$,
\begin{equation}\label{eq:holomorphic difference of two solutions of the same Dolbeault equation on F}
\bar\partial_F\left(v-j(u)\right)=j(\alpha)-j\left(\bar\partial_E u\right)=0.
\end{equation}
The section $v-j(u)$ therefore belongs to $H^0(C,F)$. Since $q(j(u))=0$, we have $q(v)=q(v-j(u))\in\mcal W\coloneqq q\left(H^0(C,F)\right)\subset H^0(C,Q)$. This is the property of $q(v)$ that we need: it is the image of a holomorphic section of $F$. Subtracting such a section from $v$ leaves $\bar\partial_F v=j(\alpha)$ unchanged and gives a section with values in $j(E)$.

\smallskip To find the section to subtract, take $p\notin\mrm{supp}\,D$ and a covector $\ell\in Q_p^*$. Evaluation followed by $\ell$ defines the linear functional $s\mapsto\ell(s(p))$ on $s\in\mcal W$. These functionals span $\mcal W^*$: a section annihilated by all of them vanishes at every $p$ outside $D$ and hence vanishes on $C$. Let $m\coloneqq\dim_{\mbb C}\mcal W$ and choose pairs $(p_a,\ell_a)$ for $a=1,\ldots,m$ giving a basis of $\mcal W^*$. Choose sections $h_b\in H^0(C,F)$ whose images under $q$ are the dual basis in $\mcal W$. In terms of the quotient map $q_{p_a}:F_{p_a}\to Q_{p_a}$, this means
\begin{equation}\label{eq:holomorphic lifts of the dual basis of the image of global sections in Q}
\ell_a\left(q_{p_a}(h_b(p_a))\right)=\delta_{ab}.
\end{equation}
To compute the sections $h_b$, we use a basis of $H^0(C,F)$ obtained from the integral kernel $\mbf{K}_{L_{\mrm{aux}}}$ in \eqref{eq:normalized Szego kernel for the auxiliary line bundle}. Fixing its second variable at a point $p\in\mrm{supp}\,D$, contracting with an element of $\left((L_{\mrm{aux}})_p^*\otimes K_{C,p}\right)^*$, and multiplying by $s_D(z)$ gives a holomorphic section of $L_{\mrm{aux}}(D)$, since the zero at $p$ cancels the pole. Using a nonzero element for each $p$ in each summand of $F$ gives a basis of $H^0(C,F)$, as proved in Appendix~\S\ref{sec:proof of the kernel formula for a general holomorphic bundle}, under \hyperref[par:holomorphic correction in the general bundle kernel derivation]{The Holomorphic Correction}. \eqref{eq:holomorphic lifts of the dual basis of the image of global sections in Q} is then a finite linear system in that basis.

\smallskip The coefficients of $q(v)$ in the basis $q(h_a)$ are $\ell_a\left(q_{p_a}(v(p_a))\right)$. Subtracting the corresponding linear combination of the $h_a$ therefore gives a section of $j(E)$. Applying $r$ to that section gives
\begin{equation}\label{eq:solution in E obtained by subtracting the holomorphic lift in F}
u_\alpha(z)\coloneqq r_z\left(v(z)-\sum_{a=1}^{m}h_a(z)\,\ell_a\left(q_{p_a}\left(v(p_a)\right)\right)\right).
\end{equation}
The section inside $r_z$ in \eqref{eq:solution in E obtained by subtracting the holomorphic lift in F} takes values in $j(E)$, on which $j\circ r$ is the identity. Applying $j$ to $u_\alpha$ therefore recovers that section. Since the $h_a$ are holomorphic and the coefficients $\ell_a\left(q_{p_a}\left(v(p_a)\right)\right)$ do not depend on $z$, we have
\begin{equation}\label{eq:Dolbeault equation for the solution obtained from the holomorphic lift}
j\left(\bar\partial_Eu_\alpha\right)=\bar\partial_F\left(j(u_\alpha)\right)=\bar\partial_Fv=j(\alpha).
\end{equation}
Injectivity of $j$ gives $\bar\partial_Eu_\alpha=\alpha$. The original section $u$ is needed only to establish \eqref{eq:holomorphic difference of two solutions of the same Dolbeault equation on F}; the formula \eqref{eq:solution in E obtained by subtracting the holomorphic lift in F} requires only $\alpha$.

\smallskip Substitute the integral \eqref{eq:action of the auxiliary kernel on a smooth F valued form} with $\beta=j(\alpha)$ for $v(z)$ and the same integral at $z=p_a$ for each $v(p_a)$ in \eqref{eq:solution in E obtained by subtracting the holomorphic lift in F}. The resulting integral operator has kernel
\begin{equation}\label{eq:integral kernel of the solution for exact E valued sources}
\wt{\mbf{K}}_E(z,z')\coloneqq r_z\left(T(z,z')-\sum_{a=1}^{m}h_a(z)\,\ell_a\left(q_{p_a}\left(T(p_a,z')\right)\right)\right)j_{z'}.
\end{equation}
In the sum, $q_{p_a}$ and $\ell_a$ act on the $F_{p_a}$ factor of $T(p_a,z')$, and $h_a(z)$ supplies the $F_z$ factor. Both $T(z,z')$ and $T(p_a,z')$ are given by \eqref{eq:auxiliary kernel on the sum of line bundles}, so the Szeg\H{o} kernel of $L_{\mrm{aux}}$ enters both the solution in $F$ and the coefficients of the holomorphic section subtracted from it. The calculation leading from \eqref{eq:solution in E obtained by subtracting the holomorphic lift in F} to \eqref{eq:integral kernel of the solution for exact E valued sources} is given in Appendix~\S\ref{sec:proof of the kernel formula for a general holomorphic bundle}, under \hyperref[par:integral formula for the solution with an exact source]{The Integral Formula for an Exact Source}.

\smallskip For an arbitrary smooth $E$-valued $(0,1)$-form $\alpha$, first remove its projection $\Pi_E^{(1)}\alpha$ onto $\ker\bar\partial_E^*$. Then $\left(1-\Pi_E^{(1)}\right)\alpha$ lies in $\mrm{im}\,\bar\partial_E$ by \eqref{eq:splitting identities for the Dolbeault exact sequence}, and \eqref{eq:integral kernel of the solution for exact E valued sources} gives a solution. Subtracting the projection of that section onto $H^0(C,E)$ leaves its Dolbeault derivative unchanged and makes the section orthogonal to $H^0(C,E)$. Thus, the normalized inverse is given by
\begin{equation}\label{eq:prime form formula for the Dolbeault kernel of a general bundle}
\mbf{K}_E=\left(1-\Pi_E^{(0)}\right)\wt{\mbf{K}}_E\left(1-\Pi_E^{(1)}\right).
\end{equation}
In \eqref{eq:prime form formula for the Dolbeault kernel of a general bundle}, $\wt{\mbf{K}}_E$ denotes the integral operator
\begin{equation}\label{eq:action of the kernel for exact E valued sources on a smooth form}
\left(\wt{\mbf{K}}_E(\alpha)\right)(z)=\bigintsss_C\left\langle\wt{\mbf{K}}_E(z,z'),\alpha(z')\right\rangle.
\end{equation}
We use the same convention for $\mbf{K}_E$, whose action is defined in \eqref{eq:action of the Dolbeault kernel on a source}. The two $L^2$ projections can be computed by \eqref{eq:Gram matrix formula for the projections in the general bundle kernel derivation}. For every smooth source $\alpha$, the resulting section $u=\mbf{K}_E(\alpha)$ satisfies $\bar\partial_Eu=(\mbf{1}-\Pi_E^{(1)})\alpha$ and $\Pi_E^{(0)}u=0$. These are the two identities in \eqref{eq:projected equations for the general bundle kernel in the appendix}, proved in Appendix~\S\ref{sec:proof of the kernel formula for a general holomorphic bundle}, under \hyperref[par:normalization and independence in the general bundle kernel derivation]{The Normalized Inverse and Its Uniqueness}.

\smallskip Two solutions satisfying these conditions for the same source differ by a holomorphic section orthogonal to $H^0(C,E)$, so their difference vanishes. For the fixed metrics on $C$ and $E$, the integral kernel is consequently independent of the auxiliary line bundle $L_{\mrm{aux}}$, the divisor $D$, the inclusion $j$ defined by the basis $s_1,\ldots,s_N$, and its smooth left inverse $r$. It is also independent of the evaluation points $p_a$, the linear functionals $\ell_a$, and the holomorphic lifts $h_b$ in \eqref{eq:holomorphic lifts of the dual basis of the image of global sections in Q}.

\begin{rmk}[The General Formula on a Holomorphically Trivial Bundle]\label{rmk:recovery of the scalar formula from the general bundle kernel}
Let $E=C\times V$ with the Hermitian metric induced by a fixed metric on $V$. The $L^2$ inner product is obtained by integrating the pointwise Hermitian inner product induced by the metrics on $C$ and $V$ against the metric volume form of $C$. In a constant orthonormal basis $e_1,\ldots,e_{\dim V}$ of $V$, it is the sum of the scalar $L^2$ inner products. Thus, $\bar\partial_E$ and $\bar\partial_E^*$ act componentwise, and for $\alpha=\sum_i\alpha_i e_i$ we have $\Pi_E^{(1)}\alpha=\sum_i\left(\Pi_{\mcal O_C}^{(1)}\alpha_i\right)e_i$. Since $C$ is compact and connected, the holomorphic sections of $C\times V$ are the constant sections, so $H^0(C,E)\simeq V$. The vanishing in \eqref{eq:vanishing of holomorphic adjoint sections for stable semisimple backgrounds} concerns the adjoint bundle of the stable background and is not assumed in this remark. For a smooth section $u=\sum_i u_i e_i$, the orthogonal projection onto the constant sections is
\begin{equation}\label{eq:orthogonal projection onto constant sections of a holomorphically trivial bundle}
\Pi_E^{(0)}u=\sum_i\left(\bigintsss_C u_i\mu_C\right)e_i,
\end{equation}
where $\mu_C$ is the normalized volume form defined in \eqref{eq:unit volume form on C}. Thus, $u$ is $L^2$-orthogonal to $H^0(C,E)$ precisely when $\Pi_E^{(0)}u=0$, which holds if and only if each component $u_i$ has zero mean with respect to $\mu_C$.

\smallskip Let $u_i=\bar\partial_{\mcal O_C}^{-1}\alpha_i$, where $\bar\partial_{\mcal O_C}$ denotes the Dolbeault operator on the trivial holomorphic line bundle. Applying the integral kernel in \eqref{eq:prime form formula for the scalar Dolbeault kernel} to $\alpha_i$ gives $\bar\partial_Cu_i=\alpha_i-\Pi_{\mcal O_C}^{(1)}\alpha_i$ by \eqref{eq:Green equation for the scalar prime form kernel}, and $\bigintsss_C u_i\mu_C=0$ by \eqref{eq:normalization of the inverse on the trivial line bundle}. Hence $u=\sum_i u_i e_i$ satisfies $\bar\partial_Eu=\left(\mbf{1}-\Pi_E^{(1)}\right)\alpha$ and $\Pi_E^{(0)}u=0$. By uniqueness, this is the section obtained from \eqref{eq:prime form formula for the Dolbeault kernel of a general bundle} for every $\alpha$. The integral kernels therefore agree:
\begin{equation}\label{eq:reduction of the general kernel to the scalar formula on a trivial bundle}
\mbf{K}_{C\times V}(z,z')=\mbf{K}_{\mcal O_C}(z,z')\mrm{id}_V,
\end{equation}
with $\mbf{K}_{\mcal O_C}(z,z')$ is given in \eqref{eq:prime form formula for the scalar Dolbeault kernel} as it is expected. \qed
\end{rmk}

\subsubsection{Sheaf-Theoretic Description of the Propagator}\label{sec:sheaf theoretic description of the propagator of 4d htBF theory}

In this section, we provide a sheaf-theoretic perspective on the propagator of 4d HT BF theory. This will be useful in obtaining an algebro-geometric perspective on R-matrices constructed from this theory. 

\smallskip The dependence of the propagator \eqref{eq:factorized propagator for connection components along Sigma} on the two points of $C$ is carried by the integral kernel $\mbf{K}_E$ of the normalized inverse of $\bar\partial_E$. Here,  $E=\g_{P_0}$, where $P_0$ has the holomorphic structure induced by the restriction of $\A^{\mrm{cl}}$ to $C$. Given a source $\alpha\in\Omega^{(0,1)}(C,E)$, write $u\in\Omega^0(C,E)$ for the section obtained from the normalized inverse. Using the pairing in \eqref{eq:action of the Dolbeault kernel on a source}, we have
\begin{equation}\label{eq:source and output of the normalized Dolbeault inverse}
u(z)=\left(\bar\partial_E^{-1}\alpha\right)(z)=\bigintsss_C\left\langle\mbf{K}_E(z,z'),\alpha(z')\right\rangle.
\end{equation}
The integral runs over the source variable $z'$ and returns $u(z)\in E_z$. The section $u$ satisfies
\begin{equation}\label{eq:normalized Dolbeault equation for the source and its primitive}
\bar\partial_Eu=\alpha-\Pi_E^{(1)}\alpha,\qquad \Pi_E^{(0)}u=0.
\end{equation}
Thus, $u$ is a primitive of the source after its harmonic part is removed. The second condition selects the primitive orthogonal to the holomorphic sections of $E$. For an exact source, $u$ is the normalized primitive of $\alpha$ itself.

\begin{rmk}[Dependence of the Kernel on the Background]\label{rmk:dependence of the kernel on the background}
With the Hermitian metrics fixed, the kernel $\mbf{K}_E$ of the normalized inverse depends on $\A^{\mrm{cl}}$ through the holomorphic structure it induces on $E$. Varying that structure can change both $\bar\partial_E$ and the harmonic projections in \eqref{eq:normalized Dolbeault equation for the source and its primitive}. Thus $\mbf{K}_E(z,z')$ can vary with the background while the two distinct points $z,z'\in C$ are held fixed.\qed
\end{rmk}

\smallskip We use distributional sections to include the diagonal singularity of the kernel. For a vector bundle $F$ on a smooth manifold $N$, write $\mrm{Dens}_N$ for the complexified density bundle. A distributional section of $F$ on an open set $U\subset N$ is a continuous linear functional on $\Gamma_c(U,F^*\otimes\mrm{Dens}_N)$, where the subscript $c$ is to emphasize compactly supported sections. A smooth section acts by integrating its pairing with a test section. For a scalar distribution, a choice of positive density identifies these test sections with the usual compactly supported smooth test functions. Restriction is defined by extending test sections by zero, and a partition of unity glues compatible distributions. We write $\mcal{D}'_N(F)$ for the resulting sheaf.

\smallskip For vector bundles $V,W$ on $N$, a continuous linear operator $T:\Gamma_c(N,V)\to\Gamma(N,\mcal{D}'_N(W))$ has a Schwartz Kernel \cite[Thm.~5.2.1]{Hormander200307}
\begin{equation}\label{eq:Schwartz kernel as a distributional section over two insertion points}
\mbf{K}_T\in\Gamma\left(N\times N,\mcal{D}'_{N\times N}\left(W\boxtimes(V^*\otimes\mrm{Dens}_N)\right)\right).
\end{equation}
For the projections $p_1,p_2:N\times N\to N$, the external tensor product $W\boxtimes V^*$ is the bundle $p_1^*W\otimes p_2^*V^*$ on $N\times N$. The first variable corresponds to the output and the second to the source. The kernel is characterized by
\begin{equation}\label{eq:distributional pairing that characterizes the Schwartz kernel}
\left\langle\mbf{K}_T,\psi\boxtimes f\right\rangle_{N\times N}=\left\langle Tf,\psi\right\rangle_N,\qquad f\in\Gamma_c(N,V),\quad\psi\in\Gamma_c(N,W^*\otimes\mrm{Dens}_N).
\end{equation}
Both brackets denote evaluation on a test section. On the left, the distribution is $\mbf{K}_T$ on $N\times N$ and the test section is $\psi\boxtimes f$. On the right, the distribution is $Tf$ on $N$ and the test section is $\psi$. For a smooth kernel, the density carried by $\mbf{K}_T$ in the source variable is used to integrate its contraction with $f$. The test section $\psi$ carries the density in the output variable.

\paragraph{The Coefficient Bundle of the Propagator.}\label{par:coefficient bundle of the 4d htBF propagator} For $\bar\partial_E^{-1}$, the source bundle is $E\otimes\overline{K_C}$ and the output bundle is $E$. The orientation induced by the complex structure on $C$ identifies densities on $C$ with complex top-degree forms, as $\mrm{Dens}_N$ is complexified in our treatment. Wedge product with the source $(0,1)$-form identifies $(E\otimes\overline{K_C})^*\otimes\mrm{Dens}_C$ with $E^*\otimes K_C$. In the notation $X=C\times C$, \eqref{eq:Schwartz kernel as a distributional section over two insertion points} therefore gives
\begin{equation}\label{eq:coefficient bundle and distributional section of the inverse Dolbeault kernel}
\mbf{K}_E\in\Gamma\left(X,\mcal{D}'_X(\mcal{F}_E)\right),\qquad\mcal{F}_E\coloneqq E\boxtimes(E^*\otimes K_C).
\end{equation}
At $(z,z')$, the kernel maps the $E_{z'}$ coefficient of the source to $E_z$ and supplies the holomorphic one-form at $z'$ that is wedged with the source in \eqref{eq:action of the Dolbeault kernel on a source}.

\smallskip Let $g_1(z)$ and $g_2(z')$ take the components in the old frames to the components in the new frames at the output and source points, respectively. In \eqref{eq:source and output of the normalized Dolbeault inverse}, substitute $\alpha_{\mrm{old}}(z')=g_2(z')^{-1}\alpha_{\mrm{new}}(z')$ and multiply the output by $g_1(z)$. This gives
\begin{equation}\label{eq:source and output frame changes in the Dolbeault kernel integral}
u_{\mrm{new}}(z)=\bigintsss_C\left\langle g_1(z)(\mbf{K}_E)_{\mrm{old}}(z,z')g_2(z')^{-1},\alpha_{\mrm{new}}(z')\right\rangle.
\end{equation}
Since this holds for every source, the kernel in the new frames is
\begin{equation}\label{eq:change of frames for the Dolbeault inverse kernel}
(\mbf{K}_E)_{\mrm{new}}(z,z')=g_1(z)(\mbf{K}_E)_{\mrm{old}}(z,z')g_2(z')^{-1}.
\end{equation}
Together with the change of coordinate in the one-form at $z'$, this is the transition law for a section of $\mcal{F}_E$.

\smallskip The Hermitian metrics on $C$ and $E$ determine the formal adjoint $\bar\partial_E^*$ by \eqref{eq:defining identity for formal adjoint of Dolbeault operator for splitting on C}. In degree one on a curve, the harmonic forms are precisely those in $\ker\bar\partial_E^*$. Write
\begin{equation}\label{eq:diagonal in C x C}
\Delta_C\coloneqq\{(z,z)\mid z\in C\}.
\end{equation}
The identity on $E$-valued $(0,1)$-forms has distributional kernel $\delta^{(1)}_{\Delta_C,E}$, supported on $\Delta_C$. In a common local frame of $E$, this is the Dirac distribution in \eqref{eq:Green equation for the scalar prime form kernel} times the identity matrix. Applying $\bar\partial_E$ to the section $u(z)$ in \eqref{eq:source and output of the normalized Dolbeault inverse} differentiates the kernel in its first variable. Thus, the operator identity \eqref{eq:projected right inverse identity for the Dolbeault operator} gives
\begin{equation}\label{eq:distributional equation for the kernel of the projected Dolbeault inverse}
\bar\partial_{E,z}\mbf{K}_E(z,z')=\delta^{(1)}_{\Delta_C,E}(z,z')-\Pi_E^{(1)}(z,z').
\end{equation}
All three terms in \eqref{eq:distributional equation for the kernel of the projected Dolbeault inverse} are distributional sections of $(E\otimes\overline{K_C})\boxtimes(E^*\otimes K_C)$. The factor $\overline{K_C}$ is in the output variable, where $\bar\partial_{E,z}$ acts. The delta term fixes the local Cauchy singularity by \eqref{eq:diagonal delta contribution in the scalar kernel derivation}. Away from the diagonal, the Dolbeault derivative in $z$ is $-\Pi_E^{(1)}(z,z')$, where $\Pi_E^{(1)}(z,z')$ is the smooth kernel of the degree-one projection in \eqref{eq:Gram matrix formula for the projections in the general bundle kernel derivation}. If $H^1(C,E)\ne0$, this smooth projection kernel is nonzero somewhere off the diagonal. It therefore accounts for the failure of holomorphy in the first variable there.

\paragraph{Comparison with Meromorphic Kernels.}\label{par:comparison of the 4d htBF propagator with meromorphic kernels} We next ask whether the local Cauchy singularity of $\mbf{K}_E$, encoded in the first term in the right-hand side of \eqref{eq:distributional equation for the kernel of the projected Dolbeault inverse}, can be realized by a meromorphic kernel on all of $X=C\times C$. More precisely, we seek a meromorphic section $S_E$ of the coefficient bundle $\mcal{F}_E$ in \eqref{eq:coefficient bundle and distributional section of the inverse Dolbeault kernel}. It should be holomorphic away from $\Delta_C$ and have a simple pole along $\Delta_C$ with coefficient $\mrm{id}_E$ multiplying $\rd z'/(z-z')$ in a common holomorphic coordinate and frame. We will show that such a section exists precisely when
\begin{equation}\label{eq:vanishing of cohomology groups as condition for the existence of global section S_E}
    H^0(C,E)=H^1(C,E)=0.
\end{equation}
In that case, $\mbf{K}_E=-S_E/(2\pi\im)$ in our normalization. The same problem of lifting the identity along the diagonal appears in \S\ref{sec:nondyn_cech_rmat_construction}. The rational example on $\mbb P^1$ is treated in \S\ref{subsubsec:YangDolbeault}.

\smallskip A meromorphic section of $\mcal{F}_E$ with at most a simple pole along $\Delta_C$ and holomorphic elsewhere is a holomorphic section of $\mcal{F}_E(\Delta_C)=\mcal{F}_E\otimes\mcal{O}_X(\Delta_C)$. The restriction of $\mcal{O}_X(\Delta_C)$ to the diagonal is the normal bundle of $\Delta_C$ in $X$, which is isomorphic to $T^{1,0}C$. Pairing it with the $K_C$ factor of $\mcal{F}_E$ identifies the pole coefficient with a section of $\mrm{End}(E)$ on the diagonal. For the inclusion $\iota_\Delta:\Delta_C\hookrightarrow X$, the exact sequence is
\begin{equation}\label{eq:diagonal residue sequence for the bundle of Dolbeault kernels}
\begin{tikzcd} 
0\arrow[r] & \mcal{O}(\mcal{F}_E)\arrow[r] & \mcal{O}(\mcal{F}_E(\Delta_C))\arrow[r,"\mrm{res}_{\Delta_C}"] & \iota_{\Delta*}\mcal{O}(\mrm{End}(E))\arrow[r] & 0. 
\end{tikzcd}
\end{equation}
Here, $\mrm{res}_{\Delta_C}$ takes the coefficient of $\rd z'/(z-z')$. The direct image $\iota_{\Delta*}$ assigns to an open set of $X$ the sections on its intersection with the diagonal. The problem is therefore to find a global section $S_E$ with $\mrm{res}_{\Delta_C}(S_E)=\mrm{id}_E$.

\smallskip On a product of coordinate discs with a common holomorphic frame of $E$, the kernel $\mrm{id}_E\,\rd z'/(z-z')$ has the required coefficient. Choose such local sections $S_i$ on an open cover $\{U_i\}$ of $X$, taking $S_i=0$ on patches disjoint from the diagonal. On an overlap $U_i\cap U_j$ that meets the diagonal, the pole terms of $S_i$ and $S_j$ have the same coefficient and cancel in $S_j-S_i$. On an overlap disjoint from the diagonal, both sections are holomorphic there. Thus, $S_j-S_i$ is holomorphic on every overlap. The differences form a \v{C}ech cocycle representing the image of the identity under the connecting homomorphism
\begin{equation}\label{eq:obstruction class for lifting the identity along the diagonal}
\delta_\Delta:H^0\left(\Delta_C,\mcal{O}(\mrm{End}(E))\right)\longrightarrow H^1\left(X,\mcal{O}(\mcal{F}_E)\right),\qquad \delta_\Delta(\mrm{id}_E)=[\{S_j-S_i\}].
\end{equation}
If the class vanishes, then, after refinement of the open covering $\{U_i\}$ if necessary, there are holomorphic sections $A_i$ of $\mcal{F}_E$ on $U_i$ with $S_j-S_i=A_j-A_i$ on the overlaps. The sections $S_i-A_i$ then agree on overlaps and have the prescribed coefficient of the pole. They glue to the desired section $S_E$. Conversely, a global $S_E$ gives these corrections simply by $A_i=S_i-S_E|_{U_i}$.

\smallskip Suppose such a global section $S_E$ exists. By the local Cauchy identity \eqref{eq:diagonal delta contribution in the scalar kernel derivation}, applying $\bar\partial_E$ in the first variable to $-S_E/(2\pi\im)$ gives the kernel of the identity on $E$-valued $(0,1)$-forms. Using $-S_E/(2\pi\im)$ in the integral \eqref{eq:source and output of the normalized Dolbeault inverse} therefore gives a primitive of every smooth source $\alpha$. Thus, $\bar\partial_E$ is surjective and its cokernel $H^1(C,E)$ vanishes.

\smallskip The same coefficient of the pole also implies $H^0(C,E)=0$. Let $s\in H^0(C,E)$. For fixed $z$, the expression $S_E(z,z')s(z')$ is a meromorphic differential in $z'$ with values in the fixed vector space $E_z$. Its only possible pole is at $z'=z$. Since $\rd z'/(z-z')=-\rd z'/(z'-z)$, the residue in $z'$ is $-s(z)$. By the global residue theorem, the residues of a meromorphic one-form on the compact curve $C$ sum to zero \cite[Prop.~II.5.4]{FarkasKra1992}. We apply the theorem to each component of $S_E(z,z')s(z')$ in a basis of the fixed vector space $E_z$. Here, there is only one possible residue, so $-s(z)=0$. This holds at every $z$, hence $s=0$.

\smallskip Conversely, assume $H^0(C,E)=H^1(C,E)=0$. Serre duality gives the same vanishing for $E^*\otimes K_C$. The K\"unneth formula for $\mcal{F}_E=E\boxtimes(E^*\otimes K_C)$ then gives
\begin{equation}\label{eq:cohomology vanishing for the coefficient bundle of the Dolbeault kernel}
    H^0(X,\mcal{O}(\mcal{F}_E))=H^1(X,\mcal{O}(\mcal{F}_E))=0.
\end{equation}
By \eqref{eq:obstruction class for lifting the identity along the diagonal}, the degree-one vanishing gives $\delta_\Delta(\mrm{id}_E)=0$, so $S_E$ exists. The degree-zero vanishing gives uniqueness, since two such kernels differ by a global holomorphic section of $\mcal{F}_E$. This is the Szeg\H{o} kernel, where we follow the convention of \cite[Sec.~3.4, Def.~3.4.1]{BenZviBiswas200211}. Since $H^1(C,E)=0$, the equation $\bar\partial_Eu=\alpha$ has a solution $u\in\Omega^0(C,E)$ for every source $\alpha\in\Omega^{(0,1)}(C,E)$. Two solutions differ by a holomorphic section of $E$, so $H^0(C,E)=0$ gives uniqueness. Thus, $\mbf{K}_E=-S_E/(2\pi\im)$ is the kernel of the inverse $\bar\partial_E^{-1}$ of the Dolbeault operator. 

\smallskip The auxiliary line bundle $L_{\mrm{aux}}$ we used in the construction of the kernel of the inverse of the Dolbeault operator in \S\ref{sec:kernel for the case of holomorphically nontrivial bundles} is acyclic. It has degree $g-1$ and lies outside the theta divisor, so $H^0(C,L_{\mrm{aux}})=0$. Since $\deg L_{\mrm{aux}}=g-1$, the line-bundle formula in Footnote~\ref{ftn:Riemann Roch formulas on a compact curve} gives $h^0(C,L_{\mrm{aux}})-h^1(C,L_{\mrm{aux}})=0$, hence $H^1(C,L_{\mrm{aux}})=0$. The kernel of $\bar\partial_{L_{\mrm{aux}}}^{-1}$ is given in \eqref{eq:normalized Szego kernel for the auxiliary line bundle}.

\smallskip For the stable adjoint bundles at genus $g>1$, the nonzero group $H^1(C,E)$ in \eqref{eq:first cohomology of the degree zero adjoint bundle} obstructs a global meromorphic kernel with the prescribed pole. The normalized inverse in this case satisfies \eqref{eq:distributional equation for the kernel of the projected Dolbeault inverse} with the nonzero projection onto harmonic $(0,1)$-forms.

\paragraph{Variation of the Propagator with the Holomorphic Bundle.}\label{par:variation of the 4d htBF propagator with the holomorphic bundle} So far we have fixed the holomorphic background $P_0$ on $C$ and determined the bundle in which $\mbf{K}_E(z,z')$ takes its values. We now vary $P_0$. A varying background changes the fibers in which the kernel takes values and also changes the operator whose kernel we compute.

\smallskip The dependence on the background connection is explicit in the identification \eqref{eq:associated bundle identification by flat surface transport}. In a smooth frame of $E=\g_{P_0}$, the Dolbeault operator of \eqref{eq:holomorphic structure on adjoint and coadjoint bundles} reads
\begin{equation}\label{eq:dependence of the adjoint Dolbeault operator on the background connection}
\bar\partial_E s=\left(\partial_{\bz}s+[\A_{\bz}^{\mrm{cl}},s]\right)\rd\bz .
\end{equation}
Varying the $(0,1)$-connection therefore gives a family of holomorphic structures. We write
\begin{equation}\label{eq:moduli stack of holomorphic principal G bundles on C}
    \mcal{B}\coloneqq\mrm{Bun}_G(C),
\end{equation}
for the moduli stack of holomorphic principal $G$-bundles on $C$. In the fixed smooth bundle sector, we use the component containing $P_0$ as described in \S\ref{sec:role of the kernel of the inverse of Dolbeault operator}, under \hyperref[par:topological and holomorphic triviality of the coefficient bundle]{Topological and Holomorphic Triviality}. For a complex manifold $B$, a map $f:B\to\mcal{B}$ specifies a family $P_B$ of holomorphic principal $G$-bundles on $C\times B$. The universal bundle $\mcal{P}$ on $C\times\mcal{B}$ is the family corresponding to the identity map of $\mcal{B}$. In particular,
\begin{equation}\label{eq:universal principal bundle and adjoint bundle on a family}
P_B\simeq(\mrm{id}_C\times f)^*\mcal{P},\qquad \mcal{E}\coloneqq\mcal{P}\times_G\g,\qquad \mcal{E}_B\coloneqq P_B\times_G\g .
\end{equation}
We denote the restriction of $\mcal{E}_B$ to $C\times\{b\}$ by $E_b$.

\smallskip The kernel has a source point and an output point on $C$, both with the same background parameter. Its base is therefore
\begin{equation}\label{eq:product space C x C x Bun_G(C)}
    X_{\mcal{B}}\coloneqq C\times C\times\mcal{B},
\end{equation}
with the two projections in the Cartesian square
\begin{equation}\label{eq:relative square of the curve over the moduli stack of holomorphic bundles}
\begin{tikzcd}
X_{\mcal{B}}\arrow[r,"e_2"]\arrow[d,"e_1"'] & C\times\mcal{B}\arrow[d]
\\
C\times\mcal{B}\arrow[r] & \mcal{B}.
\end{tikzcd}
\end{equation}
Here, $e_i$ retains point $i$ of the curve and the common background. Let $p_C:C\times\mcal{B}\to C$ be the projection. The coefficient bundle in \eqref{eq:coefficient bundle and distributional section of the inverse Dolbeault kernel} then extends to $X_{\mcal{B}}$ as
\begin{equation}\label{eq:coefficient bundle for the family of Dolbeault kernels over the moduli stack}
\mcal{F}_{\mcal{E}}\coloneqq e_1^*\mcal{E}\otimes e_2^*(\mcal{E}^*\otimes p_C^*K_C).
\end{equation}
For the family over $B$, write
\begin{equation}\label{eq:relative square and coefficient bundle over a family}
X_B\coloneqq C\times C\times B,\qquad \mcal{F}_B\coloneqq(\mrm{id}_{C\times C}\times f)^*\mcal{F}_{\mcal{E}}.
\end{equation}
The fiber of $\mcal{F}_B$ at $(z,z',b)$ is $(E_b)_z\otimes(E_b)_{z'}^*\otimes K_{C,z'}$, as required for the kernel of an operator with source at $z'$ and output at $z$.

\smallskip We now ask how the kernel changes when the holomorphic bundle $E_b$ varies. At each $b\in B$, write $D_b\coloneqq\bar\partial_{E_b}$ and denote its normalized inverse by $Q_b$. We begin with what the inverse does to a source. Given a smooth family of $E_b$-valued $(0,1)$-forms $\alpha_b$, our first aim is to show that the sections $u_b=Q_b\alpha_b$ depend smoothly on the point $z\in C$ and on the parameter $b$ together.

\smallskip To specify $u_b$, we first subtract the harmonic representative of the Dolbeault class of $\alpha_b$. The resulting source is exact, so it has a primitive. Any two primitives differ by a holomorphic section, and we choose the one orthogonal to the holomorphic sections. These two steps use Hermitian metrics. We fix the metric on $C$ and choose metrics on $E_b$ that vary smoothly with $b$. Let $\Pi_b^{(1)}$ be the orthogonal projection onto the harmonic $(0,1)$-forms and $\Pi_b^{(0)}$ the orthogonal projection onto the holomorphic sections associated with the point $b\in B$. The two conditions on $u_b$ are then
\begin{equation}\label{eq:normalized Dolbeault equation for a family of sources}
D_bu_b=\alpha_b-\Pi_b^{(1)}\alpha_b,\qquad \Pi_b^{(0)}u_b=0.
\end{equation}
The operator that gives this solution is
\begin{equation}\label{eq:normalized inverse for a smooth family of Dolbeault operators}
Q_b\coloneqq\bar\partial_{E_b}^{-1}=D_b^*T_b^{-1},\qquad T_b\coloneqq D_bD_b^*+\Pi_b^{(1)}.
\end{equation}
The added projection makes $T_b$ the identity on the harmonic forms, where $D_bD_b^*$ vanishes. On their orthogonal complement, $T_b$ is the degree-one Dolbeault Laplacian.

\smallskip As $b$ varies, the spaces onto which we project can vary as well. We assume that their dimensions, $h^0(C,E_b)$ and $h^1(C,E_b)$, are locally constant on $B$. This holds on the stable locus for the semisimple group considered in this work by \eqref{eq:vanishing of holomorphic adjoint sections for stable semisimple backgrounds} and \eqref{eq:first cohomology of the degree zero adjoint bundle}. We first show that the two projections vary smoothly with $b$ under this assumption. To see why the two projections vary smoothly, we look for bases of their images that vary smoothly with $b$. In degree zero, the image is $H^0(C,E_b)$. Since its dimension is locally constant, Grauert's theorem \cite[\S7, Satz~5]{Grauert196012} gives, near each point of $B$, holomorphic families of sections that form a basis of $H^0(C,E_b)$ at every $b$.

\smallskip In degree one, the image consists of harmonic $(0,1)$-forms, which are defined using the metrics. We obtain a basis of this space from holomorphic sections of the dual bundle $E_b^*\otimes K_C$. By Serre duality, the dimension of $H^0(C,E_b^*\otimes K_C)$ is $h^1(C,E_b)$, so Grauert's theorem again gives a local holomorphic basis, which we denote by $\lambda_{a,b},\,a=1,\ldots,h^1(C,E_b)$. For each $\lambda_{a,b}$, let $\eta_{a,b}$ be its metric representative as in \eqref{eq:metric representative of the integrated pairing with a dual holomorphic section}, defined by
\begin{equation}\label{eq:harmonic forms from dual holomorphic sections in a family}
\langle\eta_{a,b},\alpha\rangle_{L^2,b}=\bigintsss_C\langle\lambda_{a,b},\alpha\rangle,\qquad \alpha\in\Omega^{(0,1)}(C,E_b).
\end{equation}
When $\alpha=D_bs$, the integral vanishes by Stokes' theorem because $\lambda_{a,b}$ is holomorphic. Thus, $\eta_{a,b}$ lies in $\ker D_b^*$. The assignment $\lambda\mapsto\eta_\lambda$ in \eqref{eq:harmonic forms from dual holomorphic sections in a family} is conjugate-linear and injective. Indeed, if $\eta_\lambda=0$, then the Serre pairing of $\lambda$ with every class in $H^1(C,E_b)$ vanishes, so $\lambda=0$ by nondegeneracy. Since $H^0(C,E_b^*\otimes K_C)$ and $\ker D_b^*$ have the same dimension, the forms $\eta_{a,b}$ form a basis of the harmonic space. The passage from $\lambda_{a,b}$ to $\eta_{a,b}$ uses the metrics pointwise on $C$, so the resulting forms vary smoothly with $b$.

\smallskip In each degree, the Gram matrix records the $L^2$ inner products of the chosen basis elements, as in Appendix~\S\ref{sec:proof of the kernel formula for a general holomorphic bundle}, under \hyperref[par:Gram matrices for the projections in the general bundle kernel derivation]{The Orthogonal Projections}. Its entries vary smoothly with $b$, and it is invertible because the elements form a basis at each $b$. The projection formula \eqref{eq:Gram matrix formula for the projections in the general bundle kernel derivation} expresses each projection in terms of these basis elements and the inverse Gram matrix. Consequently, the kernels of $\Pi_b^{(0)}$ and $\Pi_b^{(1)}$ are smooth in the two curve variables and in $b$.

\smallskip We next compare the solution $u_b$ with the one at a fixed background $b_*$. Near $b_*$, choose a smooth identification of the bundles $E_b$ with $E_{b_*}$, so that all the operators act on sections and forms of the same smooth bundle. Write $D_*$, $Q_*$, and $\Pi_*^{(0)}$ for the operators at $b_*$. The operators $D_b$ and $D_*$ obey the same Leibniz rule, so their difference acts by multiplication. We write
\begin{equation}\label{eq:comparison of nearby Dolbeault operators on a fixed smooth bundle}
D_b s=D_*s+a_b s,\qquad a_b\in\Omega^{(0,1)}\bigl(C,\mrm{End}(E_{b_*})\bigr),\qquad a_{b_*}=0.
\end{equation}

\smallskip The aim is to express $u_b$ using the inverse $Q_*$ at the reference background. Apply $Q_*$ to the first equation in \eqref{eq:normalized Dolbeault equation for a family of sources}. Using the projected left inverse identity \eqref{eq:projected left inverse identity for the Dolbeault operator}, we get
\begin{equation}\label{eq:application of the reference inverse to the projected source}
u_b-\Pi_*^{(0)}u_b+Q_*(a_bu_b)=Q_*(1-\Pi_b^{(1)})\alpha_b.
\end{equation}
Since $\Pi_b^{(0)}u_b=0$, we can add this term on the left and write the equation as
\begin{equation}\label{eq:normalized Dolbeault solution in terms of the reference inverse}
u_b=v_b-Y_bu_b,\qquad v_b\coloneqq Q_*(1-\Pi_b^{(1)})\alpha_b,\qquad Y_bu\coloneqq Q_*(a_bu)+(\Pi_b^{(0)}-\Pi_*^{(0)})u .
\end{equation}
Thus, $v_b$ is obtained by applying the fixed inverse to the projected source at $b$. At $b=b_*$ the correction $Y_b$ vanishes, so the equation reduces to $u_{b_*}=v_{b_*}$. To solve it for nearby $b$, we need to control the size of that correction. To control $Y_b$, we first ask how large a section $Q_*\alpha$ can be for a given source $\alpha$. In fixed charts and frames on $C$, write $\|\cdot\|_k$ for the maximum of the absolute values of the coefficients and their derivatives through order $k$, taken on compact subsets that cover $C$. Near the diagonal, the kernel of $Q_*$ is a Cauchy kernel plus a smooth term, as shown in Appendix~\S\ref{sec:proof of the kernel formula for a general holomorphic bundle}, under \hyperref[par:absence of auxiliary poles in the normalized general bundle kernel]{Regularity Away from the Diagonal}. In a coordinate disk, localize the source with a smooth cutoff that equals one near the output point. Let $g$ be a coefficient of the localized source, extended by zero outside the disk. Up to a constant, the contribution of the Cauchy pole and its derivatives are
\begin{eqaligned}\label{eq:reference Cauchy integral in translated coordinates}
I_g(z)&=\bigintsss_{\C}\frac{g(z')}{z'-z}\,\rd^2z'
       =\bigintsss_{\C}\frac{g(z+\xi)}{\xi}\,\rd^2\xi,
\\
\partial^\beta I_g(z)&=\bigintsss_{\C}\frac{(\partial^\beta g)(z+\xi)}{\xi}\,\rd^2\xi,\qquad |\beta|\leq k.
\end{eqaligned}
Here, $\xi=z'-z$ and $\partial^\beta$ denotes derivatives in the real coordinates of $z$. For $z$ in a smaller disk, the translated supports lie in a fixed bounded set. The integrability of $1/|\xi|$ on that set justifies differentiation under the integral. Each derivative of order $|\beta|$ uses at most $|\beta|$ derivatives of the source. The smooth part of the kernel also satisfies such a bound. Thus, for each $k$, there is a constant $c_k$ such that
\begin{equation}\label{eq:bound for the inverse at the reference background}
\|Q_*\alpha\|_k\leq c_k\|\alpha\|_k.
\end{equation}

\smallskip We now apply this bound to the two terms defining $Y_b$ in \eqref{eq:normalized Dolbeault solution in terms of the reference inverse}. The product rule bounds the derivatives of $a_bu$ in terms of those of $a_b$ and $u$. For the projection difference, derivatives in the output variable act on its smooth integral kernel. Both $a_b$ and the kernel of $\Pi_b^{(0)}-\Pi_*^{(0)}$ tend to zero with their derivatives as $b\to b_*$. It follows that
\begin{equation}\label{eq:smallness of the correction to the reference Dolbeault solution}
\|Y_bu\|_k\leq r_k(b)\|u\|_k,\qquad r_k(b)\longrightarrow 0\quad\text{as }b\to b_* .
\end{equation}
For each fixed $k$, we can therefore choose a neighborhood of $b_*$ in which every application of $Y_b$ contributes a factor of at most $r$ for some $r<1$.

\smallskip We can now solve \eqref{eq:normalized Dolbeault solution in terms of the reference inverse} by successive substitution. Substituting $u_b=v_b-Y_bu_b$ once into the right-hand side gives $u_b=v_b-Y_bv_b+Y_b^2u_b$. After $N+1$ steps we have
\begin{equation}\label{eq:finite iteration for the normalized Dolbeault solution}
u_b=\sum_{n=0}^{N}(-Y_b)^n v_b+(-Y_b)^{N+1}u_b.
\end{equation}
By \eqref{eq:smallness of the correction to the reference Dolbeault solution}, the remainder is bounded by $r^{N+1}\|u_b\|_k$ near $b_*$, with $r<1$. At each such $b$ it tends to zero, and hence
\begin{equation}\label{eq:series for the normalized Dolbeault solution}
u_b=\sum_{n=0}^{\infty}(-Y_b)^n v_b.
\end{equation}

\smallskip To see why the sum is smooth in $b$, consider what happens when we differentiate a term. Each derivative acts on one of the $n$ copies of $Y_b$ or on $v_b$. For any fixed order of differentiation, the differentiated factors are bounded on a smaller neighborhood of $b_*$, since the coefficients and kernels defining them vary smoothly. After $p$ derivatives there are at most $(n+1)^p$ terms, and at least $n-p$ copies of $Y_b$ in each term are still undifferentiated. For $n\geq p$, these copies give a factor of at most $r^{n-p}$. The resulting bounds are summable in $n$, so the differentiated series converges uniformly in $\|\cdot\|_k$. Since $k$ and $p$ can be chosen arbitrarily, $u_b=Q_b\alpha_b$ varies smoothly over $C$ and $B$. 

\smallskip Let $\mbf{K}_b$ be the kernel of $Q_b=\bar\partial^{-1}_{E_b}$, the inverse of the Dolbeault operator associated with the holomorphic bundle $E_b$. We have shown that the output $Q_b\alpha_b$ varies smoothly with $b$ whenever the source $\alpha_b$ does. To express this result in terms of the kernel, we test it over both variables in $C\times C$. For a smooth family of sources $\alpha_b$ and a smooth family of output test sections $\psi_b$, the defining identity \eqref{eq:distributional pairing that characterizes the Schwartz kernel} gives
\begin{equation}\label{eq:Schwartz kernel pairing for the family of Dolbeault inverses}
\left\langle\mbf{K}_b,\psi_b\boxtimes\alpha_b\right\rangle
=\left\langle Q_b\alpha_b,\psi_b\right\rangle .
\end{equation}
The right-hand side is smooth in $b$. For a general test section, work in local frames and temporarily denote its first curve variable in $C\times C$ by $w$. Its coefficients in the second variable are smooth sources indexed by $(w,b)$. Applying $Q_b$ to these sources gives sections whose values at $z$ vary smoothly with $(z,w,b)$. The argument for \eqref{eq:series for the normalized Dolbeault solution} applies because $Y_b$ is independent of $w$, so derivatives in $w$ act only on the sources. Setting $z=w$, pairing with the output covectors, and integrating in $w$ gives the kernel pairing. This pairing is smooth in $b$.

\smallskip Write $\mcal{D}'_{X_B/B}(\mcal{F}_B)$ for the sheaf of families of distributional sections $S_b$ on the fibers $C\times C$ of $X_B\to B$ for which
\begin{equation}\label{eq:smooth test pairings for distributions along the two curve variables}
b\longmapsto\left\langle S_b,\varphi_b\right\rangle\quad\text{is smooth}
\end{equation}
for every smooth family of test sections $\varphi_b$ with compact support in $C\times C$, locally uniform in $b$. The kernels $\mbf{K}_b$ thus define a section
\begin{equation}\label{eq:normalized Dolbeault kernel as a section over a family}
\mbf{K}_B\in\Gamma\left(X_B,\mcal{D}'_{X_B/B}(\mcal{F}_B)\right).
\end{equation}
For distinct spectral points, we use the open subset
\begin{equation}\label{eq:complement of the relative diagonal over a family}
X_B^\circ\coloneqq X_B\setminus(\Delta_C\times B).
\end{equation}
The restriction of $\mbf{K}_B$ to $X_B^\circ$ is a smooth section of $\left.\mcal{F}_B\right|_{X_B^\circ}$. This is the restriction evaluated in the crossing of two lines at distinct spectral points. \eqref{eq:normalized Dolbeault kernel as a section over a family} is the sheaf-theoretic description of the propagator of 4d HT BF theory that we were looking for. The next task is to determine the classical $R$-matrix, which is the content of \S\ref{sec:R-matrices from 4d holomorphic-topological BF theory}.

\section{\texorpdfstring{$R$}{}-Matrix from 4d Holomorphic-Topological BF Theory}
\label{sec:R-matrices from 4d holomorphic-topological BF theory}

In this section, we compute the classical $r$-matrix from a crossing of two line defects on $\Sigma=\mbb R^2$ in the background $(\A^{\mrm{cl}},0)$. The two lines lie at distinct points of $C$, and their projections to $\Sigma$ cross transversely. At order $\hbar$, the contribution joining the two lines is a single exchange of the propagator \eqref{eq:factorized propagator for connection components along Sigma}, pairing an $\A$ insertion on one line with a $\B$ insertion on the other. This is the BF analogue of the crossing calculation in four-dimensional Chern--Simons theory \cite[Sec.~4]{CostelloWittenYamazaki201709}. We first describe the higher-genus setting, then define the line defects and compute their crossing. 

\subsection{Classical \texorpdfstring{$r$}{r}-Matrices on Higher-Genus Curves}\label{sec:classical r matrices on higher genus curves}

In a holomorphic-topological gauge theory on $\Sigma\times C$, the point $p\in C$ at which a line is inserted serves as its spectral parameter. Two lines can cross in their projections to $\Sigma$ while lying at distinct points $p_1,p_2\in C$. With the endpoint frames and the normalization specified below, the crossing operator has an expansion
\begin{equation}\label{eq:classical coefficient of a crossing at two spectral points}
\mcal R_{12}(p_1,p_2)=\mbf{1}_{V_1\otimes V_2}+\hbar\varepsilon_{12}\,r_{12}(p_1,p_2)+O(\hbar^2),
\end{equation}
where $V_i$ is the representation space of line $i$ and $\varepsilon_{12}$ is the sign of the oriented crossing, defined in \eqref{eq:surface delta integral gives the oriented crossing sign for htBF lines}. We compute $r_{12}$ at a fixed background $(\A^{\mrm{cl}},0)$ in \S\ref{sec:classical r matrix from crossing line defects of 4d htBF theory}.

\paragraph{Spectral Parameters in Four-Dimensional Chern--Simons Theory.}\label{par:spectral parameters in four dimensional Chern Simons theory and the genus restriction} The Belavin--Drinfeld classification concerns nondegenerate meromorphic solutions of the classical Yang--Baxter equation in difference form, with values in $\g\otimes\g$ for a complex simple Lie algebra $\g$ \cite{BelavinDrinfeld198207,BelavinDrinfeld198307,BelavinDrinfeld199808}. Here, nondegeneracy means that contraction with $r(z)$ gives an isomorphism $\g^*\to\g$ for generic $z$. The three types of solutions are rational, trigonometric, and elliptic \cite[Sec.~2.2]{CostelloWittenYamazaki201709}. For the classical Yang--Baxter equation in difference form, see \S\ref{sec:classification of curves of spectral parameters and its limitations}.

\smallskip The corresponding geometric data in the four-dimensional Chern--Simons construction are $(\C,\rd z)$, $(\C^\times,\rd z/z)$, and $(E_\tau,\rd z)$, where $E_\tau$ is an elliptic curve \cite[Sec.~3.2, Eqs.~(3.13)--(3.14)]{CostelloWittenYamazaki201709}. The group actions preserving the differential account for the dependence on a difference, or on a ratio in the multiplicative coordinate on $\C^\times$. In this construction the differential $\omega$ can have poles on the compactification $\overline C$, and one works with choices for which it has no zeros. The divisor identity $\deg(\mrm{div}(\omega))=2g(\overline C)-2$ then forces $g(\overline C)\leq 1$. In genus zero, the total pole order is two, and in genus one the differential is holomorphic. This genus bound is a condition on the data entering the gauge theory.

\smallskip The ordinary quantum Yang--Baxter equation also makes sense with three independent spectral points $p_1,p_2,p_3\in C$. If $R_{\mrm{rat}}$ is a rational difference-form solution and $f:C\to\mbb P^1$ is a nonconstant meromorphic map, then $R_C(p,q)=R_{\mrm{rat}}(f(p)-f(q))$ satisfies the equation by substitution of $f(p_i)$ for the three spectral parameters. On a compact curve of positive genus, any such nonconstant map has degree greater than one. If $R_{\mrm{rat}}$ has a pole at zero, distinct points in the same generic fibre of $f$ then give poles away from the diagonal in $C\times C$. The dependence on $C$ factors through $f$, and the pole locus records this choice of map. Further examples are discussed in \S\ref{sec:possibility of higher genus curves of spectral parameters}.

\paragraph{Classical \texorpdfstring{$r$}{r}-Matrices and Holomorphic Bundles.}\label{par:classical r matrices and holomorphic bundle moduli on higher genus curves} Higher-genus examples arise from the geometry of holomorphic bundles. Felder constructs dynamical $r$-matrices and uses them to express the connection on the bundle of Wess--Zumino--Witten conformal blocks \cite[Thms.~4.5 and 5.2]{Felder199609}. Dolgushev uses Tyurin data to describe the Poisson brackets of the Lax differential of the Hitchin system \cite[Sec.~2, Eqs.~(16), (19)--(20)]{Dolgushev200209}. Using loop group uniformization near a regularly stable bundle, one can construct an $r$-matrix whose compatibility equation contains derivatives in the bundle moduli \cite[Thm.~3.3, Eq.~(3.28), and Thm.~3.6]{Abedin202401}. Those derivatives vary the holomorphic bundle at fixed spectral points. For the construction by loop group uniformization, see \S\ref{sec:dyn_cech_rmat_construction}.

\smallskip A kernel with values in $\g\otimes\g^*$ over a formal chart of the moduli of regularly stable bundles is constructed in \cite{AbedinNiu202411}. Both spectral variables lie in a formal disc at a chosen point of $C$. The skew combination has the split Casimir as its polar coefficient and satisfies a spectral classical dynamical Yang--Baxter equation \cite[Sec.~3.3, Prop.~3.5, Eqs.~(3.34)--(3.37)]{AbedinNiu202411}. In local frames on $C$, the two mixed terms of the HT BF crossing have the same tensor types as those in the skew kernel, namely $\g\otimes\g^*$ and $\g^*\otimes\g$. For lines without derivative couplings, take the coefficient of the $\B$ term to be one, as in \eqref{eq:line defects in 4d HT BF theory}. With $K_C$ trivialized locally by $\rd z$, the coefficient of the pole in \eqref{eq:diagonal singularity of the classical r-matrix crossing in a holomorphic frame} is the image of the split Casimir of $\g\ltimes\g^*$ under the two line representations.

\paragraph{The Crossing in 4d Holomorphic-Topological BF Theory.}\label{par:higher genus Dolbeault kernel and the classical crossing} In the action for 4d HT BF theory  \eqref{eq:classical action of 4d htBF theory}, the holomorphic one-form leg needed for the integral is carried by $\B$ itself. Its pairing with the partial curvature defines a four-form on $\Sigma\times C$ for any genus of $C$. Higher genus enters the crossing through the propagator on the holomorphic curve. At the background $(\A^{\mrm{cl}},0)$, let $P_0$ be the induced holomorphic $G$-bundle on $C$ and set $E=\g_{P_0}$. The factor along $C$ in the propagator \eqref{eq:factorized propagator for connection components along Sigma} is the kernel $\mbf{K}_E$ of the projected inverse of $\bar\partial_E$. At distinct points, $\mbf{K}_E(p_1,p_2)$ lies in $E_{p_1}\otimes E_{p_2}^*\otimes K_{C,p_2}$ and pairs an $\A$ insertion on the first line with a $\B$ insertion on the second.

\smallskip For the stable backgrounds used here, semisimplicity gives $H^0(C,E)=0$, and the adjoint bundle has degree zero. By Riemann--Roch, $h^1(C,E)=(g-1)\mrm{rk}(E)$, which is positive for $g>1$. For an $E$-valued $(0,1)$-form $\alpha$ orthogonal to the harmonic forms, the projected inverse gives the unique section $s$ with $\bar\partial_E s=\alpha$. It sends harmonic sources to zero. In its distributional kernel equation \eqref{eq:distributional equation for the kernel of the projected Dolbeault inverse}, the delta distribution on the diagonal fixes the local Cauchy pole. Away from the diagonal the equation reads
\begin{equation}\label{eq:off diagonal Dolbeault equation for the higher genus crossing kernel}
\bar\partial_{E,z}\mbf{K}_E(z,w)=-\Pi_E^{(1)}(z,w),\qquad z\ne w,
\end{equation}
where $\Pi_E^{(1)}(z,w)$ is the smooth kernel of the projection onto harmonic $E$-valued $(0,1)$-forms. The projection has positive rank, so its smooth kernel is nonzero on an open set of $C\times C$ off the diagonal. The projected inverse therefore has a nonzero Dolbeault derivative there. The mixed contractions inherit the local pole, while their dependence on $P_0$ at separated spectral points involves the full normalized kernel.

\smallskip The space $H^1(C,E)$ describes first-order changes of the holomorphic structure on $P_0$ modulo infinitesimal gauge transformations. Over a family with locally constant cohomology dimensions and chosen Hermitian metrics, \eqref{eq:normalized Dolbeault kernel as a section over a family} describes how the factor of the propagator along $C$ varies as the holomorphic bundle moves in moduli.

\smallskip The gauge-fixing condition \eqref{eq:gauge conditions on antiholomorphic connection and coadjoint fluctuation} imposes $\bar\partial_E^*(\A'_{\bz}\rd\bz)=0$, so the $(0,1)$-connection fluctuation is harmonic along $C$. In the calculation involving two crossing lines, we fix the background and hold this harmonic fluctuation fixed together with the component of the coadjoint-valued field that pairs with it in the quadratic action \eqref{eq:quadratic classical action at zero coadjoint background}. These are the residual fields relevant to the crossing. They are left outside the block inverted in \eqref{eq:inverse of the kinetic block for connection components along Sigma}. Deriving a dynamical Yang--Baxter equation would require a three-line comparison that accounts for how the line operators act on these modes.

\subsection{Gauge-Invariant Line Defects}\label{sec:gauge invariant line defects}

Let $\gamma:I\to\Sigma$ parametrize an oriented curve $\mscr{C}$, with $I=[a_-,a_+]$ and parameter $\tau$. At a fixed point $p\in C$, the line in $M$ is given by $\iota_p(\tau)\coloneqq(\gamma(\tau),p)\in \Sigma \times C$. Choose a trivialization of $P$ along the line. The partial connection contributes its component $\A_\tau$ tangent to the line. In the component form of \eqref{eq:componets of fields of 4d thBF theory}, this gives
\begin{eqaligned}\label{eq:adjoint components restricted to a line at a fixed spectral point}
\iota_p^*\A=\A_\tau\rd\tau,\qquad \A_\tau=\dot x\A_x+\dot y\A_y.
\end{eqaligned}
For $\B$, we contract the leg along $\Sigma$ with the tangent to $\gamma$ and keep the holomorphic leg on $C$. 
\begin{equation}\label{eq:coadjoint components restricted to a line at a fixed spectral point}
\beta_\tau\coloneqq\B_{(\gamma(\tau),p)}\left((\dot\gamma(\tau),0),\cdot\right)\Big|_{T_p^{1,0}C}=\B_{\tau z}\left.\rd z\right|_p,\qquad \B_{\tau z}\coloneqq\dot x\B_{xz}+\dot y\B_{yz}.
\end{equation}
Here, $T_p^{1,0}C$ is the holomorphic tangent space at $p\in C$, $(x(\tau),y(\tau))$ are the local coordinates of $\gamma(\tau)$, the dots denote derivatives with respect to $\tau$, and the field components are evaluated at $(\gamma(\tau),p)$. The ordinary pullback of the two-form $\B$ to $I$ is zero. The contraction in \eqref{eq:coadjoint components restricted to a line at a fixed spectral point} gives the one-form $\beta_\tau\rd\tau$ on $I$ with values in $\g^*\otimes K_{C,p}$, where $K_{C,p}$ is the fiber of the canonical bundle at $p$. The component $\B_{z\bz}$ makes no contribution because both of its legs are on $C$.

\subsubsection{Line Defects Associated with Cotangent Lie Algebra}\label{sec:line defects associated with Cotangent Lie algebra}

The two components in \eqref{eq:adjoint components restricted to a line at a fixed spectral point} and \eqref{eq:coadjoint components restricted to a line at a fixed spectral point} combine into a connection along the line for the group
\begin{equation}\label{eq:semidirect product gauge group at the spectral point of a line defect}
H_p\coloneqq G\ltimes\left(\g^*\otimes K_{C,p}\right).
\end{equation}
The second factor is additive, and $G$ acts on it by the coadjoint action on $\g^*$. The bracket on the Lie algebra of $H_p$ is \eqref{eq:cotangent Lie algebra bracket for gauge transformations}, with the coadjoint summand tensored with $K_{C,p}$. A choice of basis of $K_{C,p}$ identifies $H_p$ with the gauge group $\msf G$ in \eqref{eq:combined gauge group of 4d HT BF theory}. Choose a holomorphic representation $\rho:H_p\to\mrm{GL}(V)$ on a finite-dimensional complex vector space $V$\footnote{Infinite-dimensional representations occur, for example, in noncompact $\mrm{SL}(2,\mbb{R})$ spin chains \cite[Sec.~2.1]{DerkachovKorchemskyManashov200210}. For an infinite-dimensional representation on the line, one would also need to specify a space on which the path-ordered exponential is well defined.}, and let $\rho_*$ denote its differential at the identity. The associated vector bundle over $I$ is
\begin{equation}\label{eq:associated vector bundle for a line defect at a fixed spectral point}
E^{\iota}_{\rho,p}\coloneqq\left(\iota_p^*P\right)\times_G V,
\end{equation}
where $G$ acts on $V$ by $g\mapsto\rho(g,0)$. Extending the structure group gives the principal $H_p$-bundle $(\iota_p^*P)\times_G H_p$. Its associated vector bundle is identified with $E^{\iota}_{\rho,p}$ by the map $[[q,h],v]\mapsto[q,\rho(h)v]$, where $q\in\iota_p^*P$, $h\in H_p$, and $v\in V$. The $H_p$-quotient allows us to take $h$ to be the identity, leaving the $G$-quotient that defines $E^{\iota}_{\rho,p}$. In the chosen trivialization, the line operator is
\begin{equation}\label{eq:line defects in 4d HT BF theory}
\mcal W[\A,\B;\mscr{C},p]\coloneqq\mrm{P}\exp\left(-\bigintsss_I\rho_*\left(\iota_p^*\A,\beta_\tau\rd\tau\right)\right).
\end{equation}
Here, $\mrm{P}\exp$ denotes the path-ordered exponential from $a_-$ to $a_+$. In components, this is
\begin{equation}\label{eq:explicit form of line defects}
\mcal W[\A,\B;a_-,a_+]=\mrm{P}\exp\left(-\bigintsss_{a_-}^{a_+}\rho_*\left(\A_\tau,\B_{\tau z}\left.\rd z\right|_p\right)\rd\tau\right),
\end{equation}
where $p$, $\gamma$, and $\rho$ are understood in the notation on the left.

\smallskip For fixed $p$ and $\rho$, let $\msf C_{u,\tau}\coloneqq(\A_\tau,u\beta_\tau)$, with $u\in\C$. The line connection $\msf C_{u,\tau}\rd\tau$ defines the family of lines,
\begin{equation}\label{eq:line defects W_{u}}
\mcal W_u[\A,\B;a_-,a_+]\coloneqq\mrm{P}\exp\left(-\bigintsss_{a_-}^{a_+}\rho_*(\msf C_{u,\tau})\rd\tau\right),
\end{equation}
which we call generalized Wilson lines for $H_p$. The value $u=1$ gives \eqref{eq:explicit form of line defects}. At $u=0$, we recover the ordinary Wilson line for the restriction of $\rho$ to $G$. The complex parameter $u$ sets the coefficient of the $\B$ term, and $p$ fixes the position of the line on $C$.

\smallskip For an ordinary gauge transformation, set $R_g(\tau)\coloneqq\rho(g(\tau),0)$. By \eqref{eq:gauge transformations of A and B}, the two components of the line connection in the representation $\rho$ transform as
\begin{eqaligned}\label{eq:ordinary gauge transformations of the represented components along a line defect}
\rho_*(\A_\tau^g,0)&=R_g\rho_*(\A_\tau,0)R_g^{-1}-\frac{\rd R_g}{\rd\tau}R_g^{-1},
\\ 
\rho_*(0,\beta_\tau^g)&=R_g\rho_*(0,\beta_\tau)R_g^{-1}.
\end{eqaligned}
The line operator sends $v(a_-)$ to $v(a_+)$, where $v:I\to V$ solves $\rd v/\rd\tau+\rho_*(\msf C_{u,\tau})v=0$. Differentiating $R_gv$ gives the extra term $(\rd R_g/\rd\tau)v$. When $\rho_*(\A_\tau^g,0)$ acts on $R_gv$, its derivative term contributes $-(\rd R_g/\rd\tau)v$, so the two terms cancel. If we keep only the $\B$ term, the equation is covariant under an ordinary gauge transformation precisely when $R_g$ is constant along the line. 

\smallskip Whether $\mcal W_u$ has a well-defined limit as $u\to\infty$ is a separate question. We can ask the following question: Can the representation $\rho$ carried by the line make the $\A$ term vanish while retaining a nonzero $\B$ term? For this to happen, $\rho_*(a,0)$ must vanish for every $a\in\g$, and $\rho_*(0,\lambda)$ must be nonzero for some $\lambda\in\g^*\otimes K_{C,p}$. The mixed bracket in \eqref{eq:cotangent Lie algebra bracket for gauge transformations} gives
\begin{equation}\label{eq:compatibility of the adjoint and coadjoint representation maps on a line}
\left[\rho_*(a,0),\rho_*(0,\lambda)\right]=\rho_*(0,\mrm{ad}_a^*\lambda),
\qquad a\in\g,\quad\lambda\in\g^*\otimes K_{C,p}.
\end{equation}
Here, $\mrm{ad}_a^*$ acts on the $\g^*$ factor. If $\rho_*(a,0)=0$ for every $a\in\g$, then $\rho_*(0,\cdot)$ vanishes on the span of all $\mrm{ad}_a^*\lambda$. By the identity $\langle\mrm{ad}_a^*\lambda,b\rangle=-\langle\lambda,[a,b]\rangle$, an element $b\in\g$ pairs to zero with this span exactly when it belongs to the center of $\g$. For semisimple $\g$, the center is zero, so the span is all of $\g^*\otimes K_{C,p}$. Hence, the $\B$ term vanishes as well. As such, there cannot exist generalized Wilson lines with only $\B$ insertion. 

\begin{rmk}[Lines for Reductive Gauge Groups]\label{rmk:line operators for reductive gauge groups}
For reductive $\g$, the same pairing argument identifies the span of the $\mrm{ad}_a^*\lambda$ with the kernel of restriction to the center,
\begin{equation}\label{eq:restriction of the coadjoint line coupling to the center}
\g^*\otimes K_{C,p}\longrightarrow\mfk z(\g)^*\otimes K_{C,p},
\qquad
\lambda\longmapsto\left.\lambda\right|_{\mfk z(\g)}.
\end{equation}
Thus, when $\rho_*(a,0)$ vanishes for every $a\in\g$, the map $\rho_*(0,\cdot)$ factors through this restriction. If $G$ is connected, it fixes the center pointwise and therefore acts trivially on $\mfk z(\g)^*\otimes K_{C,p}$. When the center is nonzero, we can take $G$ to act trivially and choose a nontrivial holomorphic representation of $\mfk z(\g)^*\otimes K_{C,p}$ as a group under addition. For $u\ne 0$, the resulting line couples only to the component of $\B$ dual to the center.\qed
\end{rmk}

\smallskip Let $(g,\varrho)$ be a gauge transformation of the bulk fields. The coadjoint shift acts after the ordinary gauge transformation, so $\B^{g,\varrho}\coloneqq\B^g+\mrm{D}_{\A^g}^*\varrho$. Write $g(\tau)$ for the ordinary gauge transformation along the line and $\eta(\tau)$ for the restriction of the shift parameter $\varrho$ to the line, as a section with values in $\g^*\otimes K_{C,p}$ in the chosen trivialization. The element of $H_p$ acting on the line connection is
\begin{equation}\label{eq:semidirect product gauge transformation along the line}
h_u(\tau)\coloneqq\left(g(\tau),-u\eta(\tau)\right).
\end{equation}
The line operator transforms by the endpoint values of $h_u$,
\begin{equation}\label{eq:combined gauge transformation of line defects W_u}
\mcal W_u[\A^g,\B^{g,\varrho};a_-,a_+]=\rho(h_u(a_+))\mcal W_u[\A,\B;a_-,a_+]\rho(h_u(a_-))^{-1}.
\end{equation}
For the ordinary transformation \eqref{eq:gauge transformations of A and B}, this reads
\begin{equation}\label{eq:gauge transformation of line defects W_{u}}
\mcal W_u[\A^g,\B^g;a_-,a_+]=\rho(g(a_+),0)\mcal W_u[\A,\B;a_-,a_+]\rho(g(a_-),0)^{-1}.
\end{equation}
In particular, for the unscaled line,
\begin{equation}\label{eq:gauge transformation of the line defect}
\mcal W[\A^g,\B^g;a_-,a_+]=\rho(g(a_+),0)\mcal W[\A,\B;a_-,a_+]\rho(g(a_-),0)^{-1}.
\end{equation}
The proof of \eqref{eq:combined gauge transformation of line defects W_u} and its application to the lines below are given in Appendix~\S\ref{sec:lines associated with cotangent Lie algebra}. On a finite interval the line operator is a linear map between the endpoint fibers of the associated bundle \eqref{eq:associated vector bundle for a line defect at a fixed spectral point},
\begin{equation}\label{eq:parallel transport between endpoint fibers of an open line defect}
\mcal W_u[\A,\B;a_-,a_+]:(E^{\iota}_{\rho,p})_{a_-}\longrightarrow(E^{\iota}_{\rho,p})_{a_+}.
\end{equation}
In fixed endpoint frames, its matrix elements are invariant under gauge transformations that act trivially on both endpoint fibers. We can also couple the open line to a vector $v_-\in(E^{\iota}_{\rho,p})_{a_-}$ at the initial endpoint and a covector $\ell_+\in\left((E^{\iota}_{\rho,p})_{a_+}\right)^*$ at the final endpoint. In the chosen frames, take these fields to transform as
\begin{equation}\label{eq:gauge transformations of endpoint fields coupled to an open line defect}
v_-\longmapsto\rho(h_u(a_-))v_-,\qquad \ell_+\longmapsto\ell_+\circ\rho(h_u(a_+))^{-1}.
\end{equation}
The endpoint factors in \eqref{eq:combined gauge transformation of line defects W_u} then cancel in the contraction $\ell_+\left(\mcal W_u[\A,\B;a_-,a_+]v_-\right)$, which is gauge invariant. On a closed line, $\mcal W_u$ is an endomorphism of the fiber at the base point. Its trace is invariant under conjugation.

\smallskip For the crossing on $\Sigma=\mbb{R}^2$ we use curves parametrized by $\R$ that run to infinity at both ends. We fix frames at the two ends and restrict the gauge transformations by
\begin{equation}\label{eq:boundary conditions for gauge invariant line defects}
g(\tau)\longrightarrow 1_G,\qquad \eta(\tau)\longrightarrow 0,\qquad \tau\longrightarrow\pm\infty .
\end{equation}
Here, $1_G$ is the identity element of $G$. In the fixed endpoint frames, we require $\mcal W_u[\A,\B;a_-,a_+]$ to converge as $a_-\to-\infty$ and $a_+\to+\infty$. For example, if $\msf C_{u,\tau}$ has compact support in a trivialization compatible with those frames, the line operator is independent of the endpoints once $[a_-,a_+]$ contains that support. On such a line,
\begin{eqaligned}\label{eq:family of line defects parameterized by C}
\mcal W_u[\A,\B;-\infty,+\infty]&\coloneqq\lim_{\substack{a_-\to-\infty\\a_+\to+\infty}}\mcal W_u[\A,\B;a_-,a_+]
\\
&=\mrm{P}\exp\left(-\bigintsss_{-\infty}^{+\infty}\rho_*\left(\A_\tau,u\B_{\tau z}\left.\rd z\right|_p\right)\rd\tau\right).
\end{eqaligned}
By \eqref{eq:combined gauge transformation of line defects W_u} and \eqref{eq:boundary conditions for gauge invariant line defects},
\begin{equation}\label{eq:gauge invariance line defect}
\mcal W_u[\A^g,\B^{g,\varrho};-\infty,+\infty]=\mcal W_u[\A,\B;-\infty,+\infty].
\end{equation}
This includes the unscaled defect
\begin{equation}\label{eq:gauge-invariant line defect}
\mcal W[\A,\B;-\infty,+\infty]\coloneqq\mcal W_1[\A,\B;-\infty,+\infty].
\end{equation}

\smallskip For an $\A$ insertion at $p$ and a $\B$ insertion at $p'$, the kernel $\mbf{K}_E(p,p')$ in \eqref{eq:factorized propagator for connection components along Sigma} takes values in $E_p\otimes E_{p'}^*\otimes K_{C,p'}$. Choose frames at the two insertions and let $\rho:H_p\to\mrm{GL}(V)$ and $\rho':H_{p'}\to\mrm{GL}(V')$ be the representations on the two lines. In these frames, take a simple tensor $X\otimes\mu$ in this tensor product, with $X\in\g$ and $\mu\in\g^*\otimes K_{C,p'}$. The generator $X$ acts on the first line by $\rho_*(X,0)$. On the second line, $s\mapsto(1_G,s\mu)$ is a one-parameter subgroup of the additive factor of $H_{p'}$. Differentiating its action on $V'$ gives
\begin{equation}\label{eq:infinitesimal action of the coadjoint factor on a line representation}
\rho'_*(0,\mu)=\left.\frac{\rd}{\rd s}\rho'(1_G,s\mu)\right|_{s=0}.
\end{equation}
With coupling $u'$ on the second line, the induced map to $\mrm{End}(V\otimes V')$ sends $X\otimes\mu$ to $\rho_*(X,0)\otimes u'\rho'_*(0,\mu)$.

\smallskip If $\rho'$ factors through $H_{p'}\to G$, then $\rho'(1_G,s\mu)=\mrm{id}_{V'}$ for all $s$, so the derivative vanishes and the line has no $\B$ insertion. In the adjoint representation, the bracket \eqref{eq:cotangent Lie algebra bracket for gauge transformations} gives $\mrm{ad}_{(0,\mu)}(Y,\xi)=(0,-\mrm{ad}_Y^*\mu)$. When $\g$ is non-Abelian, this is nonzero for some $Y$ and $\mu$, so the adjoint representation gives a line with a nontrivial $\B$ coupling for $u'\ne 0$.

\subsubsection{Line Defects Associated with Cotangent Lie Algebra of Takiff Algebra}\label{sec:generalized Wilson lines with holomorphic derivative couplings}

In \eqref{eq:line defects W_{u}}, the line at $p\in C$ couples to the values of $\A_\tau$ and $\beta_\tau$ at $p$. We can also couple the line to finitely many holomorphic derivatives of those fields at the same point. Choose a disk $\mbb D\subset C$ with a holomorphic coordinate $z$ satisfying $z(p)=0$. To take derivatives at $p$, choose a smooth trivialization of the pullback of $P$ by $(\tau,q)\mapsto(\gamma(\tau),q)$ on $I\times \mbb{D}$. For $q\in \mbb{D}$, define $\A_\tau(\tau,q)$ and $\beta_\tau(\tau,q)$ by \eqref{eq:adjoint components restricted to a line at a fixed spectral point} and \eqref{eq:coadjoint components restricted to a line at a fixed spectral point}, with $q$ in place of $p$. In the crossing calculation of \S\ref{sec:classical r matrix from crossing line defects of 4d htBF theory}, the trivialization comes from a holomorphic trivialization of $P_0$ over $\mbb D$, extended along $\Sigma$ by \eqref{eq:principal bundle identification by flat surface transport in full 4d htBF theory}.

\smallskip Fix the highest derivative order $N\geq0$. We keep the Taylor coefficients through degree $N$ by working in the ring
\begin{equation}\label{eq:truncated polynomial ring for derivative couplings on a line}
T_N\coloneqq\C[z]/(z^{N+1}).
\end{equation}
For a smooth field $f(\tau,q)$, its holomorphic jet at $p$ is
\begin{equation}\label{eq:finite holomorphic jet of a smooth field at a spectral insertion}
(j_p^N f)(\tau)\coloneqq\sum_{m=0}^N\left.\frac{z^m}{m!}\partial_z^m f(\tau,q)\right|_{q=p}.
\end{equation}
The derivatives are taken with $\bar z$ held fixed and evaluated at $q=p$. The $z$ on the right is the variable of the resulting polynomial. For $\beta_\tau=\B_{\tau z}\rd z$, we take the jet of $\B_{\tau z}$ and keep the factor $\rd z$.

\smallskip Gauge transformations near $p$ also have Taylor coefficients. Let $G(T_N)$ be the group of $N$-jets at $p$ of holomorphic maps $\mbb{D}\to G$. The group law is induced by pointwise multiplication, followed by truncation modulo $z^{N+1}$. It acts on the coadjoint coefficients by the coadjoint action reduced to the same order. The group of the line we construct below is thus
\begin{equation}\label{eq:semidirect product group of holomorphic jets at a point}
H_p^{(N)}\coloneqq G(T_N)\ltimes\left(\g^*\otimes T_N\,\rd z\right).
\end{equation}
Choose a holomorphic representation $\rho_N:H_p^{(N)}\to\mrm{GL}(V)$. The line connection is now $\msf C_{u,\tau}^{(N)}\coloneqq\left(j_p^N\A_\tau,u(j_p^N\B_{\tau z})\rd z\right)$, and the line operator is
\begin{equation}\label{eq:path ordered line defect with finite holomorphic jets}
\mcal W_u^{(N)}[\A,\B;a_-,a_+]\coloneqq\mrm{P}\exp\left(-\bigintsss_{a_-}^{a_+}\rho_{N,*}\left(\msf C_{u,\tau}^{(N)}\right)\rd\tau\right).
\end{equation}
For example, a term $z^m a$ in $j_p^N\A_\tau$ contributes the matrix $\rho_{N,*}(z^m a,0)$ to the integrand. At $N=0$, the frame $\rd z|_p$ identifies $H_p^{(0)}$ with $H_p$, and \eqref{eq:path ordered line defect with finite holomorphic jets} gives the line operator \eqref{eq:line defects W_{u}}.

\smallskip The Lie algebra of $G(T_N)$ is
\begin{equation}\label{eq:definition of generalized Takiff algebra}
    \g_N\coloneqq\g\otimes T_N,
\end{equation}
the generalized Takiff algebra of $\g$ \cite[Sec.~2]{PanyushevYakimova201710}. Its bracket is $[z^m a,z^n b]=z^{m+n}[a,b]$ modulo $z^{N+1}$. For $N=1$, this is the ordinary Takiff algebra, in which the generators of degree one commute with each other \cite{Takiff197110}. To identify the coadjoint factor of $H_p^{(N)}$ with the dual of $\g_N$, pair $\lambda(z)\rd z\in\g^*\otimes T_N\,\rd z$ with $a(z)\in\g_N$ by
\begin{equation}\label{eq:residue pairing for the dual of the Takiff algebra}
\left\langle\lambda(z)\rd z,a(z)\right\rangle_N
\coloneqq\mrm{res}_{z=0}\frac{\left\langle\lambda(z),a(z)\right\rangle}{z^{N+1}}\,\rd z,
\end{equation}
where the pairing on the right-hand side is the one between $\g$ and $\g^*$. The residue selects the coefficient of $z^N$ in $\langle\lambda(z),a(z)\rangle$. Each coefficient of degree $m$ in $a(z)$ therefore pairs with the coefficient of degree $N-m$ in $\lambda(z)$. The pairing is nondegenerate, and $\langle\mrm{ad}_a^*(\lambda\rd z),b\rangle_N=-\langle\lambda\rd z,[a,b]\rangle_N$ shows that it gives the coadjoint action of $\g_N$ on its dual. Thus, in the chosen coordinate, the Lie algebra represented in \eqref{eq:path ordered line defect with finite holomorphic jets} is the cotangent Lie algebra of the Takiff algebra,
\begin{equation}\label{eq:finite jet Lie algebra as the cotangent of the Takiff algebra}
\mrm{Lie}(H_p^{(N)})\simeq\g_N\oplus_{\mrm{ad}^*_{\g_N}}\g_N^*,
\end{equation}
where $\oplus_{\mrm{ad}^*_{\g_N}}$ means that $\g_N$ acts on $\g_N^*$ by the coadjoint action of $\g_N$. For $0\leq m,n,k\leq N$, $X,Y\in\g$, and $\mu\in\g^*$, the action and its pairing are
\begin{eqaligned}\label{eq:cotangent action of g_N on g_N^*}
\mrm{ad}^*_{z^mX}(z^n\mu\,\rd z)
&=z^{m+n}\mrm{ad}_X^*\mu\,\rd z\pmod{z^{N+1}},
\\
\left\langle\mrm{ad}^*_{z^mX}(z^n\mu\,\rd z),z^kY\right\rangle_N
&=-\delta_{m+n+k,N}\left\langle\mu,[X,Y]\right\rangle.
\end{eqaligned}
Here, $\delta_{m+n+k,N}$ is $1$ when $m+n+k=N$ and $0$ otherwise. At a crossing of two lines of orders $N_1$ and $N_2$, the two factors of the crossing tensor lie in the cotangent Lie algebras of $\g_{N_1}$ and $\g_{N_2}$, respectively. The order-$\hbar$ crossing coefficient in \eqref{eq:classical r matrix for crossing lines with finite holomorphic jet couplings} is obtained by applying the differentials of the representations carried by lines to this tensor.

\smallskip If we keep all the holomorphic Taylor coefficients formally, the Lie algebra is\footnote{More precisely, let $\mrm{pr}_{N+1,N}:\mrm{Lie}(H_p^{(N+1)})\to\mrm{Lie}(H_p^{(N)})$ be the map that reduces both components modulo $z^{N+1}$. The inverse limit is
\begin{equation*}
\begin{aligned}
\varprojlim_{N\geq 0}\mrm{Lie}(H_p^{(N)})
&\coloneqq\left\{(c_N)_{N\geq 0}\in\prod_{N\geq 0}\mrm{Lie}(H_p^{(N)})\Bigm|\mrm{pr}_{N+1,N}(c_{N+1})=c_N
\text{ for every }N\geq 0\right\}.
\end{aligned}
\end{equation*}
The compatibility condition says that once a Taylor coefficient appears at some order, it has the same value at every higher order. Thus, a compatible family determines one formal power series in each summand. As such, the Lie bracket is computed at each finite order.}
\begin{equation}\label{eq:untruncated formal current algebra for generalized Wilson lines}
\lim_{N\to\infty}\mrm{Lie}(H_p^{(N)})
\simeq\g[\![z]\!]\oplus_{\mrm{ad}^*_{L\g}}\left(\g^*[\![z]\!]\,\rd z\right).
\end{equation}
The first factor acts on the second by extending $\mrm{ad}^*_{z^mX}(z^n\mu\,\rd z)=z^{m+n}\mrm{ad}_X^*\mu\,\rd z$ to formal power series, and hence the notation $\oplus_{\mrm{ad}^*_{L\g}}$ where $L\g$ is the loop group associated with $\g$.  At $u=0$, the line uses the $\g[\![z]\!]$ series for $\A_\tau$. This is the classical Taylor-series coupling of the Wilson lines of Costello, Witten, and Yamazaki, whose line representations factor through finite truncations \cite[Sec.~3.3, Eqs.~(3.17)-(3.21)]{CostelloWittenYamazaki201709}. The second factor in \eqref{eq:untruncated formal current algebra for generalized Wilson lines} is the Taylor series of the coadjoint-valued one-form in HT BF theory.

\smallskip For the line at $q\in \mbb D$, let $h_u(\tau,q)$ be the gauge transformation in \eqref{eq:semidirect product gauge transformation along the line}, and set $h_u^{(N)}\coloneqq j_p^N h_u$. The line operator \eqref{eq:path ordered line defect with finite holomorphic jets} transforms by the endpoint values of $h_u^{(N)}$ as
\begin{equation}\label{eq:gauge transformation of a generalized Wilson line with derivative couplings}
\mcal W_u^{(N)}[\A^g,\B^{g,\varrho};a_-,a_+]
=\rho_N\left(h_u^{(N)}(a_+)\right)
\mcal W_u^{(N)}[\A,\B;a_-,a_+]
\rho_N\left(h_u^{(N)}(a_-)\right)^{-1}.
\end{equation}
The proof of \eqref{eq:gauge transformation of a generalized Wilson line with derivative couplings} is given in Appendix~\S\ref{sec:lines with derivative couplings}, under \hyperref[par:gauge transformation of lines with equal derivative couplings]{Gauge Transformation of Lines Associated with Equal Derivative Orders}. For an infinite line, we require the limit in \eqref{eq:family of line defects parameterized by C} to exist for $\mcal W_u^{(N)}$ and impose $h_u^{(N)}(\tau)\to 1_{H_p^{(N)}}$ as $\tau\to\pm\infty$. The endpoint bases are bases of the fibers at $a_-$ and $a_+$ of the vector bundle over $I$ associated to $\rho_N$. Its transition functions are $\rho_N(j_p^N g,0)$, where $g$ ranges over the transition functions of the pullback of $P$ along $(\tau,q)\mapsto(\gamma(\tau),q)$ on $I\times\mbb{D}$. In these bases, the matrices $\rho_N(h_u^{(N)}(a_+))$ and $\rho_N(h_u^{(N)}(a_-))^{-1}$ in \eqref{eq:gauge transformation of a generalized Wilson line with derivative couplings} both tend to $\mrm{id}_V$ as $a_+\to+\infty$ and $a_-\to-\infty$. The line operators for $(\A,\B)$ and $(\A^g,\B^{g,\varrho})$ therefore have the same limit. Thus, the infinite line operator is invariant under gauge transformations satisfying the stated endpoint condition.

\subsubsection{Line Defects with Derivative Couplings of Different Orders}\label{sec:different derivative orders for the two fields on a line} 

We can construct an even larger class of line defects. Suppose we keep derivatives of $\A_\tau$ through order $N_{\A}$ and derivatives of $\beta_\tau$ through order $N_{\B}$, with $N_{\A}\geq N_{\B}$. The group acting on the line is
\begin{equation}\label{eq:jet group for different derivative orders}
H_p^{(N_{\A},N_{\B})}\coloneqq
G(T_{N_{\A}})\ltimes\left(\g^*\otimes T_{N_{\B}}\,\rd z\right).
\end{equation}
An element of $G(T_{N_{\A}})$ acts on the coadjoint-valued coefficients through its reduction to $G(T_{N_{\B}})$. Choose a holomorphic representation $\rho_{N_{\A},N_{\B}}:H_p^{(N_{\A},N_{\B})}\to\mrm{GL}(V)$. In the frame $\rd z$, the line connection is
\begin{equation}\label{eq:line connection on generalized Wilson lines with different derivative orders}
    \msf C_{u,\tau}^{(N_{\A},N_{\B})}
\coloneqq\left(j_p^{N_{\A}}\A_\tau,u\,j_p^{N_{\B}}\beta_\tau\right),
\end{equation}
and the corresponding line defect is
\begin{eqaligned}\label{eq:line operator with different derivative orders}
\mcal W_u^{(N_{\A},N_{\B})}[\A,\B;a_-,a_+]
&\coloneqq\mrm{P}\exp\left(-\bigintsss_{a_-}^{a_+}
(\rho_{N_{\A},N_{\B}})_*\left(\msf C_{u,\tau}^{(N_{\A},N_{\B})}\right)\rd\tau\right).
\end{eqaligned}
For a gauge transformation $(g,\varrho)$, let $\eta$ be the restriction of $\varrho$ to the lines parametrized by $q\in\mbb{D}$, as in \eqref{eq:semidirect product gauge transformation along the line}. Set $h_u^{(N_{\A},N_{\B})}\coloneqq(j_p^{N_{\A}}g,-u\,j_p^{N_{\B}}\eta)$. The transformation law is
\begin{eqaligned}\label{eq:gauge transformation of a line with different derivative orders}
\mcal W_u^{(N_{\A},N_{\B})}[\A^g,\B^{g,\varrho};a_-,a_+]
&=\rho_{N_{\A},N_{\B}}\left(h_u^{(N_{\A},N_{\B})}(a_+)\right)
\mcal W_u^{(N_{\A},N_{\B})}[\A,\B;a_-,a_+]
\\
&\qquad{}\times\rho_{N_{\A},N_{\B}}\left(h_u^{(N_{\A},N_{\B})}(a_-)\right)^{-1}.
\end{eqaligned}
The proof is given in Appendix~\S\ref{sec:lines with derivative couplings}, under \hyperref[par:gauge transformation of lines with different derivative orders]{Gauge Transformation of Lines with Different Derivative Orders}.

\smallskip For an infinite line, take $a_-\to-\infty$ and $a_+\to+\infty$ in fixed frames of the vector bundle over $I$ associated to $\rho_{N_{\A},N_{\B}}$. Its transition functions are $\rho_{N_{\A},N_{\B}}(j_p^{N_{\A}}k,0)$, where $k$ ranges over the transition functions of the pullback of $P$ to $I\times\mbb{D}$. We require the finite-interval line operator to converge as $a_-\to-\infty$ and $a_+\to+\infty$. This holds, for example, if $\msf C_{u,\tau}^{(N_{\A},N_{\B})}$ has compact support in $\tau$ in the chosen trivialization. We restrict the gauge transformations to those for which $h_u^{(N_{\A},N_{\B})}(\tau)$ tends to the identity at both ends.  The two matrices multiplying the line operator in \eqref{eq:gauge transformation of a line with different derivative orders} then tend to $\mrm{id}_V$, so the line operators for $(\A,\B)$ and $(\A^g,\B^{g,\varrho})$ have the same limit. Hence, such lines are gauge-invariant, and exist in the theory.  

\smallskip If $N_{\B}>N_{\A}$, the transformation of the coadjoint-valued coefficients can require derivatives of $g$, the parameter of the ordinary gauge transformation, beyond order $N_{\A}$. For example, a term of degree $N_{\A}+1$ in $g$ can act on the constant coefficient of $\beta_\tau$ and produce a term of degree $N_{\A}+1$ in $\beta_\tau^g$. This term is still retained at order $N_{\B}$. For semisimple $\g$, this rules out a genuine coupling to derivatives of $\beta_\tau$ above order $N_{\A}$ within the class of line operators defined by representations of $H_p^{(N_{\B})}$. If the representation kills the ordinary coefficients above order $N_{\A}$, it must also kill the coadjoint-valued coefficients of those degrees. For connected reductive $G$ with nonzero Lie algebra center $\mfk z(\g)$, higher derivatives can couple through the restriction of $\beta_\tau$ to $\mfk z(\g)$. The proof is given in Appendix~\ref{sec:lines with derivative couplings}, under  \hyperref[par:coupling of coadjoint-valued fields to higher-order derivatives]{Coupling of Coadjoint-Valued Field to Higher Derivatives}.

\subsection{The Classical \texorpdfstring{$r$}{}-Matrix from Crossing Line Defects}\label{sec:classical r matrix from crossing line defects of 4d htBF theory}

In this section, we compute the classical $r$-matrix $r_{12}(p_1,p_2)$ in \eqref{eq:classical coefficient of a crossing at two spectral points} from the order-$\hbar$ term in the correlation function of two line operators. The lines lie at distinct points $p_1,p_2\in C$, and their projections cross transversely in $\Sigma=\mbb R^2$. The relation between the crossing and the $R$-matrix of a spin chain is explained in \S\ref{sec:holomorphic topological theories as a guiding framework}. We expand about the background $(\A^{\mrm{cl}},0)$ used in \S\ref{sec:kinetic operator and propagator}. 

\smallskip The identity term in \eqref{eq:classical coefficient of a crossing at two spectral points} comes from evaluating the two line operators at the background. Each line lies at a fixed point of $C$, so the vanishing of the components of $\A^{\mrm{cl}}$ along $\Sigma$ in \eqref{eq:vanishing surface connection coefficients in parallel trivialization} gives $\A_\tau^{\mrm{cl}}=0$ on the line. Since $\B^{\mrm{cl}}=0$, the integrand in \eqref{eq:family of line defects parameterized by C} vanishes. The line operator acts between the endpoint fibers of the associated vector bundle $E^\iota_{\rho,p}=(\iota_p^*P)\times_G V$ defined in \eqref{eq:associated vector bundle for a line defect at a fixed spectral point}. This trivialization identifies both fibers with the representation space $V$. Using the same basis of $V$ at both ends, the line operator at the background has matrix $\mrm{id}_V$.

\paragraph{The Term of Order $\hbar$ in the Crossing.}\label{par:leading connected contribution to a crossing of line defects} For $i=1,2$, let $\gamma_i:I_i\to\Sigma$ be the oriented projection of line $i$, parametrized by $\tau_i$. The line in $M$ is $\tau_i\mapsto(\gamma_i(\tau_i),p_i)$, as in \S\ref{sec:gauge invariant line defects}. We take $I_i=\mbb R$ with the boundary conditions \eqref{eq:boundary conditions for gauge invariant line defects} and assume that the two projections cross transversely at a single point. On line $i$, choose a holomorphic representation $\rho_i:H_{p_i}\to\mrm{GL}(V_i)$ and let $u_i$ be the coefficient multiplying the $\B$-term in \eqref{eq:line defects W_{u}}. We write $\mcal W_{u_i}$ for the line operator \eqref{eq:family of line defects parameterized by C} defined by $\gamma_i$, $p_i$, $\rho_i$, and $u_i$.

\smallskip To expand $\mcal W_{u_i}$ in the fluctuations, write the two parts of the differential of $\rho_i$ in the chosen frames as
\begin{equation}\label{eq:representation maps for connection and coadjoint fields at a crossing}
\rho_i^{\A}(a)\coloneqq\rho_{i,*}(a,0),\qquad
\rho_i^{\B}(\lambda)\coloneqq\rho_{i,*}(0,\lambda),\qquad
a\in E_{p_i},\quad \lambda\in E_{p_i}^*\otimes K_{C,p_i}.
\end{equation}
Let $\A'_{\tau_i}$ be the component of $\A'$ along the tangent to line $i$, as in \eqref{eq:adjoint components restricted to a line at a fixed spectral point}. Let $\beta'_i$ be the contraction of $\B'$ with the same tangent, retaining the holomorphic one-form at $p_i$ as in \eqref{eq:coadjoint components restricted to a line at a fixed spectral point}. Define
\begin{equation}\label{eq:linear fluctuation insertion on each of the crossing htBF lines}
L_{u_i}\coloneqq\bigintsss_{I_i}\left(\rho_i^{\A}(\A'_{\tau_i})+u_i\rho_i^{\B}(\beta'_i)\right)\rd\tau_i.
\end{equation}
The constant term of $\mcal W_{u_i}$ is $\mbf{1}_{V_i}$, and the term linear in the fluctuations is $-L_{u_i}$.

\smallskip The gauge condition \eqref{eq:gauge conditions on antiholomorphic connection and coadjoint fluctuation} makes $\A'_{\bz}\rd\bz$ harmonic along $C$. Its surface derivatives are also harmonic because $\bar\partial_E$ and the metrics are fixed along $\Sigma$. In \eqref{eq:quadratic classical action integrand in components}, these derivatives pair with the holomorphic components of $\B'_{xz}\rd z$ and $\B'_{yz}\rd z$. For either form, its holomorphic component is the unique holomorphic section of $E^*\otimes K_C$ with the same integrated pairings against all harmonic $E$-valued $(0,1)$-forms on $C$. These are the residual fields described in \S\ref{sec:classical r matrices on higher genus curves}. In the Gaussian integral for the crossing at $(\A^{\mrm{cl}},0)$, we set them to zero and integrate over the remaining fluctuations. The remaining parts of $\B'_{xz}\rd z$ and $\B'_{yz}\rd z$ pair with the exact forms $\bar\partial_E\A'_x$ and $\bar\partial_E\A'_y$. The inverse in \eqref{eq:inverse of the kinetic block for connection components along Sigma} gives the propagator between these parts of $\B'$ and the components of $\A'$ along $\Sigma$.

\smallskip Write $\langle\cdot\rangle$ for the normalized perturbative expectation with weight $\exp(\im S/\hbar)$ and $\langle\cdot\rangle_0$ for the normalized Gaussian expectation with weight $\exp(\im S_{(\A^{\mrm{cl}},0)}^{(2)}/\hbar)$, where $S_{(\A^{\mrm{cl}},0)}^{(2)}$ is the quadratic action \eqref{eq:quadratic classical action at zero coadjoint background}. Each Wick contraction contributes one power of $\hbar$ by \eqref{eq:Green equation for the free two point function from Gaussian integration by parts}. Each bulk interaction vertex contributes one factor of $\hbar^{-1}$ from the action in the exponent. For a diagram with $n_i$ insertions on line $i$ and $m$ bulk vertices of degrees $k_1,\ldots,k_m$, let $n$ be the number of Wick pairs. Counting the field factors gives
\begin{equation}\label{eq:hbar counting for diagrams at a crossing of two lines}
2n=n_1+n_2+\sum_{a=1}^m k_a,\qquad
\hbar^{n-m}=\hbar^{\frac12\left(n_1+n_2+\sum_{a=1}^m(k_a-2)\right)}.
\end{equation}
A diagram that meets both lines has $n_1,n_2\geq1$. If it also has a bulk interaction vertex, then $k_a\geq3$ for at least one vertex and the exponent exceeds one. Since $n-m$ is an integer, the diagram contributes at order $\hbar^2$ or higher. At order $\hbar$, the only contraction meeting both lines pairs one insertion from each. The two minus signs in $-L_{u_1}$ and $-L_{u_2}$ give the contribution $\langle L_{u_1}\otimes L_{u_2}\rangle_0$.

\smallskip We regard the crossing operator as an endomorphism of $V_1\otimes V_2$, with $\mcal W_{u_1}$ acting on the first factor and $\mcal W_{u_2}$ on the second. The contributions confined to each line are included in its own expectation value. Using the same regularization for these contributions in the one-line and two-line expectations gives
\begin{equation}\label{eq:two line expectation separated into one line terms and the exchange}
\left\langle\mcal W_{u_1}\otimes\mcal W_{u_2}\right\rangle
=
\left\langle\mcal W_{u_1}\right\rangle\otimes\left\langle\mcal W_{u_2}\right\rangle
+\left\langle L_{u_1}\otimes L_{u_2}\right\rangle_0+\mcal{O}(\hbar^2).
\end{equation}
Each single-line expectation starts with the identity, so its inverse exists as a formal series. Multiplying by these inverses cancels the single-line terms and changes the order-$\hbar$ exchange only at order $\hbar^2$. Thus
\begin{eqaligned}\label{eq:normalized two line crossing through order hbar}
\mcal R_{12}
&=\left\langle\mcal W_{u_1}\otimes\mcal W_{u_2}\right\rangle
\left(\left\langle\mcal W_{u_1}\right\rangle^{-1}\otimes\left\langle\mcal W_{u_2}\right\rangle^{-1}\right)+\mcal{O}(\hbar^2),
\\
&=\mbf{1}_{V_1\otimes V_2}+\left\langle L_{u_1}\otimes L_{u_2}\right\rangle_0+\mcal{O}(\hbar^2).
\end{eqaligned}
As in the four-dimensional Chern--Simons calculation of \cite[Sec.~4]{CostelloWittenYamazaki201709}, the order-$\hbar$ term comes from a single propagator between the lines. Here, the propagator is \eqref{eq:factorized propagator for connection components along Sigma}, which pairs an $\A'$ insertion with a $\B'$ insertion.

\paragraph{The Mixed Contractions at the Crossing.}\label{par:evaluation of the two mixed propagator contractions at the htBF crossing} To evaluate $\langle L_1\otimes L_2\rangle_0$ in \eqref{eq:normalized two line crossing through order hbar}, we need the two contractions in which $\A'$ is inserted on one line and $\B'$ on the other. In the oriented coordinates $(x,y)$ on $\Sigma$, let $\epsilon_{\mu\nu}$ be antisymmetric with $\epsilon_{xy}=1$. Write $\beta'_{\nu,i}(\sigma)\coloneqq\B'_{\nu z}(\sigma,p_i)\left.\rd z\right|_{p_i}$ for the component of $\B'$ obtained by contracting with $\partial_\nu$ along $\Sigma$ and retaining the holomorphic one-form along $C$. We use the tensor-product convention of Footnote~\ref{ftn:tensor product of fields in the mixed propagator}. The first factor is evaluated on line $1$ and the second on line $2$, so each line representation acts on its corresponding factor. For example, the contraction with $\A'$ on line $1$ takes values in $E_{p_1}\otimes(E_{p_2}^*\otimes K_{C,p_2})$, the same space as $\mbf{K}_E(p_1,p_2)$. Using the same convention for the delta distribution $\delta_\Sigma$ along $\Sigma$ as in \eqref{eq:factorized propagator for connection components along Sigma} and \eqref{eq:defining relation of delta_Sigma}, we obtain
\begin{eqaligned}\label{eq:ordered mixed propagators for two crossing htBF lines}
\left\langle\A'_\mu(\sigma,p_1)\otimes\beta'_{\nu,2}(\sigma')\right\rangle_0
&=-2\pi\im\hbar\epsilon_{\mu\nu}\delta_\Sigma(\sigma,\sigma')\mbf{K}_E(p_1,p_2),
\\
\left\langle\beta'_{\mu,1}(\sigma)\otimes\A'_\nu(\sigma',p_2)\right\rangle_0
&=+2\pi\im\hbar\epsilon_{\mu\nu}\delta_\Sigma(\sigma,\sigma')\mbf{K}_E^{21}(p_2,p_1).
\end{eqaligned}
For the second contraction, $\A'$ is inserted on line $2$, so the propagator gives $\mbf{K}_E(p_2,p_1)$ with indices $\nu,\mu$ along $\Sigma$. We interchange its tensor factors to obtain $\mbf{K}_E^{21}(p_2,p_1)$, so the coadjoint-valued factor at $p_1$ comes first, and the adjoint-valued factor at $p_2$ comes second. The holomorphic one-form along $C$ stays with the coadjoint factor. The scalar coefficient of $\delta_\Sigma$ is symmetric under exchange of the two points on $\Sigma$, and $\epsilon_{\nu\mu}=-\epsilon_{\mu\nu}$ gives the relative minus sign between the contractions.

\smallskip To use the two propagators in \eqref{eq:ordered mixed propagators for two crossing htBF lines} in the line integrals \eqref{eq:linear fluctuation insertion on each of the crossing htBF lines}, we evaluate them at $\sigma=\gamma_1(\tau_1)$ and $\sigma'=\gamma_2(\tau_2)$. Each insertion uses the field component along the tangent to its line, so the component with index $\mu$ is multiplied by $\dot\gamma_1^\mu(\tau_1)$ and the component with index $\nu$ by $\dot\gamma_2^\nu(\tau_2)$. In both propagators, this turns the coordinate tensor $\epsilon_{\mu\nu}$ into the determinant
\begin{equation}\label{eq:oriented tangent determinant for the two htBF line insertions}
J_{12}(\tau_1,\tau_2)\coloneqq\sum_{\mu,\nu}\epsilon_{\mu\nu}\dot\gamma_1^\mu(\tau_1)\dot\gamma_2^\nu(\tau_2)=\det\left(\dot\gamma_1(\tau_1),\dot\gamma_2(\tau_2)\right).
\end{equation}

\smallskip The other factor along $\Sigma$ is $\delta_\Sigma(\sigma,\sigma')$. In the integrals along the lines, we use its scalar coefficient $\delta^{(2)}(\sigma-\sigma')$ relative to $\rd x\wedge\rd y$. Evaluating $\delta^{(2)}(\sigma-\sigma')$ at $\sigma=\gamma_1(\tau_1)$ of line $1$ and $\sigma'=\gamma_2(\tau_2)$ of line $2$ on $\Sigma$ gives the argument $F(\tau_1,\tau_2)\coloneqq\gamma_1(\tau_1)-\gamma_2(\tau_2)$. Let $\tau_i^\times$ be the parameter value on line $i$ at the crossing, so that $\gamma_1(\tau_1^\times)=\gamma_2(\tau_2^\times)$. The columns of the derivative of $F$ are $\dot\gamma_1$ and $-\dot\gamma_2$. The projections of the two lines meet transversely in $\Sigma$, meaning that their tangent vectors $\dot\gamma_1(\tau_1^\times)$ and $\dot\gamma_2(\tau_2^\times)$ are linearly independent. Thus, the determinant of the derivative of $F$ at the crossing is $-J_{12}(\tau_1^\times,\tau_2^\times)\ne 0$. Since this is the only zero of $F$, changing variables locally from $(\tau_1,\tau_2)$ to $F(\tau_1,\tau_2)$ gives
\begin{equation}\label{eq:delta distribution in the two line parameters at a transverse crossing}
\delta^{(2)}\left(F(\tau_1,\tau_2)\right)
=\frac{\delta(\tau_1-\tau_1^\times)\delta(\tau_2-\tau_2^\times)}
{\left|J_{12}(\tau_1^\times,\tau_2^\times)\right|}.
\end{equation}
The two Dirac distributions evaluate the numerator $J_{12}(\tau_1,\tau_2)$ at the crossing. Thus
\begin{eqaligned}\label{eq:surface delta integral gives the oriented crossing sign for htBF lines}
\bigintsss_{I_1}\bigintsss_{I_2}J_{12}(\tau_1,\tau_2)\delta^{(2)}\left(F(\tau_1,\tau_2)\right)\rd\tau_2\rd\tau_1
&=\frac{J_{12}(\tau_1^\times,\tau_2^\times)}{\left|J_{12}(\tau_1^\times,\tau_2^\times)\right|}=\varepsilon_{12},
\end{eqaligned}
with $\varepsilon_{12}\coloneqq\mrm{sgn}\left(J_{12}(\tau_1^\times,\tau_2^\times)\right)$. The tensor $\epsilon_{\mu\nu}$ encodes the orientation of the coordinate axes. The sign $\varepsilon_{12}$ records the orientation of the two tangents at the crossing, with the tangent to line $1$ taken first. In particular, $\varepsilon_{12}=1$ when line $1$ points along the positive $x$-direction and line $2$ along the positive $y$-direction.

\smallskip We now evaluate $\langle L_1\otimes L_2\rangle_0$ using the linear terms \eqref{eq:linear fluctuation insertion on each of the crossing htBF lines}. The propagator obtained from \eqref{eq:inverse of the kinetic block for connection components along Sigma} pairs an $\A'$ insertion with a $\B'$ insertion. Thus only the two terms with one insertion of each field contribute. With each field evaluated on its own line, we obtain
\begin{eqaligned}\label{eq:mixed contractions of the linear insertions on the two lines}
\left\langle L_1\otimes L_2\right\rangle_0
=&u_1\bigintsss_{I_1}\bigintsss_{I_2}\left[\left(\rho_1^{\B}\otimes\rho_2^{\A}\right)\left\langle\beta'_1\otimes\A'_{\tau_2}\right\rangle_0\right]\rd\tau_2\rd\tau_1
\\
&+u_2\bigintsss_{I_1}\bigintsss_{I_2}\left[\left(\rho_1^{\A}\otimes\rho_2^{\B}\right)\left\langle\A'_{\tau_1}\otimes\beta'_2\right\rangle_0\right]\rd\tau_2\rd\tau_1.
\end{eqaligned}
In the first term, $\beta'_1$ contributes $\dot\gamma_1^\mu\beta'_{\mu,1}$ and $\A'_{\tau_2}$ contributes $\dot\gamma_2^\nu\A'_\nu$, with the component indices summed. In the second term, the same tangents multiply $\A'_\mu$ on line $1$ and $\beta'_{\nu,2}$ on line $2$. Hence, the contraction with $\epsilon_{\mu\nu}$ gives $J_{12}$ in both terms by \eqref{eq:oriented tangent determinant for the two htBF line insertions}. Substituting the two propagators from \eqref{eq:ordered mixed propagators for two crossing htBF lines} gives
\begin{eqaligned}\label{eq:linear insertions evaluated with the two mixed propagators}
\left\langle L_1\otimes L_2\right\rangle_0
&=2\pi\im\hbar\left(\bigintsss_{I_1}\bigintsss_{I_2}J_{12}(\tau_1,\tau_2)\delta^{(2)}\left(F(\tau_1,\tau_2)\right)\rd\tau_2\rd\tau_1\right)
\\
&\qquad\times\left[u_1\left(\rho_1^{\B}\otimes\rho_2^{\A}\right)\mbf{K}_E^{21}(p_2,p_1)-u_2\left(\rho_1^{\A}\otimes\rho_2^{\B}\right)\mbf{K}_E(p_1,p_2)\right].
\end{eqaligned}
The integral is $\varepsilon_{12}$ by \eqref{eq:surface delta integral gives the oriented crossing sign for htBF lines}. Comparing \eqref{eq:normalized two line crossing through order hbar} with \eqref{eq:classical coefficient of a crossing at two spectral points}, we obtain
\begin{eqaligned}\label{eq:classical r matrix from the two mixed contractions of crossing htBF lines}
r_{12}(p_1,p_2)
&=2\pi\im\left[u_1\left(\rho_1^{\B}\otimes\rho_2^{\A}\right)\mbf{K}_E^{21}(p_2,p_1)-u_2\left(\rho_1^{\A}\otimes\rho_2^{\B}\right)\mbf{K}_E(p_1,p_2)\right].
\end{eqaligned}

\smallskip Taking $u_1=0$ and $u_2=1$ selects the term with an $\A'$ insertion on line $1$ and a $\B'$ insertion on line $2$. For the crossing with line $1$ directed along positive $x$ and line $2$ along positive $y$, these insertions are $\A'_x$ and $\B'_{yz}\left.\rd z\right|_{p_2}$, respectively. Line $1$ is the ordinary Wilson line. The operator on line $2$ contains both the $\A$ and $\B$ terms of \eqref{eq:family of line defects parameterized by C}, and its $\B'$ insertion is the one that contributes to this contraction.

\paragraph{Derivative Couplings.}\label{par:finite holomorphic jet couplings and their contribution to the htBF crossing} We now compute the order-$\hbar$ crossing coefficient when the two lines couple to holomorphic derivatives of the fields. The line operators were defined in \eqref{eq:line operator with different derivative orders}. In the crossing calculation, the derivatives in their insertions act on the corresponding arguments of $\mbf{K}_E$.

\smallskip For $i=1,2$, choose a holomorphic coordinate $z_i$ on a disk $\mbb{D}_i\subset C$ about $p_i$, with $z_i(p_i)=0$. The disks may be chosen disjoint since $p_1\ne p_2$ and $C$ is Hausdorff. Choose a holomorphic trivialization of $P_0$ over each disk and extend it along $\Sigma$ by \eqref{eq:principal bundle identification by flat surface transport in full 4d htBF theory}. On line $i$, we keep derivatives through order $N_{i,\A}$ for $\A_{\tau_i}$ and order $N_{i,\B}$ for $\beta_{\tau_i}$, where $N_{i,\A}\geq N_{i,\B}$. Let $\rho_i$ be a representation of $H_{p_i}^{(N_{i,\A},N_{i,\B})}$ on $V_i$, and let $u_i$ be the coefficient of the $\B$ term. We take $I_i=\R$ and use the infinite line operators of \S\ref{sec:different derivative orders for the two fields on a line}. When both orders on a line equal $N_i$, the corresponding Lie algebra is the cotangent Lie algebra of the Takiff algebra $\g_{N_i}$ by \eqref{eq:finite jet Lie algebra as the cotangent of the Takiff algebra}.

\smallskip Let $I_{i,a}$ and $I_i^a$, with $a=1,\ldots,\dim\g$, be dual bases of $\g$ and $\g^*$ in the trivialization over $\mbb{D}_i$. Define the matrices
\begin{equation}\label{eq:representation matrices for adjoint and coadjoint holomorphic jet modes on a line}
\rho_{i,m,a}\coloneqq\rho_{i,*}(z_i^m I_{i,a},0),
\qquad
\rho_{i,m}{}^a\coloneqq\rho_{i,*}(0,z_i^m I_i^a\,\rd z_i),
\end{equation}
for $0\leq m\leq N_{i,\A}$ and $0\leq m\leq N_{i,\B}$, respectively. Here, $\A_{\tau_i}^{\prime a}$ is the coefficient of $I_{i,a}$, and $\B'_{a,\tau_i,z_i}$ is the coefficient of $I_i^a\,\rd z_i$ in the contraction of $\B'$ defined by \eqref{eq:coadjoint components restricted to a line at a fixed spectral point}. In the chosen trivializations, $\A^{\mrm{cl}}$ has vanishing components along $\Sigma$ throughout each disk by \eqref{eq:vanishing surface connection coefficients in parallel trivialization}. Thus, its jets along the line vanish, and the background line operator is $\mbf{1}_{V_i}$. Taking the term with one insertion in the path-ordered exponential and substituting \eqref{eq:finite holomorphic jet of a smooth field at a spectral insertion} gives $-L_i^{\mrm{jet}}$, with
\begin{eqaligned}\label{eq:linear insertion for a holomorphic jet line}
L_i^{\mrm{jet}}
&=\sum_{m=0}^{N_{i,\A}}\frac{1}{m!}\bigintsss_{I_i}
\rho_{i,m,a}\left.\partial_{z_i}^m\A_{\tau_i}^{\prime a}\right|_{p_i}\rd\tau_i
\\
&\qquad+u_i\sum_{m=0}^{N_{i,\B}}\frac{1}{m!}\bigintsss_{I_i}
\rho_{i,m}{}^a\left.\partial_{z_i}^m\B'_{a,\tau_i z_i}\right|_{p_i}\rd\tau_i.
\end{eqaligned}
Repeated Lie algebra indices are summed. In each term the matrix in \eqref{eq:representation matrices for adjoint and coadjoint holomorphic jet modes on a line} comes from the factor $z_i^m$ in the jet, and the Taylor coefficient supplies $1/m!$. The derivative $\partial_{z_i}$ is taken with $\bar z_i$ fixed.

\smallskip As in \eqref{eq:normalized two line crossing through order hbar}, the contribution at order $\hbar$ is $\langle L_1^{\mrm{jet}}\otimes L_2^{\mrm{jet}}\rangle_0$. The two mixed contractions pair $\B'$ on line $1$ with $\A'$ on line $2$, or $\A'$ on line $1$ with $\B'$ on line $2$. To evaluate them, first place the two lines at variable spectral points $q_i\in\mbb{D}_i$. In the frames determined by the chosen trivializations, write
\begin{eqaligned}\label{eq:kernel coefficients in the two orders at a crossing}
\mbf{K}_E(q_1,q_2)&=k_{12}^{a}{}_{b}(q_1,q_2)\,I_{1,a}\otimes(I_2^b\,\rd z_2),
\\
\mbf{K}_E(q_2,q_1)&=k_{21}^{b}{}_{a}(q_2,q_1)\,I_{2,b}\otimes(I_1^a\,\rd z_1).
\end{eqaligned}
The holomorphic one-form is at the $\B'$ insertion in each contraction. By \eqref{eq:ordered mixed propagators for two crossing htBF lines}, contracting with the two line tangents gives the common factor $J_{12}\delta^{(2)}(\gamma_1(\tau_1)-\gamma_2(\tau_2))$. Its integral over $I_1\times I_2$ is $\varepsilon_{12}$ by \eqref{eq:surface delta integral gives the oriented crossing sign for htBF lines}. With the field on line $i$ evaluated at $(\tau_i,q_i)$, the integrated component contractions are therefore
\begin{eqaligned}\label{eq:integrated mixed contractions in the holomorphic frames}
\bigintsss_{I_1}\bigintsss_{I_2}
\left\langle\B'_{a,\tau_1 z_1}\A_{\tau_2}^{\prime b}\right\rangle_0
\rd\tau_2\rd\tau_1
&=+2\pi\im\hbar\,\varepsilon_{12}\,k_{21}^{b}{}_{a}(q_2,q_1),
\\
\bigintsss_{I_1}\bigintsss_{I_2}\left\langle\A_{\tau_1}^{\prime a}\B'_{b,\tau_2 z_2}\right\rangle_0
\rd\tau_2\rd\tau_1
&=-2\pi\im\hbar\,\varepsilon_{12}\,k_{12}^{a}{}_{b}(q_1,q_2).
\end{eqaligned}

\smallskip The factor involving the two tangents and the delta distribution depends only on $\tau_1,\tau_2$. The kernel coefficients in \eqref{eq:integrated mixed contractions in the holomorphic frames} are smooth on the product of the disjoint disks. Thus a term with $m$ derivatives on line $1$ and $n$ on line $2$ is obtained by applying $\partial_{z_1}^m\partial_{z_2}^n$ to the corresponding kernel coefficient and then setting $q_i=p_i$. In $k_{21}^{b}{}_{a}(q_2,q_1)$, $\partial_{z_1}$ acts on the second argument and $\partial_{z_2}$ on the first. Multiplying the two contractions by the corresponding matrices and Taylor factors in \eqref{eq:linear insertion for a holomorphic jet line} yields $\hbar\varepsilon_{12}r_{12}^{\mrm{jet}}(p_1,p_2)$, where the coefficient for a positive crossing is
\begin{eqaligned}\label{eq:classical r matrix for crossing lines with finite holomorphic jet couplings}
r_{12}^{\mrm{jet}}(p_1,p_2)
&=2\pi\im\Bigg[
u_1\sum_{m=0}^{N_{1,\B}}\sum_{n=0}^{N_{2,\A}}\left.
\frac{\rho_{1,m}{}^a\otimes\rho_{2,n,b}}{m!\,n!}
\partial_{z_1}^m\partial_{z_2}^n k_{21}^{b}{}_{a}(q_2,q_1)\right|_{q_i=p_i}
\\
&\qquad-u_2\sum_{m=0}^{N_{1,\A}}\sum_{n=0}^{N_{2,\B}}\left.
\frac{\rho_{1,m,a}\otimes\rho_{2,n}{}^b}{m!\,n!}
\partial_{z_1}^m\partial_{z_2}^n k_{12}^{a}{}_{b}(q_1,q_2)\right|_{q_i=p_i}
\Bigg].
\end{eqaligned}
Setting all four orders to zero recovers \eqref{eq:classical r matrix from the two mixed contractions of crossing htBF lines}.

\paragraph{The Diagonal Pole and the Background.}\label{par:diagonal pole and background dependence of the classical htBF crossing} To examine the crossing as $p_1$ approaches $p_2$, choose one holomorphic coordinate $z$ and one holomorphic trivialization of $P_0$ on a disk containing both points. Write $z_i=z(p_i)$ and $\rd z_i=\left.\rd z\right|_{p_i}$. Let $I_a$ and $I^a$ be the dual bases of the fibers of the adjoint and coadjoint bundles in this trivialization. The identity kernel in \eqref{eq:distributional equation for the kernel of the projected Dolbeault inverse} acts separately on each component of an $E$-valued source. Applying \eqref{eq:diagonal delta contribution in the scalar kernel derivation} to each component therefore fixes the coefficient of the pole to be the identity matrix in this frame. The construction in Appendix~\S\ref{sec:derivation of the formulas for the kernel of the inverse of the Dolbeault operator}, under \hyperref[par:absence of auxiliary poles in the normalized general bundle kernel]{Regularity Away from the Diagonal}, shows that the two orthogonal projections used to normalize the inverse add kernels that are smooth in both variables. Consequently,
\begin{equation}\label{eq:local pole of the normalized propagator in a common frame}
\mbf{K}_E(p_1,p_2)
=\frac{\sum_a I_a\otimes(I^a\,\rd z_2)}{2\pi\im(z_2-z_1)}
+\mbf{K}_E^{\mrm{reg}}(p_1,p_2),
\end{equation}
where $\mbf{K}_E^{\mrm{reg}}$ extends smoothly across the diagonal.

\smallskip For lines without derivative couplings, the two terms in \eqref{eq:classical r matrix from the two mixed contractions of crossing htBF lines} use the kernel in opposite orders. Interchanging $p_1$ and $p_2$ reverses the denominator in \eqref{eq:local pole of the normalized propagator in a common frame}, and interchanging the tensor factors puts the coadjoint factor on line $1$. Including the prefactors of the two mixed contractions gives
\begin{eqaligned}\label{eq:signs of the two diagonal pole contributions}
2\pi\im\left(\mbf{K}_E^{21}(p_2,p_1)\right)^{\mrm{sing}}
&=\frac{\sum_a(I^a\,\rd z_1)\otimes I_a}{z_1-z_2},
\\
-2\pi\im\left(\mbf{K}_E(p_1,p_2)\right)^{\mrm{sing}}
&=-\frac{\sum_a I_a\otimes(I^a\,\rd z_2)}{z_2-z_1}
=\frac{\sum_a I_a\otimes(I^a\,\rd z_2)}{z_1-z_2}.
\end{eqaligned}
Applying the representation maps on the two lines and including the coefficient $u_i$ at each $\B$ insertion yields
\begin{eqaligned}\label{eq:diagonal singularity of the classical r-matrix crossing in a holomorphic frame}
r_{12}^{\mrm{sing}}(z_1,z_2)
&=\frac{1}{z_1-z_2}\sum_a\left[u_1\rho_1^{\B}(I^a\,\rd z_1)\otimes\rho_2^{\A}(I_a)+u_2\rho_1^{\A}(I_a)\otimes\rho_2^{\B}(I^a\,\rd z_2)\right].
\end{eqaligned}

\smallskip The frame $\rd z$ identifies each $K_{C,p_i}$ with $\C$. In this frame, the cotangent Lie algebra $\g\oplus_{\mrm{ad}^*}\g^*$ has the invariant symmetric pairing $\bigl((a,\lambda),(b,\mu)\bigr)\mapsto\langle\lambda,b\rangle+\langle\mu,a\rangle$. The basis vector $(I_a,0)$ is dual to $(0,I^a)$, and conversely. The tensor inverse to the pairing is therefore the split Casimir
\begin{equation}\label{eq:split Casimir of the cotangent Lie algebra}
\Omega=\sum_a\bigl[(I_a,0)\otimes(0,I^a)+(0,I^a)\otimes(I_a,0)\bigr].
\end{equation}
For $u_1=u_2=1$, the numerator in \eqref{eq:diagonal singularity of the classical r-matrix crossing in a holomorphic frame} is the image of $\Omega$ under $\rho_{1,*}\otimes\rho_{2,*}$. More generally, define $s_u(a,\lambda)\coloneqq(a,u\lambda)$. The numerator is the image of $(s_{u_1}\otimes s_{u_2})\Omega$. Thus, each $u_i$ weights the term whose coadjoint factor acts on $V_i$. When both couplings equal $u$, the tensor is $u\Omega$.

\smallskip For lines with derivative couplings, take the jet coordinate on line $i$ to be $z-z(p_i)$ and use the common frame above to define the matrices in \eqref{eq:representation matrices for adjoint and coadjoint holomorphic jet modes on a line}. In \eqref{eq:classical r matrix for crossing lines with finite holomorphic jet couplings}, differentiation of the smooth remainder in \eqref{eq:local pole of the normalized propagator in a common frame} gives a smooth function. Both mixed terms therefore reduce to derivatives of the simple denominator in \eqref{eq:signs of the two diagonal pole contributions}. Including the two Taylor factors gives
\begin{equation}\label{eq:derivatives of the simple spectral pole}
\frac{1}{m!\,n!}\partial_{z_1}^m\partial_{z_2}^n\frac{1}{z_1-z_2}
=\frac{(-1)^m}{(z_1-z_2)^{m+n+1}}\binom{m+n}{m}.
\end{equation}
Thus the singular part for these lines is
\begin{eqaligned}\label{eq:diagonal singularity for lines with derivative couplings}
r_{12}^{\mrm{jet,sing}}(z_1,z_2)
&=u_1\sum_{m=0}^{N_{1,\B}}\sum_{n=0}^{N_{2,\A}}
\frac{(-1)^m\binom{m+n}{m}}{(z_1-z_2)^{m+n+1}}\,
\rho_{1,m}{}^a\otimes\rho_{2,n,b}\,\delta^b_a
\\
&\qquad+u_2\sum_{m=0}^{N_{1,\A}}\sum_{n=0}^{N_{2,\B}}
\frac{(-1)^m\binom{m+n}{m}}{(z_1-z_2)^{m+n+1}}\,
\rho_{1,m,a}\otimes\rho_{2,n}{}^b\,\delta^a_b .
\end{eqaligned}
The pole has order at most $1+\max\{N_{1,\B}+N_{2,\A},N_{1,\A}+N_{2,\B}\}$. The terms with $m=n=0$ give the simple pole in \eqref{eq:diagonal singularity of the classical r-matrix crossing in a holomorphic frame} in the corresponding degree-zero representation maps.

\smallskip The local pole is fixed by the identity kernel for every background. For $p_1\ne p_2$, the crossing depends on the value $\mbf{K}_E(p_1,p_2)$. Here, $\mbf{K}_E$ is the integral kernel of the normalized projected inverse of $\bar\partial_E$ on the holomorphic adjoint bundle $E=\g_{P_0}$. For the stable semisimple backgrounds at genus $g>1$, \eqref{eq:first cohomology of the degree zero adjoint bundle} gives $h^1(C,E)=\mrm{rk}(E)(g-1)$. The projection $\Pi_E^{(1)}$ maps an $E$-valued $(0,1)$-form to its harmonic part. These harmonic forms represent the first-order deformations of $P_0$. Away from the diagonal, \eqref{eq:distributional equation for the kernel of the projected Dolbeault inverse} gives $\bar\partial_{E,z_1}\mbf{K}_E=-\Pi_E^{(1)}(p_1,p_2)$, where $\Pi_E^{(1)}(p_1,p_2)$ denotes the integral kernel of the projection. This is how the harmonic normalization enters the dependence of the crossing on the spectral points. The two-line calculation holds the residual fields fixed. A three-line comparison must also account for how each line acts on those fields before it can give a dynamical Yang--Baxter equation.

\begin{rmk}[Sheaf-Theoretic Description of the Classical $r$-Matrix]\label{rmk:sheaf theoretic description of the classical r matrix}
Take a family $f:B\to\mcal{B}=\mrm{Bun}_G(C)$ as in \S\ref{sec:sheaf theoretic description of the propagator of 4d htBF theory}, with $h^0(C,E_b)$ and $h^1(C,E_b)$ constant on $B$. We use $X_B$ and $\mcal{F}_B$ from \eqref{eq:relative square and coefficient bundle over a family} and restrict to $X_B^\circ$ defined in \eqref{eq:complement of the relative diagonal over a family}. Let $\mrm{flip}:X_B\to X_B$ exchange the two points of $C$, so that $\mrm{flip}(p_1,p_2,b)=(p_2,p_1,b)$. Choose the line representations in smooth families on vector bundles $\mcal{V}_1,\mcal{V}_2\to X_B^\circ$, so that the fiber of $\mcal{V}_i$ at $(p_1,p_2,b)$ is the representation space of line $i$ at $(p_i,b)$. Consider the two lines without derivative couplings. In \eqref{eq:classical r matrix from the two mixed contractions of crossing htBF lines}, the two orders of evaluating the kernel of the normalized inverse of $\bar\partial_{E_b}$ give sections of $\mcal{F}_B$ and $\mrm{flip}^*\mcal{F}_B$ over $X_B^\circ$. The differentials of the two representations send these sections to endomorphisms of $\mcal{V}_1\otimes\mcal{V}_2$. The coefficient $r_{12}$ is therefore a smooth section of $\mrm{End}(\mcal{V}_1\otimes\mcal{V}_2)$ over $X_B^\circ$. Write $\mcal{C}^\infty_Y(F)$ for the sheaf of smooth sections of a vector bundle $F$ over $Y$. The crossing operator in \eqref{eq:classical coefficient of a crossing at two spectral points}, through the order computed here, is a section
\begin{equation}\label{eq:crossing operator through first order as a section over a family}
\mcal{R}_{12}\bmod\hbar^2\in\Gamma\left(X_B^\circ,\mcal{C}^\infty_{X_B^\circ}\left(\mrm{End}(\mcal{V}_1\otimes\mcal{V}_2)\right)\right)\otimes_{\C}\bigl(\C[\hbar]/(\hbar^2)\bigr).
\end{equation}

\smallskip Suppose the representation bundles and their actions extend smoothly across the relative diagonal $\Delta_C\times B$. In the common coordinate $z$ used in \eqref{eq:diagonal singularity of the classical r-matrix crossing in a holomorphic frame}, the product $(z_1-z_2)r_{12}$ then extends smoothly across the diagonal. Equivalently, the classical coefficient extends to a section
\begin{equation}\label{eq:classical crossing coefficient as a section over a family}
r_{12}\in\Gamma\left(X_B,\mcal{C}^\infty_{X_B}\left(\mrm{End}(\mcal{V}_1\otimes\mcal{V}_2)\otimes\mcal{O}_{X_B}(\Delta_C\times B)\right)\right).
\end{equation} 
For $u_1=u_2=1$, the value of $(z_1-z_2)r_{12}$ on the diagonal, in the frame $\rd z$, is the image of the split Casimir \eqref{eq:split Casimir of the cotangent Lie algebra} under $\rho_{1,*}\otimes\rho_{2,*}$.

\smallskip The Dolbeault construction in \S\ref{sec:dolbeault_rmat_construction} also uses a splitting to define an inverse of $\bar\partial_E$ on its image and extend it to all sources. The generalized classical dynamical Yang--Baxter equation \eqref{eq:DolbeaultgcdYBE} concerns the resulting family of kernels and involves derivatives with respect to the bundle parameters.

\smallskip At a background $b\in B$ for which $H^0(C,E_b)=H^1(C,E_b)=0$, both harmonic projections vanish. The construction following \eqref{eq:vanishing of cohomology groups as condition for the existence of global section S_E} then identifies $\mbf{K}_b$ with $-S_{E_b}/(2\pi\im)$, where $S_{E_b}$ is the Szeg\H{o} kernel. If the representations carried by the two lines form holomorphic families in the spectral parameter, then at this fixed $b$ the coefficient $r_{12}$ is holomorphic in $p_1$ and $p_2$ away from the diagonal.\qed
\end{rmk}

\subsection{Comments on the Quantum \texorpdfstring{$R$}{R}-Matrix}\label{sec:comments on the quantum R matrix}

The preceding section determines the coefficient $\varepsilon_{12}r_{12}$ of $\hbar$ in the general normalized crossing relation \eqref{eq:classical coefficient of a crossing at two spectral points}. At order $\hbar^2$, two insertions on each line can be paired by two propagators joining the lines. The counting rule \eqref{eq:hbar counting for diagrams at a crossing of two lines} also assigns order $\hbar^2$ to a diagram with three propagators and one classical cubic vertex. In the gauge used here, however, the classical bosonic cubic term in \eqref{eq:classical action expansion at zero coadjoint background} vanishes when the residual fluctuations are set to zero. Indeed, every component of this term contains either $\B'_{z\bz}$, which vanishes by \eqref{eq:gauge conditions on antiholomorphic connection and coadjoint fluctuation}, or $\A'_{\bz}$, which vanishes when its harmonic part is fixed at the chosen background.

\smallskip At distinct spectral points, the factor of the propagator along $C$ is smooth. The delta distribution along $\Sigma$ in \eqref{eq:factorized propagator for connection components along Sigma} localizes each pair of insertions to the crossing of the projected lines. With two propagators, this places both insertions on each line at the same value of its parameter, on the boundary of the integration region defined by path ordering. One must regularize these integrals and include any local counterterms needed to remove the regulator. The same line operators must be used in the two-line expectation and in the single-line expectations whose inverses enter \eqref{eq:normalized two line crossing through order hbar}.

\smallskip In the computation of \S\ref{sec:classical r matrix from crossing line defects of 4d htBF theory}, we only used the classical action of the theory \eqref{eq:classical action of 4d htBF theory}. The classical BV master equation was not needed for the order-$\hbar$ calculation. The only contribution joining the two lines at that order is a single propagator, which is determined by the quadratic part of the classical action \eqref{eq:quadratic classical action at zero coadjoint background}.

\smallskip At higher orders, one must include all vertices of the gauge-fixed bulk action that contribute at the order being computed, including any ghost and counterterm vertices. The bulk counterterms must be chosen so that the renormalized BV master action satisfies the quantum master equation. This ensures that the quantum BRST differential squares to zero. The renormalized line operators must be closed under this differential to define quantum observables. Once the renormalized line operators have been constructed, one can compute the coefficients of $\hbar^n$ in the normalized crossing for $n\geq 2$. We leave the calculation of these corrections to the quantum $R$-matrix to our forthcoming work on the BV quantization of 4d HT BF theory \cite{AbedinMoosavianNiu2027}.

\smallskip The related problem of quantizing the Dolbeault dynamical $r$-matrix is discussed in \S\ref{subsec:failedquantization}, which describes the singularities that arise along partial diagonals in products of $C$ and proposes factorization algebras as a framework for addressing them.

\section{Conclusion and Future Directions}
\label{sec:conclusion and future directions}

In this work, we have constructed integrable spin chains whose spectral parameters lie on a prescribed compact Riemann surface $C$ and whose dynamical variables come from the moduli of holomorphic $G$-bundles on $C$. In \S\ref{sec:dyn_cech_rmat_construction} and \S\ref{sec:dolbeault_rmat_construction}, we developed the \v{C}ech and Dolbeault constructions of classical dynamical $r$-matrices for the cotangent Lie algebra $T^*\g$. The Dolbeault construction gives a kernel at every pair of distinct points of $C$ and a generalized classical dynamical Yang--Baxter identity for the family of kernels. In \S\ref{sec:dyn_cl_rmats_spin_chains}, we explained how classical dynamical $r$-matrices give Gaudin-type Hamiltonians. We describe the formal \v{C}ech quantization in \S\ref{subsubsec:Cech} and analyze the diagonal singularities that arise in the Dolbeault construction in \S\ref{subsec:failedquantization}. On the physics side, we computed the propagator of 4d HT BF theory in \S\ref{sec:kinetic operator and propagator} and use it in \S\ref{sec:classical r matrix from crossing line defects of 4d htBF theory} to compute the order-$\hbar$ crossing of generalized Wilson lines, including lines with holomorphic derivative couplings. This led to the classical $r$-matrices for our spin-chain models. The formulas for the classical $r$-matrix specify how the interactions between sites depend on the curve, the positions of the sites, and the holomorphic bundle. Evaluating those formulas in concrete examples would show how changing these data affects the dynamics. 

\smallskip Let us now mention a few interesting future directions. 

\paragraph{Explicit Spin-Chain Hamiltonians.}\label{par:explicit spin chain Hamiltonians on compact curves}
The Hamiltonians in \eqref{eq:dyn_cl_gaudin_hamiltonians} are expressed in terms of evaluations of the $r$-matrix and momenta conjugate to the bundle coordinates. A concrete starting point is a curve of genus two with a small number of sites and a family of bundles for which the kernel can be evaluated explicitly. One can then describe the reduced phase space, determine how many of the commuting Hamiltonians are functionally independent, and study their flows. For the formally quantized models, the corresponding problem is to construct transfer operators in specified site representations and determine their spectra.

\paragraph{Quantization and the Dynamical Exchange Relation.}\label{par:quantization and the dynamical exchange relation for line defects} The singularities discussed in \S\ref{subsec:failedquantization} occur in products and evaluations of kernels needed for the quantum exchange relation. The gauge theory gives another way to study these products. In \S\ref{sec:comments on the quantum R matrix}, we briefly explain how the quantum BV master equation and the renormalization of line operators enter the calculation beyond order $\hbar$. Comparing the crossings of three lines also requires determining how a line acts on the residual fields that describe deformations of the holomorphic bundle. This would allow us to derive the exchange relation with the bundle variables included and compare it, in formal spectral coordinates, with the one obtained from the cotangent Yangian. The quantum BV action is the subject of \cite{AbedinMoosavianNiu2027}.

\paragraph{Geometric Classification of Dynamical $r$-Matrices.}\label{par:geometric classification of cotangent valued dynamical r matrices} The Dolbeault construction starts from a splitting of the deformation sequence. This raises the question of how much of the resulting $r$-matrix is determined by the curve, the bundle family, and the diagonal pole. For $T^*\g$, one can ask which changes of splitting give equivalent solutions and whether there are solutions with the same split Casimir at the diagonal that arise from other constructions. These questions motivate the geometric classification of dynamical classical $r$-matrices in \cite{AbedinMoosavianNiu2027II}.

\paragraph{Other Gauge Groups.}\label{par:reductive gauge groups and Lie supergroups}
For a connected reductive group with nonzero center, the adjoint bundle has central holomorphic sections. These contribute to the residual fields and affect the projection used in the propagator. They can also give generalized Wilson lines that couple only to the part of $\B$ dual to the center, as in Remark~\ref{rmk:line operators for reductive gauge groups}. A further possibility is to use a Lie supergroup. In that case the cotangent Lie algebra is replaced by the cotangent Lie superalgebra, and the Dolbeault complex has both even and odd components. One can ask which backgrounds admit the required splitting and how the two components enter the graded Yang--Baxter equation.

\paragraph{Kapustin's Twist with Hypermultiplets.}\label{par:Kapustin twist with hypermultiplets}
The calculation in Appendix~\ref{sec:four dimensional holomorphic topological BF theory from Kapustin twist} treats the vector multiplet. With hypermultiplets present, one can carry their fields and antifields through the same calculation and determine the resulting matter terms in the BV master action. The local description of the twist as a generalized Chern--Simons theory gives a formulation against which to check the reduction \cite[Thm.~10.7 of the arXiv version]{ElliottSafronovWilliams202002}. Matter also makes it possible to impose the anomaly cancellation condition $C(G)=C(R)$ on each simple factor, where $C(G)$ and $C(R)$ are the indices of the adjoint and hypermultiplet representations \cite[Secs.~2.1 and~3.4]{Kapustin200612}. In these theories one can study which additional line couplings the matter fields allow and how they affect the crossing.

\paragraph{Magnetic Line Defects and Duality.}\label{par:magnetic line defects and duality}
A magnetic line in Kapustin's theory imposes a monopole singularity in the connection and an accompanying singularity in the Higgs field. To identify its image under the BV reduction, one can excise a tube around the line and carry both the singular field conditions and the terms on the boundary of the tube through the change of variables. The $\mrm{SU}(2)$ theory with four massless fundamental hypermultiplets gives a specific example, since Kapustin's proposed duality relates an ordinary Wilson line to a Wilson--'t Hooft line \cite[Secs.~4.2 and~6.2]{Kapustin200612}. Once the generalized Wilson lines are constructed in the anomaly-free quantum theory, the same comparison can ask what singular conditions describe their duals and how these conditions depend on the coupling $u$ in \eqref{eq:line defects W_{u}}. The same question applies to the lines with holomorphic derivative couplings constructed in \S\ref{sec:generalized Wilson lines with holomorphic derivative couplings} and \S\ref{sec:different derivative orders for the two fields on a line}.

\section*{Acknowledgments}

We would like to thank Kevin Costello for discussion. R.A. benefited from the support of SFB~1624, ``Higher structures, moduli spaces and integrability'' (506632645), and of the German Research Foundation (DFG) under Germany's Excellence Strategy through EXC~2121, ``Quantum Universe'' (390833306).  S.F.M.'s research is funded by ERC Consolidator Grant No.~864828, ``Algebraic Foundations of Supersymmetric Quantum Field Theory'' (SCFTAlg). He carried out the later stages of his work on this project while visiting the Department of Physics at Sharif University of Technology. W.N. receives research support from Perimeter Institute for Theoretical Physics. Research at Perimeter Institute is supported in part by the Government of Canada through the Department of Innovation, Science and Economic Development Canada and by the Province of Ontario through the Ministry of Colleges and Universities.

\smallskip 

\appendix

\section{Some Mathematical Excursions}
\label{sec:some mathematical excursions}
In this appendix, we collect the mathematical background used in the main text. We review cotangent Lie algebras in \S\ref{sec:some basic facts about cotangent Lie algebra}. In \S\ref{sec:covariant Leibniz identity for vector bundles}, we record the Leibniz rule for the pairing of differential forms with values in a vector bundle and its dual. We then review holomorphic principal and vector bundles over a compact connected Riemann surface $C$ and discuss their notions of stability. We also introduce theta functions, the prime form, and the Szeg\H{o} kernel for bundles with vanishing cohomology. In \S\ref{sec:splitting of the Dolbeault exact sequence for the adjoint bundle}, we use harmonic representatives to split the Dolbeault exact sequence. This splitting extends the normalized inverse of the Dolbeault operator to arbitrary smooth bundle-valued $(0,1)$-forms: we first project the source onto the image of the Dolbeault operator and then apply the inverse there. The integral kernel of the resulting operator gives the factor of the propagator along $C$ used to compute the $R$-matrix.

\subsection{Some Basic Facts on Cotangent Lie Algebras}\label{sec:some basic facts about cotangent Lie algebra}

We collect some basic facts about the concept of cotangent Lie algebras.

\smallskip For a complex semisimple Lie group $G$, the adjoint action on the corresponding complex semisimple Lie algebra $\g=\mrm{Lie}(G)$ dictates an action, known as the coadjoint action on $\g^*$, the dual of $\g$. Defining a pairing $\langle\cdot,\cdot\rangle:\g^*\times\g\to\C$, the coadjoint action associated with $g\in G$, which we denote as $\mrm{Ad}^*_g$, is defined through
\begin{equation}\label{eq:coadjoint action by a Lie group}
    \langle \mrm{Ad}^*_g\mu,Y\rangle=\langle\mu,\mrm{Ad}_{g^{-1}}X\rangle,\qquad \forall Y\in\g,
\end{equation}
where $\mrm{Ad}_g$ denotes the usual adjoint action on $G$ by conjugation $\mrm{Ad}_gX=gXg^{-1}$. \eqref{eq:coadjoint action by a Lie group} has an infinitesimal form $\mrm{ad}_X^*$, which, for $g=\exp(X)$, can be read off as
\begin{equation}
    \langle \mrm{ad}^*_X\mu,Y\rangle=-\langle\mu,\mrm{ad}_{X}Y\rangle=-\langle\mu,[X,Y]\rangle.
\end{equation}
Therefore, $\g^*$ is a $\g$-module.

\smallskip On the other hand, the tangent bundle of a Lie group $G$ is the smooth manifold $G\times\g$, and its cotangent bundle is the smooth manifold $G\times\g^*$. The latter can be turned into a Lie group by defining the group product as
\begin{equation}\label{eq:group product on T^*G}
    (g,\mu)\cdot(h,\nu)=(gh,\nu+\mrm{Ad}^*_{h^{-1}}\mu), \qquad \forall g,h\in G,\qquad \mu,\nu\in\g^*.
\end{equation}
We denote the corresponding Lie group as
\begin{equation}
    T^*G=G\ltimes_{\mrm{Ad}^*}\g^*,
\end{equation}
where $\ltimes_{\mrm{Ad}^*}$ denotes that $T^*G$ has the structure of a semi-direct product defined by the coadjoint action of $G$ on $\g^*$. Having a Lie group, one can consider the corresponding Lie algebra. The Lie bracket implemented by \eqref{eq:group product on T^*G} is
\begin{equation}\label{eq:Lie bracket on cotangent Lie algebra}
    [(X,\mu),(Y,\nu)]=([X,Y],\mrm{ad}^*_X\nu-\mrm{ad}^*_Y\mu), \qquad X,Y\in\g, \qquad \mu,\nu\in\g^*. 
\end{equation}
The Lie algebra with this Lie bracket is denoted as 
\begin{equation}
    T^*\g\coloneqq \g\oplus_{\mrm{ad}^*}\g^*,
\end{equation}
where $\oplus_{\mrm{ad}^*}$ denotes that $T^*\g$ has the structure of a semi-direct sum, as it is apparent from \eqref{eq:Lie bracket on cotangent Lie algebra}. $T^*\g$ is called the cotangent Lie algebra associated with the complex semisimple Lie algebra $\g$.

\subsection{Covariant Leibniz Identity for Vector Bundles.}\label{sec:covariant Leibniz identity for vector bundles}

We establish the covariant Leibniz identity in a general geometric setting before specializing it to the adjoint and coadjoint bundles appearing in four-dimensional topological-holomorphic BF theory.

\smallskip Let $X$ be a smooth manifold, and let $E$ and $F$ be smooth complex vector bundles over $X$, equipped with connections $\nabla^E$ and $\nabla^F$, respectively. These connections induce a connection on the Hom bundle  $\nabla^{\mrm{Hom}}$ on $\mrm{Hom}(E,F)$, characterized by
\begin{equation}\label{eq:induced connection on Hom bundle of 4d htBF theory}
(\nabla_X^{\mrm{Hom}}T)(u)=\nabla_X^F(Tu)-T(\nabla_X^E u),
\end{equation}
where $X$ is a smooth vector field, $T\in\Gamma(\mrm{Hom}(E,F))$, and $u\in\Gamma(E)$. This definition ensures compatibility between the connections and the natural evaluation map $\mrm{Hom}(E,F)\otimes E\longrightarrow F$.

\smallskip Denote the corresponding exterior covariant differentials by $\mrm{D}^E$, $\mrm{D}^F$, and $\mrm{D}^{\mrm{Hom}}$. For $T\in\Omega^r(X,\mrm{Hom}(E,F))$ and $u\in\Omega^p(X,E)$, the induced connections satisfy
\begin{equation}\label{eq:general covariant Leibniz identity for vector bundles of 4d htBF theory}
\mrm{D}^F(T\wedge u)=(\mrm{D}^{\mrm{Hom}}T)\wedge u+(-1)^r T\wedge\mrm{D}^E u.
\end{equation}
Here, the products combine the exterior product of differential forms with the natural evaluation of bundle homomorphisms on sections.

\smallskip To prove this identity, work in arbitrary local frames of $E$ and $F$, and denote their connection one-forms by $\Gamma_E$ and $\Gamma_F$. The induced connection on $\mrm{Hom}(E,F)$ acts on a homogeneous $r$-form $T$ according to
\begin{equation}
\mrm{D}^{\mrm{Hom}}T=\rd T+\Gamma_F\wedge T-(-1)^r T\wedge\Gamma_E.
\end{equation}
On the other hand, the ordinary graded Leibniz rule gives
\begin{equation}
\mrm{D}^F(T\wedge u)=\rd T\wedge u+(-1)^r T\wedge\rd u+\Gamma_F\wedge T\wedge u.
\end{equation}
Adding and subtracting the term $(-1)^r T\wedge\Gamma_E\wedge u$, we obtain
\begin{equation}
\mrm{D}^F(T\wedge u)=\left(\rd T+\Gamma_F\wedge T-(-1)^r T\wedge\Gamma_E\right)\wedge u+(-1)^r T\wedge(\rd u+\Gamma_E\wedge u).
\end{equation}
Recognizing the induced covariant differentials proves \eqref{eq:general covariant Leibniz identity for vector bundles of 4d htBF theory}. Since the connections and the evaluation map are globally defined, the identity holds independently of the chosen local frames.

\smallskip We now specialize to the vector bundles associated with the principal $G$-bundle $P$. The adjoint connection $\A$ induces compatible covariant differentials on $\g_P$ and $\g_P^*$, denoted by $\mrm{D}_{\A}$ and $\mrm{D}_{\A}^*$, respectively. For an adjoint-valued scalar $\lambda$, the coadjoint action defines a section
\begin{equation}
\mrm{ad}_\lambda^*\in\Gamma(\mrm{End}(\g_P^*)).
\end{equation}
The connection induced on $\mrm{End}(\g_P^*)$ satisfies
\begin{equation}\label{eq:connection compatibility with coadjoint representation of 4d htBF theory}
\mrm{D}_{\A}^{\mrm{End}}(\mrm{ad}_\lambda^*)=\mrm{ad}_{\mrm{D}_{\A}\lambda}^*.
\end{equation}
Indeed, in a local trivialization, the left-hand side is
\begin{equation}
\rd_{\mrm{HT}}(\mrm{ad}_\lambda^*)+[\mrm{ad}_{\A}^*,\mrm{ad}_\lambda^*]=\mrm{ad}_{\rd_{\mrm{HT}}\lambda}^*+\mrm{ad}_{[\A,\lambda]}^*=\mrm{ad}_{\mrm{D}_{\A}\lambda}^*,
\end{equation}
where we have used the definition of the coadjoint representation \eqref{eq:coadjoint Lie-algebra action}. This establishes \eqref{eq:connection compatibility with coadjoint representation of 4d htBF theory}.

\smallskip Applying the general covariant Leibniz identity \eqref{eq:general covariant Leibniz identity for vector bundles of 4d htBF theory} with $E=F=\g_P^*$ and $T=\mrm{ad}_\lambda^*$, which has differential-form degree zero, gives
\begin{equation}\label{eq:covariant Leibitz identity for coadjoint bundle}
\mrm{D}_{\A}^*(\mrm{ad}_\lambda^*\varrho)=\mrm{ad}_{\mrm{D}_{\A}\lambda}^*\varrho+\mrm{ad}_\lambda^*\mrm{D}_{\A}^*\varrho.
\end{equation}
Restricting the covariant differentials to the directions of $\Sigma$, we recover
\begin{equation}\label{eq:covariant Leibniz identity for gauge commutator of 4d htBF theory}
\mrm{D}_{\Sigma,\A}^*(\mrm{ad}_\lambda^*\varrho)=\mrm{ad}_{\mrm{D}_{\Sigma,\A}\lambda}^*\varrho+\mrm{ad}_\lambda^*\mrm{D}_{\Sigma,\A}^*\varrho.
\end{equation}
The same argument applies to the antiholomorphic covariant differential along $C$.

\smallskip Likewise, taking $E=F=\g_P$ and replacing the coadjoint representation by the adjoint representation gives the corresponding compatibility identity for adjoint-valued fields. More generally, the construction applies to every vector bundle associated with $P$ through a finite-dimensional representation of $G$.

\subsection{Some Aspects of Riemann Surfaces}\label{sec:some aspects of Riemann surfaces}

In this section, we fix the normalization of holomorphic one-forms and their periods, recall stability for holomorphic principal bundles, and construct the harmonic splitting of the Dolbeault exact sequence. Throughout, $C$ is a compact connected Riemann surface of genus $g$.

\subsubsection{Basics}\label{sec:basics}

In this section, we normalize a basis of holomorphic one-forms relative to a symplectic homology basis. We then derive the symmetry and positivity properties of the period matrix from Riemann's bilinear relation.

\smallskip Recall that $H_1(C,\mbb{Z})\simeq \mbb{Z}^{2g}$. Let $\{a_i,b_i\}_{i=1}^g$ be a basis of $H_1(C,\mbb{Z})$ satisfying the intersection pairings
\begin{equation}
    a_i\cdot a_j=0, \qquad b_i\cdot b_j=0, \qquad a_i\cdot b_j=\delta_{ij}, \qquad i,j=1,\ldots,g.
\end{equation}

For smooth closed complex-valued one-forms $\eta$ and $\eta'$, Riemann's bilinear relation is
\begin{equation}\label{eq:Riemann bilinear relation for closed one forms on C}
\bigintsss_C\eta\wedge\eta'=\sum_{k=1}^g\left(\bigointsss_{a_k}\eta\bigointsss_{b_k}\eta'-\bigointsss_{b_k}\eta\bigointsss_{a_k}\eta'\right).
\end{equation}
Indeed, cutting $C$ along representatives of the symplectic basis gives a fundamental polygon $\mcal P$. On its interior, $\eta=\rd F$ for a primitive $F$, and Stokes' theorem gives
\begin{equation}\label{eq:Stokes formula for Riemann bilinear relation on C}
\bigintsss_C\eta\wedge\eta'=\bigointsss_{\partial\mcal P}F\eta'.
\end{equation}
Across the paired $a_k$-edges, the primitive differs by the $b_k$-period of $\eta$; their oppositely oriented boundary integrals contribute $-(\bigointsss_{b_k}\eta)(\bigointsss_{a_k}\eta')$. The paired $b_k$-edges contribute $(\bigointsss_{a_k}\eta)(\bigointsss_{b_k}\eta')$. Summing these contributions proves \eqref{eq:Riemann bilinear relation for closed one forms on C}.

\paragraph{Holomorphic One-Forms.}\label{par:holomorphic one forms and normalization of their periods on C} We construct the basis of holomorphic one-forms whose $a$-periods form the identity matrix. The canonical bundle $K_C$ is the holomorphic cotangent bundle, and its global holomorphic sections form $H^0(C,K_C)$.\footnote{The type decomposition is taken after complexification of the real tangent and cotangent bundles: $T_{\mbb R}C\otimes_{\mbb R}\C=T^{(1,0)}C\oplus T^{(0,1)}C$ and $T_{\mbb R}^*C\otimes_{\mbb R}\C=T^{*(1,0)}C\oplus T^{*(0,1)}C$. The underlying smooth bundle of $K_C$ is $T^{*(1,0)}C$.} The Riemann--Roch Theorem gives $\dim H^0(C,K_C)=g$.\footnote{For a holomorphic line bundle $L$, the Riemann--Roch Theorem states that $h^0(C,L)-h^1(C,L)=\deg L-g+1$, where $h^q(C,L)\coloneqq\dim H^q(C,L)$. For $L=K_C$, Serre duality gives $h^1(C,K_C)=h^0(C,\mcal O_C)=1$, and $\deg K_C=2g-2$. Hence $h^0(C,K_C)-1=g-1$, so $h^0(C,K_C)=g$.}

\smallskip For a basis $\{\beta_1,\ldots,\beta_g\}$ of $H^0(C,K_C)$, its matrix of $a$-periods is
\begin{equation}\label{eq:a period matrix of an arbitrary holomorphic one form basis on C}
p_{ij}\coloneqq\bigointsss_{a_i}\beta_j,\qquad \mbs p\coloneqq[p_{ij}],\qquad i,j=1,\ldots,g.
\end{equation}
To prove that $\mbs p$ is invertible, we consider the complex-linear map
\begin{equation}\label{eq:a period map on holomorphic one forms on C}
H^0(C,K_C)\longrightarrow\C^g,\qquad \beta\longmapsto\left(\bigointsss_{a_1}\beta,\ldots,\bigointsss_{a_g}\beta\right).
\end{equation}
If all $a$-periods of $\beta$ vanish, Riemann's bilinear relation \eqref{eq:Riemann bilinear relation for closed one forms on C}, applied to $\beta$ and $\bar\beta$, gives
\begin{equation}\label{eq:vanishing norm for a holomorphic one form with zero a periods}
\im\bigintsss_C\beta\wedge\bar\beta=0.
\end{equation}
In a holomorphic coordinate $z=u+\im v$, the expression $\beta=f(z)\rd z$ satisfies $\im\beta\wedge\bar\beta=2|f(z)|^2\rd u\wedge\rd v$. The integral can therefore vanish only when $\beta=0$. The map \eqref{eq:a period map on holomorphic one forms on C} is injective and, since both spaces have dimension $g$, is an isomorphism. Its matrix $\mbs p$ is consequently invertible.

\smallskip The normalized basis is
\begin{equation}\label{eq:normalized basis of holomorphic one forms on C}
\omega_i\coloneqq\sum_{j=1}^g\left(\mbs p^{-1}\right)_{ji}\beta_j,\qquad i=1,\ldots,g.
\end{equation}
Indeed,
\begin{equation}\label{eq:a period normalization of holomorphic one forms on C}
\bigointsss_{a_k}\omega_i=\sum_{j=1}^g p_{kj}\left(\mbs p^{-1}\right)_{ji}=\delta_{ki}.
\end{equation}

\paragraph{Period Matrix.}\label{par:period matrix and Riemann bilinear relations on C} The remaining periods of the normalized forms determine the period matrix. We establish its symmetry and positive-definite imaginary part, keeping the normalization needed for the later kernel formulas.

\smallskip The period matrix is
\begin{equation}\label{eq:definition of normalized period matrix of C}
\tau_{ij}\coloneqq\bigointsss_{b_i}\omega_j,\qquad \mbs\tau\coloneqq[\tau_{ij}],\qquad i,j=1,\ldots,g.
\end{equation}
The exterior product of two holomorphic one-forms vanishes on $C$. Applying \eqref{eq:Riemann bilinear relation for closed one forms on C} to $\omega_i$ and $\omega_j$, and using \eqref{eq:a period normalization of holomorphic one forms on C}, therefore gives
\begin{equation}\label{eq:symmetry of normalized period matrix of C}
0=\bigintsss_C\omega_i\wedge\omega_j=\tau_{ij}-\tau_{ji}.
\end{equation}
Thus, $\mbs\tau^{\mrm t}=\mbs\tau$. Applying the same relation to $\omega_i$ and $\bar\omega_j$ gives
\begin{equation}\label{eq:integral of omega_i bar omega_j over C}
\bigintsss_C\omega_i\wedge\bar\omega_j=\overline{\tau_{ij}}-\tau_{ji}=-2\im\left(\mrm{Im}\,\mbs\tau\right)_{ij}.
\end{equation}

\smallskip For a nonzero column vector $c=(c_1,\ldots,c_g)^{\mrm t}$, the holomorphic form $\omega\coloneqq\sum_i c_i\omega_i$ is nonzero. The local positivity used in \eqref{eq:vanishing norm for a holomorphic one form with zero a periods} now gives
\begin{equation}\label{eq:positive definiteness of imaginary part of period matrix of C}
\bar c^{\,\mrm t}\left(\mrm{Im}\,\mbs\tau\right)c=\frac{\im}{2}\bigintsss_C\omega\wedge\bar\omega>0.
\end{equation}
Consequently, $\mrm{Im}\,\mbs\tau$ is positive definite.

\subsubsection{Holomorphic Structures and Stability of Principal Bundles}\label{sec:holomorphic structures and stability of principal bundles on C}

In this section, we recall holomorphic structures on principal and vector bundles and state the stability condition used for the classical backgrounds. We explain its equivalence to slope stability for $\mrm{GL}_n(\mbb C)$ and $\mrm{SL}_n(\mbb C)$, discuss the restrictions in genus one, and identify the holomorphic adjoint sections of a stable principal bundle. Here, $G$ is a connected complex reductive linear algebraic group, including the semisimple groups used in the main text.

\paragraph{Holomorphic Principal and Vector Bundles.}\label{par:holomorphic principal and vector bundles on C} We recall the definitions of holomorphic principal and vector bundles needed to state the stability condition below. The construction of their holomorphic structures from the partial connection $\A$ is given in \eqref{eq:partial connection induced on C}--\eqref{eq:integrability of induced Dolbeault operator}, with the induced operators on associated bundles specified in \eqref{eq:holomorphic structure on associated bundles}. In the following, for consistency with the discussion in the main text, we use $P_\sigma$ and $E_\sigma$ to represent a principal $G$-bundle and a complex vector bundle over $C$, respectively.  

\smallskip A holomorphic structure on the smooth principal $G$-bundle $P_\sigma\to C$ is a complex structure on its total space for which the projection, the right $G$-action, and local  trivializations are all holomorphic. Equivalently, $P_\sigma$ admits an atlas of smooth $G$-equivariant local trivializations whose transition functions are holomorphic maps into $G$. In terms of the corresponding local sections $p_\alpha$ over open subsets $U_\alpha\subset C$, these transition functions satisfy $p_\beta=p_\alpha h_{\alpha\beta}$ on overlaps, with $h_{\alpha\beta}:U_\alpha\cap U_\beta\to G$ holomorphic. The coordinate changes on the total space are then holomorphic because multiplication and inversion in the complex Lie group $G$ are holomorphic.

\smallskip A holomorphic structure on a smooth complex vector bundle $E_\sigma\to C$ of rank $n$ is an atlas of complex-linear local trivializations whose transition matrices are holomorphic maps into $\mrm{GL}_n(\mbb C)$. A smooth section is holomorphic when its coefficients in these trivializations are holomorphic functions. This condition is independent of the chosen holomorphic frame, since the transition matrices and their inverses are holomorphic.

\smallskip For a finite-dimensional holomorphic representation $\rho:G\to\mrm{GL}(V)$, the associated bundle $E_\sigma=P_\sigma\times_GV$ inherits a holomorphic structure from $P_\sigma$. Indeed, the transition functions $h_{\alpha\beta}$ induce the transition matrices $\rho(h_{\alpha\beta})$, which are holomorphic. This is the holomorphic structure described by the operator \eqref{eq:holomorphic structure on associated bundles}. In a holomorphic frame, that operator acts on the coefficients of a section as $\bar\partial_C$. Consequently, the space of global holomorphic sections is
\begin{equation}\label{eq:holomorphic sections as kernel of induced Dolbeault operator on C}
H^0(C,E_\sigma)=\ker\left(\bar\partial_{E_\sigma}:\Omega^{(0,0)}(C,E_\sigma)\longrightarrow\Omega^{(0,1)}(C,E_\sigma)\right).
\end{equation}
Here, $\Omega^{(0,0)}(C,E_\sigma)$ denotes the space of smooth sections, so the condition for being in the kernel specifies which of them are holomorphic.

\smallskip The complex-linear dual of a holomorphic vector bundle is holomorphic: its transition matrices are the inverse transposes of those of the original bundle. In particular, the adjoint representation gives the holomorphic bundle $\g_{P_\sigma}$, and the coadjoint representation gives its holomorphic dual $\g_{P_\sigma}^*$. Their Dolbeault operators are written explicitly in \eqref{eq:holomorphic structure on adjoint and coadjoint bundles}.

\smallskip The canonical line bundle $K_C$ is the holomorphic cotangent bundle of $C$. Its local holomorphic frames are the forms $\rd z$ in holomorphic coordinates. The tensor product $K_C\otimes\g_{P_\sigma}^*$ is therefore a holomorphic vector bundle whose smooth sections are the forms in $\Omega^{(1,0)}(C,\g_{P_\sigma}^*)$. Its global holomorphic sections form $H^0(C,K_C\otimes\g_{P_\sigma}^*)$. For the classical backgrounds considered in the main text, all these bundles carry the structures induced by $\A_{\bz}^{\mrm{cl}}$.

\paragraph{Stability of Holomorphic Principal Bundles.}\label{par:stability of holomorphic principal bundles on C} We now recall the condition defining stability and explain its relation to the usual slope stability of vector bundles. Stability concerns holomorphic reductions of the structure group to proper parabolic subgroups.

\smallskip For a holomorphic vector bundle $W$ on $C$, its degree is the degree of its determinant line bundle:
\begin{equation}\label{eq:degree and slope of holomorphic vector bundles on C}
\mu(W)\coloneqq\frac{\deg W}{\mrm{rk}(W)},\qquad \deg W\coloneqq\left\langle c_1(\det W),[C]\right\rangle,
\end{equation}
where $c_1(\cdot)$ denotes the first Chern class of a line bundle and $[C]$ denotes the fundamental class in the top homology group of $C$. The slope $\mu(W)$ is defined when $W$ has positive rank.

\begin{rmk}[Stable Principal $G$-Bundles]\label{rmk:stability of holomorphic principal bundles}
We use Ramanathan's notion of stability \cite[Def.~1.1]{Ramanathan197506}, in the relative-tangent-bundle formulation of \cite[Def.~2.1]{BiswasSchumacher200704}. The bundle $P_\sigma$ is equipped with its induced holomorphic structure from \eqref{eq:induced Dolbeault operator on principal bundle}. For every maximal proper parabolic subgroup\footnote{A parabolic subgroup of $G$ is a closed algebraic subgroup $Q$ for which $G/Q$ is projective.} $Q\subsetneq G$, a holomorphic reduction of structure group is a holomorphic section $\rho:C\to P_\sigma/Q$ of the associated bundle $P_\sigma/Q\to C$. Stability requires
\begin{equation}\label{eq:Ramanathan stability condition for holomorphic principal bundles on C}
\deg\left(\rho^*T_{(P_\sigma/Q)/C}\right)>0
\end{equation}
for every such $Q$ and $\rho$. Here, $T_{(P_\sigma/Q)/C}$ is the relative holomorphic tangent bundle: its vectors are tangent to the fibers of $P_\sigma/Q\to C$.

\smallskip For $G=\mrm{GL}_n(\mbb C)$, the associated rank-$n$ holomorphic vector bundle is denoted by $V$, with $d\coloneqq\deg V$. A maximal proper parabolic subgroup is the stabilizer of an $r$-dimensional subspace of $\mbb C^n$, where $1\leq r<n$. A holomorphic reduction to this subgroup corresponds to a rank-$r$ holomorphic subbundle $F\subset V$ with locally free quotient $V/F$. The bundle $P_\sigma/Q$ is the relative Grassmannian of $r$-dimensional subspaces of the fibers of $V$. At a point $z\in C$, the tangent space to the Grassmannian at $F_z\subset V_z$ is $\mrm{Hom}_{\mbb C}(F_z,V_z/F_z)$. Consequently, the relative tangent bundle pulled back along the section determined by $F$ is
\begin{equation}\label{eq:relative tangent bundle of Grassmannian reduction in principal bundle stability}
\rho^*T_{(P_\sigma/Q)/C}\simeq F^*\otimes(V/F).
\end{equation}
The exact sequence $0\to F\to V\to V/F\to0$ gives $\deg(V/F)=d-\deg F$. The determinant identity for a tensor product gives $\deg(A\otimes B)=\mrm{rk}(B)\deg A+\mrm{rk}(A)\deg B$. Hence
\begin{equation}\label{eq:degree of relative tangent bundle for GLn stability on C}
\deg\left(F^*\otimes(V/F)\right)=-(n-r)\deg F+r(d-\deg F)=rd-n\deg F.
\end{equation}
The positivity condition \eqref{eq:Ramanathan stability condition for holomorphic principal bundles on C} is therefore equivalent to
\begin{equation}\label{eq:slope inequality equivalent to principal GLn stability on C}
\frac{\deg F}{r}<\frac{d}{n}.
\end{equation}

\smallskip This is the usual characterization of stability in terms of the slope. It suffices to test subbundles with locally free quotient: every coherent subsheaf of $V$ of rank strictly between $0$ and $n$ is contained in its saturation, which has the same rank and at least the same degree. On a smooth curve, the saturation is a subbundle with locally free quotient. Thus, checking \eqref{eq:slope inequality equivalent to principal GLn stability on C} on these subbundles also checks the inequality for all coherent subsheaves of smaller positive rank.

\smallskip For $G=\mrm{SL}_n(\mbb C)$, the maximal parabolic subgroups again stabilize proper nonzero subspaces. The same calculation applies, with the additional determinant condition $\det V\simeq\mcal O_C$. Thus, stability of the principal $\mrm{SL}_n(\mbb C)$-bundle is equivalent to  stability of its associated rank-$n$ vector bundle with trivial determinant in terms of its slope. We would like to emphasize that the existence of stable principal bundles must be checked for the chosen structure group and topological type. \qed
\end{rmk}

\smallskip For the classical backgrounds considered in the main text, parallel transport gives holomorphic isomorphisms between the principal bundles over fibers belonging to the same connected component of $\Sigma$, as established in \S\ref{sec:equations of motion and classical backgrounds}, under \hyperref[par:flat surface transport of classical backgrounds]{Parallel Transport along $\Sigma$}. Stability is preserved by a holomorphic bundle isomorphism. Consequently, stability of a bundle associated with one point of a connected component of $\Sigma$ implies stability at every point of that component.

\begin{rmk}[Stable Principal Bundles on an Elliptic Curve]\label{rmk:genus one restrictions on stable classical backgrounds of 4d htBF theory}
 On an elliptic curve, stable holomorphic vector bundles of rank $n$ and degree $d$ exist precisely when $\gcd(n,d)=1$ \cite[App.~A]{Tu199303}. For $\mrm{SL}_n(\mbb C)$ with $n\geq2$, the determinant condition $\det V\simeq\mcal O_C$ gives $d=0$. Since $\gcd(n,0)=n>1$, there are no stable vector bundles of this rank with trivial determinant. The equivalence established above therefore excludes stable principal $\mrm{SL}_n(\mbb C)$-bundles on an elliptic curve.

\smallskip Stable bundles for other groups remain possible. A stable vector bundle of coprime rank and degree gives a stable principal $\mrm{GL}_n(\mbb C)$-bundle. Its associated principal $\mrm{PGL}_n(\mbb C)$-bundle is also stable. Indeed, the scalar matrices act trivially on every Grassmannian, so the corresponding bundles of Grassmannians for the $\mrm{GL}_n(\mbb C)$-bundle and its $\mrm{PGL}_n(\mbb C)$-bundle are the same. Their maximal parabolic reductions and pulled-back relative tangent bundles therefore satisfy the same degree inequalities \eqref{eq:degree of relative tangent bundle for GLn stability on C}. Hence, elliptic curves admit stable principal bundles for some semisimple groups, including $\mrm{PGL}_n(\mbb C)$ in the examples just described. The stability hypothesis in the main text applies only when the chosen group and topological type admit such a bundle. \qed
\end{rmk}

\paragraph{Holomorphic Sections of the Adjoint Bundle.}\label{par:holomorphic sections of adjoint bundle of stable principal bundles on C} We now state the result that makes stability useful in the main text. For a stable holomorphic principal $G$-bundle over compact connected $C$, every holomorphic adjoint section belongs to the central subbundle \cite[Prop.~2.6]{BiswasSchumacher200704}. We describe that subbundle explicitly to identify the space of these sections.

\smallskip The adjoint bundle is $\g_{P_\sigma}=P_\sigma\times_G\g$. Its central subbundle is $P_\sigma\times_G\mathfrak z(\g)$, where $\mathfrak z(\g)$ is the center of $\g$. The canonical trivialization is
\begin{equation}\label{eq:canonical trivialization of central adjoint subbundle of 4d htBF theory}
\jmath_\sigma:C\times\mathfrak z(\g)\longrightarrow\g_{P_\sigma},\qquad \jmath_\sigma(z,Z)\coloneqq[p,Z],\qquad p\in(P_\sigma)_z.
\end{equation}
To check independence of $p$, the relevant fact is that the adjoint action of the connected group $G$ fixes every $Z\in\mathfrak z(\g)$. Indeed, for $g\in G$ and $X\in\g$,
\begin{equation}\label{eq:constancy of adjoint group action on the Lie algebra center}
\left.\frac{\rd}{\rd t}\right|_{t=0}\mrm{Ad}_{g\exp(tX)}Z=\mrm{Ad}_g[X,Z]=0.
\end{equation}
Thus, the map $g\mapsto\mrm{Ad}_gZ$ has zero differential everywhere. Connectedness of $G$ makes it constant, with value $Z$. Replacing $p$ by $pg$ therefore leaves $[p,Z]$ unchanged.

\smallskip In a holomorphic local trivialization of $P_\sigma$, the map $\jmath_\sigma$ is the inclusion of the constant subspace $\mathfrak z(\g)$ into $\g$. It is consequently a holomorphic bundle isomorphism onto the central subbundle. Since every holomorphic function on compact connected $C$ is constant, its holomorphic sections are precisely those represented by constant elements of $\mathfrak z(\g)$. Hence,
\begin{equation}\label{eq:adjoint holomorphic sections of stable classical background of 4d htBF theory}
H^0(C,\g_{P_\sigma})=\left\{z\longmapsto\jmath_\sigma(z,Z)\mid Z\in\mathfrak z(\g)\right\}\simeq\mathfrak z(\g),
\end{equation}
as proved in \cite[Prop.~2.6]{BiswasSchumacher200704}. For semisimple $G$, the Lie algebra center $\mathfrak z(\g)$ is zero, so $H^0(C,\g_{P_\sigma})=0$.

\smallskip The space $H^0(C,\g_{P_\sigma})$ is the Lie algebra of holomorphic automorphisms of $P_\sigma$: an infinitesimal gauge transformation preserves the holomorphic structure precisely when its adjoint-valued parameter is annihilated by $\bar\partial_{\g_{P_\sigma}}$. Thus \eqref{eq:adjoint holomorphic sections of stable classical background of 4d htBF theory} describes infinitesimal holomorphic automorphisms. The full holomorphic automorphism group may still contain nonidentity elements.

\subsubsection{Theta Functions, Prime Forms, and Szeg\H{o} Kernels}\label{sec:theta functions, prime forms, and Szego kernels on C}

Let $C$ be a compact connected Riemann surface of genus $g\geq 1$. We introduce the prime form used in \eqref{eq:prime form formula for the scalar Dolbeault kernel} and the Szeg\H{o} kernel used in \eqref{eq:normalized Szego kernel for the auxiliary line bundle}. Both constructions use the normalized holomorphic one-forms in \eqref{eq:a period normalization of holomorphic one forms on C} and the period matrix in \eqref{eq:definition of normalized period matrix of C}.

\paragraph{Historical Remarks.}\label{par:historical remarks on prime forms and Szego kernels} Before explaining the concepts, let us provide some historical remarks on the development of the concepts explained below to the best of our knowledge to give the credit where it is due. The classical prime form goes back to Schottky and Klein \cite{Schottky1887,Klein188609,Klein188809}, and was developed systematically by Fay \cite[Sec.~II]{Fay197311}. For a line bundle, the Szeg\H{o} kernel was already present in the work of Hawley and Schiffer on half-order differentials \cite{HawleySchiffer1966}, in Raina's study of the $bc$ system \cite{Raina199109}, and in the geometric realisation of conformal
field theory by Kawamoto, Namikawa, Tsuchiya and Yamada \cite{Kawamoto198804}. The analytic higher-rank version, the non-Abelian Szeg\H{o} kernel, was already present in Fay \cite{Fay199203,Fay1992} and in the work of Zograf and Takhtajan on moduli of vector bundles \cite{ZografTakhtadzhyan1990}. In the following, we mostly follow the construction of Ben-Zvi and Biswas. What they add is a clean algebraic formulation, in particular the higher-rank/non-Abelian prime form as a pullback of the determinant line bundle \cite[Sec.~4.1.2]{BenZviBiswas200211}, with the line-bundle Szeg\H{o} kernel as in \cite[Def.~3.4.1]{BenZviBiswas200211}.
A different route to the addition formulae for non-Abelian theta functions, and to Fay's trisecant identity, is given by G\'omez Gonz\'alez and Plaza Mart\'in \cite{GomezGonzalez200008} and by Polishchuk \cite{Polishchuk200107}.
The present section records only the line-bundle input; the construction for a general bundle $E$ is the subject of \S\ref{sec:proof of the kernel formula for a general holomorphic bundle}.

\paragraph{The Abel Map and Theta Functions.}\label{par:Abel map and theta functions on C} Write $\mbs{\omega}=(\omega_1,\ldots,\omega_g)^{\mrm{t}}$. The period lattice and the Jacobian of $C$ are
\begin{equation}\label{eq:period lattice and Jacobian of C}
\Lambda_C\coloneqq\mbb{Z}^g+\mbs{\tau}\mbb{Z}^g,\qquad \mrm{Jac}(C)\coloneqq\C^g/\Lambda_C.
\end{equation}
Fix $p_0\in C$. The Abel map sends $z$ to the coset of the integral of $\mbs{\omega}$ along a path from $p_0$ to $z$:
\begin{equation}\label{eq:Abel map for the normalized holomorphic one forms on C}
A_{p_0}:C\longrightarrow\mrm{Jac}(C),\qquad A_{p_0}(z)\coloneqq\bigintsss_{p_0}^{z}\mbs{\omega}\pmod{\Lambda_C}.
\end{equation}
The difference between the integrals along two such paths is a period along a closed loop, so they determine the same point of $\mrm{Jac}(C)$.

\smallskip Theta functions take an argument in $\C^g$. To choose a representative of the Abel integral there, let $\pi:\wt{C}\to C$ be the universal covering map and fix $\wt{p}_0\in\pi^{-1}(p_0)$. A lift $\wt{z}$ of $z$ is a point of $\wt{C}$ with $\pi(\wt{z})=z$. For example, lifting a path from $p_0$ to $z$ starting at $\wt{p}_0$ specifies $\wt{z}$ as its endpoint. Since the forms $\pi^*\mbs{\omega}$ are closed and $\wt{C}$ is simply connected, their integral between fixed endpoints on $\wt{C}$ is independent of the path. This gives the lift of the Abel map
\begin{equation}\label{eq:lift of the Abel map to the universal cover of C}
\wt{A}_{p_0}:\wt{C}\longrightarrow\C^g,\qquad
\wt{A}_{p_0}(\wt{z})\coloneqq\bigintsss_{\wt{p}_0}^{\wt{z}}\pi^*\mbs{\omega}.
\end{equation}
Reducing $\wt{A}_{p_0}(\wt{z})$ modulo $\Lambda_C$ gives $A_{p_0}(z)$. In theta arguments involving two points, we use
\begin{equation}\label{eq:Abel integral between two lifts on the universal cover of C}
\bigintsss_{z'}^z\mbs{\omega}
\coloneqq\bigintsss_{\wt{z}'}^{\wt{z}}\pi^*\mbs{\omega}
=\wt{A}_{p_0}(\wt{z})-\wt{A}_{p_0}(\wt{z}'),
\end{equation}
where $\wt{z},\wt{z}'$ are the chosen lifts. The period multipliers below describe how the formulas change when one of these lifts is changed.

\smallskip For real column vectors $\mbs{\alpha},\mbs{\beta}\in\mbb{R}^g$ and $\xi\in\C^g$, the theta function with characteristic $(\mbs{\alpha},\mbs{\beta})$ is \cite[Sec.~2.1, Eqs.~(2.7)--(2.8)]{KallaKorotkin201307}
\begin{equation}\label{eq:Riemann theta function with characteristic}
\theta_{\mbs{\alpha},\mbs{\beta}}(\xi\mid\mbs{\tau})
\coloneqq\sum_{k\in\mbb{Z}^g}\exp\left(\pi\im(k+\mbs{\alpha})^{\mrm{t}}\mbs{\tau}(k+\mbs{\alpha})
+2\pi\im(k+\mbs{\alpha})^{\mrm{t}}(\xi+\mbs{\beta})\right).
\end{equation}
By \eqref{eq:positive definiteness of imaginary part of period matrix of C}, the real part of the exponent has a negative definite quadratic term in $k$ that dominates the term linear in $k$, uniformly for $\xi$ in compact sets. The series therefore converges absolutely and locally uniformly in $\xi$. The Riemann theta function $\theta\coloneqq\theta_{0,0}$ is even, as follows by replacing $k$ with $-k$. Expanding the exponent in \eqref{eq:Riemann theta function with characteristic} gives
\begin{equation}\label{eq:translated Riemann theta function with characteristic}
\theta_{\mbs{\alpha},\mbs{\beta}}(\xi\mid\mbs{\tau})=
\exp\left(\pi\im\mbs{\alpha}^{\mrm{t}}\mbs{\tau}\mbs{\alpha}
+2\pi\im\mbs{\alpha}^{\mrm{t}}(\xi+\mbs{\beta})\right)
\theta\left(\xi+\mbs{\tau}\mbs{\alpha}+\mbs{\beta}\mid\mbs{\tau}\right).
\end{equation}
For $m,n\in\mbb{Z}^g$, the period transformation is
\begin{eqaligned}\label{eq:period transformations of theta functions with characteristic}
\theta_{\mbs{\alpha},\mbs{\beta}}(\xi+m+\mbs{\tau}n\mid\mbs{\tau})
&=\exp\left(2\pi\im\mbs{\alpha}^{\mrm{t}}m-\pi\im n^{\mrm{t}}\mbs{\tau}n
-2\pi\im n^{\mrm{t}}(\xi+\mbs{\beta})\right)
\theta_{\mbs{\alpha},\mbs{\beta}}(\xi\mid\mbs{\tau}).
\end{eqaligned}
The factor for an $m$-shift follows from $k^{\mrm{t}}m\in\mbb{Z}$. For a $\mbs{\tau}n$-shift, completing the square and reindexing the sum by $k+n$ gives the remaining factor.

\paragraph{The Theta Divisor.}\label{par:theta divisor and theta functions associated to line bundles on C} The period multipliers in \eqref{eq:period transformations of theta functions with characteristic} are nowhere zero, so the zeros of $\theta$ and their multiplicities define a divisor $\Theta_0$ on $\mrm{Jac}(C)$. The function $\theta$ has constant Fourier coefficient $1$, so $\Theta_0$ is a proper subset of $\mrm{Jac}(C)$.

\smallskip For a divisor $D=\sum_i n_i q_i$ on $C$, define its image under the Abel map \eqref{eq:Abel map for the normalized holomorphic one forms on C} by
\begin{equation}\label{eq:Abel image of a divisor on C}
A_{p_0}(D)\coloneqq\sum_i n_i A_{p_0}(q_i)\in\mrm{Jac}(C).
\end{equation}
By Riemann's Vanishing Theorem, $\Theta_0$ is the translate of the Abel image of the effective divisors of degree $g-1$ \cite[Sec.~I, Thm.~1.1]{Fay197311}. We use the sign convention in which the vector of Riemann constants $\kappa_{p_0}\in\mrm{Jac}(C)$ is the translation vector in
\begin{equation}\label{eq:Riemann constants and the theta divisor on the Jacobian of C}
\Theta_0\coloneqq \left\{A_{p_0}(D)+\kappa_{p_0}\middle|D\text{ is effective and }\deg D=g-1\right\}.
\end{equation}
Here, an effective divisor is one whose coefficients $n_i$ are all nonnegative. Let $\mrm{Pic}^{g-1}(C)$ be the space of isomorphism classes of holomorphic line bundles of degree $g-1$. For $\mcal{L}\in\mrm{Pic}^{g-1}(C)$, choose a divisor $D_{\mcal{L}}$ representing $\mcal{L}$, so that $\mcal{O}_C(D_{\mcal{L}})\simeq\mcal{L}$. The corresponding point of $\mrm{Jac}(C)$ is
\begin{equation}\label{eq:Abel image shifted by the vector of Riemann constants on C}
v_{\mcal{L}}\coloneqq A_{p_0}(D_{\mcal{L}})+\kappa_{p_0}.
\end{equation}
Two divisors representing $\mcal{L}$ differ by a principal divisor, whose image under the Abel's map vanishes by Abel's Theorem. Thus, $v_{\mcal{L}}$ is independent of the choice of $D_{\mcal{L}}$. The map $\mcal{L}\mapsto v_{\mcal{L}}$ identifies $\mrm{Pic}^{g-1}(C)$ with $\mrm{Jac}(C)$ in this convention. By \eqref{eq:Riemann constants and the theta divisor on the Jacobian of C}, $v_{\mcal{L}}$ lies in $\Theta_0$ precisely when $\mcal{L}$ can be represented by an effective divisor, or equivalently when $H^0(C,\mcal{L})\ne 0$. This is the theta divisor in $\mrm{Pic}^{g-1}(C)$. Outside it, $H^0(C,\mcal{L})=0$, and Riemann--Roch Theorem gives $H^1(C,\mcal{L})=0$ since $\deg\mcal{L}=g-1$.

\paragraph{The Prime Form.}\label{par:prime form and its diagonal normalization on C} Let $\delta=(\mbs{\alpha}_\delta,\mbs{\beta}_\delta)$ be a half-integer characteristic, so $\mbs{\alpha}_\delta,\mbs{\beta}_\delta\in\frac{1}{2}\mbb{Z}^g$, and write $\theta_\delta\coloneqq\theta_{\mbs{\alpha}_\delta,\mbs{\beta}_\delta}$. The characteristic is odd if the integer $4\mbs{\alpha}_\delta^{\mrm{t}}\mbs{\beta}_\delta$ is odd. In that case $\theta_\delta$ is odd, by the substitution $k\mapsto-k-2\mbs{\alpha}_\delta$ in \eqref{eq:Riemann theta function with characteristic}. An odd characteristic is nonsingular if at least one of the first derivatives $\partial\theta_\delta/\partial\xi_j$ at $\xi=0$ is nonzero, where $\xi_j$ are the components $\xi$ of the theta function. There is a nonsingular odd characteristic for every $g\geq1$ \cite[Sec.~II, Def.~2.1 and the following Remark]{Fay197311}.

\smallskip A theta characteristic on $C$ is a holomorphic line bundle $S$ equipped with an isomorphism $S^{\otimes 2}\simeq K_C$, where $K_C$ is the holomorphic cotangent bundle. A holomorphic half-differential is a holomorphic section of such a bundle. Under \eqref{eq:Abel image shifted by the vector of Riemann constants on C}, the zero point corresponds to a theta characteristic $S_0$ \cite[Sec.~4.1.2]{BenZviBiswas200211}. Let $S_\delta$ be the line bundle corresponding to the half-period $\mbs{\tau}\mbs{\alpha}_\delta+\mbs{\beta}_\delta$ modulo $\Lambda_C$. Then, $S_\delta\otimes S_0^{-1}$ is a degree-zero line bundle with trivial square, so $S_\delta$ is also a theta characteristic. For a nonsingular odd $\delta$, choose the half-differential $h_\delta$ in $S_\delta$ normalized by \cite[Sec.~II, Def.~2.1]{Fay197311}
\begin{equation}\label{eq:holomorphic half differential for the prime form}
h_\delta(z)^2=\sum_{j=1}^g\frac{\partial\theta_\delta}{\partial\xi_j}(0\mid\mbs{\tau})\omega_j(z).
\end{equation}
The square uses the isomorphism $S_\delta^{\otimes 2}\simeq K_C$. With the Abelian integral running from the second point $z'$ to the first point $z$, the prime form is
\begin{equation}\label{eq:prime form in terms of an odd theta function}
\mbf{E}(z,z')=\frac{\theta_\delta\left(\bigintsss_{z'}^z\mbs{\omega}\middle|\mbs{\tau}\right)}{h_\delta(z)h_\delta(z')}.
\end{equation}
Replacing $h_\delta$ by $-h_\delta$ changes the sign of both factors in the denominator and leaves their product unchanged. The quotient extends across the zeros of $h_\delta$ and is independent of the nonsingular odd characteristic used to construct it. It is antisymmetric and vanishes to first order on the diagonal of $C\times C$, with no other zeros \cite[Sec.~II, Def.~2.1 and properties~(i)--(ii)]{Fay197311}.

\smallskip Let $u:U\to\C$ be a holomorphic coordinate on a disk containing the two points under consideration; $u(z)$ and $u(z')$ are their coordinate values. Choose a holomorphic frame $s$ of $S_\delta$ on $U$ with $s^2=\rd u$, and write $h_\delta=f s$ and $\omega_j=f_j\rd u$ on $U$. In the inverse frame $s(z)^{-1}\otimes s(z')^{-1}$, the diagonal normalization of the prime form is
\begin{equation}\label{eq:diagonal normalization of the prime form}
\mbf{E}(z,z')\sim\frac{u(z)-u(z')}{\sqrt{\rd u(z)\rd u(z')}}\qquad\text{as }z\longrightarrow z'.
\end{equation}
Here, the two square roots denote the local frames $s(z)$ and $s(z')$. To see the coefficient of $u(z)-u(z')$, lift $U$ to a single coordinate disk on $\wt{C}$ and differentiate the numerator of \eqref{eq:prime form in terms of an odd theta function} with respect to $u(z)$ at $z=z'$. This gives $\sum_j(\partial\theta_\delta/\partial\xi_j)(0\mid\mbs{\tau})f_j(z')=f(z')^2$ by \eqref{eq:holomorphic half differential for the prime form}. The scalar coefficient of the denominator at $z=z'$ is also $f(z')^2$. The leading coefficient is therefore $1$ wherever $f(z')\ne0$, and it remains $1$ at the zeros of $f$ because the prime form is holomorphic there.

\smallskip Let us next determine the line bundle in which the prime form take value. The determinant line bundle carries the Quillen metric
\cite{Quillen198501}, developed for holomorphic determinants
in \cite{Bismut198806}; only the underlying line bundle is
needed below. To describe the line bundle of the prime form on $C\times C$, let $d:C\times C\to\mrm{Jac}(C)$ be the difference map $d(z,z')\coloneqq A_{p_0}(z')-A_{p_0}(z)$. The prime form is a holomorphic section of \cite[Sec.~4.1.2]{BenZviBiswas200211}
\begin{equation}\label{eq:line bundle of the prime form on C times C}
\left(S_0^{-1}\boxtimes S_0^{-1}\right)\otimes d^*\mcal{O}_{\mrm{Jac}(C)}(\Theta_0).
\end{equation}
The symbol $\boxtimes$ denotes the tensor product of the pullbacks from the two factors of $C\times C$. The line bundle $\mcal{O}_{\mrm{Jac}(C)}(\Theta_0)$ is the one associated to the divisor $\Theta_0$. The zero divisor of $\mbf{E}$ is $\Delta_C$, the diagonal \eqref{eq:diagonal in C x C} in $C\times C$. Hence, we see that the line bundle in \eqref{eq:line bundle of the prime form on C times C} is isomorphic to $\mcal{O}_{C\times C}(\Delta_C)$, with the canonical section of $\mcal{O}_{C\times C}(\Delta_C)$ corresponding to $\mbf{E}$.

\paragraph{Period Multipliers of the Prime Form.}\label{par:period multipliers of the prime form on C} Fix lifts of $z,z'$ to $\wt{C}$, and let
\begin{equation}\label{eq:xi in the argument of theta function}
    \xi=\bigintsss_{z'}^z\mbs{\omega},
\end{equation}
as in \eqref{eq:Abel integral between two lifts on the universal cover of C}. Let $\gamma$ be a loop of homology class $\sum_{j=1}^g(m_j a_j+n_j b_j)$, with coefficient columns $m,n\in\mbb{Z}^g$. In the first formula of \eqref{eq:period multipliers of the prime form}, $\gamma$ is based at $z$ and $z^\gamma$ is the endpoint in $\wt{C}$ of its lift starting at $\wt{z}$. In the second formula, we use a loop with the same homology class based at $z'$, and $z'^\gamma$ is the endpoint of its lift starting at $\wt{z}'$. The difference in \eqref{eq:Abel integral between two lifts on the universal cover of C} changes by $m+\mbs{\tau}n$ in the first case and by $-m-\mbs{\tau}n$ in the second. By \eqref{eq:period transformations of theta functions with characteristic},
\begin{eqaligned}\label{eq:period multipliers of the prime form}
\mbf{E}(z^\gamma,z')&=\epsilon_{\gamma,1}\exp\left(-\pi\im n^{\mrm{t}}\mbs{\tau}n-2\pi\im n^{\mrm{t}}\xi\right)\mbf{E}(z,z'),
\\
\mbf{E}(z,z'^\gamma)&=\epsilon_{\gamma,2}\exp\left(-\pi\im n^{\mrm{t}}\mbs{\tau}n+2\pi\im n^{\mrm{t}}\xi\right)\mbf{E}(z,z').
\end{eqaligned}
The constant signs $\epsilon_{\gamma,1},\epsilon_{\gamma,2}\in\{1,-1\}$ account for the half-integer characteristic and for the comparison of the local half-differential frames after continuation. The multipliers have no dependence on $\xi$ for an $a_j$-cycle. For a $b_j$-cycle the terms linear in $\xi$ have opposite signs in the two variables. The constant signs do not contribute to the logarithmic derivative in \eqref{eq:definition of omega_{z,p}(z')}.

\paragraph{The Szeg\H{o} Kernel of a Line Bundle.}\label{par:Szego kernel of a line bundle outside the theta divisor} Take $\mcal{L}\in\mrm{Pic}^{g-1}(C)$ outside the theta divisor. The Szeg\H{o} kernel $S_{\mcal{L}}$ is the meromorphic section of $\mcal{L}\boxtimes(K_C\otimes\mcal{L}^*)$ that is holomorphic off the diagonal and has principal part $\rd u(z')/(u(z)-u(z'))$ in a coordinate $u$ and a common local frame of $\mcal{L}$ at $z$ and $z'$ \cite[Def.~3.4.1 and Sec.~4.2]{BenZviBiswas200211}. This condition fixes the kernel: the difference of two such kernels would be holomorphic everywhere and, for fixed $z'$, would vanish by $H^0(C,\mcal{L})=0$.

\smallskip Choose real vectors $\mbs{\alpha}_{\mcal{L}},\mbs{\beta}_{\mcal{L}}$ by
\begin{equation}\label{eq:characteristic of the theta function in the Szego kernel}
\mbs{\tau}\mbs{\alpha}_{\mcal{L}}+\mbs{\beta}_{\mcal{L}}\equiv-v_{\mcal{L}}\pmod{\Lambda_C},\qquad
\theta_{\mcal{L}}(\xi\mid\mbs{\tau})\coloneqq\theta_{\mbs{\alpha}_{\mcal{L}},\mbs{\beta}_{\mcal{L}}}(\xi\mid\mbs{\tau}).
\end{equation}
The formula for this kernel in terms of theta function is
\begin{equation}\label{eq:theta function formula for the Szego kernel of a line bundle}
S_{\mcal{L}}(z,z')=\frac{\theta_{\mcal{L}}\left(\bigintsss_{z'}^z\mbs{\omega}\middle|\mbs{\tau}\right)}
{\theta_{\mcal{L}}(0\mid\mbs{\tau})\mbf{E}(z,z')}.
\end{equation}
The two real vectors are determined modulo integral vectors. An integral change in $\mbs{\alpha}_{\mcal{L}}$ reindexes the theta series, and an integral change in $\mbs{\beta}_{\mcal{L}}$ multiplies it by a constant independent of $\xi$. Thus,  the normalized theta ratio in \eqref{eq:theta function formula for the Szego kernel of a line bundle} is independent of these choices. The denominator $\theta_{\mcal{L}}(0\mid\mbs{\tau})$ is nonzero by \eqref{eq:translated Riemann theta function with characteristic}, since $\Theta_0$ is invariant under negation and $v_{\mcal{L}}$ lies outside it.

\smallskip The sign in \eqref{eq:characteristic of the theta function in the Szego kernel} comes from the map $(z,z')\mapsto\mcal{L}\otimes\mcal{O}_C(z'-z)$ used to pull back the theta section \cite[Sec.~4.2, Eq.~(3)]{BenZviBiswas200211}. Under \eqref{eq:Abel image shifted by the vector of Riemann constants on C}, this line bundle corresponds to $v_{\mcal{L}}+A_{p_0}(z')-A_{p_0}(z)$. Set $\xi=\bigintsss_{z'}^z\mbs{\omega}$ as in \eqref{eq:xi in the argument of theta function} and take $\wt{v}_{\mcal{L}}\coloneqq-\left(\mbs{\tau}\mbs{\alpha}_{\mcal{L}}+\mbs{\beta}_{\mcal{L}}\right)$ as the representative of $v_{\mcal{L}}$ in $\C^g$. The normalized theta expression for the pullback then has argument $\wt{v}_{\mcal{L}}-\xi$, with its value at $\xi=0$ as the normalization. By \eqref{eq:translated Riemann theta function with characteristic} and the evenness of $\theta$,
\begin{equation}\label{eq:comparison of the normalized theta ratios in the Szego kernel}
\frac{\theta_{\mcal{L}}(\xi\mid\mbs{\tau})}{\theta_{\mcal{L}}(0\mid\mbs{\tau})}
=\exp\left(2\pi\im\mbs{\alpha}_{\mcal{L}}^{\mrm{t}}\xi\right)
\frac{\theta\left(\wt{v}_{\mcal{L}}-\xi\mid\mbs{\tau}\right)}{\theta\left(\wt{v}_{\mcal{L}}\mid\mbs{\tau}\right)}.
\end{equation}
By \eqref{eq:Abel integral between two lifts on the universal cover of C}, the exponential factor is $f(\wt{z})/f(\wt{z}')$, with $f(\wt{z})=\exp\left(2\pi\im\mbs{\alpha}_{\mcal{L}}^{\mrm{t}}\wt{A}_{p_0}(\wt{z})\right)$. Replacing a frame $e$ of the pulled-back line bundle $\pi^*\mcal{L}$ by $f^{-1}e$ multiplies the coefficient of a kernel by this ratio: the kernel takes values in $\mcal{L}_z$ and in the dual factor $\mcal{L}_{z'}^*$. This accounts for the change from the ordinary theta function to the theta function with characteristic in \eqref{eq:theta function formula for the Szego kernel of a line bundle}.

\smallskip When $z,z'$ approach the diagonal in the same lifted coordinate disk, $\xi$ tends to zero and the theta ratio tends to $1$. The normalization \eqref{eq:diagonal normalization of the prime form} therefore gives the stated principal part of the Szeg\H{o} kernel. Taking $\mcal{L}=L_{\mrm{aux}}$ and using the wedge-product order in \eqref{eq:action of the Dolbeault kernel on a source}, the inverse of the Dolbeault operator in \eqref{eq:normalized Szego kernel for the auxiliary line bundle} has kernel $-S_{L_{\mrm{aux}}}/(2\pi\im)$.

\section{On the Splittings of the Dolbeault Exact Sequence}
\label{sec:splitting of the Dolbeault exact sequence for the adjoint bundle}

One of the major structures we have used in the construction of $R$-matrix was the choice of the splitting of the Dolbeault exact sequence 
\begin{equation}\label{eq:Dolbeault exact sequence for a holomorphic vector bundle on C, first appearance in the appendix}
\begin{tikzcd}
    0\ar[r] & \frac{\Omega^{0,0}(C,\g_{P})}{H^0(C,\g_{P})} \ar[r,"\bar\partial_{\g_{P}}"]& \Omega^{0,1}(C,\g_{P})\ar[r,"\pi"] & H^1(C,\g_{P})\ar[r] & 0.
\end{tikzcd}
\end{equation}

\begin{rmk}[Notation $E$]
    In this work, we have used $E=\g_{P_0}$ for the vector bundle associated to a reference principal $G$-bundle $P_0$. In this appendix, unless otherwise stated, $E$ will denote a general holomorphic bundle\qed 
\end{rmk}

\subsection{The Splitting Induced by the Harmonic Forms}\label{sec:the splitting induced by the harmonic forms}

In this section, we construct a complex-linear splitting of the short exact sequence \eqref{eq:Dolbeault exact sequence for a holomorphic vector bundle on C}. The splitting assigns to each cohomology class its unique harmonic representative. We specify the Hermitian inner product and the formal adjoint, establish the orthogonal decomposition, and then construct the right inverse of the cohomology projection. The argument applies to an arbitrary holomorphic vector bundle $E\to C$ with fixed Hermitian metrics.

\paragraph{Hermitian Inner Products and Dolbeault Operators.}\label{par:Hermitian inner products and Dolbeault operators for splitting on C} We specify the inner product and the Dolbeault operator used to define harmonic representatives. The complex vector bundle $E\to C$ carries a Hermitian metric $h$, conjugate-linear in its first argument and complex-linear in its second, and $C$ carries a K\"ahler metric $g$. The Hodge star $\star_g$ is extended complex-linearly to complex-valued differential forms.

\smallskip For $E$-valued $(0,p)$-forms, the $L^2$ inner product is
\begin{equation}\label{eq:L^2 inner product on $E$}
\langle s\otimes\rho,t\otimes\eta\rangle\coloneqq\bigintsss_C h(s,t)\overline{\rho}\wedge\star_g\eta,\qquad \rho,\eta\in\Omega^{0,p}(C).
\end{equation}
The expression extends sesquilinearly to sums of decomposable forms and is independent of the local frame of $E$. We take the spaces of different degrees to be orthogonal. The conjugation in the first argument agrees with that of $h$, and
\begin{equation}\label{eq:Hermitian symmetry and positivity of L2 inner product on E}
\overline{\langle\alpha,\beta\rangle}=\langle\beta,\alpha\rangle,\qquad \|\alpha\|^2\coloneqq\langle\alpha,\alpha\rangle>0\quad\text{for }\alpha\ne0.
\end{equation}
The integrand in \eqref{eq:L^2 inner product on $E$} is already a two-form, so the volume form is included through the Hodge star.

\smallskip A holomorphic structure on $E$ is described by a complex-linear first-order operator
\begin{equation}\label{eq:Dolbeault operator defining a holomorphic vector bundle in splitting construction}
\bar\partial_E:\Omega^{0,0}(C,E)\longrightarrow\Omega^{0,1}(C,E),
\end{equation}
satisfying the Leibniz rule\footnote{$C^\infty(C,\C)$ denotes the space of smooth complex-valued functions.}
\begin{equation}\label{eq:Leibniz rule for Dolbeault operator in splitting construction}
\bar\partial_E(fu)=(\bar\partial_Cf)u+f\bar\partial_Eu,\qquad f\in C^\infty(C,\C),\qquad u\in\Omega^{0,0}(C,E).
\end{equation}
Its extension to bundle-valued forms satisfies the graded Leibniz rule and the integrability condition $\bar\partial_E^2=0$, where the square denotes composition. On a Riemann surface, this condition is automatic because $\Omega^{0,2}(C,E)=0$.

\begin{dfn}[Formal Adjoint of the Dolbeault Operator]\label{def:formal adjoint of Dolbeault operator for splitting on C}
For the fixed metrics $h$ and $g$, the formal adjoint is the complex-linear differential operator
\begin{equation}\label{eq:domain and target of formal adjoint of Dolbeault operator for splitting on C}
\bar\partial_E^*:\Omega^{0,p+1}(C,E)\longrightarrow\Omega^{0,p}(C,E)
\end{equation}
characterized by
\begin{equation}\label{eq:defining identity for formal adjoint of Dolbeault operator for splitting on C}
\langle\bar\partial_Eu,\alpha\rangle=\langle u,\bar\partial_E^*\alpha\rangle
\end{equation}
for all smooth forms of the indicated degrees, with the inner product \eqref{eq:L^2 inner product on $E$}.

\smallskip Let $\nabla_E=\partial_E+\bar\partial_E$ be the Chern connection of $h$. Its formal adjoint on $E$-valued one-forms is $\nabla_E^*=-\star_g\nabla_E\star_g$, where $\star_g$ acts on the form factor \cite[Ch.~VI, Sec.~3, Eq.~(3.13)]{Demailly201206}. On a $(0,1)$-form $\alpha$, orthogonality of types gives $\nabla_E^*\alpha=\bar\partial_E^*\alpha$. Since $\star_g\alpha$ also has type $(0,1)$, the term $\bar\partial_E\star_g\alpha$ vanishes on $C$. Thus
\begin{equation}\label{eq:Hodge star expression for formal adjoint of Dolbeault operator on C}
\bar\partial_E^*=-\star_g\partial_E\star_g,
\end{equation}
on $E$-valued $(0,1)$-forms.\qed
\end{dfn}

\paragraph{Orthogonal Decomposition of $E$-Valued $(0,1)$-Forms.}\label{par:orthogonal decomposition of E valued zero one forms for splitting on C} We identify harmonic $(0,1)$-forms with the kernel of the formal adjoint and use the Dolbeault--Hodge theorem to obtain the orthogonal decomposition. This provides the harmonic representatives used in the splitting.

\begin{prop}\label{prop:orthogonal Dolbeault decomposition for splitting on a compact curve}
For a holomorphic vector bundle $E\to C$ with fixed Hermitian metric $h$ and K\"ahler metric $g$ on $C$, the Dolbeault Laplacian is
\begin{equation}\label{eq:definition of Dolbeault Laplacian}
\Delta_{\bar\partial_E}\coloneqq\bar\partial_E\bar\partial_E^*+\bar\partial_E^*\bar\partial_E.
\end{equation}
The space of harmonic $(0,1)$-forms is
\begin{equation}\label{eq:space of harmonic (0,1)-forms}
\mcal H^{0,1}(C,E)\coloneqq\ker\left(\Delta_{\bar\partial_E}|_{\Omega^{0,1}(C,E)}\right)=\ker\left(\bar\partial_E^*|_{\Omega^{0,1}(C,E)}\right).
\end{equation}
There exists an orthogonal decomposition
\begin{equation}\label{eq:decomposition of the space of E-valued (0,1)-forms}
\Omega^{0,1}(C,E)=\mrm{im}\,\bar\partial_E\oplus^\perp\mcal H^{0,1}(C,E),
\end{equation}
where $\oplus^\perp$ denotes an orthogonal direct sum and the image is that of $\bar\partial_E:\Omega^{0,0}(C,E)\to\Omega^{0,1}(C,E)$.
\end{prop}

\begin{prf}
The defining relation \eqref{eq:defining identity for formal adjoint of Dolbeault operator for splitting on C} gives
\begin{equation}\label{eq:orthogonal complement of image of bar partial_E}
\left(\mrm{im}\,\bar\partial_E\right)^\perp=\ker\left(\bar\partial_E^*|_{\Omega^{0,1}(C,E)}\right).
\end{equation}
Indeed, orthogonality means $\langle\bar\partial_Eu,\alpha\rangle=0$ for every smooth section $u$. This is equivalent to $\langle u,\bar\partial_E^*\alpha\rangle=0$ for every $u$, and hence to $\bar\partial_E^*\alpha=0$.

\smallskip Since $\Omega^{0,2}(C,E)=0$, the operator $\bar\partial_E$ vanishes on $\Omega^{0,1}(C,E)$. Thus
\begin{equation}\label{eq:degree one Dolbeault Laplacian for splitting on C}
\Delta_{\bar\partial_E}\alpha=\bar\partial_E\bar\partial_E^*\alpha,\qquad \alpha\in\Omega^{0,1}(C,E).
\end{equation}
Every form in $\ker\bar\partial_E^*$ is therefore harmonic. Conversely, for a harmonic form $\alpha$, \eqref{eq:defining identity for formal adjoint of Dolbeault operator for splitting on C} gives
\begin{equation}\label{eq:vanishing adjoint norm for harmonic zero one forms in splitting construction}
0=\langle\Delta_{\bar\partial_E}\alpha,\alpha\rangle=\langle\bar\partial_E^*\alpha,\bar\partial_E^*\alpha\rangle=\|\bar\partial_E^*\alpha\|^2.
\end{equation}
Positive definiteness implies $\bar\partial_E^*\alpha=0$. Consequently,
\begin{equation}\label{eq:isomorphism of the space of harmonic (0,1)-forms and bar partial_E^*}
\mcal H^{0,1}(C,E)=\ker\left(\bar\partial_E^*|_{\Omega^{0,1}(C,E)}\right).
\end{equation}

\smallskip Existence of the decomposition on the full smooth form space follows from the Dolbeault--Hodge theorem \cite[Ch.~VI, Sec.~7, Thm.~7.1]{Demailly201206}. In degree $(0,1)$, its possible summand $\mrm{im}(\bar\partial_E^*:\Omega^{0,2}(C,E)\to\Omega^{0,1}(C,E))$ vanishes because its domain is zero. The remaining summands give \eqref{eq:decomposition of the space of E-valued (0,1)-forms}, with harmonic space identified by \eqref{eq:isomorphism of the space of harmonic (0,1)-forms and bar partial_E^*}.\qed
\end{prf}

\paragraph{Existence of Hermitian Metrics on Holomorphic Vector Bundles.}\label{par:existence of Hermitian metrics on holomorphic vector bundles on C} Every holomorphic vector bundle $E\to C$ admits a smooth Hermitian metric \cite[Ch.~III, Sec.~1, Thm.~1.2]{Wells200710}. We recall the construction using a partition of unity to specify the auxiliary choice entering \eqref{eq:decomposition of the space of E-valued (0,1)-forms} and the splitting \eqref{eq:splitting identities for the Dolbeault exact sequence} below. Neither construction requires stability of $E$.

\smallskip For a bundle of rank $r$, a finite holomorphic trivializing cover $\{U_\alpha\}$ provides local frames. For $z\in U_\alpha$, vectors $u,v\in E_z$ have coefficients $u_\alpha^j,v_\alpha^j$ in the corresponding frame. That frame determines a smooth Hermitian metric on $E|_{U_\alpha}$ by
\begin{equation}\label{eq:local Hermitian metrics used to construct a global metric on E}
h_{\alpha,z}(u,v)\coloneqq\sum_{j=1}^r\overline{u_\alpha^j}v_\alpha^j.
\end{equation}
A smooth partition of unity $\{\varphi_\alpha\}$ subordinate to this cover then gives
\begin{equation}\label{eq:global Hermitian metric on E constructed by partition of unity}
h_z(u,v)\coloneqq\sum_\alpha\varphi_\alpha(z)h_{\alpha,z}(u,v),
\end{equation}
where each summand is extended by zero outside $U_\alpha$. The resulting form is smooth, conjugate-linear in its first argument, and complex-linear in its second. Moreover, $\varphi_\alpha\geq0$ and $\sum_\alpha\varphi_\alpha=1$, so at least one positive-definite local metric contributes with positive weight at every point. Hence $h_z(u,u)>0$ whenever $u\ne0$, and $h$ is a global Hermitian metric on $E$.

\smallskip Together with the metric $g$ on $C$, this metric defines the $L^2$ inner product, the formal adjoint $\bar\partial_E^*$, and the harmonic representatives used above. The construction therefore applies to arbitrary holomorphic vector bundles. The metric depends on the choices of local frames and partition of unity. The harmonic representatives and the resulting splitting depend, in general, on the chosen metrics.

\paragraph{The Case of Stable $G$-Bundles.}\label{par:Hermitian metric and Dolbeault decomposition for stable semisimple principal bundles on C} We specialize the preceding construction to the adjoint bundle of a stable holomorphic principal bundle and describe a Hermitian metric induced by a reduction of its structure group. In this paragraph, $G$ is a connected complex semisimple linear algebraic group.

\smallskip A maximal compact subgroup $K\subset G$ has Lie algebra $\mfk k$, a compact real form of $\g$. The associated conjugate-linear involution $\iota:\g\to\g$ fixes $\mfk k$. If $\kappa_\g$ denotes the Killing form of $\g$, then
\begin{equation}\label{eq:positive Hermitian form on semisimple Lie algebra from compact real form}
h_\g(a,b)\coloneqq-\kappa_\g(\iota(a),b),
\end{equation}
is conjugate-linear in $a$ and complex-linear in $b$. For $a=X+\im Y$ with $X,Y\in\mfk k$, symmetry of the Killing form gives
\begin{equation}\label{eq:positivity of Hermitian form from compact real form}
h_\g(a,a)=-\kappa_\g(X,X)-\kappa_\g(Y,Y)>0,\qquad a\ne0,
\end{equation}
because the Killing form is negative definite on $\mfk k$. Conjugation $\iota$ commutes with $\mrm{Ad}_k$ for $k\in K$, and invariance of the Killing form therefore gives
\begin{equation}\label{eq:compact group invariance of Hermitian form on semisimple Lie algebra}
h_\g(\mrm{Ad}_k a,\mrm{Ad}_k b)=h_\g(a,b),\qquad k\in K.
\end{equation}

\smallskip A stable holomorphic principal $G$-bundle $P\to C$ admits a smooth reduction $P_K\subset P$ to $K$, as in \cite[Sec.~2, discussion following Lemma~2.5]{BiswasSchumacher200704}. The inclusion $P_K\hookrightarrow P$ induces the canonical isomorphism
\begin{equation}\label{eq:adjoint bundle expressed through a compact reduction}
P_K\times_K\g\simeq P\times_G\g=\g_P.
\end{equation}
The chosen reduction and \eqref{eq:compact group invariance of Hermitian form on semisimple Lie algebra} define a smooth Hermitian metric by
\begin{equation}\label{eq:Hermitian metric on adjoint bundle induced by compact reduction}
h_{P,z}([p,a],[p,b])\coloneqq h_\g(a,b),\qquad p\in(P_K)_z.
\end{equation}
Changing $p$ changes both coefficients by the adjoint action of an element of $K$, so the value is independent of this representation.

\begin{cor}\label{cor:orthogonal Dolbeault decomposition for stable semisimple principal bundles on C}
For a stable holomorphic principal $G$-bundle $P\to C$, the metric induced by the chosen reduction $P_K$, together with the fixed metric $g$ on $C$, gives
\begin{equation}\label{eq:orthogonal Dolbeault decomposition for the adjoint bundle of a stable principal bundle}
\Omega^{0,1}(C,\g_P)=\mrm{im}\,\bar\partial_{\g_P}\oplus^\perp\mcal H^{0,1}(C,\g_P).
\end{equation}
The orthogonality and harmonic space are defined using these metrics. Moreover, \eqref{eq:adjoint holomorphic sections of stable classical background of 4d htBF theory} gives $H^0(C,\g_P)=0$ for semisimple $G$. Consequently, when $E=\g_P$, the first nonzero term of \eqref{eq:Dolbeault exact sequence for a holomorphic vector bundle on C} is $\Omega^{0,0}(C,\g_P)$.
\end{cor}
\paragraph{Splitting of the Exact Sequence.}\label{par:splitting of the Dolbeault exact sequence for a holomorphic vector bundle on C} We now use \eqref{eq:decomposition of the space of E-valued (0,1)-forms} to construct a splitting of the Dolbeault exact sequence
\begin{equation}\label{eq:Dolbeault exact sequence for a holomorphic vector bundle on C}
\begin{tikzcd}
    0\ar[r] & \frac{\Omega^{0,0}(C,E)}{H^0(C,E)} \ar[r,"\bar\partial_E"]& \Omega^{0,1}(C,E)\ar[r,"\pi"] & H^1(C,E)\ar[r] & 0,
\end{tikzcd}
\end{equation}
for an arbitrary holomorphic vector bundle $E$. Since $C$ has complex dimension one, every form in $\Omega^{0,1}(C,E)$ is $\bar\partial_E$-closed. The map $\pi$ sends such a form to its Dolbeault cohomology class, followed by the Dolbeault isomorphism with the sheaf cohomology group $H^1(C,E)$ \cite[Ch.~V, Sec.~11, Prop.~11.5]{Demailly201206}. Its kernel is $\mrm{im}\,\bar\partial_E$. Moreover, $\ker\bar\partial_E$ on $\Omega^{0,0}(C,E)$ is $H^0(C,E)$. Thus, \eqref{eq:Dolbeault exact sequence for a holomorphic vector bundle on C} is a short exact sequence of complex vector spaces. The arrow labelled $\bar\partial_E$ sends the class of $u$ to $\bar\partial_Eu$. It is injective because this class is taken modulo $\ker\bar\partial_E$.

\smallskip Using the orthogonal decomposition \eqref{eq:decomposition of the space of E-valued (0,1)-forms}, any form in $\Omega^{(0,1)}(C,E)$ can be written as
\begin{equation}\label{eq:exact and harmonic components defining the Dolbeault sequence splitting}
\alpha=\bar\partial_Eu+\alpha_{\mrm h},\qquad u\in\Omega^{0,0}(C,E),\qquad \alpha_{\mrm h}\in\mcal H^{0,1}(C,E).
\end{equation}
The harmonic form $\alpha_{\mrm h}$ represents the same cohomology class as $\alpha$. If two harmonic forms represent the same class, their difference belongs to both $\mcal H^{0,1}(C,E)$ and $\mrm{im}\bar\partial_E$. Orthogonality makes that difference zero. Every class therefore has a unique harmonic representative. Consequently, the assignment
\begin{equation}\label{eq:harmonic section of the Dolbeault cohomology projection}
s:H^1(C,E)\longrightarrow\Omega^{0,1}(C,E),\qquad s([\alpha])\coloneqq\alpha_{\mrm h}
\end{equation}
is well defined. Here, $[\alpha]\coloneqq\pi(\alpha)$. Linearity of the harmonic subspace and uniqueness of the representative imply that $s$ is complex-linear, and
\begin{equation}\label{eq:splitting identities for the Dolbeault exact sequence}
\pi\circ s=\mrm{id}_{H^1(C,E)},\qquad \mrm{im}s=\mcal H^{0,1}(C,E).
\end{equation}
Thus, $s$ splits \eqref{eq:Dolbeault exact sequence for a holomorphic vector bundle on C} for the chosen metrics on $E$ and $C$. When $H^0(C,E)=0$, the quotient in its first term is simply $\Omega^{0,0}(C,E)$.

\subsection{Proof of Stronger Splitting Statement} \label{sec:product_splitting}
    In this appendix, we give a proof\footnote{We developed the idea for this proof with assistance from ChatGPT.} of the fact that for every regularly stable \(G\)-bundle \(P \in \bun\) and every \(c \in C\), there exist \'etale neighborhoods \(U \to \bun\) and \(V \to C\) such that \(G(\mathbb{D})^{\textnormal{reg.st}}_C \to C \times \bun\) admits a splitting 
    \begin{eqaligned}\label{eq:product_splitting}
        \xi\colon V \times U \to G(\mathbb{D})_C.
    \end{eqaligned} 
    Let us remark that the existence of a splitting \(W \to G(\mathbb{D})_C\) for an \'etale open neighborhood \(W \to C \times \bun\) is almost immediate from the Drinfeld-Simpson theorem \cite{DrinfeldSimpson1995}. The hard part is proving that we may take \(W = V \times U\).

    \paragraph{Existence of a Borel reductions \(Q\) satisfying \(H^0(C,\mathfrak{b}_Q \otimes \Omega_C)\).}
    Let
    $B = T \ltimes N \subseteq G$ be a Borel subgroup and choose an open subset $C' \subseteq C$
    over which $P$ is trivial. 
    Since $G$ is semisimple, we have
    \[
        \bigcap_{g \in G} \operatorname{Ad}_g(\mathfrak{b}) = 0,
    \]
    since this is a solvable ideal of the semisimple Lie algebra $\mathfrak{g}$.

    Together with the finite-dimensionality of the space
    $H^0(C,\operatorname{ad}(P) \otimes \Omega_C)$,
    this implies that there exist finitely many distinct points
    $q_1,\ldots,q_m \in C'$ and Borel subalgebras
    $\mathfrak{b}_1,\ldots,\mathfrak{b}_m \subseteq \mathfrak{g}$
    such that the evaluation map
    \begin{equation}\label{eq:injective_evaluations}
        H^0(C,\fg_P \otimes \Omega_C)
        \longrightarrow
        \bigoplus_{i=1}^m
        (\mathfrak{g}/\mathfrak{b}_i) \otimes \Omega_{C,q_i}
    \end{equation}    
    is injective. Indeed, if the kernel of the evaluation map at a
    given collection of points is nonzero, choose a nonzero
    section $\varphi$ in this kernel. Then one may choose a further
    point $q \in C'$ at which $\varphi(q) \neq 0$ and a
    Borel subalgebra $\mathfrak{b}' \subseteq \mathfrak{g}$
    such that
    \[
        \varphi(q) \notin \mathfrak{b}' \otimes \Omega_{C,q}.
    \]
    Adding this evaluation condition strictly decreases the
    dimension of the kernel and \eqref{eq:injective_evaluations} follows by induction.

    Let $p_i \in G/B$ be the flag corresponding to
    $\mathfrak{b}_i$. Since a finite collection of points in
    $G/B$ is contained in a common translate of the big Bruhat
    cell, and the latter is isomorphic to an affine space,
    there exists a morphism
    \[
        \sigma' \colon C' \longrightarrow G/B
    \]
    satisfying $\sigma'(q_i) = p_i$ for all $i = 1,\dots,m$ by polynomial interpolation.

    Using the trivialization of $P$ over $C'$, we regard
    $\sigma'$ as a section of the flag bundle
    $P/B \longrightarrow C$ over $C'$.
    By properness of $P/B \longrightarrow C$ and smoothness
    of $C$, the section $\sigma'$ extends uniquely to
    a global section
    \[
        \sigma \colon C \longrightarrow P/B.
    \]
    Let $Q$ be the corresponding $B$-reduction of $P$.
    By construction, every element of
    $H^0(C,\mathfrak{b}_Q \otimes \Omega_C)$
    belongs to the kernel of the above evaluation map.
    Since this map is injective, the assertion follows.

    \paragraph{Smoothness of \(\operatorname{Bun}_B(C)
        \longrightarrow
        \operatorname{Bun}_G(C)\) for fixed torus bundle.}
    Let us now proof that the morphism
    \[
        f_L \colon
        \operatorname{Bun}_B^L(C)
        \longrightarrow
        \operatorname{Bun}_G(C)
    \]
    is smooth at $Q$ constructed in the last paragraph, where \(L = Q/N\) is the \(T\)-bundle component of \(Q\) and 
    \[
        \operatorname{Bun}_B^L(C)
        \coloneqq
        \operatorname{Bun}_B(C)
        \times_{\operatorname{Bun}_T(C)}
        \operatorname{Spec}(\mathbb{C})
    \]
    is the fiber over the point
    $L \in \operatorname{Bun}_T(C)(\mathbb{C})$.

    A $B$-reduction of $P$ together with an identification
    of its associated $T$-bundle with $L$ is equivalent
    to a reduction of the principal $(G \times T)$-bundle
    $P \times_C L$ to the subgroup
    \[
        B \hookrightarrow G \times T,
        \qquad
        b \longmapsto (b,\overline{b}),
    \]
    where $\overline{b}$ denotes the image of $b$ in $B/N = T$.

    The corresponding homogeneous space is isomorphic to $G/N$.
    Moreover, its tangent space at the identity coset is,
    as a $B$-module, given by
    \[
        \frac{\mathfrak{g} \oplus \mathfrak{t}}
        {\{(x,\overline{x}) \mid x \in \mathfrak{b}\}}
        \cong \mathfrak{g}/\mathfrak{n}.
    \]

    Consequently, the deformation theory of sections,
    as in the proof of \cite[Proposition~1]{DrinfeldSimpson1995},
    identifies the relative obstruction space of $f_L$
    at $Q$ with
    \[
        H^1(C,\fg_P/\mathfrak{n}_Q).
    \]
    On the other hand, the Killing form on $\mathfrak{g}$
    induces an identification
    \[
        (\mathfrak{g}/\mathfrak{n})^*
        \cong \mathfrak{b}
    \]
    of $B$-modules. Hence, by Serre duality,
    \[
        H^1(C,\operatorname{ad}(P)/\mathfrak{n}_Q)^\vee
        \cong
        H^0(C,\mathfrak{b}_Q \otimes K_C)
        = 0.
    \]
    Thus the relative obstruction space vanishes
    and consequently $f_L$ is smooth at $Q$.

    \paragraph{Construction of the splitting \(\xi\).}
    Since $P$ is regularly stable, we may choose an affine
    \'etale scheme neighbourhood
    $p \colon U \longrightarrow \operatorname{Bun}_G(C)$
    of $P$. By smoothness of $f_L$ at $Q$, after an
    additional \'etale localization of $U$, the morphism
    $p$ admits a lift
    \[
        \widetilde{p} \colon U
        \longrightarrow \operatorname{Bun}_B^L(C).
    \]
    In particular, denoting by $\mathcal{P}$ and $\mathcal{Q}$
    the corresponding families of $G$-bundles and $B$-bundles
    on $U \times C$, respectively, we have \(
        \mathcal{Q} \times^B G \cong \mathcal{P}\) and \(
        \mathcal{Q}/N \cong \operatorname{pr}_C^* L.\)

    Choose an affine open neighborhood $V \subseteq C$
    of $c$ and set
    \[
        Y_V := (V \times C) \setminus \Delta_V,
    \]
    where $\Delta_V$ denotes the graph of the inclusion
    $V \hookrightarrow C$.
    Since $\Delta_V$ is a relatively ample effective Cartier
    divisor, $Y_V$ is affine over $V$. Consequently, both
    $Y_V$ and $U \times Y_V$ are affine.

    Recall that a principal $B$-bundle over an affine scheme
    is induced from its associated $T$-bundle
    (see \cite[\S 6]{DrinfeldSimpson1995}).
    Applying this to the restriction of $a^*\mathcal{Q}$
    to $U \times Y_V$, we obtain
    \[
        \textnormal{pr}_{U\times C}^*\mathcal{Q}|_{U \times Y_V}
        \cong
        \textnormal{pr}_C^*(L \times^T B)|_{U \times Y_V}.
    \]
    Extending the structure group to $G$, we conclude that
    \[
        \textnormal{pr}_{U\times C}^*\mathcal{P}|_{U \times Y_V}
        \cong
        \textnormal{pr}_C^*(L \times^T G)|_{U \times Y_V}.
    \]

    Repeating the arguments from the
    proof of \cite[Theorem~3]{DrinfeldSimpson1995} shows that, after
    Zariski shrinking $V$, the pullback of $L \times^T G$ along
    the projection $Y_V \longrightarrow C$ is trivializable.
    Pulling a trivialization back to $U \times Y_V$,
    we obtain an outgoing trivialization
    \[
        \tau_{\mathrm{out}} \colon
        \textnormal{pr}_{U\times C}^*\mathcal{P}|_{U \times Y_V}
        \xrightarrow{\cong}
        (U \times Y_V) \times G.
    \]
    
    After further Zariski shrinking $V$, we may assume
    that $L|_V$ is trivial. Since $U \times V$ is affine,
    the same argument concerning $B$-bundles over affine
    schemes yields
    \[
        \mathcal{P}|_{U \times V}
        \cong
        (\operatorname{pr}_V^*(L|_V)) \times^T G
        \cong (U \times V) \times G.
    \]
    Let $\widehat{\Delta}_V$ be the formal completion
    of $V \times C$ along $\Delta_V$, and let
    $\widehat{\Delta}_V^\circ = \widehat{\Delta}_V\setminus\Delta_V$.
    Pulling back the preceding trivialization and restricting
    to the formal neighborhood of the moving diagonal,
    we obtain an inner trivialization
    \[
        \tau_{\mathrm{in}} \colon
        \textnormal{pr}_{U\times C}^*\mathcal{P}|_{U \times \widehat{\Delta}_V}
        \xrightarrow{\cong}
        (U \times \widehat{\Delta}_V) \times G.
    \]

    Comparing the two trivializations over
    $U \times \widehat{\Delta}_V^\times$ gives a
    $G$-valued transition function
    \[
        \tau_{\mathrm{out}} \circ \tau_{\mathrm{in}}^{-1}
        \colon
        U \times \widehat{\Delta}_V^\circ
        \longrightarrow G.
    \]
    By the definition of the relative loop group,
    this determines the desired morphism \(\xi\) from \eqref{eq:product_splitting}. 
    Indeed, by Beauville--Laszlo gluing, the family of
    $G$-bundles reconstructed from this transition function
    is isomorphic to $\textnormal{pr}_{U\times C}^*\mathcal{P}$.

\section{4d Holomorphic-Topological BF Theory from Kapustin's Twist}
\label{sec:four dimensional holomorphic topological BF theory from Kapustin twist}

In this appendix, we derive the classical BV action of four-dimensional holomorphic-topological BF theory from the vector-multiplet sector of Kapustin's $\beta''$ twist in \cite{Kapustin200612}. We identify the partial connection $\A$ and the gaugino whose BRST variation is its curvature. Taking the antifield of this gaugino as the field $\B$ gives the classical action \eqref{eq:classical action of 4d htBF theory} of 4d HT BF theory. A fermionic term in Kapustin's action then gives the BV coupling for the coadjoint-valued shift of $\B$.

\paragraph{Relation to Previous Work.}\label{par:relation to previous work on the Kapustin twist} Before explaining the details, let us put our derivation in the context of the previous literature on the subject. The original proposal of the equivalence of Kapustin's twist of the pure vector multiplet to a theory with the Yangian symmetry for $\g\oplus_{\mrm{ad}^*}\g^*$ appeared in \cite[Sec.~0.16]{Costello201303}. The perturbative equivalence of the rank-$(1,1)$ twist of four-dimensional $\mscr{N}=2$ super Yang--Mills theory on $\R^2\times\C$ to a generalized Chern--Simons theory is established in \cite[Theorem~10.7 of the arXiv version]{ElliottSafronovWilliams202002}. Setting the matter representation to zero leaves the gauge sector and its coadjoint partner, which together give 4d HT BF theory \cite[Examples~1.5 and~1.46--1.48 of the arXiv version]{ElliottSafronovWilliams202002}. Our contribution here is threefold: (1) We first construct the classical BV master action of the Kapustin-twisted pure $\mscr{N}=2$ vector multiplet theory; (2) We then provide the explicit canonical\footnote{Here, we use the adjective ``canonical'' in the sense that it preserves the BV antibracket.} change of variables from Kapustin's component fields to a new set of BV field/anti-field variables that brings the (reduced) master action into the form of the classical BV master action of 4d HT BF theory; (3) Finally, we use this change of variables to compare our generalized Wilson-line, discussed in \S\ref{sec:line defects associated with Cotangent Lie algebra}, to the line defects of the Kapustin-twisted pure $\mscr{N}=2$ vector multiplet theory. 

\subsection{Kapustin's \texorpdfstring{$\beta''$}{beta double prime} Twist}\label{sec:Kapustin beta double prime twist and vector multiplet}

Kapustin denotes the topological surface by $C$ and the holomorphic surface by $\Sigma$. These are our $\Sigma$ and $C$, respectively. His local coordinate $z$ on the topological surface is our $w=x+\im y$, and his coordinate $w$ on the holomorphic surface is our $z$ \cite[Sec.~2.4]{Kapustin200612}. We use these conventions throughout the appendix.

\paragraph{Fields of the Kapustin-Twisted $\mscr{N}=2$ Vector Multiplet.}\label{par:fields and gradings of the Kapustin vector multiplet} 

We take the original gauge group to be a compact real form of $G$ and work with complexified fields on a fixed principal $G$-bundle $P\to M=\Sigma\times C$. We give $\Sigma$ a complex structure compatible with its orientation and use a product Hermitian metric on $M$. In Table~\ref{tab:fields and gradings of the Kapustin vector multiplet}, $A$ denotes Kapustin's full connection, and the other fields take values in $\g_P$. The barred gauginos are independent right-handed fields in the Euclidean theory. The connection, Higgs field and auxiliary field are even, and the gauginos are odd \cite[Secs.~2.2 and 2.4]{Kapustin200612}.

\smallskip Form degree counts the differential-form legs on $M$. We use Kapustin's ghost-number assignments for the vector multiplet. The BRST differential raises ghost number by one \cite[Sec.~2.4]{Kapustin200612}.

\begin{table}[H]
\centering
\begin{tabular}{@{}cccc@{}}
\toprule
Field & Local form & Form degree & Ghost number \\
\midrule
Connection & $A_w\rd w+A_{\bw}\rd\bw+A_z\rd z+A_{\bz}\rd\bz$ & $1$ & $0$ \\[.1cm]
Higgs field & $\phi_w\rd w,\quad\phi_{\bw}\rd\bw$ & $1$ & $0$ \\[.1cm]
One-form gauginos &
$\begin{array}{@{}l@{\quad}l@{}}
\lambda_w\rd w, & \bar\lambda_{\bw}\rd\bw \\
\lambda_z\rd z, & \bar\lambda_z\rd z
\end{array}$
& $1$ & $1$ \\[.1cm]
Two-form gauginos &
$\begin{array}{@{}l@{\quad}l@{}}
\lambda_{w\bw}\rd w\wedge\rd\bw, & \bar\lambda_{w\bw}\rd w\wedge\rd\bw \\
\lambda_{\bz w}\rd\bz\wedge\rd w, & \bar\lambda_{\bz\bw}\rd\bz\wedge\rd\bw
\end{array}$
& $2$ & $-1$ \\[.1cm]
Auxiliary field & $H_{w\bw}\rd w\wedge\rd\bw$ & $2$ & $0$ \\
\bottomrule
\end{tabular}
\caption{Fields of Kapustin's twisted vector multiplet in our coordinates.}
\label{tab:fields and gradings of the Kapustin vector multiplet}
\end{table}

\smallskip In the construction of the BV action, we also introduce the ghost $c$ for ordinary gauge transformations, an odd $\g_P$-valued scalar of ghost number one. For a field $\Phi$ of form degree $p$ and ghost number $k$, its antifield $\Phi^\vee$ has form degree $4-p$, ghost number $-1-k$ and opposite Grassmann parity. The complementary form degrees allow the variation of a field and its antifield to pair in a four-form on $M$.

\paragraph{The Twist and Its BRST Differential.}\label{par:Kapustin beta double prime twist and its BRST differential} The starting point of Kapustin is four-dimensional $\mscr{N}=2$ gauge theory with massless hypermultiplets \cite[Sec. 2.1]{Kapustin200612}. Twisting changes how the fields transform under rotations of a surface by combining those rotations with an internal symmetry. For the $\beta$ twist, Kapustin uses the $\mrm{U}(1)_N$ R-symmetry along our $\Sigma$. The adjoint scalar has charge $+2$ under this symmetry rotation and becomes the $(1,0)$-form $\phi_w\rd w$. Its partner $\phi_{\bw}\rd\bw$ has charge $-2$. The connection is neutral, and the unbarred and barred gauginos have charges $+1$ and $-1$, respectively. The $\beta'$ twist adds a twist along our $C$ using the maximal torus of $\mrm{SU}(2)_R$ \cite[Secs.~2.2-2.3]{Kapustin200612}.

\smallskip Write $q$ and $\wt q$ for the two complex scalars of the hypermultiplet before twisting. In the $\beta'$ twist, both take values in $K_C^{-1/2}$ tensored with their respective gauge bundles. The baryon symmetry $\mrm{U}(1)_B$ acts on $q$ and $\wt q$ with opposite charges and acts trivially on the vector multiplet. Kapustin modifies the twist along $C$ by this symmetry so that $\wt q$ becomes a scalar on both surfaces. This gives the $\beta''$ twist. The hypermultiplet fields now have integral spins, and the vector multiplet is the one listed in Table~\ref{tab:fields and gradings of the Kapustin vector multiplet} \cite[Sec.~2.3, Table~1]{Kapustin200612}.

\smallskip The twist leaves two scalar supercharges, $Q_\ell$ and $Q_r$. The BRST charge is a linear combination of the two, and $t$ is the ratio of the coefficient of $Q_r$ to that of $Q_\ell$. In Kapustin's component formulas, $\xi$ and $\bar\xi$ are the odd parameters of the two scalar supersymmetries. For a fixed value of $t$, set
\begin{equation}\label{eq:relation between parameters of supersymmetry transformations}
\bar\xi=-\im t\xi.
\end{equation}
Write $\delta_{\xi,\bar\xi}\Phi$ for the supersymmetry variation of a field $\Phi$. We define the BRST differential $Q_t$ by taking the coefficient of $\xi$ after this substitution,
\begin{equation}\label{eq:definition of the Kapustin BRST differential at fixed t}
\delta_{\xi,\bar\xi}\Phi\Big|_{\bar\xi=-\im t\xi}=\xi\,Q_t\Phi.
\end{equation}
Below we write $Q$ for $Q_t$. All BRST variations are taken at fixed $t$, so
\begin{equation}\label{eq:BRST-invariance of t}
    Qt=0.
\end{equation}
The two supercharges have opposite $\mrm{U}(1)_N$ weights, so at the classical level a rotation by this symmetry changes the phase of $t$. We take $t\in\C^\times$, for which Kapustin's theory is topological along our $\Sigma$ and holomorphic along our $C$ \cite[Secs.~2.4-2.5]{Kapustin200612}.

\smallskip We restrict to the classical vector-multiplet sector by setting the hypermultiplet fields and their antifields to zero. The BRST variations of the hypermultiplet fields vanish at zero matter fields, and every term involving matter in the action written in terms of components is at least quadratic in those fields \cite[Secs.~2.4-2.5]{Kapustin200612}. We work with smooth fields away from defects. The reduction concerns the local BV action in the bulk, with action densities identified up to total spacetime derivatives. We compute variational derivatives using compactly supported variations in the interior.

\smallskip For the action on $\Sigma\times C$, with $\Sigma=\R^2$ and $C$ closed, we take the trivial bundle and use the trivial connection as the background, with all other background fields set to zero. In this trivialization, we take the connection one-form, the remaining fields, the ghosts, the antifields and their allowed variations to have compact support along $\Sigma$. The BV differential and the canonical changes of variables about this background preserve compact support because they are local in the fields and their derivatives and send the zero configuration to zero. For other backgrounds, we require boundary conditions that are preserved by the BV differential and the canonical changes of variables. These conditions must make the boundary terms in \eqref{eq:boundary term in the BRST variation of the Kapustin fermionic action} and \eqref{eq:boundary expression for the variation of the Kapustin theta term} vanish at infinity, along with the surface term obtained by integrating by parts in the variation of 4d HT BF theory \eqref{eq:first variation of classical 4d htBF action}.

\paragraph{Kapustin's Action for the Twisted Vector Multiplet.}\label{par:Kapustin twisted vector multiplet action and gauge fermion} In Kapustin's convention, the covariant derivative is $\rd+\im A_{\mrm{K}}$, where $A_{\mrm{K}}$ is the full connection written in Hermitian generators $T^a$ of the compact gauge group \cite[Sec.~1]{Kapustin200612}. We rescale it by
\begin{equation}\label{eq:rescaling of the connection in the Kapustin vector multiplet}
    A_{\mrm{K}}\longmapsto A\coloneqq\im A_{\mrm{K}}.
\end{equation}
For the remaining fields in Table~\ref{tab:fields and gradings of the Kapustin vector multiplet}, the subscript $\mrm{K}$ denotes Kapustin's notation. We rescale their components by
\begin{eqaligned}\label{eq:rescaling of the Higgs gaugino and auxiliary fields in the Kapustin vector multiplet}
\phi_{\mrm{K}}&\longmapsto\phi\coloneqq\im\phi_{\mrm{K}},&\qquad \lambda_{\mrm{K}}&\longmapsto\lambda\coloneqq\im\lambda_{\mrm{K}},
\\
\bar\lambda_{\mrm{K}}&\longmapsto\bar\lambda\coloneqq\im\bar\lambda_{\mrm{K}},&\qquad H_{\mrm{K}}&\longmapsto H\coloneqq\im H_{\mrm{K}}.
\end{eqaligned}
The adjoint covariant derivative and the curvature of $A$ are
\begin{equation}\label{eq:adjoint covariant derivative and curvature in the rescaled Kapustin variables}
\mrm{D}_A=\rd+[A\wedge\cdot],\qquad F_A=\rd A+\frac{1}{2}[A\wedge A].
\end{equation}
The pairing in Kapustin's notation has matrix $\mrm{Tr}(T^aT^b)$ in the Hermitian basis of his choice. In the anti-Hermitian basis $\im T^a$, it is represented by 
\begin{equation}\label{eq:conversion between Kapustin's and our conventions}
    \kappa_{\mrm{K}}(X,Y)\coloneqq-\mrm{Tr}(XY).
\end{equation}
Indeed, $\kappa_{\mrm{K}}(\im T^a,\im T^b)=\mrm{Tr}(T^aT^b)$. We use its complex bilinear extension to $\g$. For adjoint-valued forms, we pair the Lie-algebra coefficients by $\kappa_{\mrm{K}}$ and wedge the form factors in the order written.

\smallskip With the hypermultiplet set to zero, Kapustin's action for the twisted pure vector multiplet takes the form \cite[Sec.~2.5, Eq.~(11)]{Kapustin200612}
\begin{equation}\label{eq:Kapustin classical action for the pure twisted vector multiplet}
I_{\mrm{K}}=Q\Psi+I_{1,\mrm{vec}}+I_\theta.
\end{equation}
Here, $\Psi$ is the gauge fermion, an odd functional of ghost number $-1$ whose $Q$-variation gives the first term in the action. Write $g_M=g_\Sigma\oplus g_C$ for the product metric on $M$ and $\mrm{vol}_{g_M}$ for its volume form. With $e$ the Yang--Mills coupling and $\theta$ the theta angle, we have
\begin{equation}\label{eq:gauge fermion and theta term of the Kapustin twisted vector multiplet}
\Psi\coloneqq\frac{1}{e^2}\bigintsss_M\Bigg(\sum_{j=1}^4\Psi_j\Bigg)\mrm{vol}_{g_M},\qquad I_\theta\coloneqq-\frac{\im\theta}{8\pi^2}\bigintsss_M\kappa_{\mrm{K}}(F_A,F_A).
\end{equation}

\smallskip To write the four integrands $\Psi_j$, introduce the complex connection
\begin{equation}\label{eq:complex connection of the Kapustin twisted vector multiplet}
\cA(t)\coloneqq A+t\phi_w\rd w-t^{-1}\phi_{\bw}\rd\bw.
\end{equation}
We denote its curvature by $\cF(t)$. The terms involving the Higgs field and its conjugate are one-forms on $\Sigma$, so the components along $C$ are $\cA(t)_z=A_z$ and $\cA(t)_{\bz}=A_{\bz}$. We use the following combinations of the gauginos in Table~\ref{tab:fields and gradings of the Kapustin vector multiplet} \cite[Secs.~2.4-2.5]{Kapustin200612}.
\begin{eqaligned}\label{eq:Kapustin topological two form gauginos and holomorphic one form gaugino}
\Upsilon_{w\bw}&\coloneqq\lambda_{w\bw}-\im t^{-1}\bar\lambda_{w\bw}, &\qquad \Omega_{w\bw}&\coloneqq\lambda_{w\bw}+\im t^{-1}\bar\lambda_{w\bw},
\\
\Lambda_z&\coloneqq\im\bar\lambda_z-t\lambda_z, &\qquad \zeta_{\bz}&\coloneqq\rd w\,\lambda_{\bz w}+\im t^{-1}\rd\bw\,\bar\lambda_{\bz\bw}.
\end{eqaligned}
In particular, $\Upsilon\coloneqq\Upsilon_{w\bw}\rd w\wedge\rd\bw$ is a two-form on $\Sigma$, and $\zeta_{\bz}$ is a one-form on $\Sigma$ with an antiholomorphic index on $C$.

\smallskip Write $g_{\Sigma,w\bw}$ and $g_{C,z\bz}$ for the metric components on the two factors and $g_\Sigma^{w\bw}$ and $g_C^{z\bz}$ for their inverse components. The off-shell BRST transformations are $Q\Omega_{w\bw}=H_{w\bw}$ and $QH_{w\bw}=0$. With the hypermultiplet fields set to zero, Kapustin gives the equation of motion $H_{w\bw}=H_0$ for the auxiliary field, where \cite[Sec.~2.4]{Kapustin200612}
\begin{equation}\label{eq:auxiliary field equation in the pure Kapustin vector multiplet}
H_0\coloneqq4\left(t^{-1}\mrm{D}_{A,w}\phi_{\bw}-t\mrm{D}_{A,\bw}\phi_w\right)-4g_C^{z\bz}g_{\Sigma,w\bw}(F_A)_{z\bz}.
\end{equation}
The four integrands $\Psi_j$ in the gauge fermion \eqref{eq:gauge fermion and theta term of the Kapustin twisted vector multiplet} are \cite[Sec.~2.5]{Kapustin200612}
\begin{eqaligned}\label{eq:gauge fermion densities of the pure Kapustin vector multiplet}
\Psi_1&=-\frac{1}{2} g_\Sigma^{w\bw}g_C^{z\bz}\kappa_{\mrm{K}}\left(\lambda_{\bz w},\cF(-t)_{z\bw}\right),
\\
\Psi_2&=-\frac{\im t^{-1}}{2}g_\Sigma^{w\bw}g_C^{z\bz}\kappa_{\mrm{K}}\left(\bar\lambda_{\bz\bw},\cF(-t)_{zw}\right),
\\
\Psi_3&=-\frac14(g_\Sigma^{w\bw})^2\kappa_{\mrm{K}}\left(\Upsilon_{w\bw},\cF(-t)_{w\bw}\right),
\\
\Psi_4&=\frac1{16}(g_\Sigma^{w\bw})^2\kappa_{\mrm{K}}\left(\Omega_{w\bw},H_{w\bw}-2H_0\right).
\end{eqaligned}
The signs in the curvature terms follow from \eqref{eq:complex connection of the Kapustin twisted vector multiplet} with $t$ replaced by $-t$. For example, $\cF(-t)_{z\bw}=(F_A)_{z\bw}+t^{-1}\mrm{D}_{A,z}\phi_{\bw}$, and the term used in $\Psi_3$ is
\begin{equation}\label{eq:topological curvature component of the Kapustin connection at minus t}
\cF(-t)_{w\bw}=(F_A)_{w\bw}-[\phi_w,\phi_{\bw}]+t^{-1}\mrm{D}_{A,w}\phi_{\bw}+t\mrm{D}_{A,\bw}\phi_w.
\end{equation}
The part of $Q\Psi_4$ containing $H_{w\bw}$ is proportional to $\kappa_{\mrm{K}}(H_{w\bw},H_{w\bw}-2H_0)$. Since $H_0$ is independent of $H_{w\bw}$, variation of this term gives $H_{w\bw}=H_0$. We keep $H_{w\bw}$ as an independent field until we eliminate the pair $(\Omega_{w\bw},H_{w\bw})$ in \eqref{eq:contractible vector multiplet pairs in the Kapustin twist}.

\smallskip The partial connection $\A$ of \eqref{eq:space in which A field takes value} consists of the $\rd w$, $\rd\bw$ and $\rd\bz$ components of $\cA(t)$. Thus, locally,
\begin{equation}\label{eq:partial connection obtained from the Kapustin complex connection}
    \A=\cA(t)-A_z\rd z.
\end{equation}
By \eqref{eq:holomorphic-topological differential}, its curvature $\F_\A$ consists of the $w\bw$, $w\bz$ and $\bw\bz$ components of $\cF(t)$. We write 
\begin{equation}\label{eq:gauge covariant derivative of 4d htBF theory in component form}
    \mrm{D}_\mu=\partial_\mu+[\A_\mu,\cdot], \qquad \mu=x,y,\bz. 
\end{equation}
In real coordinates on $\Sigma$, put $\zeta_{\bz}=\zeta_{\bz,x}\rd x+\zeta_{\bz,y}\rd y$ and $\Upsilon=\Upsilon_{xy}\rd x\wedge\rd y$. With the volume form $\nu$ from \eqref{eq:volume form on Sigma x C}, the remaining fermionic term in the vector-multiplet action is \cite[Sec.~2.5]{Kapustin200612}
\begin{eqaligned}\label{eq:Kapustin fermionic action in the pure vector multiplet}
I_{1,\mrm{vec}}&=\frac{1}{2e^2}\bigintsss_M\Big[\kappa_{\mrm{K}}(\zeta_{\bz,x},\mrm{D}_y\Lambda_z)-\kappa_{\mrm{K}}(\zeta_{\bz,y},\mrm{D}_x\Lambda_z)-\kappa_{\mrm{K}}(\Upsilon_{xy},\mrm{D}_{\bz}\Lambda_z)\Big]\nu.
\end{eqaligned}
In each pairing the odd gaugino coefficients occur in the order shown.

\paragraph{Partial Connection and BRST Transformations.}\label{par:partial connection and curvature gaugino of the Kapustin twist} The classical action \eqref{eq:classical action of 4d htBF theory} of 4d HT BF theory comes from pairing a gaugino's antifield with its BRST variation, the partial curvature $\F_\A$ defined in \eqref{eq:partial curvature of 4d htBF theory}. We identify the gaugino and use it to show that the BRST variation of $I_{1,\mrm{vec}}$ is a boundary term.

\smallskip With the coordinate and field conventions above, Kapustin's transformations of the connection and Higgs field give \cite[Sec.~2.4]{Kapustin200612}
\begin{eqaligned}\label{eq:BRST variations of the connection and Higgs components in the Kapustin vector multiplet}
QA_w&=-t\lambda_w, &\qquad QA_{\bw}&=-\im\bar\lambda_{\bw}, &\qquad QA_{\bz}&=0,
\\
Q\phi_w&=\lambda_w, &\qquad Q\phi_{\bw}&=-\im t\bar\lambda_{\bw}, &\qquad QA_z&=\im\bar\lambda_z+t\lambda_z.
\end{eqaligned}
In particular, \eqref{eq:BRST-invariance of t} implies $Q(t\phi_w)=t\lambda_w$. Using the complex connection \eqref{eq:complex connection of the Kapustin twisted vector multiplet} and its projection \eqref{eq:partial connection obtained from the Kapustin complex connection}, we find
\begin{equation}\label{eq:cancellation of BRST variations in the Kapustin partial connection}
Q\A_w=-t\lambda_w+t\lambda_w=0,\qquad Q\A_{\bw}=-\im\bar\lambda_{\bw}+\im\bar\lambda_{\bw}=0,\qquad Q\A_{\bz}=0.
\end{equation}
Thus, the partial connection is $Q$-closed. The gaugino transformations that give its curvature are \cite[Sec.~2.4, Eqs.~(5)-(7)]{Kapustin200612}
\begin{equation}\label{eq:curvature transformations of the Kapustin gauginos}
Q\lambda_{\bz w}=-4(\F_\A)_{\bz w},\qquad Q\bar\lambda_{\bz\bw}=4\im t(\F_\A)_{\bz\bw},\qquad Q\Upsilon_{w\bw}=4(\F_\A)_{w\bw}.
\end{equation}
With the hypermultiplet fields set to zero, $Q\lambda_z=Q\bar\lambda_z=0$ \cite[Sec.~2.4]{Kapustin200612}. The definition of $\Lambda_z$ in \eqref{eq:Kapustin topological two form gauginos and holomorphic one form gaugino} then gives $Q\Lambda_z=0$. The dependence on the matter truncation can be seen directly in Kapustin's original coordinates and normalization, where $w$ is his coordinate on the holomorphic curve. With matter present, his variations give
\begin{equation}\label{eq:BRST variation of the Kapustin shift gaugino with matter}
Q_t(\im\bar\lambda_w-t\lambda_w)=-8t\,q_wT\wt q^\dagger.
\end{equation}
Here, $T$ is the intertwiner from the matter representation tensored with its dual to the adjoint representation.

\smallskip Define the adjoint-valued two-form
\begin{equation}\label{eq:Kapustin gauginos combined into the partial curvature BRST partner}
\chi\coloneqq\frac14\left(\Upsilon-\rd\bz\wedge\zeta_{\bz}\right).
\end{equation}
Its coefficients are odd and have ghost number $-1$. Both form legs belong to the span of $\rd w$, $\rd\bw$ and $\rd\bz$. Substituting \eqref{eq:curvature transformations of the Kapustin gauginos} into the definition of $\zeta_{\bz}$ gives $Q\zeta_{\bz}=-4\big((\F_\A)_{\bz w}\rd w+(\F_\A)_{\bz\bw}\rd\bw\big)$. Therefore,
\begin{equation}\label{eq:BRST variation of the Kapustin curvature gaugino two form}
Q\chi=(\F_\A)_{w\bw}\rd w\wedge\rd\bw+\rd\bz\wedge\big((\F_\A)_{\bz w}\rd w+(\F_\A)_{\bz\bw}\rd\bw\big)=\F_\A.
\end{equation}
This identity holds off-shell.

\begin{rmk}[Notation for the Gaugino and the Shift]\label{rmk:curvature gaugino and coadjoint shift notation in the Kapustin reduction}
Here $\chi$ denotes the combination of gauginos as in \eqref{eq:Kapustin gauginos combined into the partial curvature BRST partner}. Below, $\eta$ is the ghost for the coadjoint shift and $\varrho$ is its commuting gauge parameter. Kapustin uses these letters for hypermultiplet variables \cite[Sec.~2.4]{Kapustin200612}.
\qed
\end{rmk}

\smallskip In real coordinates, $\chi_{xy}=\Upsilon_{xy}/4$ and $\chi_{\mu\bz}=\zeta_{\bz,\mu}/4$ for $\mu=x,y$. For each $\mu=x,y,\bz$, the $\mu z$ term of $\mrm{D}_\A(\rd z\Lambda_z)$ is $(\mrm{D}_\mu\Lambda_z)\rd\mu\wedge\rd z$, with $\mrm{D}_\mu$ given in \eqref{eq:gauge covariant derivative of 4d htBF theory in component form}. Pairing the $x\bz$ term of $\chi$ with the $yz$ term gives $\rd x\wedge\rd\bz\wedge\rd y\wedge\rd z=\nu$. Exchanging $x$ and $y$ gives $-\nu$ for the second pairing of \eqref{eq:Kapustin fermionic action in the pure vector multiplet}. The last pairing gives $\rd x\wedge\rd y\wedge\rd\bz\wedge\rd z=-\nu$. With the factor of $1/4$ in $\chi$, these are precisely the terms in \eqref{eq:Kapustin fermionic action in the pure vector multiplet}, so
\begin{equation}\label{eq:Kapustin fermionic action expressed using the partial curvature BRST partner}
I_{1,\mrm{vec}}=\frac{2}{e^2}\bigintsss_M\kappa_{\mrm{K}}\left(\chi,\mrm{D}_\A(\rd z\Lambda_z)\right).
\end{equation}

\smallskip Since $Q\A=0$ and $Q\Lambda_z=0$, the BRST variation of $\mrm{D}_\A(\rd z\Lambda_z)$ vanishes. Varying the first entry of the pairing using \eqref{eq:BRST variation of the Kapustin curvature gaugino two form} yields
\begin{equation}\label{eq:BRST variation of the fermionic action in terms of the partial curvature}
QI_{1,\mrm{vec}}=\frac{2}{e^2}\bigintsss_M\kappa_{\mrm{K}}\left(\F_\A,\mrm{D}_\A(\rd z\Lambda_z)\right).
\end{equation}
Apply the covariant Leibniz identity \eqref{eq:general covariant Leibniz identity for vector bundles of 4d htBF theory} in Appendix~\S\ref{sec:covariant Leibniz identity for vector bundles} to the coadjoint-valued two-form $\kappa_{\mrm{K}}(\F_\A,\cdot)$ and the adjoint-valued one-form $\rd z\Lambda_z$. By invariance of $\kappa_{\mrm{K}}$, the covariant derivative of the first factor is $\kappa_{\mrm{K}}(\mrm{D}_\A\F_\A,\cdot)$. Hence, the integrand is
\begin{equation}\label{eq:covariant Leibniz rule for the pairing of partial curvature and holomorphic gaugino}
\kappa_{\mrm{K}}(\F_\A,\mrm{D}_\A(\rd z\Lambda_z))=\rd_{\mrm{HT}}\kappa_{\mrm{K}}(\F_\A,\rd z\Lambda_z)-\kappa_{\mrm{K}}(\mrm{D}_\A\F_\A,\rd z\Lambda_z).
\end{equation}
The second term on the right vanishes by the partial Bianchi identity \eqref{eq:partial Bianchi identity from the connection commutator in full 4d htBF theory}. Hence
\begin{equation}\label{eq:boundary term in the BRST variation of the Kapustin fermionic action}
QI_{1,\mrm{vec}}=\frac{2}{e^2}\bigintsss_M\rd_{\mrm{HT}}\kappa_{\mrm{K}}(\F_\A,\rd z\Lambda_z).
\end{equation}
The three-form in this integral already contains a factor of $\rd z$, so its $\partial_C$ derivative vanishes. Thus
\begin{equation}\label{eq:equality of exterior derivatives on the curvature and holomorphic gaugino pairing}
\rd_{\mrm{HT}}\kappa_{\mrm{K}}(\F_\A,\rd z\Lambda_z)=\rd\kappa_{\mrm{K}}(\F_\A,\rd z\Lambda_z).
\end{equation}
For $\Sigma=\R^2$ and closed $C$, let $B_R$ be the closed disk of radius $R$ in $\Sigma$ and set $M_R\coloneqq B_R\times C$. Then $\partial M_R=\partial B_R\times C$. Using \eqref{eq:equality of exterior derivatives on the curvature and holomorphic gaugino pairing}, Stokes' theorem gives
\begin{equation}\label{eq:Stokes formula for the curvature and holomorphic gaugino pairing on a disk times C}
\bigintsss_{M_R}\rd_{\mrm{HT}}\kappa_{\mrm{K}}(\F_\A,\rd z\Lambda_z)=\bigintsss_{\partial M_R}\kappa_{\mrm{K}}(\F_\A,\rd z\Lambda_z).
\end{equation}
We impose that the integral on the right tends to zero as $R\to\infty$. This holds, for example, if $\rd z\Lambda_z$ has compact support along $\Sigma$.

\subsection{The Classical BV Action and Its Reduction}\label{sec:classical BV reduction of the Kapustin vector multiplet}

The vector multiplet carries Kapustin's BRST differential $Q$ and has ordinary gauge symmetry. The classical BV formulation incorporates both in a single differential. We use this differential to identify a smaller set of fields that computes the same classical BV cohomology of local expressions.

\paragraph{Removal of the BRST-Exact Term and the Contractible Pairs.}\label{par:canonical removal of the BRST exact action and contractible pairs of Kapustin twist} We construct the classical BV action of Kapustin's twisted $\mscr{N}=2$ vector multiplet and reduce it to the field variables from which we will obtain the classical action \eqref{eq:classical action of 4d htBF theory} of 4d HT BF theory. The reduction proceeds in three steps.
\begin{enumerate}
\item We combine Kapustin's BRST differential $Q$ with the differential for ordinary gauge transformations, construct the classical BV action, and verify the classical master equation.
\item We remove the term $Q\Psi$ in \eqref{eq:Kapustin classical action for the pure twisted vector multiplet} by a canonical transformation and omit $I_\theta$, which is constant on the chosen connected component of the space of connections.
\item We separate four contractible pairs and their antifields. Setting these variables to zero gives a reduced action for $\A$, $\chi$, $\rd z\Lambda_z$ and $c$ and their antifields, with the same classical BV cohomology of local expressions.
\end{enumerate}

\smallskip Let $s_{\mrm{g}}$ be the BRST differential associated with ordinary gauge transformations, with ghost $c$. On the connection $A$, a tensorial adjoint field $\Phi$, and the ghost, it acts by
\begin{equation}\label{eq:ordinary gauge BRST transformations of the Kapustin vector multiplet and ghost}
s_{\mrm{g}}A=\mrm{D}_A c,\qquad s_{\mrm{g}}\Phi=-[c,\Phi],\qquad s_{\mrm{g}}c=-\frac12[c,c].
\end{equation}
The graded Jacobi identity\footnote{\label{ftn:graded Jacobi identity for BRST transformations} For homogeneous Lie-algebra-valued coefficients $\alpha,\beta,\gamma$, with Grassmann parities $|\alpha|,|\beta|,|\gamma|$, the graded Jacobi identity is
\begin{equation*}
[\alpha,[\beta,\gamma]]=[[\alpha,\beta],\gamma]+(-1)^{|\alpha||\beta|}[\beta,[\alpha,\gamma]].
\end{equation*}
For odd $c$, this gives $2[c,[c,\Phi]]=[[c,c],\Phi]$ and $[c,[c,c]]=0$.} gives $s_{\mrm{g}}^2\Phi=s_{\mrm{g}}^2c=0$. On the connection, the two terms in $s_{\mrm{g}}^2A$ cancel because $\mrm{D}_A[c,c]=2[\mrm{D}_A c,c]$. The auxiliary field $H_{w\bw}$ gives $Q^2=0$ off-shell on the vector multiplet \cite[Sec.~2.4]{Kapustin200612}. We extend $Q$ by $Qc=0$. The two differentials $Q$ and $s_{\mrm{g}}$ anticommute. On an adjoint field, $Q(-[c,\Phi])=[c,Q\Phi]$ cancels $s_{\mrm{g}}(Q\Phi)$. On the connection, $Q(\mrm{D}_A c)=[QA,c]=[c,QA]$ cancels $s_{\mrm{g}}(QA)$, since $QA$ transforms in the adjoint representation. On $c$, both compositions vanish. Hence the total BRST differential
\begin{equation}\label{eq:total BRST generator}
s\coloneqq Q+s_{\mrm{g}}
\end{equation}
satisfies $s^2=0$.

\smallskip To construct the BV action, we need $sI_{\mrm{K}}=0$ for the action in \eqref{eq:Kapustin classical action for the pure twisted vector multiplet}. Each integrand $\Psi_j$ in \eqref{eq:gauge fermion densities of the pure Kapustin vector multiplet} pairs adjoint-valued factors by the invariant form $\kappa_{\mrm{K}}$, with fixed metric coefficients. Thus
\begin{equation}\label{eq:ordinary gauge invariance of the Kapustin gauge fermion}
s_{\mrm{g}}\Psi=0.
\end{equation}
Since $s_{\mrm{g}}$ anticommutes with $Q$, the term $Q\Psi$ is also gauge invariant. The pairings in $I_{1,\mrm{vec}}$ and $I_\theta$ give ordinary gauge invariance of those terms as well. For the $Q$-variation, $Q^2=0$ gives $Q(Q\Psi)=0$, and the boundary condition stated below \eqref{eq:Stokes formula for the curvature and holomorphic gaugino pairing on a disk times C} gives $QI_{1,\mrm{vec}}=0$.

\smallskip To compute the variation of $I_\theta$, let $A(\varepsilon)$ be a path of connections on the fixed bundle $P$, with $A(0)=A$, and let a dot denote differentiation at $\varepsilon=0$. Since $\dot F_A=\mrm{D}_A\dot A$ and the two curvature factors have degree two, the two contributions are equal. Using \eqref{eq:gauge fermion and theta term of the Kapustin twisted vector multiplet}, we obtain
\begin{equation}\label{eq:first variation of the theta term for the Kapustin vector multiplet}
\dot I_\theta=-\frac{\im\theta}{4\pi^2}\bigintsss_M\kappa_{\mrm{K}}(\mrm{D}_A\dot A,F_A).
\end{equation}
The covariant Leibniz identity \eqref{eq:general covariant Leibniz identity for vector bundles of 4d htBF theory} and the Bianchi identity $\mrm{D}_A F_A=0$ give
\begin{equation}\label{eq:covariant Leibniz identity for the variation of the Kapustin theta term}
\kappa_{\mrm{K}}(\mrm{D}_A\dot A,F_A)=\rd\kappa_{\mrm{K}}(\dot A,F_A).
\end{equation}
Applying Stokes' theorem on $M_R=B_R\times C$, defined after \eqref{eq:equality of exterior derivatives on the curvature and holomorphic gaugino pairing}, gives
\begin{equation}\label{eq:boundary expression for the variation of the Kapustin theta term}
\dot I_\theta=-\frac{\im\theta}{4\pi^2}\lim_{R\to\infty}\bigintsss_{\partial M_R}\kappa_{\mrm{K}}(\dot A,F_A).
\end{equation}
We impose that this boundary integral tends to zero for the allowed variations, including the BRST variation of $A$. Hence $QI_\theta=0$, and $I_\theta$ is constant on each connected component of the space of connections on $P$ with these boundary conditions. We have therefore shown
\begin{equation}\label{eq:invariance of the Kapustin vector multiplet action under the total BRST differential}
sI_{\mrm{K}}=0.
\end{equation}

\smallskip Denote the fields, including $c$, by $\Phi^I$ and their antifields by $\Phi^\vee_I$. We normalize the BV antibracket by
\begin{equation}\label{eq:BV antibracket normalization for the Kapustin vector multiplet}
(\Phi^I,\Phi^\vee_J)_{\mrm{BV}}=2\pi(-1)^{\epsilon_I}\delta^I_J,
\end{equation}
where $\epsilon_I$ is the Grassmann parity of $\Phi^I$ and the spacetime Dirac delta distribution is suppressed. The classical BV action associated with Kapustin's classical action of the twisted pure $\mscr{N}=2$ vector multiplet is
\begin{equation}\label{eq:BV master action of the pure Kapustin twisted vector multiplet}
S_{\mrm{K}}^{\mrm{BV}}=I_{\mrm{K}}+\frac{1}{2\pi}\bigintsss_M\sum_I\Phi^\vee_I\cdot s\Phi^I.
\end{equation}
The dot pairs the coefficient bundle of each field with its dual and wedges the form factors in the displayed order, with the antifield first. The normalization of the antibracket, together with the antifield-first ordering just stated, gives
\begin{equation}\label{eq:field variation generated by the Kapustin BV master action}
(S_{\mrm{K}}^{\mrm{BV}},\Phi^I)_{\mrm{BV}}=s\Phi^I.
\end{equation}
Since $S_{\mrm{K}}^{\mrm{BV}}$ is even, the Jacobi identity for the odd BV antibracket\footnote{\label{ftn:graded Jacobi identity for the BV antibracket} For homogeneous functionals $J_1,J_2,J_3$ of Grassmann parities $\epsilon_1,\epsilon_2,\epsilon_3$, the odd Jacobi identity is
\begin{equation*}
(J_1,(J_2,J_3)_{\mrm{BV}})_{\mrm{BV}}=((J_1,J_2)_{\mrm{BV}},J_3)_{\mrm{BV}}+(-1)^{(\epsilon_1+1)(\epsilon_2+1)}(J_2,(J_1,J_3)_{\mrm{BV}})_{\mrm{BV}}.
\end{equation*}
} gives
\begin{equation}\label{eq:relation between BRST nilpotence and the Kapustin BV master equation}
\left((S_{\mrm{K}}^{\mrm{BV}},S_{\mrm{K}}^{\mrm{BV}})_{\mrm{BV}},\Phi^I\right)_{\mrm{BV}}=2s^2\Phi^I=0.
\end{equation}
Taking the antibracket with $\Phi^I$ differentiates with respect to $\Phi^\vee_I$. Thus,  $(S_{\mrm{K}}^{\mrm{BV}},S_{\mrm{K}}^{\mrm{BV}})_{\mrm{BV}}$ is independent of the antifields. At zero antifields, its only contributions are the two cross terms between $I_{\mrm{K}}$ and the antifield-linear term. They add to $2sI_{\mrm{K}}$, which vanishes by \eqref{eq:invariance of the Kapustin vector multiplet action under the total BRST differential}. The action therefore satisfies the classical BV master equation 
\begin{equation}\label{eq:classical BV master equation for the Kapustin vector multiplet}
(S_{\mrm{K}}^{\mrm{BV}},S_{\mrm{K}}^{\mrm{BV}})_{\mrm{BV}}=0.
\end{equation}

\smallskip As we will explain, the antifield of $\chi$, defined in \eqref{eq:Kapustin gauginos combined into the partial curvature BRST partner},  will become the BF field $\B$, and $I_{1,\mrm{vec}}$ involves $\A$, $\chi$ and $\rd z\Lambda_z$. We keep these three fields and the ghost $c$ associated with ordinary gauge transformations. To separate them from the rest of the multiplet, we first remove $Q\Psi$ from the BV master action \eqref{eq:BV master action of the pure Kapustin twisted vector multiplet}. Let $S(\ell)$ be the action along the Hamiltonian flow generated by the gauge fermion $\Psi$, with parameter $\ell$. It satisfies
\begin{equation}\label{eq:Hamiltonian flow of the Kapustin master action generated by the gauge fermion}
\frac{\rd S(\ell)}{\rd\ell}=(\Psi,S(\ell))_{\mrm{BV}},\qquad S(0)=S_{\mrm{K}}^{\mrm{BV}}.
\end{equation}
The BV Jacobi identity in Footnote~\ref{ftn:graded Jacobi identity for the BV antibracket} makes $(\Psi,\cdot)_{\mrm{BV}}$ a derivation of the antibracket. The flow therefore defines a canonical transformation for each $\ell$. Since $\Psi$ depends only on the fields, the brackets $(\Psi,\Phi^I)_{\mrm{BV}}$ vanish and $(\Psi,\Phi^\vee_I)_{\mrm{BV}}$ depend only on the fields. The fields are thus fixed along the flow, and each antifield has a constant derivative with respect to $\ell$. Integrating from $0$ to $\ell$ gives
\begin{equation}\label{eq:antifield translation generated by the Kapustin gauge fermion}
\Phi^\vee_I\longmapsto\Phi^\vee_I+\ell\,(\Psi,\Phi^\vee_I)_{\mrm{BV}}.
\end{equation}

\smallskip Since $s_{\mrm{g}}\Psi=0$ by \eqref{eq:ordinary gauge invariance of the Kapustin gauge fermion}, one has $s\Psi=Q\Psi$. The antibracket of $\Psi$ with the original master action is
\begin{equation}\label{eq:first antibracket of the gauge fermion with the Kapustin BV action}
(\Psi,S_{\mrm{K}}^{\mrm{BV}})_{\mrm{BV}}=-(S_{\mrm{K}}^{\mrm{BV}},\Psi)_{\mrm{BV}}=-Q\Psi.
\end{equation}
The bracket $(\Psi,Q\Psi)_{\mrm{BV}}$ vanishes because both entries depend only on the fields. Thus, $S(\ell)=S_{\mrm{K}}^{\mrm{BV}}-\ell Q\Psi$ solves \eqref{eq:Hamiltonian flow of the Kapustin master action generated by the gauge fermion}. We choose $\ell=1$ to cancel the full term $Q\Psi$,
\begin{equation}\label{eq:canonical transformation removing the BRST exact Kapustin action term}
S(1)=\exp\left((\Psi,\cdot)_{\mrm{BV}}\right)S_{\mrm{K}}^{\mrm{BV}}=S_{\mrm{K}}^{\mrm{BV}}-Q\Psi.
\end{equation}
We work on one connected component of the space of connections on $P$ with the boundary conditions we worked with so far. On this component, $I_\theta$ is constant, and as such has zero antibracket with every functional, so we omit it from the classical BV action. However, we need to keep in mind that its value can still give different weights to different components in a path integral.

\smallskip To identify the pairs that can be removed from the master action, we change coordinates on the space of fields. Choose a fixed reference connection $A_{\mrm{ref}}$ on $P$. For the trivial bundle with compact support along $\Sigma$ specified in \S\ref{sec:Kapustin beta double prime twist and vector multiplet}, take $A_{\mrm{ref}}=0$ in the chosen trivialization. With $\phi_w$ and $\phi_{\bw}$ as independent fields, \eqref{eq:complex connection of the Kapustin twisted vector multiplet} and \eqref{eq:partial connection obtained from the Kapustin complex connection} give the change of connection coordinates
\begin{equation}\label{eq:change from full connection to partial connection and reference difference}
(A_w,A_{\bw},A_z,A_{\bz})\longmapsto(\A_w,\A_{\bw},A_z-A_{\mrm{ref},z},\A_{\bz}).
\end{equation}
In particular, $A_w=\A_w-t\phi_w$, $A_{\bw}=\A_{\bw}+t^{-1}\phi_{\bw}$ and $A_{\bz}=\A_{\bz}$. For the gauginos, we use the change of coordinates
\begin{equation}\label{eq:change of gaugino coordinates for the Kapustin BV reduction}
(\lambda_{w\bw},\bar\lambda_{w\bw},\lambda_{\bz w},\bar\lambda_{\bz\bw},\lambda_z,\bar\lambda_z)\longmapsto(\chi_{w\bw},\chi_{w\bz},\chi_{\bw\bz},\Omega_{w\bw},\Lambda_z,QA_z).
\end{equation}
The components of $\chi$ recover $\Upsilon_{w\bw}$ and $\zeta_{\bz}$ by \eqref{eq:Kapustin gauginos combined into the partial curvature BRST partner}. The sum and difference defining $\Upsilon_{w\bw}$ and $\Omega_{w\bw}$ recover $\lambda_{w\bw}$ and $\bar\lambda_{w\bw}$. Likewise $\Lambda_z$ and $QA_z$ recover $\lambda_z$ and $\bar\lambda_z$. The mixed gauginos are recovered from the two components of $\zeta_{\bz}$. These inversions use $t\in\C^\times$.

\smallskip Besides the fields $\A$, $\chi$, $\rd z\Lambda_z$ and $c$ that we keep, the resulting coordinates consist of the four pairs $(\upsilon_j,\upsilon_j^Q)$, where $\upsilon_j^Q=Q\upsilon_j$. The variations in \eqref{eq:BRST variations of the connection and Higgs components in the Kapustin vector multiplet} and the auxiliary-field transformations give
\begin{eqaligned}\label{eq:contractible vector multiplet pairs in the Kapustin twist}
(\upsilon_1,\upsilon_1^Q)&=(\phi_w,\lambda_w), &\qquad (\upsilon_2,\upsilon_2^Q)&=(\phi_{\bw},-\im t\bar\lambda_{\bw}),
\\
(\upsilon_3,\upsilon_3^Q)&=(A_z-A_{\mrm{ref},z},\im\bar\lambda_z+t\lambda_z), &\qquad (\upsilon_4,\upsilon_4^Q)&=(\Omega_{w\bw},H_{w\bw}).
\end{eqaligned}
For each component of a pair, $\C\,\upsilon_j$ and $\C\,\upsilon_j^Q$ denote the complex lines spanned by the two coordinates. They form the complex
\begin{equation}\label{eq:two term complex of a Kapustin BRST contractible pair}
\begin{tikzcd} 0\arrow[r] & \C\,\upsilon_j\arrow[r,"Q"] & \C\,\upsilon_j^Q\arrow[r] & 0. \end{tikzcd}
\end{equation}
The map taking $\upsilon_j^Q$ to $\upsilon_j$ and $\upsilon_j$ to zero is a contracting homotopy for this complex.\footnote{\label{ftn:contracting homotopy for a BRST pair} A contracting homotopy for a complex with differential $Q$ is a degree $-1$ map $h$ such that $Qh+hQ=\mrm{id}$. In \eqref{eq:two term complex of a Kapustin BRST contractible pair}, this equality holds on both generators. If $Qf=0$ in the complex, the identity gives $f=Q(hf)$, so the cohomology vanishes.} For the total differential $s$, we use $\upsilon_j^s\coloneqq s\upsilon_j$ in place of $\upsilon_j^Q$. The inverse is $\upsilon_j^Q=\upsilon_j^s-s_{\mrm{g}}\upsilon_j$, since $s_{\mrm{g}}\upsilon_j$ is independent of the partners. Thus,  $s\upsilon_j=\upsilon_j^s$ and $s\upsilon_j^s=0$.

\smallskip We make the change of fields canonical by transforming the antifields so as to preserve the BV symplectic potential\footnote{\label{ftn:canonical BV one form and exterior differential on the space of fields} The BV symplectic potential $\Theta_{\mrm{BV}}$ is a one-form on the space of fields and antifields. It pairs a variation of each field with its antifield. The operator $\delta$ is the odd exterior differential on this space, so $\delta\Phi^I$ has Grassmann parity $\epsilon_I+1$. The exterior derivative $\delta\Theta_{\mrm{BV}}$ is the odd symplectic form that defines the BV antibracket in \eqref{eq:BV antibracket normalization for the Kapustin vector multiplet}. Preserving the potential therefore preserves the antibracket.}
\begin{equation}\label{eq:canonical BV one form used in the Kapustin field redefinition}
\Theta_{\mrm{BV}}\coloneqq\frac{1}{2\pi}\bigintsss_M\sum_I\Phi^\vee_I\cdot\delta\Phi^I.
\end{equation}
For the third pair in \eqref{eq:contractible vector multiplet pairs in the Kapustin twist}, the reference connection is held fixed, so $\upsilon_3^s=\upsilon_3^Q+\mrm{D}_{A,z}c$. Its variation is
\begin{equation}\label{eq:variation of the BRST partner of the holomorphic connection component}
\delta\upsilon_3^s=\delta\upsilon_3^Q+[\delta\upsilon_3,c]+\mrm{D}_{A,z}\delta c.
\end{equation}
Write $T_c(\delta\upsilon_3)=[\delta\upsilon_3,c]$. Its transpose is taken in the pairing with the antifield first. In components, $[\delta\upsilon_3,c]^i=f^i{}_{ab}\delta\upsilon_3^a c^b$, where $f^i{}_{ab}$ are the Lie-algebra structure constants. Since both $\delta\upsilon_3$ and $c$ are odd, moving $c$ past $\delta\upsilon_3$ gives
\begin{equation}\label{eq:graded transpose of the ghost commutator in the holomorphic connection pair}
\left(T_c^{\mrm{t}}(\upsilon_3^s)^\vee\right)_a=-(\upsilon_3^s)^\vee_i f^i{}_{ab}c^b.
\end{equation}
The formal transpose of $\mrm{D}_{A,z}$ is defined by integration by parts with the boundary conditions imposed on the fields and their variations,
\begin{equation}\label{eq:integration by parts in the antifield change for the holomorphic connection component}
\bigintsss_M(\upsilon_3^s)^\vee\cdot\mrm{D}_{A,z}\delta c=\bigintsss_M(\mrm{D}_{A,z})^{\mrm{t}}(\upsilon_3^s)^\vee\cdot\delta c.
\end{equation}
Inserting \eqref{eq:variation of the BRST partner of the holomorphic connection component} into the pairing in the new variables gives the coefficients of $\delta\upsilon_3^Q$, $\delta\upsilon_3$ and $\delta c$. Equating these coefficients to the ones in the old coordinates gives
\begin{eqaligned}\label{eq:antifield lift for the holomorphic connection component in the Kapustin reduction}
(\upsilon_3^Q)^\vee_{\mrm{old}}&=(\upsilon_3^s)^\vee,
\\
(\upsilon_3)^\vee_{\mrm{old}}&=(\upsilon_3)^\vee_{\mrm{new}}+T_c^{\mrm{t}}(\upsilon_3^s)^\vee,
\\
c^\vee_{\mrm{old}}&=c^\vee_{\mrm{new}}+(\mrm{D}_{A,z})^{\mrm{t}}(\upsilon_3^s)^\vee.
\end{eqaligned}
For $j=1,2,4$, the change of variables is $\upsilon_j^s=\upsilon_j^Q-[c,\upsilon_j]$. Applying the odd exterior differential $\delta$ gives
\begin{equation}\label{eq:variation of the BRST partners for the other three Kapustin pairs}
\delta\upsilon_j^s=\delta\upsilon_j^Q-[\delta c,\upsilon_j]+[c,\delta\upsilon_j].
\end{equation}
In the pairing $(\upsilon_j^s)^\vee\cdot\delta\upsilon_j^s$, the three terms give the coefficients of $\delta\upsilon_j^Q$, $\delta c$ and $\delta\upsilon_j$, respectively. In the same local coefficient bases, the antifield changes for the substitution in pair $j$ are
\begin{eqaligned}\label{eq:antifield changes for the three Kapustin pairs with algebraic gauge action}
(\upsilon_j^Q)^\vee_{\mrm{old}}&=(\upsilon_j^s)^\vee,
\\
\left((\upsilon_j)^\vee_{\mrm{old}}\right)_b&=\left((\upsilon_j)^\vee_{\mrm{new}}\right)_b+(\upsilon_j^s)^\vee_i f^i{}_{ab}c^a,
\\
(c^\vee_{\mrm{old}})_a&=(c^\vee_{\mrm{new}})_a-(\upsilon_j^s)^\vee_i f^i{}_{ab}\upsilon_j^b.
\end{eqaligned}
The corrections to $c^\vee$ in \eqref{eq:antifield lift for the holomorphic connection component in the Kapustin reduction} and \eqref{eq:antifield changes for the three Kapustin pairs with algebraic gauge action} are contributions from individual pairs. They add when all four substitutions are made. For the redefinitions \eqref{eq:change from full connection to partial connection and reference difference} and \eqref{eq:change of gaugino coordinates for the Kapustin BV reduction}, the inverse map expresses the old field variations in terms of the new ones. Pairing those old variations with the old antifields determines the new antifields. 

\smallskip To read off the antifield terms of the action in the new variables, take the field variation $\delta\Phi^I$ in \eqref{eq:canonical BV one form used in the Kapustin field redefinition} to be the BRST variation $s\Phi^I$. This reproduces the antifield term in \eqref{eq:BV master action of the pure Kapustin twisted vector multiplet}. For each pair, $s\upsilon_j=\upsilon_j^s$ and $s\upsilon_j^s=0$, so the corresponding term is
\begin{equation}\label{eq:BV action of each contractible pair in the Kapustin reduction}
S_{\mrm{pair},j}=\frac{1}{2\pi}\bigintsss_M\upsilon_j^\vee\cdot\upsilon_j^s.
\end{equation}
On $\A$, $\chi$, $\Lambda_z$ and $c$, the total BRST differential acts by
\begin{eqaligned}\label{eq:combined BRST transformations of the retained Kapustin fields before BV polarization}
s\A&=\mrm{D}_\A c, &\qquad s\chi&=\F_\A-[c,\chi],
\\
s\Lambda_z&=-[c,\Lambda_z], &\qquad sc&=-\frac12[c,c].
\end{eqaligned}
These transformations and $I_{1,\mrm{vec}}$ depend only on $\A$, $\chi$, $\rd z\Lambda_z$ and $c$. Write $\wt S_{\mrm{K}}^{\,\mrm{BV}}$ for $S_{\mrm{K}}^{\mrm{BV}}-Q\Psi-I_\theta$ expressed in the new coordinates. The action in these variables is
\begin{equation}\label{eq:decomposition of the transformed Kapustin master action into retained fields and contractible pairs}
\wt S_{\mrm{K}}^{\mrm{BV}}=S_{\mrm{red}}^{\mrm{BV}}+\sum_{j=1}^4 S_{\mrm{pair},j}.
\end{equation}
Using the fermionic term \eqref{eq:Kapustin fermionic action expressed using the partial curvature BRST partner} and the BRST transformations \eqref{eq:combined BRST transformations of the retained Kapustin fields before BV polarization}, we obtain
\begin{eqaligned}\label{eq:reduced Kapustin BV action in vector multiplet variables}
S_{\mrm{red}}^{\mrm{BV}}&=\frac{2}{e^2}\bigintsss_M\kappa_{\mrm{K}}\left(\chi,\mrm{D}_\A(\rd z\Lambda_z)\right)
\\
&\quad+\frac{1}{2\pi}\bigintsss_M\left(\vphantom{\frac{1}{2}}\A^\vee\cdot\mrm{D}_\A c+\chi^\vee\cdot\left(\F_\A-[c,\chi]\right)\right.
\\
&\qquad\left.-(\rd z\Lambda_z)^\vee\cdot[c,\rd z\Lambda_z]-\frac12 c^\vee\cdot[c,c]\right).
\end{eqaligned}
The fields $\A$, $\chi$, $\rd z\Lambda_z$ and $c$ and their antifields have zero antibrackets with the coordinates of the four contractible pairs and their antifields. Distinct pairs also have zero antibrackets with one another. Each $S_{\mrm{pair},j}$ depends only on $\upsilon_j^\vee$ and $\upsilon_j^s$, which have zero mutual antibracket. Thus, \eqref{eq:decomposition of the transformed Kapustin master action into retained fields and contractible pairs} reduces the classical master equation for $\wt S_{\mrm{K}}^{\mrm{BV}}$ to that for $S_{\mrm{red}}^{\mrm{BV}}$.

\smallskip By \eqref{eq:BV antibracket normalization for the Kapustin vector multiplet}, the differential generated by $S_{\mrm{pair},j}$ acts by
\begin{eqaligned}\label{eq:BV differential on each contractible pair and its antifields}
s\upsilon_j&=\upsilon_j^s, &\qquad s(\upsilon_j^s)^\vee&=(-1)^{\epsilon(\upsilon_j)+1}\upsilon_j^\vee,
\\
s\upsilon_j^s&=0, &\qquad s\upsilon_j^\vee&=0.
\end{eqaligned}
To justify setting the pairs to zero, we show that a closed expression involving the pair variables contributes to cohomology through its part of degree zero in those variables. Define $h$ by reversing the two nonzero maps in \eqref{eq:BV differential on each contractible pair and its antifields},
\begin{eqaligned}\label{eq:contracting homotopy on the Kapustin pair variables and antifields}
h\upsilon_j^s&=\upsilon_j, &\qquad h\upsilon_j^\vee&=(-1)^{\epsilon(\upsilon_j)+1}(\upsilon_j^s)^\vee,
\\
h\upsilon_j&=0, &\qquad h(\upsilon_j^s)^\vee&=0.
\end{eqaligned}
Set $h=0$ on the fields in $S_{\mrm{red}}^{\mrm{BV}}$ and their antifields. The operator $sh+hs$ acts as the identity on $\upsilon_j$, $\upsilon_j^s$, $\upsilon_j^\vee$ and $(\upsilon_j^s)^\vee$, and vanishes on all other field and antifield coordinates. For each spacetime derivative of a field or antifield coordinate, define its image under $h$ by taking the same derivative of the image of the coordinate.\footnote{\label{ftn:extension of the Kapustin contracting homotopy to spacetime derivatives} In local coordinates, the field and antifield components and their partial derivatives generate the algebra of local polynomial expressions. The rule $h(\partial^\alpha q)=\partial^\alpha(hq)$ specifies $h$ on these generators, where $q$ is a field or antifield component and $\alpha$ is a multi-index. This rule respects the equality of mixed partial derivatives and extends to products by the graded product rule. It also makes $h$ commute with total spacetime derivatives, so it acts on local functionals modulo integration by parts.} Since $s$ also commutes with spacetime derivatives, $sh+hs$ acts on derivatives of the coordinates in the same way. By the graded product rule, it counts the factors in each monomial that come from the four pairs, their antifields or their spacetime derivatives. Thus, for an expression $f$ homogeneous of degree $n$ in those variables,
\begin{equation}\label{eq:pair degree counted by the Kapustin contracting homotopy}
(sh+hs)f=nf.
\end{equation}
Let $f=\sum_n f_n$ be an $s$-closed local polynomial, with $f_n$ homogeneous of degree $n$ in these variables. The differential $s$ preserves this degree: it sends each coordinate of a pair or its antifields to another coordinate of the same pair or to zero, and its action on the other coordinates does not involve the pairs. Thus, the degree-$n$ part of $sf=0$ is $sf_n=0$. For $n>0$, applying \eqref{eq:pair degree counted by the Kapustin contracting homotopy} to $f_n$ gives
\begin{equation}\label{eq:exactness of closed expressions of positive degree in the Kapustin pair variables}
nf_n=s(hf_n),\qquad f_n=s\left(\frac{hf_n}{n}\right).
\end{equation}
Thus, every closed expression is cohomologous to its degree-zero part. This part is obtained by setting $\upsilon_j$, $\upsilon_j^s$ and their antifields to zero for the four pairs in \eqref{eq:BV differential on each contractible pair and its antifields}, together with their spacetime derivatives. Restriction to the variables of $S_{\mrm{red}}^{\mrm{BV}}$ and inclusion of expressions in those variables therefore induce inverse maps on classical BV cohomology for local polynomials in the fields, antifields and their spacetime derivatives. The restriction of $\wt S_{\mrm{K}}^{\mrm{BV}}$ is exactly $S_{\mrm{red}}^{\mrm{BV}}$ in \eqref{eq:decomposition of the transformed Kapustin master action into retained fields and contractible pairs}.

\subsection{From Kapustin's Twist to the Classical Master Action of 4d HT BF Theory}\label{sec:classical master action from the Kapustin twist}

The reduced action $S_{\mrm{red}}^{\mrm{BV}}$ given in \eqref{eq:reduced Kapustin BV action in vector multiplet variables} is still written in the variables of the twisted vector multiplet. Since $Q\chi=\F_\A$, the term pairing $\chi^\vee$ with $Q\chi$ already contains the curvature of the partial connection. Taking $\chi^\vee$ as a field puts this term in the form of the classical action \eqref{eq:classical action of 4d htBF theory} of 4d HT BF theory.

\paragraph{Change of BV Polarization.}\label{par:BF polarization and coadjoint shift from Kapustin vector multiplet} We now bring $S_{\mrm{red}}^{\mrm{BV}}$ to the form of the classical BV action of 4d HT BF theory. In the canonical coordinates used here, a choice of BV polarization specifies which member of each conjugate pair is treated as the field and which as its antifield. The antifield $\chi^\vee$ is even and has ghost number zero. It is a coadjoint-valued two-form with one holomorphic leg on $C$, as required to pair with the partial two-form $\chi$ under the four-form pairing. We therefore set
\begin{equation}\label{eq:exchange of the curvature gaugino and its antifield for the BF field}
\B\coloneqq\chi^\vee,\qquad \B^\vee\coloneqq\chi.
\end{equation}
Since $\chi$ is odd, \eqref{eq:BV antibracket normalization for the Kapustin vector multiplet} gives $(\chi,\chi^\vee)_{\mrm{BV}}=-2\pi$ and $(\chi^\vee,\chi)_{\mrm{BV}}=2\pi$ in each conjugate component. The latter is the required normalization for the even field $\B$, so the exchange preserves the antibracket. Using \eqref{eq:BRST variation of the Kapustin curvature gaugino two form}, we obtain
\begin{equation}\label{eq:classical holomorphic topological BF action obtained from Kapustin twist}
\frac{1}{2\pi}\bigintsss_M\langle\chi^\vee,Q\chi\rangle=\frac{1}{2\pi}\bigintsss_M\langle\B,\F_\A\rangle=S_{\mrm{htBF}_4}[\A,\B].
\end{equation}
Here $\langle\cdot,\cdot\rangle$ is the canonical evaluation pairing between coadjoint and adjoint coefficients, extended to forms by the wedge product. The invariant form $\kappa_{\mrm{K}}$ is nondegenerate because it is the complex bilinear extension of a positive-definite form on the compact real form. It defines a bundle isomorphism $\kappa_{\mrm{K}}^\flat:\g_P\to\g_P^*$ by
\begin{equation}\label{eq:Kapustin invariant form as a map to the coadjoint bundle}
\big\langle\kappa_{\mrm{K}}^\flat(a),b\big\rangle=\kappa_{\mrm{K}}(a,b)
\end{equation}
for $a$ and $b$ in the same fiber of $\g_P$. We use this map below to convert the adjoint-valued gaugino into a coadjoint-valued ghost. For example, $\B_{z\bz}$ pairs with $(\F_\A)_{xy}$ with a plus sign because $\rd z\wedge\rd\bz\wedge\rd x\wedge\rd y=\nu$. The two mixed signs follow from the wedge products listed after \eqref{eq:action of 4d HT BF theory in component form}.

\smallskip For the action of 4d HT BF theory, integration by parts in \eqref{eq:first variation of classical 4d htBF action} gives the boundary term $(2\pi)^{-1}\langle\B,\delta\A\rangle$ integrated over $\partial M_R$, where $M_R=B_R\times C$ as above. The boundary conditions must therefore ensure that
\begin{equation}\label{eq:BF variational boundary condition in the Kapustin reduction}
\lim_{R\to\infty}\bigintsss_{\partial M_R}\langle\B,\delta\A\rangle=0
\end{equation}
for all allowed variations. For the compactly supported fields and variations specified in \S\ref{sec:Kapustin beta double prime twist and vector multiplet}, the boundary integral vanishes for all sufficiently large $R$.

\smallskip To identify the ghost for the coadjoint-valued shift, set
\begin{equation}\label{eq:coadjoint shift ghost from the Kapustin gaugino}
\eta\coloneqq\frac{4\pi}{e^2}\kappa_{\mrm{K}}(\rd z\Lambda_z,\cdot).
\end{equation}
The ghost $\eta$ is an odd section of $\pi_C^*K_C\otimes\g_P^*$ of ghost number one. The antifield $\eta^\vee$ is determined by requiring the pair $(\eta,\eta^\vee)$ to give the same term in the one-form \eqref{eq:canonical BV one form used in the Kapustin field redefinition} as the pair $(\rd z\Lambda_z,(\rd z\Lambda_z)^\vee)$. From \eqref{eq:coadjoint shift ghost from the Kapustin gaugino}, we have $\delta\eta=(4\pi/e^2)\kappa_{\mrm{K}}^\flat\left(\delta(\rd z\Lambda_z)\right)$. Symmetry of $\kappa_{\mrm{K}}$ in the pairing of coefficient bundles gives
\begin{eqaligned}\label{eq:antifield change for the coadjoint shift ghost}
\eta^\vee&=\frac{e^2}{4\pi}(\kappa_{\mrm{K}}^\flat)^{-1}\left((\rd z\Lambda_z)^\vee\right),
\\
\eta^\vee\cdot\delta\eta&=(\rd z\Lambda_z)^\vee\cdot\delta(\rd z\Lambda_z).
\end{eqaligned}
For $a$, $b$ and $d$ in the same fiber of $\g_P$, invariance gives $\kappa_{\mrm{K}}([a,b],d)=-\kappa_{\mrm{K}}(b,[a,d])$. By \eqref{eq:coadjoint Lie-algebra action}, this identity is equivalent to
\begin{equation}\label{eq:Kapustin invariant form intertwines adjoint and coadjoint actions}
\kappa_{\mrm{K}}^\flat([a,b])=\mrm{ad}_a^*\kappa_{\mrm{K}}^\flat(b).
\end{equation}
The same coefficient map therefore intertwines the adjoint and coadjoint covariant differentials, giving
\begin{equation}\label{eq:covariant differential of the coadjoint shift ghost from the Kapustin gaugino}
\mrm{D}_\A^*\eta=\frac{4\pi}{e^2}\kappa_{\mrm{K}}\left(\mrm{D}_\A(\rd z\Lambda_z),\cdot\right).
\end{equation}
In \eqref{eq:Kapustin fermionic action expressed using the partial curvature BRST partner}, the coefficient of $\chi$ appears first in the pairing. Keeping this order and substituting $\chi=\B^\vee$ gives
\begin{equation}\label{eq:Kapustin fermionic term as the BV Hamiltonian for the coadjoint shift}
I_{1,\mrm{vec}}=\frac{1}{2\pi}\bigintsss_M\B^\vee\cdot\mrm{D}_\A^*\eta.
\end{equation}
The factor $4\pi/e^2$ in \eqref{eq:coadjoint shift ghost from the Kapustin gaugino} converts the coefficient $2/e^2$ in $I_{1,\mrm{vec}}$ to the coefficient $1/(2\pi)$ of the antifield term.

\smallskip Table~\ref{tab:Kapustin and HT BF fields and antifields} gives the correspondence between the variables of $S_{\mrm{red}}^{\mrm{BV}}$, given in \eqref{eq:reduced Kapustin BV action in vector multiplet variables}, and those of the 4d HT BF classical BV master action. The form degree and ghost number are the same on both sides of each row.

\begin{table}[H]
\centering
\begin{tabular}{@{}cccccc@{}}
\toprule
\multicolumn{2}{c}{Reduced Kapustin theory} & \multicolumn{2}{c}{4d HT BF theory} & & \\
\cmidrule(lr){1-2}\cmidrule(lr){3-4}
Variable & Role & Variable & Role & Form degree & Ghost number \\
\midrule
$\A$ & Field & $\A$ & Field & $1$ & $0$ \\
$\A^\vee$ & Antifield & $\A^\vee$ & Antifield & $3$ & $-1$ \\
\addlinespace
$\chi$ & Field & $\B^\vee$ & Antifield & $2$ & $-1$ \\
$\chi^\vee$ & Antifield & $\B$ & Field & $2$ & $0$ \\
\addlinespace
$\rd z\Lambda_z$ & Field & $\eta$ & Shift ghost & $1$ & $1$ \\
$(\rd z\Lambda_z)^\vee$ & Antifield & $\eta^\vee$ & Antifield & $3$ & $-2$ \\
\addlinespace
$c$ & Gauge ghost & $c$ & Gauge ghost & $0$ & $1$ \\
$c^\vee$ & Antifield & $c^\vee$ & Antifield & $4$ & $-2$ \\
\bottomrule
\end{tabular}
\caption{Correspondence between the fields and antifields of the reduced Kapustin theory and 4d HT BF theory.}
\label{tab:Kapustin and HT BF fields and antifields}
\end{table}

\smallskip The term corresponding to the ordinary gauge transformation for $\B$ comes from $-\chi^\vee\cdot[c,\chi]$ in \eqref{eq:reduced Kapustin BV action in vector multiplet variables}. Use dual coefficient bases for each conjugate pair of form components, with structure constants $f^i{}_{ab}$. Moving the odd coefficient of $\chi=\B^\vee$ past the odd coefficient of $c$ gives
\begin{equation}\label{eq:ordinary gauge term after exchanging the curvature gaugino and its antifield}
-\B_i c^a(\B^\vee)^b f^i{}_{ab}=(\B^\vee)^b c^a f^i{}_{ab}\B_i=-(\B^\vee)^b(\mrm{ad}_c^*\B)_b.
\end{equation}
The last equality uses \eqref{eq:coadjoint Lie-algebra action}, with the coefficients of $c$ placed on the left. Applying $s$ to \eqref{eq:coadjoint shift ghost from the Kapustin gaugino} and using \eqref{eq:Kapustin invariant form intertwines adjoint and coadjoint actions} gives $s\eta=-\mrm{ad}_c^*\eta$. The BRST transformations are
\begin{eqaligned}\label{eq:ordinary gauge and coadjoint shift BRST transformations obtained from Kapustin twist}
s\A&=\mrm{D}_\A c, &\qquad s\B&=-\mrm{ad}_c^*\B+\mrm{D}_\A^*\eta,
\\
sc&=-\frac{1}{2}[c,c], &\qquad s\eta&=-\mrm{ad}_c^*\eta.
\end{eqaligned}
Setting $c=0$ and using a commuting shift parameter $\varrho$ gives $\delta_\varrho\A=0$ and $\delta_\varrho\B=\mrm{D}_\A^*\varrho$. Since $\A$ is fixed under the shift, this integrates to \eqref{eq:finite coadjoint valued gauge shift}. The minus sign in $\delta_\varrho\B_{z\bz}=-\mrm{D}_{\bz}^*\varrho_z$ in \eqref{eq:component coadjoint valued gauge shifts} comes from rewriting $\rd\bz\wedge\rd z$ as $-\rd z\wedge\rd\bz$.

\smallskip In the new coordinates, $S_{\mrm{red}}^{\mrm{BV}}$ takes the form
\begin{eqaligned}\label{eq:reduced classical BV master action of 4d htBF theory}
S_{\mrm{htBF}_4}^{\mrm{BV}}&=S_{\mrm{htBF}_4}[\A,\B]
\\
&\quad+\frac{1}{2\pi}\bigintsss_M\left(\vphantom{\frac{1}{2}}\A^\vee\cdot\mrm{D}_\A c+\B^\vee\cdot\left(\mrm{D}_\A^*\eta-\mrm{ad}_c^*\B\right)-\frac{1}{2}c^\vee\cdot[c,c]-\eta^\vee\cdot\mrm{ad}_c^*\eta\right).
\end{eqaligned}
The exchange \eqref{eq:exchange of the curvature gaugino and its antifield for the BF field} preserves the normalized antibracket \eqref{eq:BV antibracket normalization for the Kapustin vector multiplet}. For the pair $(\eta,\eta^\vee)$, the second line of \eqref{eq:antifield change for the coadjoint shift ghost} gives the same contribution to the BV one-form as the original pair. The BV symplectic form is $\delta\Theta_{\mrm{BV}}$, where $\delta$ is the exterior differential on the space of fields and antifields (see Footnote~\ref{ftn:canonical BV one form and exterior differential on the space of fields}). Thus the equality of the two terms in $\Theta_{\mrm{BV}}$ preserves the symplectic form for this pair. The classical master equation for $S_{\mrm{red}}^{\mrm{BV}}$ thus carries over to $S_{\mrm{htBF}_4}^{\mrm{BV}}$. For $t\in\C^\times$, the map from Kapustin's fields depends on $t$ through the connection \eqref{eq:complex connection of the Kapustin twisted vector multiplet} and the gaugino combinations \eqref{eq:Kapustin topological two form gauginos and holomorphic one form gaugino}. The classical bulk action \eqref{eq:reduced classical BV master action of 4d htBF theory} in the field variables of 4d HT BF theory is independent of $t$.

\smallskip To express $\B$ in the original vector-multiplet variables, let $p_\chi$ denote the antifield conjugate to $\chi$ in the linear gaugino coordinates \eqref{eq:change of gaugino coordinates for the Kapustin BV reduction}, before the translation generated by $\Psi$. The substitutions $\upsilon_j^Q\mapsto\upsilon_j^s$ are independent of $\chi$, so their canonical lifts leave this antifield fixed. Writing $\mcal T=\exp((\Psi,\cdot)_{\mrm{BV}})$ for the transformation in \eqref{eq:canonical transformation removing the BRST exact Kapustin action term}, we pull the BF coordinate back to the original variables by
\begin{equation}\label{eq:BF field in the original Kapustin BV variables}
\B_{\mrm{orig}}=\mcal T^{-1}p_\chi=p_\chi-(\Psi,p_\chi)_{\mrm{BV}}.
\end{equation}
The last equality follows because $(\Psi,p_\chi)_{\mrm{BV}}$ depends only on the fields. In particular, $\Psi_1$ in \eqref{eq:gauge fermion densities of the pure Kapustin vector multiplet} pairs $\lambda_{\bz w}=4\chi_{w\bz}$ with $\cF(-t)_{z\bw}$. The corresponding component of $\B_{\mrm{orig}}$ can therefore be nonzero when the original antifields are set to zero.

\begin{rmk}[Scope of the Reduction of the Classical BV Action]\label{rmk:classical BV reduction and the quantum anomaly of Kapustin twist}
In this appendix, we transformed the reduced classical BV action of the vector-multiplet sector of Kapustin's $\beta''$ twist to the classical BV action of 4d HT BF theory. The calculation uses complexified fields on the fixed principal bundle $P\to M$ with the boundary conditions specified above. Kapustin's quantum $\beta''$ model requires a nonanomalous $\mrm{U}(1)_N$ symmetry \cite[Sec.~2.1, Eq.~(1), and Sec.~3.4]{Kapustin200612}. The condition is $C(G)=C(R)$ on each simple factor, where $C(G)$ and $C(R)$ are the indices of the adjoint and hypermultiplet representations on that factor. For the pure non-Abelian vector multiplet, $C(R)=0$ and $C(G)\ne0$. The anomaly therefore obstructs Kapustin's quantum twist of the pure vector multiplet on a general curved product. The quantization of 4d HT BF theory in its own right is a separate question, which we will not explore in this work. It is the subject of \cite{AbedinMoosavianNiu2027}.\qed 
\end{rmk}

\subsection{Line Operators and \texorpdfstring{$S$}{S}-Duality}\label{sec:line operators and S duality in the Kapustin twist}

In this section, we compare the line defects of \S\ref{sec:gauge invariant line defects} with the Wilson and 't Hooft operators of Kapustin's $\beta''$ twist. We begin with Kapustin's Wilson loop and relate it to the trace obtained by closing one of our lines. We then cut Kapustin's loop to compare the resulting Wilson line with our line defects, including their transformation laws at the endpoints. Finally, we briefly comment on  the magnetic operators, the twist parameter $t$, the line coupling $u$ and the action of $S$-duality in the parent theory.

\paragraph{Comparison with Kapustin's Loop Operators.}\label{par:comparison of 4d htBF line operators with Kapustin Wilson t Hooft loops} Let $\cA_C$ denote the part of Kapustin's BRST-invariant connection along his topological surface $C$, which is our $\Sigma$. The corresponding rescaled connection is the component of $\cA(t)$ along $\Sigma$ in \eqref{eq:complex connection of the Kapustin twisted vector multiplet}. For $t\in\C^\times$, a closed curve $\gamma$ on the topological surface and a point $p$ on the holomorphic surface, Kapustin defines the Wilson loop in a representation $R$ of the compact gauge group by \cite[Sec.~4.2]{Kapustin200612}
\begin{equation}\label{eq:Kapustin closed Wilson loop}
W(R,\gamma,p)=\mrm{Tr}_R\,\mrm{P}\exp\left(\im\bigointsss_{\gamma\times\{p\}}\cA_C\right).
\end{equation}
In our notation, $\gamma$ lies on $\Sigma$ and $p$ lies on $C$. The rescalings \eqref{eq:rescaling of the connection in the Kapustin vector multiplet} and \eqref{eq:rescaling of the Higgs gaugino and auxiliary fields in the Kapustin vector multiplet}, together with \eqref{eq:partial connection obtained from the Kapustin complex connection}, give
\begin{equation}\label{eq:Kapustin Wilson connection restricted to the BF line}
\im\,\iota_p^*\cA_C=\iota_p^*\A=\A_\tau\rd\tau.
\end{equation}

\smallskip When one of our lines closes, the two endpoint fibers of $E^\iota_{\rho,p}$ in \eqref{eq:associated vector bundle for a line defect at a fixed spectral point} are identified with the fiber at the base point. The line operator $\mcal W_u$ in \eqref{eq:line defects W_{u}} is then an endomorphism of this fiber, and its trace gives the loop operator. At $u=0$, the trace uses only $\A_\tau$ in the representation $R(g)=\rho(g,0)$, restricted to the compact real form for comparison with Kapustin. Equation \eqref{eq:Kapustin Wilson connection restricted to the BF line} identifies the connections used in the two Wilson loops. The relation between their sign conventions can be seen by cutting the curve.

\smallskip To compare with the open line defects of \S\ref{sec:gauge invariant line defects}, cut the loop at the base point and treat the two ends of the resulting path as separate endpoints. For a path parametrized by $[a_-,a_+]$, the forward line operator maps $(E^\iota_{\rho,p})_{a_-}$ to $(E^\iota_{\rho,p})_{a_+}$, as in \eqref{eq:parallel transport between endpoint fibers of an open line defect}. In a trivialization, write $\mcal W_0(\tau)$ for the matrix of the forward map from $a_-$ to $\tau$. In the convention of \eqref{eq:line defects W_{u}}, it satisfies
\begin{equation}\label{eq:initial value problem for the opened Kapustin Wilson line}
\frac{\rd\mcal W_0(\tau)}{\rd\tau}=-R_*(\A_\tau)\mcal W_0(\tau),\qquad \mcal W_0(a_-)=\mrm{id}_V.
\end{equation}
Under a gauge transformation $g$, the matrix of the full line operator is multiplied on the left by $R(g(a_+))$ and on the right by $R(g(a_-))^{-1}$, as in \eqref{eq:gauge transformation of line defects W_{u}} at $u=0$.

\smallskip The inverse matrix satisfies $\rd(\mcal W_0^{-1})/\rd\tau=\mcal W_0^{-1}R_*(\A_\tau)$. For the positive-sign exponential in \eqref{eq:Kapustin closed Wilson loop}, choose the ordering in which the factors are written from left to right in increasing order of $\tau$. For example, the product at $\tau_1<\tau_2$ is $R_*(\A_{\tau_1})R_*(\A_{\tau_2})$. Increasing the upper endpoint thus adds a factor on the right, giving the differential equation for $\mcal W_0^{-1}$ with initial value $\mrm{id}_V$. The exponential therefore gives the inverse line operator $\mcal W_0^{-1}$, from the final fiber to the initial fiber. Its gauge transformation is
\begin{equation}\label{eq:endpoint transformation of the inverse Kapustin Wilson line}
\mcal W_0^{-1}\longmapsto R(g(a_-))\,\mcal W_0^{-1}\,R(g(a_+))^{-1}.
\end{equation} 
In this ordering, \eqref{eq:Kapustin closed Wilson loop} gives the trace of $\mcal W_0(a_+)^{-1}$ on the closed curve. This equals the trace of the forward holonomy on the reversed curve in $R$, or on the original curve in the dual representation.

\smallskip The Higgs terms $t\phi_w$ and $-t^{-1}\phi_{\bw}$ in \eqref{eq:complex connection of the Kapustin twisted vector multiplet} are already part of $\A_\tau$ in \eqref{eq:Kapustin Wilson connection restricted to the BF line}. The coefficient $u$ in \eqref{eq:line defects W_{u}} multiplies the coupling to $\B$. Thus, the ordinary Wilson comparison is at $u=0$ for every $t\in\C^\times$. For the infinite lines used in the crossing calculation of \S\ref{sec:classical r matrix from crossing line defects of 4d htBF theory}, the endpoint frames and the limit are those specified below \eqref{eq:boundary conditions for gauge invariant line defects}.

\smallskip We can now ask what happens to the $\B$ coupling when a generalized Wilson line is closed. Write $N_p\coloneqq\g^*\otimes K_{C,p}$ for the additive normal subgroup of $H_p$ in \eqref{eq:semidirect product gauge group at the spectral point of a line defect}. Choose a trivialization along the closed curve with the same frame at both endpoints. Write $g_\tau$ for the $G$-holonomy of $\A_\tau\rd\tau$ from $a_-$ to $\tau$, and set $g_\gamma=g_{a_+}$. The $H_p$-holonomy of the closed line in the convention of \eqref{eq:line defects W_{u}} is $(g_\gamma,\lambda_u)$, where
\begin{equation}\label{eq:coadjoint component of the closed line holonomy}
\lambda_u=-u\,\mrm{Ad}_{g_\gamma}^*\bigintsss_{a_-}^{a_+}\mrm{Ad}_{g_\tau^{-1}}^*\beta_\tau\,\rd\tau,
\end{equation}
where $\beta_\tau$ is the contraction of $\B$ defined in \eqref{eq:coadjoint components restricted to a line at a fixed spectral point}. To see this, factor $(g_\tau,0)$ out on the left of the $H_p$-holonomy from $a_-$ to $\tau$. The remaining generator is obtained by conjugating $(0,-u\beta_\tau)$ by $(g_\tau^{-1},0)$. By \eqref{eq:semidirect composition of finite gauge transformations}, its additive component is $-u\mrm{Ad}_{g_\tau^{-1}}^*\beta_\tau$. Integrating in $N_p$ and multiplying on the left by $(g_\gamma,0)$ gives \eqref{eq:coadjoint component of the closed line holonomy}. For connected $G$ with semisimple Lie algebra $\g$ and finite-dimensional holomorphic $\rho$, the matrices $\rho(g_\gamma,\lambda_u)$ and $\rho(g_\gamma,0)$ are block upper triangular with the same diagonal blocks in a suitable basis, as we show momentarily. Taking the trace gives
\begin{equation}\label{eq:trace of a closed generalized Wilson line factors through G}
\mrm{Tr}_V\mcal W_u=\mrm{Tr}_V\rho(g_\gamma,\lambda_u)=\mrm{Tr}_V\rho(g_\gamma,0)=\mrm{Tr}_V\mcal W_0.
\end{equation}
The trace of a closed line is thus independent of $u$. In an irreducible representation, the open line is also independent of $u$ because $N_p$ acts trivially. For a reducible example, take $V=N_p\oplus\C$ and set
\begin{equation}\label{eq:reducible line representation detecting the coadjoint holonomy}
\rho(g,\lambda)=\begin{pmatrix}\mrm{Ad}_g^*&\lambda\\0&1\end{pmatrix}.
\end{equation}
In fixed endpoint frames, the upper-right block of the open-line operator records the component of the holonomy valued in the coadjoint bundle and can depend on $u$.

\smallskip To prove the claim about the diagonal blocks, we first show that $N_p$ acts trivially in every finite-dimensional irreducible holomorphic representation of $H_p$. Put
\begin{equation}\label{eq:definition of D(lambda)}
    \mscr{D}(\lambda)\coloneqq\rho_*(0,\lambda).
\end{equation}
The commuting operators $\mscr{D}(\lambda)$ can all be put in upper triangular form in one basis. For $j=1,\ldots,\dim V$, let $\ell_j(\lambda)$ be the $j$th diagonal entry of $\mscr{D}(\lambda)$ in this basis. Since $\mscr{D}$ depends linearly on $\lambda$, each $\ell_j$ is a linear map from $N_p$ to $\C$. These maps are determined up to permutation by
\begin{equation*}
\det\bigl(x\,\mrm{id}_V-\mscr{D}(\lambda)\bigr)=\prod_{j=1}^{\dim V}\bigl(x-\ell_j(\lambda)\bigr).
\end{equation*}
Conjugation gives
\begin{equation*}
\mscr{D}(\mrm{Ad}_g^*\lambda)=\rho(g,0)\mscr{D}(\lambda)\rho(g,0)^{-1}.
\end{equation*}
The characteristic polynomial therefore has the same factors upon replacing $\lambda$ by $\mrm{Ad}_g^*\lambda$. Thus, $\ell_j\circ\mrm{Ad}_g^*$ belongs to the finite set $\{\ell_1,\ldots,\ell_{\dim V}\}$. As $g$ varies continuously in the connected group $G$, this map stays equal to $\ell_j$. The space of invariant linear forms is
\begin{equation*}
(N_p^*)^G=\mfk z(\g)\otimes K_{C,p}^*=0,
\end{equation*}
since $\g$ is semisimple and hence $\mfk z(\g)=0$. As such, all $\mscr{D}(\lambda)$ are strictly upper triangular. Their common kernel contains the first basis vector. This kernel is $G$-invariant by the conjugation formula above, and $N_p$ acts trivially on it because $\rho(1,\lambda)=\exp \mscr{D}(\lambda)$. In an irreducible representation, the kernel is therefore the whole space. 

\smallskip To see how this gives the diagonal blocks for a general representation on $V$, choose a chain of nested $H_p$-invariant subspaces of maximal length,
\begin{equation*}
0=V_0\subsetneq V_1\subsetneq\cdots\subsetneq V_m=V.
\end{equation*}
Each quotient $V_j/V_{j-1}$ is irreducible, since an invariant subspace in that quotient would give another subspace between $V_{j-1}$ and $V_j$. Begin with a basis of $V_1$ and extend it successively to bases of $V_2,\ldots,V_m$. In the resulting basis of $V$, the matrices of $\rho$ are block upper triangular by the argument just presented and their $j$th diagonal block is the matrix of the action on $V_j/V_{j-1}$. Since $N_p$ acts trivially on these quotients, $\rho(g,\lambda)=\rho(1,\lambda)\rho(g,0)$ and $\rho(g,0)$ have the same diagonal blocks.

\paragraph{Magnetic Operators.}\label{par:magnetic loop operators in the Kapustin comparison} Kapustin defines an 't Hooft loop by imposing a monopole singularity transverse to $\gamma\times\{p\}$. A coweight $\mu$ of $G$, modulo the Weyl group, specifies the magnetic charge, and BRST invariance fixes the accompanying singularity of the Higgs field \cite[Sec. 4.2]{Kapustin200612}. A mixed Wilson--'t Hooft line also carries an electric label, an irreducible representation of the centralizer of the image of $\mu:\mrm{U}(1)\to G$ in the gauge group \cite[Sec.~4.3]{Kapustin200501}. A comparison with these operators in 4d HT BF theory would require carrying the singular field conditions and the boundary terms on a tube around the curve through the BV reduction.

\paragraph{The Parent Symmetries and the Twist Parameter.}\label{par:parent symmetries and twist parameter in the Kapustin comparison} The group $\mrm{U}(1)_N$ is the R-symmetry used to twist along our $\Sigma$. Its charges on $\phi_w$ and $\phi_{\bw}$ are $+2$ and $-2$. The Cartan subgroup $\mrm{U}(1)_R\subset\mrm{SU}(2)_R$ enters the twist along our $C$. On the original vector-multiplet fields its weights give the ghost-number assignments of the twisted fields. The reduced BV grading, including the antifields, is recorded in Table~\ref{tab:Kapustin and HT BF fields and antifields}. The baryon symmetry $\mrm{U}(1)_B$ acts on the two hypermultiplet scalars by opposite phases and modifies the twist along $C$ in the $\beta''$ model. It acts trivially on the vector multiplet and hence on the variables of the classical reduction \cite[Secs.~2.1-2.4]{Kapustin200612}.

\smallskip Let $r\in\mrm{U}(1)_N$ act on the parent fields and simultaneously replace $t$ by $r^{-2}t$. This leaves both Higgs terms $t\phi_w$ and $t^{-1}\phi_{\bw}$ fixed. \eqref{eq:Kapustin topological two form gauginos and holomorphic one form gaugino} and \eqref{eq:Kapustin gauginos combined into the partial curvature BRST partner} give
\begin{equation}\label{eq:Kapustin phase rotation and the variables of the classical reduction}
(\A,\chi,\rd z\Lambda_z)\longmapsto(\A,r\chi,r^{-1}\rd z\Lambda_z).
\end{equation}
Under this rotation, $\F_\A$ is fixed and $\chi$ is multiplied by $r$. The equation $Q_t\chi=\F_\A$ therefore shows that the rotation changes the normalization of the BRST differential as it changes $t$. In the reduced coordinates, the dual transformation sends $\B$ to $r^{-1}\B$, and \eqref{eq:coadjoint shift ghost from the Kapustin gaugino} sends $\eta$ to $r^{-1}\eta$. The classical BF action consequently scales by $r^{-1}$, while the antifield terms in \eqref{eq:reduced classical BV master action of 4d htBF theory} are invariant under the dual action on the antifields.

\smallskip Put $t'=r^{-2}t$. The $\mrm{U}(1)_N$ rotation multiplies the two scalar supercharges by $r$ and $r^{-1}$, respectively, and therefore takes $Q_t$ to $rQ_{t'}$. To cancel the overall factor $r$, we multiply each vector-multiplet field of ghost number $k$ by $r^k$. This rescales a variation of the field by $r^k$, while the expression for its BRST variation has ghost number $k+1$ and scales by $r^{k+1}$. The relative factor $r^{-1}$ restores the chosen normalization of $Q_{t'}$. Thus, for a vector-multiplet field $\Phi$ of $\mrm{U}(1)_N$ charge $n$ and ghost number $k$ in Kapustin's assignment, the combined transformation is
\begin{equation}\label{eq:compensated phase rotation of the Kapustin BV variables}
\Phi'=r^{n+k}\Phi,\qquad (\Phi')^\vee=r^{-n-k}\Phi^\vee,\qquad c'=c,\qquad (c')^\vee=c^\vee.
\end{equation}
The inverse factor on the antifield preserves the BV antibracket. Using $t'$ in the primed definitions, \eqref{eq:Kapustin phase rotation and the variables of the classical reduction} gives
\begin{equation}\label{eq:reduced Kapustin variables under the compensated phase rotation}
\A'=\A,\qquad \chi'=r^{-1}(r\chi)=\chi,\qquad \rd z\Lambda'_z=r(r^{-1}\rd z\Lambda_z)=\rd z\Lambda_z.
\end{equation}
In particular, $Q_{t'}\chi'=\F_{\A'}=\F_\A=Q_t\chi$. The BF fields therefore satisfy $\B'=\B$ and $\eta'=\eta$. For every $t\in\C^\times$, the reduction gives the master action \eqref{eq:reduced classical BV master action of 4d htBF theory} in the corresponding BF-theory field variables.

\paragraph{\texorpdfstring{$S$}{S}-Duality in the Parent Theory.}\label{par:S duality and the twist parameter in the Kapustin model} Kapustin considers the effect of $S$-duality on the two scalar supercharges in the parent quantum theory. If they transform as $Q_\ell\mapsto e^{\im\alpha}Q_\ell$ and $Q_r\mapsto e^{-\im\alpha}Q_r$, the ratio of their coefficients transforms as
\begin{equation}\label{eq:duality phase of the Kapustin twist parameter}
t\longmapsto e^{-2\im\alpha}t.
\end{equation}
In the anomaly-free $\beta''$ model, a $\mrm{U}(1)_N$ rotation compensates this phase, so a duality compatible with the twist can be compared at the original value of $t$ \cite[Sec.~2.4]{Kapustin200612}. Its action on gauge couplings and operator charges depends on the matter content. In the example of $\mrm{SU}(2)$ with four massless fundamental hypermultiplets, a subgroup $\Gamma(2)$ is identified that preserves the baryon current used in the twist. Kapustin's proposed Seiberg--Witten duality sends Wilson operators to mixed Wilson--'t Hooft operators under the generator $ST^2S$ \cite[Sec.~6.2]{Kapustin200612}.

\smallskip These duality statements concern the parent quantum theory. The classical reduction here uses only the vector-multiplet sector, whose $\mrm{U}(1)_N$ anomaly is discussed in Remark~\ref{rmk:classical BV reduction and the quantum anomaly of Kapustin twist}. For every $t\in\C^\times$, opening Kapustin's Wilson loop on the given oriented path gives $\mcal W_0^{-1}$ with the ordering above. Reversing the path gives the line operator $\mcal W_0$ in \eqref{eq:line defects W_{u}}. For $u\ne 0$, the coupling to the coadjoint-valued variable is to the field $\B_{\mrm{orig}}$ in \eqref{eq:BF field in the original Kapustin BV variables} when written in the original vector-multiplet variables. In Kapustin's example above, the proposed duality sends a nontrivial Wilson loop to a Wilson--'t Hooft loop with nonzero magnetic charge, defined by the singular boundary condition of \hyperref[par:magnetic loop operators in the Kapustin comparison]{Magnetic Operators}.  \eqref{eq:trace of a closed generalized Wilson line factors through G} reduces the classical comparison for the closed trace of $\mcal W_u$ to this ordinary Wilson case. For an open line with $u \ne0$, the next question is how to construct the generalized line with the classical coupling \eqref{eq:BF field in the original Kapustin BV variables} in the anomaly-free parent quantum theory. This would allow one to ask which singular field conditions and endpoint data describe its $S$-dual, and how those data depend on $u$.

\section{Sufficient Conditions for Removing \texorpdfstring{$\B^{\mrm{cl}}$}{}}
\label{sec:sufficient conditions for removing B^cl}
In this appendix, we determine when a smooth classical background on $\Sigma=\mbb R^2$ admits a coadjoint shift that sends $\B^{\mrm{cl}}$ to zero while keeping $\A^{\mrm{cl}}$ fixed. We first prove that a global smooth parameter satisfying \eqref{eq:equation for removing the full coadjoint background of 4d htBF theory} exists if and only if \eqref{eq:Dolbeault equation for the reference curve component of the full coadjoint background} has a global smooth solution, and we construct the parameter explicitly. We then prove that compact support of $\B^{\mrm{cl}}$ in the $\Sigma$ directions guarantees the existence of such a parameter with compact support in those directions. Finally, we explain the consequence of the established gauge invariance for perturbative expansions about these backgrounds.

\paragraph{Removing the Coadjoint-Valued Background on $\mbb R^2$.}\label{par:explicit coadjoint background removal on R2 in full 4d htBF theory} We prove the solvability criterion \eqref{eq:Dolbeault equation for the reference curve component of the full coadjoint background} and construct the parameter in \eqref{eq:equation for removing the full coadjoint background of 4d htBF theory}. The isomorphisms \eqref{eq:associated bundle identification by flat surface transport}, with reference point $0\in\mbb R^2$, identify the adjoint bundles with $E\coloneqq\g_{P_0}$ and the coadjoint bundles with $E^*$. By \eqref{eq:Dolbeault intertwining by surface parallel transport in full 4d htBF theory} and \eqref{eq:ordinary surface derivatives under parallel identification in full 4d htBF theory}, the coadjoint differential is represented by $\rd_\Sigma+\bar\partial_{E^*}$, with $\bar\partial_{E^*}$ independent of $\sigma$. The coefficients of $\B^{\mrm{cl}}$ determine the following smooth families of forms on $C$:
\begin{equation}\label{eq:curve valued components of the full coadjoint background in parallel identification}
\beta_\mu(\sigma)\coloneqq\B_{\mu z}^{\mrm{cl}}(\sigma,z,\bz)\rd z,\qquad \beta_C(\sigma)\coloneqq\B_{z\bz}^{\mrm{cl}}(\sigma,z,\bz)\rd z\wedge\rd\bz,\qquad \mu\in\{x,y\}.
\end{equation}
Thus, $\beta_\mu(\sigma)\in\Omega^{(1,0)}(C,E^*)$, $\beta_C(\sigma)\in\Omega^{(1,1)}(C,E^*)$, and
\begin{equation}\label{eq:decomposition of the full coadjoint background into surface and curve components}
\B^{\mrm{cl}}=\rd x\wedge\beta_x+\rd y\wedge\beta_y+\beta_C.
\end{equation}
Our exterior-product convention gives
\begin{equation}\label{eq:Dolbeault sign on coadjoint valued holomorphic one forms in background reduction}
\bar\partial_{E^*}(\eta_z\rd z)=(\mrm{D}_{\bz}^*\eta_z)\rd\bz\wedge\rd z=-(\mrm{D}_{\bz}^*\eta_z)\rd z\wedge\rd\bz.
\end{equation}
Consequently, the equations of motion \eqref{eq:classical equations of motion of 4d htbf theory} involving the $\B$ field become
\begin{equation}\label{eq:coadjoint background closedness in the parallel identification on R2}
\partial_x\beta_y-\partial_y\beta_x=0,\qquad \partial_\mu\beta_C=\bar\partial_{E^*}\beta_\mu,\qquad \mu\in\{x,y\}.
\end{equation}

If a parameter that can remove $\B^{\mrm{cl}}$ exists, restriction of $\bar\partial_{E^*}\varrho_0=-\beta_C$ to $\sigma=0$ gives \eqref{eq:Dolbeault equation for the reference curve component of the full coadjoint background} with $u=-\varrho_0(0)$. This proves necessity. 

\smallskip Conversely, a global smooth form $u\in\Omega^{(1,0)}(C,E^*)$ satisfying $\bar\partial_{E^*}u=\beta_C(0)$ gives the required parameter by the following construction. For $\sigma=(x,y)$, the family $f$ is defined by
\begin{equation}\label{eq:radial primitive of the surface part of the full coadjoint background on R2}
f(\sigma)\coloneqq\bigintsss_0^1\left(x\beta_x(t\sigma)+y\beta_y(t\sigma)\right)\rd t.
\end{equation}
This is a smooth family of $E^*$-valued $(1,0)$-forms, and $f(0)=0$. Differentiation under the integral, followed by the identity $\partial_\mu\beta_\nu=\partial_\nu\beta_\mu$ from \eqref{eq:coadjoint background closedness in the parallel identification on R2}, gives
\begin{equation}\label{eq:surface derivative of the radial primitive of the full coadjoint background}
\partial_\mu f(\sigma)=\bigintsss_0^1\left(\beta_\mu(t\sigma)+t\sum_{\nu=x,y}\sigma^\nu\partial_\nu\beta_\mu(t\sigma)\right)\rd t=\beta_\mu(\sigma).
\end{equation}
The last equality follows because the integrand is $\frac{\rd}{\rd t}\left(t\beta_\mu(t\sigma)\right)$.

\smallskip The Dolbeault operator is independent of $\sigma$, so it commutes with $\partial_\mu$. Using \eqref{eq:coadjoint background closedness in the parallel identification on R2} and \eqref{eq:surface derivative of the radial primitive of the full coadjoint background}, we obtain
\begin{equation}\label{eq:surface derivative of the remaining curve component in full coadjoint background reduction}
\partial_\mu\left(\beta_C-\bar\partial_{E^*}f\right)=\bar\partial_{E^*}\beta_\mu-\bar\partial_{E^*}\partial_\mu f=0.
\end{equation}
The expression in parentheses is therefore independent of $\sigma$. Evaluating it at $0$, where $f(0)=0$, gives
\begin{equation}\label{eq:constant curve component after removing the surface coadjoint background}
\beta_C(\sigma)-\bar\partial_{E^*}f(\sigma)=\beta_C(0).
\end{equation}
The required parameter is
\begin{equation}\label{eq:explicit shift removing the full coadjoint background on R2}
\varrho_0(\sigma)\coloneqq-f(\sigma)-u.
\end{equation}
The preceding identities verify both required derivatives:
\begin{equation}\label{eq:verification of the explicit shift removing the full coadjoint background on R2}
\partial_\mu\varrho_0=-\beta_\mu,\qquad \bar\partial_{E^*}\varrho_0=-\bar\partial_{E^*}f-\beta_C(0)=-\beta_C(\sigma).
\end{equation}
Together with \eqref{eq:decomposition of the full coadjoint background into surface and curve components}, these equations prove $\mrm{D}_{\A^{\mrm{cl}}}^*\varrho_0=-\B^{\mrm{cl}}$. Every other smooth solution differs from this one by a form $w\in H^0(C,K_C\otimes E^*)$ independent of $\sigma$: the difference has vanishing derivatives along $\Sigma$ and vanishing Dolbeault derivative.

\paragraph{The Case of Compactly-Supported $\B^{\mrm{cl}}$.}\label{par:the case of compactly-supported Bcl} Finally, when $\B^{\mrm{cl}}$ vanishes outside $U_c\times C$ for a compact subset $U_c\subset\mbb R^2$, the parameter of the coadjoint shift can also have compact support in the $\Sigma$ directions. A closed disk $D_{U_c}$ whose interior contains $U_c$ has connected complement $\mbb R^2\setminus D_{U_c}$. On this complement, $\beta_x=\beta_y=\beta_C=0$. Equation \eqref{eq:surface derivative of the radial primitive of the full coadjoint background} therefore gives $\partial_xf=\partial_yf=0$ there. Thus $f(\sigma)$ is the same smooth $E^*$-valued $(1,0)$-form on $C$ for every $\sigma\in\mbb R^2\setminus D_{U_c}$. We denote this form by $f_{\mrm{ext}}$. In particular, $f-f_{\mrm{ext}}$ vanishes outside $D_{U_c}$. \eqref{eq:coadjoint background closedness in the parallel identification on R2} and \eqref{eq:surface derivative of the radial primitive of the full coadjoint background}, together with the independence of $\bar\partial_{E^*}$ from $\sigma$, give
\begin{equation}\label{eq:surface derivative of curve expression for compactly supported coadjoint background shift}
\partial_\mu\left(\beta_C-\bar\partial_{E^*}\left(f-f_{\mrm{ext}}\right)\right)=\bar\partial_{E^*}\beta_\mu-\bar\partial_{E^*}\partial_\mu f=0,\qquad \mu\in\{x,y\}.
\end{equation}
The expression in parentheses is therefore independent of $\sigma$ on $\mbb R^2$. Outside $D_{U_c}$, both $\beta_C$ and $f-f_{\mrm{ext}}$ vanish, so this expression is zero there and hence everywhere. Consequently,
\begin{equation}\label{eq:curve derivative of compactly supported primitive for full coadjoint background}
\bar\partial_{E^*}\left(f-f_{\mrm{ext}}\right)=\beta_C.
\end{equation}
Together with $\partial_\mu(f-f_{\mrm{ext}})=\beta_\mu$, this shows that the parameter
\begin{equation}\label{eq:compactly supported parameter removing the full coadjoint background on R2}
\varrho_{0,c}\coloneqq-f+f_{\mrm{ext}},\qquad \mrm{D}_{\A^{\mrm{cl}}}^*\varrho_{0,c}=-\B^{\mrm{cl}},\qquad \mrm{supp}\,\varrho_{0,c}\subset D_{U_c}\times C
\end{equation}
sends $\B^{\mrm{cl}}$ to zero under the coadjoint shift while leaving $\A^{\mrm{cl}}$ fixed. This construction requires no assumption that $H^0(C,E)$ vanishes.

\paragraph{Physical Equivalence of Perturbative Expansions.}\label{par:physical equivalence of perturbative expansions about coadjoint shifted backgrounds} On $\Sigma=\mbb R^2$, we have proved that a global smooth parameter satisfying $\mrm{D}_{\A^{\mrm{cl}}}^*\varrho_0=-\B^{\mrm{cl}}$ exists precisely when \eqref{eq:Dolbeault equation for the reference curve component of the full coadjoint background} has a global smooth solution. If $\B^{\mrm{cl}}$ has compact support in the $\Sigma$ directions, \eqref{eq:compactly supported parameter removing the full coadjoint background on R2} supplies such a parameter with compact support in those directions.

\smallskip Over a simply connected region $U\subset\Sigma$, the integral in \eqref{eq:radial primitive of the surface part of the full coadjoint background on R2} is replaced by integration of $\beta_x\rd x+\beta_y\rd y$ along a path in $U$ from a reference point $\sigma_0$ to $\sigma$. Equation \eqref{eq:coadjoint background closedness in the parallel identification on R2} and Stokes' theorem imply that the integral is unchanged under a homotopy with fixed endpoints. Simple connectivity therefore makes it independent of the path. The remaining calculation applies with $0$ replaced by $\sigma_0$, giving the corresponding criterion $\bar\partial_{E^*}u=\iota_{\sigma_0}^*\B^{\mrm{cl}}$.

\smallskip Whenever the constructed shift and its inverse preserve the prescribed support and boundary conditions on the full fields, and the boundary integrals in \eqref{eq:boundary term under coadjoint valued gauge shifts} vanish for all allowed off-shell fluctuations, the action is invariant by \eqref{eq:coadjoint shift invariance of full classical 4d htBF action}. The same change of fields consequently identifies the classical actions expanded about $(\A^{\mrm{cl}},\B^{\mrm{cl}})$ and $(\A^{\mrm{cl}},0)$. We may therefore use the latter background for the  perturbative expansion under these conditions. In a perturbative quantization preserving this gauge invariance, the two choices give equivalent physical observables, with the observables and gauge fixing transformed together with the fields.

\section{Details of Derivations}
\label{sec:details of derivations}

In this appendix, we provide the details of derivations of various results in the main body of the work.

\subsection{Invariance of the Classical Action Under Classical Symmetries}
\label{sec:invariance of the classical action under classical symmetries}

We establish the invariance of classical actions under various symmetries discussed in \S\ref{sec:field content, the classical action, and gauge transformations}.

\paragraph{Ordinary Gauge Invariance.}\label{par:derivation of ordinary gauge invariance} Work in a local trivialization and use a faithful matrix representation of $G$. For a form $u$ valued in this representation, write $\nabla_\A u\coloneqq\rd_{\mrm{HT}}u+\A\wedge u$. Differentiating $g^{-1}g=1$ gives $g(\rd_{\mrm{HT}}g^{-1})g=-\rd_{\mrm{HT}}g$. Substituting \eqref{eq:gauge transformations of A and B}, we therefore find
\begin{eqaligned}\label{eq:ordinary gauge conjugation of partial connection on representation valued forms}
\nabla_{\A^g}(gu)&=(\rd_{\mrm{HT}}g)\wedge u+g\rd_{\mrm{HT}}u+g\A\wedge u+g(\rd_{\mrm{HT}}g^{-1})g\wedge u=g\nabla_\A u.
\end{eqaligned}
Squaring $\nabla_\A$ gives multiplication by $\rd_{\mrm{HT}}\A+\A\wedge\A=\F_\A$, since $\rd_{\mrm{HT}}^2=0$ and the two terms involving $\A\wedge\rd_{\mrm{HT}}u$ cancel. Applying \eqref{eq:ordinary gauge conjugation of partial connection on representation valued forms} twice gives $\F_{\A^g}g=g\F_{\A}$, which is \eqref{eq:gauge transformation of partial curvature of 4d htBF theory}. The coadjoint action in \eqref{eq:coadjoint Lie-group action} now gives the pointwise identity
\begin{equation}\label{eq:ordinary gauge invariance of the local full htBF Lagrangian}
\langle\B^g,\F_{\A^g}\rangle=\left\langle\mrm{Ad}_g^*\B,\mrm{Ad}_g\F_{\A}\right\rangle=\langle\B,\F_{\A}\rangle.
\end{equation}
This proves \eqref{eq:gauge invariance of classical 4d htBF action} for every ordinary transformation that preserves the field domain.

\paragraph{Coadjoint-Valued Shift Invariance.}\label{par:derivation of coadjoint shift invariance} We first need to establish the Bianchi identity. In the faithful representation, $\nabla_\A$ commutes with $\nabla_\A^2$ by associativity, and $\nabla_\A^2$ acts by multiplication by the two-form $\F_\A$. For any representation-valued test form $u$, the graded Leibniz rule gives
\begin{equation}\label{eq:partial Bianchi identity from the connection commutator in full 4d htBF theory}
[\nabla_\A,\nabla_\A^2]u=\left(\rd_{\mrm{HT}}\F_\A+[\A\wedge\F_\A]\right)\wedge u=0.
\end{equation}
In this commutator, the curvature has degree two, so the sign between the differential compositions is minus. Faithfulness yields $\mrm{D}_\A\F_\A=0$ without imposing any field equation.

\smallskip The finite shift \eqref{eq:finite coadjoint valued gauge shift} adds $\langle\mrm{D}_\A^*\varrho,\F_\A\rangle$ to the Lagrangian. In \eqref{eq:compatibility of adjoint and coadjoint differentials} take $\alpha=\varrho$ and $\beta=\F_\A$. By the Bianchi identity the second term on the right vanishes. By \eqref{eq:compatibility of adjoint and coadjoint differentials}, the total form degree of $\varrho$ is one, so the Bianchi identity gives
\begin{equation}\label{eq:pairing identity for the coadjoint shift of the full htBF action}
\rd_{\mrm{HT}}\langle\varrho,\F_\A\rangle=\langle\mrm{D}_\A^*\varrho,\F_\A\rangle-\langle\varrho,\mrm{D}_\A\F_\A\rangle=\langle\mrm{D}_\A^*\varrho,\F_\A\rangle.
\end{equation}

\smallskip To apply Stokes' theorem, let $\rd_M$ denote the ordinary exterior derivative on scalar forms on $M$. On the product,
\begin{equation}\label{eq:comparison of ordinary and partial exterior differentials for coadjoint shift invariance}
\rd_M=\rd_\Sigma+\bar\partial_C+\partial_C=\rd_{\mrm{HT}}+\partial_C.
\end{equation}
Noting that $\langle\varrho,\F_\A\rangle$ has a $\rd z$ leg, we have $\partial_C\langle\varrho,\F_\A\rangle=0$. Hence,
\begin{equation}\label{eq:boundary term under coadjoint valued gauge shifts}
\langle\mrm{D}_\A^*\varrho,\F_\A\rangle=\rd_{\mrm{HT}}\langle\varrho,\F_\A\rangle=\rd_M\langle\varrho,\F_\A\rangle.
\end{equation}
Write $\Delta_\varrho S_{\mrm{htBF}_4}\coloneqq S_{\mrm{htBF}_4}[\A,\B+\mrm{D}_\A^*\varrho]-S_{\mrm{htBF}_4}[\A,\B]$. By \eqref{eq:classical action of 4d htBF theory} and \eqref{eq:boundary term under coadjoint valued gauge shifts},
\begin{equation}\label{eq:change in the full classical htBF action under a coadjoint shift}
\Delta_\varrho S_{\mrm{htBF}_4}=\frac{\kappa_{\mrm{BF}}}{2\pi}\bigintsss_M\langle\mrm{D}_\A^*\varrho,\F_\A\rangle=\frac{\kappa_{\mrm{BF}}}{2\pi}\bigintsss_M\rd_M\langle\varrho,\F_\A\rangle=\frac{\kappa_{\mrm{BF}}}{2\pi}\bigintsss_{\partial M}\iota^*\langle\varrho,\F_\A\rangle.
\end{equation}
where $\iota:\partial M\hookrightarrow M$ denotes the boundary inclusion. This holds for compact support of $\varrho$ in the interior, or under boundary conditions that make the limiting boundary integral vanish. This proves \eqref{eq:coadjoint shift invariance of full classical 4d htBF action} off-shell.

\paragraph{Antiholomorphic Connection Shifts and Their Classification.}\label{par:derivation of antiholomorphic connection shift classification} Consider \eqref{eq:q shift transformation of 4d htBF theory}, keeping the parameter $q$ fixed as the fields vary. In the difference of curvatures at $\A$ and $\A+q$, $\bar\partial_Cq$, $[\A_{\bz}\rd\bz\wedge q]$ and $[q\wedge q]$ vanish because each has two antiholomorphic legs on $C$. Thus, the finite curvature change is
\begin{equation}\label{eq:curvature change under finite antiholomorphic connection shifts}
\F_{\A+q}-\F_\A=\rd_\Sigma q+[\A_\Sigma\wedge q]=\mrm{D}_{\Sigma,\A}q.
\end{equation}
In particular, the $\F_{xy}$ component is unchanged. The two mixed components change by
\begin{equation}\label{eq:variation of mixed curvature under q shift of 4d htBF theory}
(\F_{\A+q}-\F_\A)_{\mu\bz}=\partial_\mu q_{\bz}+[\A_\mu,q_{\bz}],\qquad \mu\in\{x,y\}.
\end{equation}
Consequently the term containing $\B_{z\bz}$ in \eqref{eq:action of 4d HT BF theory in component form} is unchanged, and the whole action difference is
\begin{equation}\label{eq:full classical htBF action difference under an antiholomorphic connection shift}
S_{\mrm{htBF}_4}[\A+q,\B]-S_{\mrm{htBF}_4}[\A,\B]=\frac{\kappa_{\mrm{BF}}}{2\pi}\bigintsss_M\left\langle\B,\mrm{D}_{\Sigma,\A}q\right\rangle.
\end{equation}
At fixed $\A$ this expression vanishes for all $\B$ precisely when
\begin{equation}\label{eq:covariant constancy condition for q shift of 4d htBF theory}
\mrm{D}_{\Sigma,\A}q=0.
\end{equation}
For necessity, one can vary $\B_{xz}$ and $\B_{yz}$ independently with compact support in a product chart on $\Sigma\times C$: their pairings with the two mixed components in \eqref{eq:variation of mixed curvature under q shift of 4d htBF theory} are nondegenerate. Sufficiency follows pointwise from \eqref{eq:curvature change under finite antiholomorphic connection shifts}.

\smallskip For a symmetry of the action, \eqref{eq:covariant constancy condition for q shift of 4d htBF theory} must hold for every admissible $\A$. Replace $\A_\Sigma$ by $\A_\Sigma+\eta$ with an arbitrary smooth compactly supported adjoint-valued one-form $\eta$ on $\Sigma$, and subtract the two expressions for $\mrm{D}_\Sigma$ in \eqref{eq:covariant constancy condition for q shift of 4d htBF theory}. In local components,
\begin{equation}\label{eq:centrality condition for q shift of 4d htBF theory}
[\eta_\mu,q_{\bz}]=0,\qquad \mu\in\{x,y\},
\end{equation}
for arbitrary values of $\eta_\mu$ at any interior point. Hence, $q$ is central. Because $G$ is connected, its adjoint action is trivial on $\mfk z(\g)$: it is trivial on exponentials, which generate $G$. Thus the bundle associated to this subrepresentation is the vector bundle associated with $\mfk z(\g)$, instead of $\g$. The covariant constancy condition \eqref{eq:covariant constancy condition for q shift of 4d htBF theory} now reduces to $\rd_\Sigma q=0$ in this canonical central subbundle. For connected $\Sigma$, $q$ is therefore the pullback of a $\mfk z(\g)$-valued $(0,1)$-form on $C$. Conversely, such a pullback has $\mrm{D}_{\Sigma,\A}q=0$ for every $\A$ and is a finite symmetry whenever the shift preserves the field domain.

\subsection{Derivation of the Algebra of Gauge Transformations}\label{sec:derivation of algebra of gauge transformations} Set $\theta_g\coloneqq(\rd_{\mrm{HT}}g)g^{-1}$, so that $\A^g=g\A g^{-1}-\theta_g$. Differentiating $g^{-1}g=1$ gives $\rd_{\mrm{HT}}g^{-1}=-g^{-1}\theta_g$. For $X\in\g$ constant in the chosen trivialization,
\begin{equation}\label{eq:derivative of the conjugated adjoint test section in full 4d htBF theory}
\rd_{\mrm{HT}}\left(g^{-1}Xg\right)=-g^{-1}\theta_g Xg+g^{-1}X\theta_g g=-g^{-1}[\theta_g,X]g.
\end{equation}
Differentiating the coadjoint pairing with $\xi\in\g^*$ also constant gives
\begin{equation}\label{eq:derivative of the coadjoint gauge action in full 4d htBF theory}
\langle\left(\rd_{\mrm{HT}}\mrm{Ad}_g^*\right)\xi,X\rangle=-\langle\mrm{Ad}_g^*\xi,[\theta_g,X]\rangle=\langle\mrm{ad}_{\theta_g}^*\left(\mrm{Ad}_g^*\xi\right),X\rangle.
\end{equation}
Thus $\rd_{\mrm{HT}}\mrm{Ad}_g^*=\mrm{ad}_{\theta_g}^*\mrm{Ad}_g^*$. For the homogeneous term, $g^{-1}[g\A g^{-1},X]g=[\A,g^{-1}Xg]$ gives $\mrm{ad}_{g\A g^{-1}}^*\mrm{Ad}_g^*=\mrm{Ad}_g^*\mrm{ad}_\A^*$. Hence, for any coadjoint-valued form $\alpha$,
\begin{equation}\label{eq:ordinary gauge covariance of the coadjoint differential}
\mrm{D}_{\A^g}^*\left(\mrm{Ad}_g^*\alpha\right)-\mrm{Ad}_g^*\mrm{D}_\A^*\alpha=\left(\rd_{\mrm{HT}}\mrm{Ad}_g^*-\mrm{ad}_{\theta_g}^*\mrm{Ad}_g^*\right)\wedge\alpha=0.
\end{equation}

\smallskip To compose the transformations, apply $(g',\varrho')$ first and $(g,\varrho)$ second. The product rule for $(gg')^{-1}=(g')^{-1}g^{-1}$ gives
\begin{equation}\label{eq:composition of finite ordinary gauge transformations on A in full 4d htBF theory}
(\A^{g'})^g=(gg')\A(gg')^{-1}+gg'\left(\rd_{\mrm{HT}}(g')^{-1}\right)g^{-1}+g\rd_{\mrm{HT}}g^{-1}=\A^{gg'}.
\end{equation}
Each shift is evaluated at the connection produced by its ordinary gauge transformation. Thus the resulting coadjoint-valued field is
\begin{eqaligned}\label{eq:successive finite ordinary gauge transformations and coadjoint shifts on B}
\B'&=\mrm{Ad}_g^*\left(\mrm{Ad}_{g'}^*\B+\mrm{D}_{\A^{g'}}^*\varrho'\right)+\mrm{D}_{\A^{gg'}}^*\varrho,
\\
&=\mrm{Ad}_{gg'}^*\B+\mrm{D}_{\A^{gg'}}^*\left(\varrho+\mrm{Ad}_g^*\varrho'\right).
\end{eqaligned}
The second line uses $\mrm{Ad}_g^*\mrm{Ad}_{g'}^*=\mrm{Ad}_{gg'}^*$ and \eqref{eq:ordinary gauge covariance of the coadjoint differential} at $\A^{g'}$. The composite is therefore $(gg',\varrho+\mrm{Ad}_g^*\varrho')$, as in \eqref{eq:semidirect composition of finite gauge transformations}. \qed 

\subsection{Derivation of the Kernel of the Inverse of the Dolbeault Operator}\label{sec:derivation of the formulas for the kernel of the inverse of the Dolbeault operator}

In this appendix, we prove the formulas \eqref{eq:prime form formula for the scalar Dolbeault kernel} and \eqref{eq:prime form formula for the Dolbeault kernel of a general bundle} for the kernel of the inverse of the Dolbeault operator for the case of trivial and nontrivial bundles, respectively. 

\subsubsection{Holomorphically-Trivial Bundle}\label{sec:proof of the kernel formula on the trivial line bundle} For the trivial holomorphic line bundle, we first show that the differential in \eqref{eq:definition of omega_{z,p}(z')} is independent of the chosen lifts. We then verify the Green equation \eqref{eq:Green equation for the scalar prime form kernel} and the normalization \eqref{eq:normalization of the inverse on the trivial line bundle}. We use $\mbf{E}$ as defined in Appendix~\S\ref{sec:theta functions, prime forms, and Szego kernels on C}, under \hyperref[par:prime form and its diagonal normalization on C]{The Prime Form}. Write $Y=\mrm{Im}\,\mbs{\tau}$ and let $\mu_C$ be the normalized area form of \eqref{eq:unit volume form on C}.

\paragraph{Independence of the Lifts.}\label{par:independence of lifts in the scalar kernel formula} Choose lifts of $z,z',p\in C$ to the universal cover of $C$. In the Abelian integral
\begin{equation}\label{eq:definition of the integral of the column of holomorphic one form}
I\coloneqq\bigintsss_p^z\mbs{\omega},
\end{equation}
the endpoints denote the chosen lifts of $p$ and $z$, and the holomorphic one-forms are pulled back to the universal cover. The pulled-back forms are closed, so the integral is independent of the path between these fixed lifts. In local frames, $\partial_{z'}\log$ of the prime form ratio means the differential of the ratio divided by the ratio. The half-differential factors in $z'$ cancel, and changing the local frames at $z$ or $p$ multiplies the ratio by a factor independent of $z'$. Thus, no choice of a branch of the logarithm is needed.

\smallskip A loop $\gamma$ of homology class $\sum_{j=1}^g(m_j a_j+n_j b_j)$ has period $m+\mbs{\tau}n$, by \eqref{eq:a period normalization of holomorphic one forms on C} and \eqref{eq:definition of normalized period matrix of C}. If we continue the lift of $z$ along $\gamma$, the second-variable multiplier in \eqref{eq:period multipliers of the prime form} multiplies $\mbf{E}(z',z)$ by a constant times $\exp\left(2\pi\im\,n^{\mrm t}\bigintsss_z^{z'}\mbs{\omega}\right)$. The logarithmic derivative in \eqref{eq:definition of omega_{z,p}(z')} therefore increases by $2\pi\im\,n^{\mrm t}\mbs{\omega}(z')$. At the same time, $I$ increases by $m+\mbs{\tau}n$, so the correction term changes by $-2\pi\im\,\mbs{\omega}(z')^{\mrm t}Y^{-1}Yn=-2\pi\im\,n^{\mrm t}\mbs{\omega}(z')$. Continuing $p$ instead changes the logarithmic derivative by $-2\pi\im\,n^{\mrm t}\mbs{\omega}(z')$ because its prime form is in the denominator. It decreases $I$ by $m+\mbs{\tau}n$, giving the opposite change in the correction term.

\smallskip Write $z'^\gamma$ for the lift reached by continuing the chosen lift of $z'$ along $\gamma$. The multipliers for continuation in the first variable in \eqref{eq:period multipliers of the prime form} give
\begin{equation}\label{eq:continuation of the prime form ratio in the differential variable}
\frac{\mbf{E}(z'^\gamma,z)}{\mbf{E}(z'^\gamma,p)}=\exp\left(2\pi\im n^{\mrm t}I\right)\frac{\mbf{E}(z',z)}{\mbf{E}(z',p)}.
\end{equation}
The common factors cancel, and $\bigintsss_z^{z'}\mbs{\omega}-\bigintsss_p^{z'}\mbs{\omega}=-I$ by \eqref{eq:definition of the integral of the column of holomorphic one form}. Since the multiplier is independent of $z'$, the logarithmic derivative is unchanged. The term involving $Y^{-1}$ is also unchanged because $\mbs{\omega}(z')$ is globally defined. This proves independence of all three lifts. With the starting lift of $p$ fixed, a change of path from $p$ to $z$ in $C$ is accounted for by the endpoint lift of $z$. Thus, $\omega_{z,p}$ is independent of the path used to evaluate the Abelian integral.

\smallskip For $z\ne p$, the simple zero of the prime form along the diagonal gives simple poles of $\omega_{z,p}$ at $z'=z$ and $z'=p$, with residues $+1$ and $-1$, respectively. There are no other poles. \eqref{eq:continuation of the prime form ratio in the differential variable} also determines the real part of the period of the logarithmic derivative along $\gamma$: it is the logarithm of the modulus of the multiplier, namely $-2\pi n^{\mrm t}\mrm{Im}\,I$. The real part of the period of the correction term is $2\pi n^{\mrm t}\mrm{Im}\,I$, since $\mrm{Im}\left(m+\mbs{\tau}n\right)=Yn$. Thus, all periods of $\omega_{z,p}$ along loops avoiding the poles are purely imaginary.

\smallskip The residues $+1$ at $z$ and $-1$ at $p$, together with the requirement that all periods along loops in $C\setminus\{z,p\}$ be purely imaginary, determine $\omega_{z,p}$ uniquely among differentials of the third kind with poles only at $z$ and $p$ \cite{FarkasKra1992}. For the construction of this differential from the prime form, see \cite{Fay197311}. The difference of two such differentials is holomorphic and has purely imaginary periods. If its column of $a$-periods is $\im c$, with $c\in\mbb{R}^g$, its column of $b$-periods is $\im\mbs{\tau}c$ by \eqref{eq:a period normalization of holomorphic one forms on C} and \eqref{eq:definition of normalized period matrix of C}. The real part of the latter column is $-Yc$. Since $Y$ is positive definite, $c=0$, and the differential vanishes. This characterization shows that $\omega_{z,p}$, and hence its average in \eqref{eq:prime form formula for the scalar Dolbeault kernel}, is independent of the chosen symplectic homology basis.

\paragraph{The Distributional Green Equation.}\label{par:distributional Green equation in the scalar kernel derivation} In a common holomorphic coordinate $u$ near $z'=z$, the normalization \eqref{eq:diagonal normalization of the prime form} gives
\begin{equation}\label{eq:local pole of the logarithmic derivative of the prime form}
\partial_{z'}\log\mbf{E}(z',z)=\frac{\rd u(z')}{u(z')-u(z)}+R(z,z'),
\end{equation}
where the logarithmic derivative is taken in the local frames determined by $u$, and $R(z,z')$ is holomorphic with a one-form factor in $z'$. For $z,z',p$ in the same coordinate disk, applying \eqref{eq:local pole of the logarithmic derivative of the prime form} to both prime forms in the ratio gives
\begin{eqaligned}\label{eq:local expression for the differential of the third kind in the scalar kernel derivation}
\omega_{z,p}(z')&=\left(\frac{1}{u(z')-u(z)}-\frac{1}{u(z')-u(p)}\right)\rd u(z')
\\
&\quad+R(z,z')-R(p,z')-2\pi\im\mbs{\omega}(z')^{\mrm t}Y^{-1}\mrm{Im}(I).
\end{eqaligned}
The last term, which involves the imaginary part $Y$ of the period matrix and the Abelian integral \eqref{eq:definition of the integral of the column of holomorphic one form}, is smooth in the chosen local lifts. We use the Euclidean area form in a complex coordinate $w$,
\begin{equation}\label{eq:Euclidean area form in a complex coordinate}
\rd^2 w\coloneqq\frac{\im}{2}\rd w\wedge\rd\bar w.
\end{equation}
The estimate \eqref{eq:integral of the inverse distance on a complex coordinate disk} bounds the integral of the absolute value of each of the two pole coefficients in \eqref{eq:local expression for the differential of the third kind in the scalar kernel derivation}. The bound is uniform when the center of the pole varies in a smaller disk. These bounds justify integration over $p$ and the exchanges of integration below.

\smallskip Fix $z'_0\in C$ and choose a smooth cutoff $\chi$ supported in a coordinate disk about $z'_0$ and equal to one near $z'_0$. Write $w=u(z')$, $b=u(p)$, and express $\chi(p)\mu_C(p)$ as $\rho(b)\rd^2 b$ in this chart. Since $\chi$ has compact support in the coordinate disk, $\rho$ has compact support in the image of that disk under $u$. Extending $\rho$ by zero outside this image gives a smooth function of compact support on $\mbb C$. For $z'$ near $z'_0$, the contribution of the pole at $z'=p$ to the integral of $\omega_{z,p}(z')$ is $-\rd w$ times the integral
\begin{equation}\label{eq:translation in the local integral of the scalar Cauchy kernel}
\bigintsss_{\mbb C}\frac{\rho(b)}{w-b}\rd^2 b=-\bigintsss_{\mbb C}\frac{\rho(w+\xi)}{\xi}\rd^2\xi,
\end{equation}
where $\xi=b-w$. Differentiation in $w$ acts on $\rho(w+\xi)$ on the right. On compact sets of $w$, the supports of these differentiated coefficients lie in a fixed bounded set, and $|\xi|^{-1}$ is integrable there by \eqref{eq:integral of the inverse distance on a complex coordinate disk}. The integral is therefore smooth in $w$. On the support of $1-\chi$, $p$ stays away from $z'$ for $z'$ sufficiently close to $z'_0$.

\smallskip The pole at $z'=z$ is independent of $p$. Since $\bigintsss_C\mu_C=1$, the scalar formula consequently takes the following form in a neighborhood of the diagonal:
\begin{equation}\label{eq:local Cauchy singularity of the scalar normalized kernel}
\mbf{K}_{\mcal O_C}(z,z')=\frac{\rd u(z')}{2\pi\im\left(u(z')-u(z)\right)}+S(z,z'),
\end{equation}
where $S$ is smooth. Away from the diagonal, the same calculation of the averaged pole at $z'=p$ gives smoothness of the kernel. To apply \eqref{eq:local Cauchy singularity of the scalar normalized kernel} to a smooth source in \eqref{eq:action of the Dolbeault kernel on a source}, use \eqref{eq:translation in the local integral of the scalar Cauchy kernel} with center $u(z)$ and integration variable $u(z')$. It shows that the singular term also gives a smooth function of $z$ after integration against the source.

\smallskip We compute the contribution of the pole in \eqref{eq:local Cauchy singularity of the scalar normalized kernel} to the Green equation. Let $\varphi$ be a smooth compactly supported test function on $\mbb C$. With respect to the Euclidean area form \eqref{eq:Euclidean area form in a complex coordinate}, the Dirac delta $\delta^{(2)}$ at the origin is characterized by
\begin{equation}
    \bigintsss_{\mbb C}\delta^{(2)}(u)\varphi(u)\rd^2 u=\varphi(0).
\end{equation}
Since $1/u$ is locally integrable, the integral of $(\partial_{\bar u}\varphi)/u$ over $\mbb C$ is the limit of its integral over $|u|>\varepsilon$ as $\varepsilon\to 0^+$. To compute the integral over $|u|>\varepsilon$, we apply Stokes' theorem on the annulus between $|u|=\varepsilon$ and a circle enclosing the support of $\varphi$ in its interior. On this annulus, $\rd\left((\varphi/u)\rd u\right)=2\im(\partial_{\bar u}\varphi/u)\rd^2 u$. The outer boundary integral vanishes because $\varphi$ is zero there. The inner boundary is oriented clockwise, so writing its integral counterclockwise introduces a minus sign:
\begin{eqaligned}\label{eq:distributional Cauchy identity in the scalar kernel derivation}
\bigintsss_{\mbb C}\frac{\partial_{\bar u}\varphi(u)}{u}\rd^2 u
&=\lim_{\varepsilon\to 0^+}\bigintsss_{|u|>\varepsilon}\frac{\partial_{\bar u}\varphi(u)}{u}\rd^2 u
\\
&=-\frac{1}{2\im}\lim_{\varepsilon\to 0^+}\bigintsss_{|u|=\varepsilon}\frac{\varphi(u)}{u}\rd u
\\
&=-\pi\varphi(0).
\end{eqaligned}
For the last equality, parametrize the counterclockwise circle by $u=\varepsilon e^{\im\theta}$ with $0\leq\theta\leq 2\pi$. Then $\rd u/u=\im\rd\theta$, and $\varphi(\varepsilon e^{\im\theta})$ converges uniformly to $\varphi(0)$. The circle integral therefore tends to $2\pi\im\varphi(0)$. By definition, the distributional derivative $\partial_{\bar u}(1/u)$ acts on $\varphi$ by the negative of the integral on the left of \eqref{eq:distributional Cauchy identity in the scalar kernel derivation}. Thus, $\partial_{\bar u}(1/u)=\pi\delta^{(2)}(u)$. To apply this identity to the pole in \eqref{eq:local Cauchy singularity of the scalar normalized kernel}, fix $z'$ and differentiate in $z$. The denominator is $u(z')-u(z)=-\left(u(z)-u(z')\right)$, so the derivative of its reciprocal with respect to $\bar u(z)$ is $-\pi\delta^{(2)}\left(u(z)-u(z')\right)$. Multiplication by $1/(2\pi\im)$ gives the coefficient $\im/2$. Including the $(0,1)$-form $\rd\bar u(z)$ from $\bar\partial_z$ gives
\begin{equation}\label{eq:diagonal delta contribution in the scalar kernel derivation}
\bar\partial_z\left(\frac{\rd u(z')}{2\pi\im\left(u(z')-u(z)\right)}\right)=\frac{\im}{2}\delta^{(2)}\left(u(z)-u(z')\right)\rd\bar u(z)\wedge\rd u(z').
\end{equation}
Here, $\rd\bar u(z)$ and $\rd u(z')$ are pulled back from the first and second copies of $C$, respectively.

\smallskip To see why the right-hand side is an identity kernel, take a source $\alpha(z')=a(z')\rd\bar u(z')$ supported in the coordinate domain $U_C$ of $u$. In the integral over $z'$, the factor $\rd\bar u(z)$ stays outside the integral, and $\rd u(z')$ wedges with $\alpha(z')$. Using $\rd u(z')\wedge\rd\bar u(z')=-2\im\rd^2 u(z')$, we obtain
\begin{eqaligned}\label{eq:action of the diagonal delta contribution on a scalar source}
&\frac{\im}{2}\rd\bar u(z)\bigintsss_{U_C}\delta^{(2)}\left(u(z)-u(z')\right)\rd u(z')\wedge\alpha(z')=\alpha(z).
\end{eqaligned}
The integral thus returns the source at $z$. This is the defining action of $\delta_C^{(1)}$ in \eqref{eq:Green equation for the scalar prime form kernel}.

\smallskip In the chosen lifts, the logarithmic derivative in \eqref{eq:definition of omega_{z,p}(z')} is holomorphic in $z$ off the diagonal, and the term $-\partial_{z'}\log\mbf{E}(z',p)$ is independent of $z$. The smooth contribution to the Green equation comes from the term involving $Y^{-1}$. For fixed $p$, the Abelian integral $I$ defined in \eqref{eq:definition of the integral of the column of holomorphic one form} is holomorphic in $z$ with $\partial_z I=\mbs{\omega}(z)$. Therefore
\begin{equation}\label{eq:antiholomorphic derivative of the imaginary part of the Abelian integral}
\bar\partial_z\mrm{Im}(I)=-\frac{1}{2\im}\overline{\mbs{\omega}(z)}.
\end{equation}
Substitution into \eqref{eq:definition of omega_{z,p}(z')} and use of \eqref{eq:diagonal delta contribution in the scalar kernel derivation} give
\begin{equation}\label{eq:Green equation before averaging over the auxiliary point}
\bar\partial_z\left(\frac{\omega_{z,p}(z')}{2\pi\im}\right)=\delta_C^{(1)}(z,z')-\frac{\im}{2}\overline{\mbs{\omega}(z)}^{\mrm t}Y^{-1}\mbs{\omega}(z').
\end{equation}
The two form factors on the right are in the order $z,z'$. The integrability established from \eqref{eq:local expression for the differential of the third kind in the scalar kernel derivation} allows us to apply $\bar\partial_z$ under the integral in \eqref{eq:prime form formula for the scalar Dolbeault kernel}. We obtain
\begin{eqaligned}\label{eq:averaging the Green equation for the differential of the third kind}
\bar\partial_z\mbf{K}_{\mcal O_C}(z,z')
&=\bigintsss_C\bar\partial_z\left(\frac{\omega_{z,p}(z')}{2\pi\im}\right)\mu_C(p)
\\
&=\left(\delta_C^{(1)}(z,z')-\frac{\im}{2}\overline{\mbs{\omega}(z)}^{\mrm t}Y^{-1}\mbs{\omega}(z')\right)\bigintsss_C\mu_C(p)
\\
&=\delta_C^{(1)}(z,z')-\frac{\im}{2}\overline{\mbs{\omega}(z)}^{\mrm t}Y^{-1}\mbs{\omega}(z').
\end{eqaligned}
This is precisely \eqref{eq:Green equation for the scalar prime form kernel}.

\paragraph{The Projection onto Harmonic Forms.}\label{par:identification of the harmonic projection in the scalar kernel derivation} In the scalar case, \eqref{eq:space of harmonic (0,1)-forms} and \eqref{eq:Hodge star expression for formal adjoint of Dolbeault operator on C} identify harmonic $(0,1)$-forms with the forms $\alpha$ satisfying $\partial_C\alpha=0$, since $\star_g\alpha=\im\alpha$ in this degree. Thus these forms are precisely the complex conjugates of the holomorphic one-forms. The kernel subtracted in \eqref{eq:Green equation for the scalar prime form kernel} acts on a source $\alpha$ by
\begin{equation}\label{eq:action of the harmonic term in the scalar Green equation}
\frac{\im}{2}\sum_{i,j=1}^g\bar\omega_i(z)(Y^{-1})_{ij}\bigintsss_C\omega_j\wedge\alpha.
\end{equation}
For $\alpha=\bar\omega_k$, the integral is $-2\im Y_{jk}$ by \eqref{eq:integral of omega_i bar omega_j over C}, so \eqref{eq:action of the harmonic term in the scalar Green equation} equals $\bar\omega_k$. For $\alpha=\bar\partial_C f$, the integral vanishes by Stokes' theorem, since $\omega_j\wedge\bar\partial_C f=-\rd_C(f\omega_j)$. By the orthogonal decomposition \eqref{eq:decomposition of the space of E-valued (0,1)-forms}, these two actions identify \eqref{eq:action of the harmonic term in the scalar Green equation} with $\Pi_{\mcal O_C}^{(1)}$.

\paragraph{Normalization and Uniqueness.}\label{par:normalization and uniqueness in the scalar kernel derivation} Interchanging $z$ and $p$ in \eqref{eq:definition of omega_{z,p}(z')} inverts the prime form ratio and reverses the Abelian integral. Consequently, $\omega_{z,p}(z')=-\omega_{p,z}(z')$. For fixed $z'$, the two poles in \eqref{eq:local expression for the differential of the third kind in the scalar kernel derivation} give inverse distances in $z$ and $p$, respectively. The estimate \eqref{eq:integral of the inverse distance on a complex coordinate disk} gives absolute convergence of the double integral against $\mu_C(z)\wedge\mu_C(p)$. Interchanging the two integration variables gives
\begin{equation}\label{eq:zero mean of the scalar kernel in the output variable}
\bigintsss_C\mbf{K}_{\mcal O_C}(z,z')\,\mu_C(z)=\frac{1}{2\pi\im}\bigintsss_{C\times C}\omega_{z,p}(z')\,\mu_C(z)\wedge\mu_C(p)=0.
\end{equation}
This proves \eqref{eq:normalization of the inverse on the trivial line bundle} after integrating the kernel against a smooth source.

\smallskip For every smooth scalar $(0,1)$-form $\alpha$, let $u_\alpha$ be the function obtained by integrating the kernel against $\alpha$ in \eqref{eq:action of the Dolbeault kernel on a source}. The preceding calculations give
\begin{equation}\label{eq:normalized equation solved by the scalar kernel}
\bar\partial_C u_\alpha=\alpha-\Pi_{\mcal O_C}^{(1)}\alpha,\qquad \bigintsss_C u_\alpha\,\mu_C=0.
\end{equation}
Two solutions of the first equation differ by a constant because $C$ is compact and connected. The second equation fixes that constant. In particular, $u_\alpha=0$ for a harmonic source, and for a smooth function $f$, we have $u_{\bar\partial_C f}=f-\bigintsss_C f\,\mu_C$. Thus, \eqref{eq:prime form formula for the scalar Dolbeault kernel} gives the inverse on the orthogonal complements, extended by zero on the harmonic sources.

\smallskip Finally, in a holomorphic trivialization $C\times V$ with a fixed Hermitian metric on $V$, the operator and the two orthogonal projections act componentwise in an orthonormal basis of $V$. Applying the scalar calculation to each component gives $\mbf{K}_{C\times V}(z,z')=\mbf{K}_{\mcal O_C}(z,z')\mrm{id}_V$.

\subsubsection{General Holomorphic Bundles}\label{sec:proof of the kernel formula for a general holomorphic bundle}

We prove \eqref{eq:prime form formula for the Dolbeault kernel of a general bundle} for a holomorphic vector bundle $E$ over the compact connected Riemann surface $C$. We keep the metrics on $C$ and $E$ fixed. The construction first solves the equation in a bundle $F$ with a holomorphic inclusion $j:E\hookrightarrow F$. For an exact $E$-valued source, the image of this solution in $F/j(E)$ can be removed by subtracting a holomorphic section of $F$.

\paragraph{The Kernel on the Auxiliary Line Bundle.}\label{par:verification of the inverse on the auxiliary line bundle} Let $L_{\mrm{aux}}$ be the line bundle of degree $g-1$ outside the theta divisor used in \eqref{eq:normalized Szego kernel for the auxiliary line bundle}. In particular, $H^0(C,L_{\mrm{aux}})=H^1(C,L_{\mrm{aux}})=0$. By \eqref{eq:theta function formula for the Szego kernel of a line bundle}, $\mbf{K}_{L_{\mrm{aux}}}$ in \eqref{eq:normalized Szego kernel for the auxiliary line bundle} is a meromorphic section of $L_{\mrm{aux}}\boxtimes(K_C\otimes L_{\mrm{aux}}^*)$ with only a simple pole along the diagonal. In a holomorphic coordinate $u$ and a common local holomorphic frame of $L_{\mrm{aux}}$, its singular part is
\begin{equation}\label{eq:local Cauchy singularity of the auxiliary line bundle kernel}
\frac{\rd u(z')}{2\pi\im\left(u(z')-u(z)\right)}.
\end{equation}
Indeed, the theta ratio is one at the diagonal, and the prime form has the normalization \eqref{eq:diagonal normalization of the prime form}. The prefactor in \eqref{eq:normalized Szego kernel for the auxiliary line bundle} gives the sign in \eqref{eq:local Cauchy singularity of the auxiliary line bundle kernel}.

\smallskip The calculation \eqref{eq:diagonal delta contribution in the scalar kernel derivation} applies in this frame: the distributional derivative in the first variable gives the identity kernel on $L_{\mrm{aux}}$-valued $(0,1)$-forms. The holomorphic remainder contributes zero, as does the kernel away from the diagonal. The local Cauchy kernel maps smooth sources to smooth functions, as in Appendix~\S\ref{sec:proof of the kernel formula on the trivial line bundle}, under \hyperref[par:distributional Green equation in the scalar kernel derivation]{The Distributional Green Equation}. It follows that $\mbf{K}_{L_{\mrm{aux}}}$ gives a smooth solution of $\bar\partial_{L_{\mrm{aux}}} v=\beta$ for every smooth $L_{\mrm{aux}}$-valued $(0,1)$-form $\beta$. This solution is unique because $H^0(C,L_{\mrm{aux}})=0$.

\paragraph{The Inclusion into a Direct Sum of Line Bundles.}\label{par:holomorphic inclusion used in the general bundle kernel derivation} We seek a reduced effective divisor $D$ for which $E^*\otimes L_{\mrm{aux}}(D)$ is generated by global sections. To construct $D$, we identify $C$ with the analytification of a smooth projective complex curve \cite[Ch.~VII, Sec.~14, Cor.~14.3]{Demailly201206}. By Serre's GAGA theorem \cite[no.~12, Thms.~1--3]{Serre1956}, every holomorphic vector bundle on $C$ is the analytification of an algebraic vector bundle on that projective curve, and analytification identifies their spaces of global sections. Let $A$ be a very ample line bundle on $C$. By Serre's theorem \cite[no.~66, Thm.~2(a)]{Serre195503}, $E^*\otimes L_{\mrm{aux}}\otimes A^{\otimes n}$ is generated by global sections for all sufficiently large $n$; see \cite[Prop.~28.27.13, item~(7)]{StacksProjectAuthors01Q3} for a convenient formulation. Choose such an $n$ and let $D$ be a general hyperplane section of the embedding defined by $A^{\otimes n}$. The divisor $D$ is reduced by Bertini's theorem \cite[Lem.~33.47.3]{StacksProjectAuthors0FD6}. Since $\mcal O_C(D)\simeq A^{\otimes n}$, the bundle $E^*\otimes L_{\mrm{aux}}(D)$ is generated by global sections. We may also require $D$ to avoid any prescribed finite set of points, since the hyperplanes through each of those points form a proper closed subset of the space of hyperplanes.

\smallskip If $s_1,\ldots,s_N$ generate $E^*\otimes L_{\mrm{aux}}(D)$, the evaluation maps $s_i(z):E_z\to L_{\mrm{aux}}(D)_z$ together give $j:E\hookrightarrow F=L_{\mrm{aux}}(D)^{\oplus N}$. They separate vectors in every fiber, so $j$ has constant rank $\mrm{rk}(E)$ and its image is a holomorphic subbundle. Write $q:F\to Q=F/j(E)$ for the quotient map. A smooth left inverse $r:F\to E$ exists: project onto $j(E)$ using any smooth Hermitian metric on $F$ and apply the inverse of $j:E\to j(E)$.

\paragraph{The Right Inverse on $F$.}\label{par:distributional right inverse on the sum of auxiliary line bundles} Let $s_D$ be the canonical section of $\mcal O_C(D)$. We show that $T$ in \eqref{eq:auxiliary kernel on the sum of line bundles} defines a locally integrable kernel and that $\bar\partial_F(T(\beta))=\beta$ for every smooth $\beta\in\Omega^{(0,1)}(C,F)$. The action of $T$ is defined by \eqref{eq:action of the auxiliary kernel on a smooth F valued form}, with the pairing and wedge order of \eqref{eq:action of the Dolbeault kernel on a source}.

\smallskip The only possible singularities in \eqref{eq:auxiliary kernel on the sum of line bundles} are the diagonal and the points $z'\in\mrm{supp}\,D$. Where just one of these conditions holds, the coefficients have at most a simple pole. At an intersection $(p,p)$ with $p\in\mrm{supp}\,D$, choose a coordinate $u$ with $u(p)=0$ and local holomorphic frames. The coefficient of $s_D$ is $u$ times a nonvanishing holomorphic function. By \eqref{eq:local Cauchy singularity of the auxiliary line bundle kernel}, the coefficients of $T$ are bounded by a constant times
\begin{equation}\label{eq:local integrability estimate for the auxiliary kernel across the divisor}
\frac{|u(z)|}{|u(z')|\,|u(z')-u(z)|}\leq\frac{1}{|u(z')|}+\frac{1}{|u(z')-u(z)|}.
\end{equation}
Write $w=u(z')$ and choose $R>0$ so that the domain of integration in this chart is contained in the disk $|w|<R/2$. In polar coordinates centered at $a$, the coordinate area form $\frac{\im}{2}\rd w\wedge\rd\bar w$ is $r\rd r\wedge\rd\theta$, where $r=|w-a|$. Thus
\begin{equation}\label{eq:integral of the inverse distance on a complex coordinate disk}
\bigintsss_{|w-a|<R}\frac{\im\rd w\wedge\rd\bar w}{2|w-a|}=\lim_{\varepsilon\to 0^+}\bigintsss_0^{2\pi}\bigintsss_\varepsilon^R\rd r\rd\theta=2\pi R.
\end{equation}
The two terms in \eqref{eq:local integrability estimate for the auxiliary kernel across the divisor} have centers $a=0$ and $a=u(z)$, respectively. Restrict $z$ to a smaller coordinate disk on which $|u(z)|<R/2$. For either center, we then have $|a|<R/2$, so $|w-a|\leq |w|+|a|<R$ throughout the integration domain.  \eqref{eq:integral of the inverse distance on a complex coordinate disk} therefore bounds the integral of each inverse distance by $2\pi R$, independently of $z$. A finite cover gives local integrability on $C\times C$ and shows that $v=T(\beta)$ has bounded coefficients for every smooth source.

\smallskip For $\varepsilon>0$, let $\chi_\varepsilon$ be a smooth cutoff between zero and one, vanishing near $\mrm{supp}\,D$ and equal to one away from coordinate disks of radius $\varepsilon$ around its points. Thus, $\chi_\varepsilon\beta/s_D$ extends by zero to a smooth $L_{\mrm{aux}}^{\oplus N}$-valued source. Apply $\mbf{K}_{L_{\mrm{aux}}}$ componentwise and set
\begin{equation}\label{eq:cutoff solution on the auxiliary bundle}
v_\varepsilon\coloneqq s_D\,\mbf{K}_{L_{\mrm{aux}}}\left(\frac{\chi_\varepsilon\beta}{s_D}\right),\qquad \bar\partial_F v_\varepsilon=\chi_\varepsilon\beta.
\end{equation}
The second equality uses \eqref{eq:Dolbeault differential of a section multiplied by the divisor section} and the inverse on $L_{\mrm{aux}}$. By \eqref{eq:auxiliary kernel on the sum of line bundles}, $v_\varepsilon=T(\chi_\varepsilon\beta)$. The difference from $T(\beta)$ is the integral over the disks where $\chi_\varepsilon$ differs from $1$. The first term in \eqref{eq:local integrability estimate for the auxiliary kernel across the divisor} integrates over a disk $|u(z')|<\varepsilon$ to $2\pi\varepsilon$ against coordinate area. For the second term, split the disk at $|u(z')-u(z)|=\varepsilon$. The part with distance less than $\varepsilon$ has integral at most $2\pi\varepsilon$, and the rest has integral at most $\pi\varepsilon^2/\varepsilon=\pi\varepsilon$. These bounds are uniform in $z$. When $z$ is outside a neighborhood of the disk center, the diagonal pole is absent and the simple pole at the center gives the same $\mcal{O}(\varepsilon)$ bound. Since $D$ is finite and $\beta$ is smooth, these estimates give
\begin{equation}\label{eq:uniform convergence of the cutoff solutions on the auxiliary bundle}
\sup_{z\in C}\left|v_\varepsilon(z)-v(z)\right|_F\leq c_\beta\varepsilon
\end{equation}
for a constant $c_\beta$ independent of $\varepsilon$, using the chosen Hermitian metric on $F$. Hence $v$ is continuous. To prove smoothness and verify the equation across $D$, work in a holomorphic frame on a coordinate disk, where $\beta=b(u)\rd\bar u$. Choose a smooth cutoff $\chi$ supported in the disk and equal to one on a smaller disk. Extend $\chi b$ by zero to the coordinate plane and define
\begin{equation}\label{eq:local smooth solution of the Dolbeault equation on F}
f(u)\coloneqq\frac{1}{\pi}\bigintsss_{\mbb C}\frac{\chi(w)b(w)}{u-w}\rd^2 w.
\end{equation}
The translation in \eqref{eq:translation in the local integral of the scalar Cauchy kernel} shows that $f$ is smooth, and \eqref{eq:distributional Cauchy identity in the scalar kernel derivation} gives $\partial_{\bar u}f=\chi b$. On the smaller disk, \eqref{eq:cutoff solution on the auxiliary bundle} thus becomes
\begin{equation}\label{eq:local equation for the difference of the cutoff solution and the Cauchy integral on F}
\partial_{\bar u}\left(v_\varepsilon-f\right)=\left(\chi_\varepsilon-1\right)b.
\end{equation}
On any disk whose closure is contained in the smaller disk and misses $\mrm{supp}(D)$, the right-hand side vanishes for sufficiently small $\varepsilon$. By \eqref{eq:uniform convergence of the cutoff solutions on the auxiliary bundle}, $v-f$ is a locally uniform limit of holomorphic functions away from $\mrm{supp}(D)$ and is therefore holomorphic there. It is continuous at the points of $\mrm{supp}(D)$, so the removable singularity theorem makes it holomorphic at those points too. Thus, $v=f+(v-f)$ is smooth and has antiholomorphic derivative $b$ on the smaller disk. This proves
\begin{equation}\label{eq:right inverse identity on the sum of auxiliary line bundles}
\bar\partial_F v=\beta
\end{equation}
on all of $C$.

\paragraph{The Holomorphic Correction.}\label{par:holomorphic correction in the general bundle kernel derivation} We describe the sections of $F$ needed in \eqref{eq:integral kernel of the solution for exact E valued sources}. For each $p\in\mrm{supp}\,D$, contract $s_D(z)\mbf{K}_{L_{\mrm{aux}}}(z,p)$ in its second factor with a nonzero element of $\left((L_{\mrm{aux}})_p^*\otimes K_{C,p}\right)^*$. This gives a holomorphic section of $L_{\mrm{aux}}(D)$: the simple zero of $s_D$ cancels the pole at $p$. Its value at $p$ is nonzero by \eqref{eq:local Cauchy singularity of the auxiliary line bundle kernel}, and its value at every other point of $\mrm{supp}\,D$ is zero. A holomorphic section of $L_{\mrm{aux}}(D)$ vanishing at all points of $\mrm{supp}\,D$ can be divided by $s_D$ to give a holomorphic section of $L_{\mrm{aux}}$, which is zero. Thus evaluation on $\mrm{supp}\,D$ is injective on $H^0(C,L_{\mrm{aux}}(D))$, and the sections just constructed map to a basis of the sum of the fibers there. They form a basis of $H^0(C,L_{\mrm{aux}}(D))$. Inserting them into each summand gives a basis of $H^0(C,F)$.

\smallskip Put $\mcal W=q(H^0(C,F))\subset H^0(C,Q)$ and $m=\dim\mcal W$. The functionals $s\mapsto\ell(s(p))$ on $s\in\mcal W$, with $p\notin\mrm{supp}\,D$ and $\ell\in Q_p^*$, span $\mcal W^*$: a section annihilated by all these functionals vanishes outside $D$ and hence everywhere. For $p\notin\mrm{supp}(D)$, denote evaluation at $p$ by
\begin{equation}\label{eq:evaluation of a section in the image of global sections of F}
\mrm{ev}_p:\mcal W\longrightarrow Q_p,\qquad \mrm{ev}_p(s)\coloneqq s(p).
\end{equation}
Choose a basis $\ell_a\circ\mrm{ev}_{p_a}$ of $\mcal W^*$ from these functionals. To find the lifts $h_b\in H^0(C,F)$ of the dual basis of $\mcal W$, write each $h_b$ as a linear combination of the basis sections of $H^0(C,F)$ constructed from the points of $D$. Solve \eqref{eq:holomorphic lifts of the dual basis of the image of global sections in Q} for the coefficients of that combination. The sum in \eqref{eq:integral kernel of the solution for exact E valued sources} is empty for $m=0$.

\smallskip Now let $\alpha=\bar\partial_E u$ be an exact source and let $v=T(j(\alpha))$. By \eqref{eq:right inverse identity on the sum of auxiliary line bundles} and holomorphicity of $j$, both $v$ and $j(u)$ have Dolbeault derivative $j(\alpha)$. Thus $v-j(u)$ is holomorphic, and $q(v)=q(v-j(u))\in\mcal W$. The dual basis identifies $q(v)$ with the image under $q$ of the section $\sum_{a=1}^m h_a\ell_a\left(q_{p_a}\left(v(p_a)\right)\right)$. In particular,
\begin{equation}\label{eq:solution in the holomorphic subbundle after the quotient correction}
v-\sum_{a=1}^m h_a\ell_a\left(q_{p_a}\left(v(p_a)\right)\right)\in\Omega^{(0,0)}(C,j(E)).
\end{equation}
Subtracting this holomorphic sum leaves the Dolbeault derivative $j(\alpha)$ unchanged. On the section \eqref{eq:solution in the holomorphic subbundle after the quotient correction}, $r$ acts as the holomorphic inverse of $j:E\to j(E)$. Applying $r$ therefore gives a solution with Dolbeault derivative $\alpha$. 

\paragraph{The Integral Formula for an Exact Source.}\label{par:integral formula for the solution with an exact source} Let $\alpha=\bar\partial_Eu$ and $v=T(j(\alpha))$. Applying \eqref{eq:action of the auxiliary kernel on a smooth F valued form} at $z$ and at each $p_a$ gives
\begin{eqaligned}\label{eq:integrals for the auxiliary solution and the holomorphic lift coefficients}
v(z)&=\bigintsss_C\left\langle T(z,z')j_{z'},\alpha(z')\right\rangle,
\\
\ell_a\left(q_{p_a}\left(v(p_a)\right)\right)&=\bigintsss_C\left\langle \ell_a\left(q_{p_a}(T(p_a,z'))\right)j_{z'},\alpha(z')\right\rangle.
\end{eqaligned}
In the second integral, $\ell_a\circ q_{p_a}$ acts on the $F_{p_a}$ factor of $T(p_a,z')$. It can be brought inside the integral because it is a linear map independent of $z'$, and the integral is absolutely convergent by the estimates following \eqref{eq:local integrability estimate for the auxiliary kernel across the divisor}. At fixed $z$, the same reasoning applies to $r_z$ and to multiplication by $h_a(z)$. Substituting \eqref{eq:integrals for the auxiliary solution and the holomorphic lift coefficients} into \eqref{eq:solution in E obtained by subtracting the holomorphic lift in F} therefore gives
\begin{equation}\label{eq:integral formula before orthogonal normalization for exact E valued sources}
u_\alpha(z)=\bigintsss_C\left\langle r_z\left(T(z,z')-\sum_{a=1}^{m}h_a(z)\ell_a\left(q_{p_a}(T(p_a,z'))\right)\right)j_{z'},\alpha(z')\right\rangle.
\end{equation}
The pairing uses the same evaluation and wedge order as \eqref{eq:action of the Dolbeault kernel on a source}. The kernel in this integral is precisely $\wt{\mbf{K}}_E(z,z')$ in \eqref{eq:integral kernel of the solution for exact E valued sources}.

\paragraph{The Orthogonal Projections.}\label{par:Gram matrices for the projections in the general bundle kernel derivation} For $k=0,1$, let $\{e_i^{(k)}\}$ be a basis of the image of $\Pi_E^{(k)}$ and let $G_{ij}^{(k)}=\langle e_i^{(k)},e_j^{(k)}\rangle_{L^2}$ be its Gram matrix, with the inner product conjugate-linear in the first argument. The coefficients of the orthogonal projection are found by imposing orthogonality to each basis element, which gives
\begin{equation}\label{eq:Gram matrix formula for the projections in the general bundle kernel derivation}
\Pi_E^{(k)}\xi=\sum_{i,j}e_i^{(k)}\left((G^{(k)})^{-1}\right)_{ij}\langle e_j^{(k)},\xi\rangle_{L^2}.
\end{equation}
If $H^0(C,E)=\{0\}$, then $\Pi_E^{(0)}=0$ and the sum for $k=0$ in \eqref{eq:Gram matrix formula for the projections in the general bundle kernel derivation} is empty. If there are no nonzero harmonic $E$-valued $(0,1)$-forms, then $\Pi_E^{(1)}=0$ and the sum for $k=1$ is empty. To find a basis in degree zero, identify $H^0(C,E)$ via $j$ with the subspace of $H^0(C,F)$ consisting of sections $h$ that satisfy
\begin{equation}\label{eq:evaluation conditions for holomorphic sections of E inside F}
\left(\ell_a\circ\mrm{ev}_{p_a}\right)\left(q(h)\right)=0,\qquad a=1,\ldots,m.
\end{equation}
Here, $\mrm{ev}_{p_a}$ is the evaluation map in \eqref{eq:evaluation of a section in the image of global sections of F}. Since the functionals $\ell_a\circ\mrm{ev}_{p_a}$ form a basis of $\mcal W^*$, these equations are equivalent to $q(h)=0$. In degree one, a basis can be obtained from holomorphic sections of $K_C\otimes E^*$. For a smooth section $\lambda$ of this bundle, define the smooth $(0,1)$-form $\eta_\lambda$ with values in $E$ by
\begin{equation}\label{eq:metric representative of the integrated pairing with a dual holomorphic section}
\langle\eta_\lambda,\alpha\rangle_{L^2}\coloneqq\bigintsss_C\langle\lambda,\alpha\rangle,\qquad \alpha\in\Omega^{(0,1)}(C,E).
\end{equation}
On the right, the form factor of $\lambda$ is wedged before $\alpha$. The wedge pairing on each fiber is nondegenerate. Dividing the resulting two-form by the metric volume form and using the Hermitian inner product on the fiber gives a pointwise antilinear isomorphism $\lambda\mapsto\eta_\lambda$.

\smallskip Apply the covariant Leibniz identity derived in Appendix~\S\ref{sec:covariant Leibniz identity for vector bundles}, to the pairing of $\lambda$ with a smooth section $u$ of $E$. Taking its component of type $(1,1)$ gives
\begin{equation}\label{eq:Dolbeault Leibniz identity for the pairing with a dual section}
\rd_C\langle\lambda,u\rangle
=\langle\bar\partial_{E^*}\lambda,u\rangle-\langle\lambda,\bar\partial_E u\rangle.
\end{equation}
Here $\bar\partial_{E^*}\lambda$ is the exterior Dolbeault derivative of the $E^*$-valued $(1,0)$-form $\lambda$. Stokes' theorem and \eqref{eq:metric representative of the integrated pairing with a dual holomorphic section} give
\begin{equation}\label{eq:integrated Dolbeault pairing detecting holomorphic dual sections}
\langle\eta_\lambda,\bar\partial_E u\rangle_{L^2}
=\bigintsss_C\langle\lambda,\bar\partial_E u\rangle
=\bigintsss_C\langle\bar\partial_{E^*}\lambda,u\rangle.
\end{equation}
For holomorphic $\lambda$, the last integral vanishes. Conversely, if it vanishes for every $u$, take $u$ supported in a coordinate disk and vary its coefficients independently in a holomorphic frame. The integral then pairs each coefficient of $\bar\partial_{E^*}\lambda$ with arbitrary smooth compactly supported test functions, so each coefficient vanishes. This means that $\lambda$ is holomorphic. By \eqref{eq:decomposition of the space of E-valued (0,1)-forms}, the forms $\eta_\lambda$ for holomorphic $\lambda$ are therefore precisely the harmonic $E$-valued $(0,1)$-forms. Choosing a basis of holomorphic sections $\lambda$ supplies the basis in degree one in \eqref{eq:Gram matrix formula for the projections in the general bundle kernel derivation}. In both degrees the bases are smooth, so the projections have smooth kernels.

\paragraph{The Normalized Inverse and Its Uniqueness.}\label{par:normalization and independence in the general bundle kernel derivation} For an arbitrary smooth source $\alpha$, its projection $(1-\Pi_E^{(1)})\alpha$ is exact by \eqref{eq:decomposition of the space of E-valued (0,1)-forms}. The operator with kernel \eqref{eq:integral kernel of the solution for exact E valued sources} solves the equation for this projected source. Subtracting the projection of the output onto $H^0(C,E)$ changes it by a holomorphic section and makes it orthogonal to $H^0(C,E)$. Hence \eqref{eq:prime form formula for the Dolbeault kernel of a general bundle} gives
\begin{equation}\label{eq:projected equations for the general bundle kernel in the appendix}
\bar\partial_E(\mbf{K}_E\alpha)=(1-\Pi_E^{(1)})\alpha,\qquad \Pi_E^{(0)}(\mbf{K}_E\alpha)=0.
\end{equation}
These two conditions determine the output: the difference of any two solutions is holomorphic and orthogonal to $H^0(C,E)$, so it vanishes. In particular, the output is zero for a harmonic source and $\mbf{K}_E(\bar\partial_E u)=(1-\Pi_E^{(0)})u$ for every smooth section $u$.

\smallskip For the fixed metrics, uniqueness proves that the inverse is independent of $L_{\mrm{aux}},D,j,r$, the bases, and the evaluations used in the holomorphic correction. Their distributional kernels therefore agree by uniqueness in the Schwartz kernel theorem (applied in local frames) \cite[Thm.~5.2.1]{Hormander200307}. If $U:E\to E'$ is a holomorphic isomorphism carrying the metric of $E$ to that of $E'$, it intertwines the Dolbeault operators and carries the corresponding orthogonal complements to one another. Applying $U$ to the solution in \eqref{eq:projected equations for the general bundle kernel in the appendix} and using uniqueness yields
\begin{equation}\label{eq:covariance of the general Dolbeault kernel under metric preserving holomorphic isomorphisms}
\mbf{K}_{E'}(z,z')=U_z\,\mbf{K}_E(z,z')\,U_{z'}^{-1}.
\end{equation}

\paragraph{Regularity Away from the Diagonal.}\label{par:absence of auxiliary poles in the normalized general bundle kernel} Fix $z'_0\in C$. Uniqueness of the normalized inverse satisfying \eqref{eq:projected equations for the general bundle kernel in the appendix} allows us to choose the auxiliary data for this calculation. Take $D$ to avoid $z'_0$ and choose all $p_a$ outside $\mrm{supp}(D)\cup\{z'_0\}$. Evaluations outside this finite set still separate the sections of $\mcal W$. Choose a coordinate disk about $z'_0$ disjoint from $\mrm{supp}(D)\cup\{p_1,\ldots,p_m\}$. For $z'$ in this disk, every $T(p_a,z')$ is smooth, and $T(z,z')$ is smooth for $z\ne z'$.

\smallskip Use a common coordinate $u$ and local holomorphic frames for $z,z'$ in this disk. The pole in \eqref{eq:local Cauchy singularity of the auxiliary line bundle kernel} contributes
\begin{equation}\label{eq:Cauchy term before taking the diagonal value of the coefficient}
\frac{\rd u(z')}{2\pi\im\left(u(z')-u(z)\right)}r_z\left(\frac{s_D(z)}{s_D(z')}\right)j_{z'}
\end{equation}
to \eqref{eq:integral kernel of the solution for exact E valued sources}, with the scalar coefficients of $s_D$ taken in the same local frame. For fixed $z$, the matrix multiplying the Cauchy kernel is holomorphic in $z'$. At $z'=z$ it represents $r_zj_z=\mrm{id}_{E_z}$, whose matrix in the chosen holomorphic frame is $\mbf{1}$. Write $w=u(z')$ and let $J_z(w)$ denote the matrix multiplying the Cauchy kernel in \eqref{eq:Cauchy term before taking the diagonal value of the coefficient}. Since $J_z$ is holomorphic in $w$ and $J_z(u(z))=\mbf{1}$, the fundamental theorem of calculus along the coordinate segment from $u(z)$ to $w$ gives
\begin{equation}\label{eq:factorization of the matrix coefficient of the Cauchy pole}
J_z(w)-\mbf{1}
=\left(w-u(z)\right)\bigintsss_0^1 J_z'\left(u(z)+t\left(w-u(z)\right)\right)\rd t.
\end{equation}
Here $J_z'$ denotes the complex derivative in $w$. The factor $w-u(z)$ cancels the Cauchy denominator in the term with numerator $J_z(w)-\mbf{1}$. The remaining integral is smooth in both variables, including at $w=u(z)$, where it equals $J_z'(u(z))$. Hence
\begin{equation}\label{eq:local Cauchy singularity before the orthogonal projections for a general bundle}
\wt{\mbf{K}}_E(z,z')=\frac{\rd u(z')}{2\pi\im\left(u(z')-u(z)\right)}\mbf{1}+S_E(z,z'),
\end{equation}
where $S_E$ is smooth in the chosen frames.

\smallskip At the level of integral operators, \eqref{eq:prime form formula for the Dolbeault kernel of a general bundle} gives
\begin{equation}\label{eq:corrections to the general bundle kernel from the orthogonal projections}
\mbf{K}_E-\wt{\mbf{K}}_E=-\Pi_E^{(0)}\wt{\mbf{K}}_E-\left(\mbf{1}-\Pi_E^{(0)}\right)\wt{\mbf{K}}_E\Pi_E^{(1)}.
\end{equation}
To compute the kernel of $\left(\mbf{1}-\Pi_E^{(0)}\right)\wt{\mbf{K}}_E\Pi_E^{(1)}$, take the harmonic basis $e_i^{(1)}=\eta_{\lambda_i}$ associated to holomorphic sections $\lambda_i$ of $K_C\otimes E^*$. By \eqref{eq:Gram matrix formula for the projections in the general bundle kernel derivation} and \eqref{eq:metric representative of the integrated pairing with a dual holomorphic section}, this kernel is
\begin{equation}\label{eq:kernel of the correction from the projection on the source}
\sum_{i,j}\left((G^{(1)})^{-1}\right)_{ij}
\left[\left(\mbf{1}-\Pi_E^{(0)}\right)\wt{\mbf{K}}_E e_i^{(1)}\right](z)\otimes\lambda_j(z').
\end{equation}
The integral in \eqref{eq:integral formula before orthogonal normalization for exact E valued sources} defines a smooth output for any smooth input: $T(j(\alpha))$ is smooth by the proof of \eqref{eq:right inverse identity on the sum of auxiliary line bundles}, and the map $r$ and sections $h_a$ used in the formula are smooth. Thus, \eqref{eq:kernel of the correction from the projection on the source} is smooth. For the projection on the output, \eqref{eq:Gram matrix formula for the projections in the general bundle kernel derivation} instead gives
\begin{eqaligned}\label{eq:kernel of the correction from the projection on the output}
\left(\Pi_E^{(0)}\wt{\mbf{K}}_E\right)(z,z')&=\sum_{i,j}\left((G^{(0)})^{-1}\right)_{ij}e_i^{(0)}(z)\otimes c_j(z'),
\\
c_j(z')&\coloneqq\bigintsss_C\left\langle e_j^{(0)}(p),\wt{\mbf{K}}_E(p,z')\right\rangle_{E_p}\nu_C(p).
\end{eqaligned}
We use the Hermitian metric on $E_p$ to pair $e_j^{(0)}(p)$ with the $E_p$ factor of $\wt{\mbf{K}}_E(p,z')$. This leaves an element of $E_{z'}^*\otimes K_{C,z'}$, the fiber in which $c_j(z')$ takes values. Choose a cutoff in $p$ supported in the coordinate disk about $z'_0$ and equal to one near $z'_0$. The only term requiring a smoothness calculation is the singular term of \eqref{eq:local Cauchy singularity before the orthogonal projections for a general bundle} multiplied by this cutoff. With $w=u(z')$ and $b=u(p)$, its contribution to $c_j(z')$ is
\begin{equation}\label{eq:coordinate integral for the projection on the output of the general bundle kernel}
\frac{\rd w}{2\pi\im}\bigintsss_{\mbb C}\frac{\rho_j(b)}{w-b}\rd^2 b,
\end{equation}
where $\rho_j$ is the smooth row of coefficients obtained by pairing with $e_j^{(0)}$ and multiplying by the cutoff and the density of $\nu_C$. It is compactly supported in the coordinate disk. By \eqref{eq:translation in the local integral of the scalar Cauchy kernel}, \eqref{eq:coordinate integral for the projection on the output of the general bundle kernel} is smooth in $w$, and hence $c_j$ is smooth near $z'_0$. In \eqref{eq:kernel of the correction from the projection on the output}, each $e_i^{(0)}(z)$ is smooth on $C$ and each $c_j(z')$ is smooth near $z'_0$. The output correction is therefore smooth in both variables for $z\in C$ and $z'$ near $z'_0$. The source correction in \eqref{eq:kernel of the correction from the projection on the source} is also smooth there. Adding these two corrections changes only the smooth remainder in \eqref{eq:local Cauchy singularity before the orthogonal projections for a general bundle}. Since $z'_0$ was arbitrary, $\mbf{K}_E$ is smooth off the diagonal and has the stated singularity along it.

\subsection{Gauge Transformation Formulas for Line Defects}\label{sec:gauge transformation formulas for line defects}

We prove the gauge transformations of various types of line defects constructed in \S\ref{sec:gauge invariant line defects}. We work in a trivialization along the line $\iota_p(\tau)=(\gamma(\tau),p)$ and use $\eta(\tau)$ for the restriction of the coadjoint shift parameter $\varrho$ to this line as a section with values in $\g^*\otimes K_{C,p}$.

\subsubsection{Lines Associated with Cotangent Lie Algebra}\label{sec:lines associated with cotangent Lie algebra}

We begin with the line defect \eqref{eq:line defects W_{u}}.

\paragraph{Gauge Transformation of the Line Connection.}\label{par:gauge transformation of the line connection} Apply the ordinary gauge transformation first and the coadjoint shift second. Contracting \eqref{eq:gauge transformations of A and B} and \eqref{eq:component coadjoint valued gauge shifts} with the tangent to the line as in \eqref{eq:adjoint components restricted to a line at a fixed spectral point} and \eqref{eq:coadjoint components restricted to a line at a fixed spectral point} gives
\begin{eqaligned}\label{eq:restriction of the combined gauge transformation to a line in 4d HT BF theory}
\A_\tau'&=g\A_\tau g^{-1}+g\frac{\rd g^{-1}}{\rd\tau},
\\
\beta_\tau'&=\mrm{Ad}_g^*\beta_\tau+\frac{\rd\eta}{\rd\tau}+\mrm{ad}_{\A_\tau'}^*\eta .
\end{eqaligned}
In the second line, the derivative along $\gamma$ acts on the coadjoint-valued coefficient of $\varrho$; the factor $K_{C,p}$ is fixed along the line.

\smallskip The group law on $H_p$ is the pointwise law \eqref{eq:semidirect composition of finite gauge transformations}. In particular, $(g,\chi)^{-1}=(g^{-1},-\mrm{Ad}_{g^{-1}}^*\chi)$. For $h=(g,\chi)$ and $(k,\xi)$ in $H_p$, the group law and inverse give
\begin{equation}\label{eq:conjugation in the group acting along a line}
h(k,\xi)h^{-1}=\left(gkg^{-1},\chi+\mrm{Ad}_g^*\xi-\mrm{Ad}_{gkg^{-1}}^*\chi\right).
\end{equation}
Differentiating \eqref{eq:conjugation in the group acting along a line} at $(k,\xi)=(1_G,0)$ gives the adjoint action in the first line below. To compute the inhomogeneous term, set $k_\epsilon=g(\tau)g(\tau+\epsilon)^{-1}$ and $Z=g\rd g^{-1}/\rd\tau$. The additive component of $h(\tau)h(\tau+\epsilon)^{-1}$ is $\chi(\tau)-\mrm{Ad}_{k_\epsilon}^*\chi(\tau+\epsilon)$. Its derivative at $\epsilon=0$ gives the additive component in the second line:
\begin{eqaligned}\label{eq:adjoint action and inhomogeneous term for a gauge transformation along the line}
\mrm{Ad}_{h}(X,\xi)&=\left(gXg^{-1},\mrm{Ad}_g^*\xi-\mrm{ad}_{gXg^{-1}}^*\chi\right),
\\
h\frac{\rd h^{-1}}{\rd\tau}&=\left(Z,-\frac{\rd\chi}{\rd\tau}-\mrm{ad}_{Z}^*\chi\right).
\end{eqaligned}
Take $\chi=-u\eta$, as in $h_u$ of \eqref{eq:semidirect product gauge transformation along the line}. For $\msf C_{u,\tau}=(\A_\tau,u\beta_\tau)$, the sum of the two terms in \eqref{eq:adjoint action and inhomogeneous term for a gauge transformation along the line} is
\begin{eqaligned}\label{eq:gauge transformation of the semidirect product line connection}
\mrm{Ad}_{h_u}\msf C_{u,\tau}+h_u\frac{\rd h_u^{-1}}{\rd\tau}&=\left(\A_\tau',u\left(\mrm{Ad}_g^*\beta_\tau+\frac{\rd\eta}{\rd\tau}+\mrm{ad}_{\A_\tau'}^*\eta\right)\right)
\\
&=\msf C_{u,\tau}'.
\end{eqaligned}
Thus, the plus sign in the coadjoint shift of $\B$ is reproduced by the negative additive component of $h_u$.

\paragraph{Gauge Transformation of the Generalized Wilson Lines.}\label{par:gauge transformation of holonomies of line defects} Fix $\tau_0\in I$. The line operator \eqref{eq:line defects W_{u}} satisfies the initial-value problem
\begin{eqaligned}\label{eq:differential equation satisfied by the line defect W_u}
\frac{\rd\mcal W_u[\A,\B;\tau_0,\tau]}{\rd\tau}&=-\rho_*(\msf C_{u,\tau})\mcal W_u[\A,\B;\tau_0,\tau],
\\
\mcal W_u[\A,\B;\tau_0,\tau_0]&=\mrm{id}_V.
\end{eqaligned}
Let $Q_u(\tau)\coloneqq\rho(h_u(\tau))$ and set
\begin{equation}\label{eq:definition of V}
\mcal V_u(\tau)\coloneqq Q_u(\tau)\mcal W_u[\A,\B;\tau_0,\tau]Q_u(\tau_0)^{-1}.
\end{equation}
The product rule and \eqref{eq:differential equation satisfied by the line defect W_u} give
\begin{eqaligned}\label{eq:differential equation for the gauge conjugated line holonomy}
\frac{\rd\mcal V_u}{\rd\tau}&=-\left(Q_u\rho_*(\msf C_{u,\tau})Q_u^{-1}+Q_u\frac{\rd Q_u^{-1}}{\rd\tau}\right)\mcal V_u
\\
&=-\rho_*(\msf C_{u,\tau}')\mcal V_u,
\end{eqaligned}
where the last equality follows by applying $\rho_*$ to \eqref{eq:gauge transformation of the semidirect product line connection}. Since $\mcal V_u(\tau_0)=\mrm{id}_V$, uniqueness of the initial-value problem gives $\mcal V_u(\tau)=\mcal W_u[\A^g,\B^{g,\varrho};\tau_0,\tau]$. Taking $\tau_0=a_-$ and $\tau=a_+$ proves \eqref{eq:combined gauge transformation of line defects W_u}. For $\varrho=0$, we have $h_u=(g,0)$ and obtain \eqref{eq:gauge transformation of line defects W_{u}}. By \eqref{eq:boundary conditions for gauge invariant line defects}, $h_u(\tau)\to(1_G,0)$ as $\tau\to\pm\infty$, so both endpoint factors tend to $\mrm{id}_V$. If the limit in \eqref{eq:family of line defects parameterized by C} exists, the right-hand side of \eqref{eq:combined gauge transformation of line defects W_u} tends to $\mcal W_u[\A,\B;-\infty,+\infty]$. The transformed line operator has the same limit, which proves \eqref{eq:gauge invariance line defect}.

\subsubsection{Lines with Derivative Couplings}\label{sec:lines with derivative couplings}

We next consider lines \eqref{eq:path ordered line defect with finite holomorphic jets} and \eqref{eq:line operator with different derivative orders}, respectively. 

\paragraph{Gauge Transformation of Lines with Equal Derivative Orders.}\label{par:gauge transformation of lines with equal derivative couplings} Apply \eqref{eq:gauge transformation of the semidirect product line connection} to the line at each $q\in\mbb{D}$. For fixed $\tau$, write $g(\tau,q)=g(\tau,p)\exp s_\tau(q)$ near $p$, using the local inverse of the exponential at the identity. The map $q\mapsto g(\tau,p)\exp\bigl((j_p^N s_\tau)(z(q))\bigr)$ is holomorphic on $\mbb{D}$ and has the same $N$-jet at $p$ as $g(\tau,\cdot)$. By the chain rule, equality of these jets is preserved under holomorphic change of coordinates on $G$. In the frame $\rd z$ for the coadjoint-valued factor, multiplication and inversion are holomorphic, so taking the holomorphic jet at $p$ commutes with both operations. It also commutes with differentiation in $\tau$ and in any auxiliary real parameter, since the coordinate $z$ is fixed. The adjoint action is obtained by differentiating conjugation at the identity. The inhomogeneous term is obtained by differentiating $h_u(\tau,q)h_u(\tau+s,q)^{-1}$ at $s=0$. Taking $N$-jets in the connection transformation rule therefore gives
\begin{equation}\label{eq:gauge transformation of the line connection with holomorphic jets}
\left(\msf C_{u,\tau}^{(N)}\right)'=\mrm{Ad}_{h_u^{(N)}}\msf C_{u,\tau}^{(N)}
+h_u^{(N)}\frac{\rd (h_u^{(N)})^{-1}}{\rd\tau}.
\end{equation}
The initial-value argument in \eqref{eq:definition of V} and \eqref{eq:differential equation for the gauge conjugated line holonomy} now applies with $\rho_N$, $\msf C_{u,\tau}^{(N)}$, and $h_u^{(N)}$ in place of $\rho$, $\msf C_{u,\tau}$, and $h_u$. Taking $\tau_0=a_-$ and evaluating the solution at $\tau=a_+$ proves \eqref{eq:gauge transformation of a generalized Wilson line with derivative couplings}. 

\paragraph{Gauge Transformation of Lines with Different Derivative Orders.}\label{par:gauge transformation of lines with different derivative orders} For $N_{\A}\geq N_{\B}$, start with the group $H_p^{(N_{\A})}$, in which both components are taken through order $N_{\A}$. Reduce the coadjoint-valued component through order $N_{\B}$:
\begin{equation}\label{eq:reduction to different derivative orders}
\pi_{N_{\A},N_{\B}}\colon H_p^{(N_{\A})}\longrightarrow H_p^{(N_{\A},N_{\B})},
\qquad
(k,\lambda\,\rd z)\longmapsto
\left(k,(\lambda\bmod z^{N_{\B}+1})\,\rd z\right).
\end{equation}
This is a group homomorphism because reducing the result of the coadjoint action to order $N_{\B}$ depends only on the reductions of $k$ and $\lambda$ to that order. Its differential sends $\msf C_{u,\tau}^{(N_{\A})}$ to $\msf C_{u,\tau}^{(N_{\A},N_{\B})}$, and the homomorphism sends $h_u^{(N_{\A})}$ to $h_u^{(N_{\A},N_{\B})}$. Thus, the line operator defined by the representation $\rho_{N_{\A},N_{\B}}\circ\pi_{N_{\A},N_{\B}}$ of $H_p^{(N_{\A})}$ is exactly \eqref{eq:line operator with different derivative orders}. Applying \eqref{eq:gauge transformation of a generalized Wilson line with derivative couplings} to this representation proves \eqref{eq:gauge transformation of a line with different derivative orders}.

\smallskip To see what happens when $N_{\B}>N_{\A}$, take $g(z)=\exp(z^{N_{\A}+1}a)$ with $a\in\g$, and take $\beta_\tau=\lambda\,\rd z$ with $\lambda\in\g^*$ independent of $z$. The jet $j_p^{N_{\A}}g$ is the identity, while the coefficient of $z^{N_{\A}+1}$ in $\beta_\tau^g$ is $\mrm{ad}_a^*\lambda\,\rd z$. Whenever this is nonzero, the retained jet of $\beta_\tau^g$ distinguishes $g$ from the identity.

\paragraph{Coupling of Coadjoint-Valued Field to Higher Derivatives.}\label{par:coupling of coadjoint-valued fields to higher-order derivatives} To determine which higher coadjoint-valued coefficients can couple, let $\rho_{N_{\B}}$ be a representation of $H_p^{(N_{\B})}$ whose differential kills $(z^m a,0)$ for every $a\in\g$ and every $N_{\A}<m\leq N_{\B}$. Bracketing $(z^m a,0)$ with $(0,\lambda\,\rd z)$ gives
\begin{equation}\label{eq:constraint on higher coadjoint couplings}
(\rho_{N_{\B}})_*\left(0,z^m\mrm{ad}_a^*\lambda\,\rd z\right)=0
\qquad\text{for every }a\in\g\text{ and }\lambda\in\g^*.
\end{equation}
The span of the $\mrm{ad}_a^*\lambda$ is the annihilator of $\mfk z(\g)$ in $\g^*$. For semisimple $\g$, this is all of $\g^*$, so every coadjoint-valued  coefficient above order $N_{\A}$ acts trivially. 

\smallskip For connected reductive $G$, the adjoint action fixes the center $\mfk z(\g)$ pointwise, so the induced action on its dual $\mfk z(\g)^*$ is trivial. Write the coadjoint-valued factor as $\lambda(z)\,\rd z$ in the chosen frame. For $k\in G(T_{N_{\B}})$ and $Z\in\mfk z(\g)$, we have $\langle\mrm{Ad}_k^*\lambda(z),Z\rangle=\langle\lambda(z),\mrm{Ad}_{k^{-1}}Z\rangle=\langle\lambda(z),Z\rangle$. Thus, the semidirect-product law adds the restrictions of the two coadjoint-valued factors to the center. Taking the coefficient of $z^m$ after restriction therefore defines a homomorphism from $H_p^{(N_{\B})}$ to the additive group of $\mfk z(\g)^*$. Composing this homomorphism with a nontrivial holomorphic character gives a line that, for $u\ne0$, couples to the $m$th Taylor coefficient of $\beta_\tau$ valued in the dual of the center.

\bibliography{References}
\bibliographystyle{JHEP}

\end{document}